\documentclass[11pt, a4paper]{article}
\usepackage{url}
\usepackage{geometry}
\usepackage{a4wide}
\usepackage{graphicx}
\usepackage{natbib}
\usepackage{enumitem}
\usepackage{hyperref}
\usepackage{setspace}
\usepackage{booktabs}
\usepackage{amsmath, amsthm, amssymb, amsfonts}
\usepackage{bm, bbm}
\usepackage[dvipsnames]{xcolor}
\usepackage{pifont}
\usepackage{titletoc}
\usepackage[page, header]{appendix}

\theoremstyle{plain}
\newtheorem{assumption}{Assumption}
\newtheorem{definition}{Definition}

\newtheorem{corollary}{Corollary}
\newtheorem{remark}{Remark}
\newtheorem{theorem}{Theorem}
\newtheorem{lemma}{Lemma}
\newtheorem{proposition}{Proposition}
      
\allowdisplaybreaks

\DeclareMathAlphabet\mathbfcal{OMS}{cmsy}{b}{n}

\newcommand{\mbf}{\mathbf}
\newcommand{\mc}{\mathcal}
\newcommand{\bmx}{\begin{bmatrix}}
\newcommand{\emx}{\end{bmatrix}}

\newcommand{\eps}{\epsilon}

\newcommand{\vecop}{\mathsf{vec}}

\renewcommand{\l}{\left}
\renewcommand{\r}{\right}

\def\diag{\text{diag}}

\def\orc{\text{ORC}}
\def\imb{\text{IMB}}
\def\bmb{\text{BMB}}

\def\rce{\text{FPR}}

\def\rce{\text{DS}}

\def\wh{\widehat}
\def\wt{\widetilde}

\def\sign{\text{sign}}

\newcommand{\E}[0]{\mathsf{E}}
\newcommand{\Var}[0]{\mathsf{Var}}
\newcommand{\Cov}[0]{\mathsf{Cov}}
\newcommand{\tr}[0]{\mathsf{tr}}
\newcommand{\p}{\mathsf{P}}
\newcommand{\R}{\mathbb{R}}
\newcommand{\Z}{\mathbb{Z}}
\newcommand{\N}{\mathbb{N}}

\newcommand{\nn}{\nonumber}

\newcounter{scenario}
\newcommand{\scenario}[1]{%
\begingroup
\renewcommand{\thescenario}{D#1}%
\refstepcounter{scenario}%
\label{scenario:D#1}%
(\thescenario)%
\endgroup
}

\graphicspath{{./figs/}}

\title{Simultaneous inference for high-dimensional factor models}
\author{
Yuqi Zhang$^1$ \and
Matteo Barigozzi$^2$ \and
Haeran Cho$^3$
}

\begin{document}

\maketitle

\footnotetext[1]{School of Mathematics, University of Bristol.
Email: \url{yuqi.zhang@bristol.ac.uk}.
Supported by the Engineering and Physical Sciences Research Council (EP/S023569/1).}

\footnotetext[2]{Department of Economics, Universit\`a di Bologna.
Email: \url{matteo.barigozzi@unibo.it}.}

\footnotetext[3]{School of Mathematics, University of Bristol.
Email: \url{haeran.cho@bristol.ac.uk}.
Supported by the Engineering and Physical Sciences Research Council
(EP/Z531327/1).}


\begin{abstract}
We study simultaneous inference for loadings, factors and common components of approximate factor models for high-dimensional time series. We focus on principal component estimators in a setting where both the sample size $n$ and the cross-sectional dimension $p$ increase jointly, while the number of factors remains fixed. We first derive finite-sample error bounds for the estimators of loadings and factors, with which we establish non-asymptotic Gaussian approximation results for the maximum estimation errors of all three targets while permitting both temporal and cross-sectional dependence. These approximations lay the foundation for constructing confidence intervals with simultaneous coverage over the entire loading matrix, factor sequence, or the common components across all cross-sections and time stamps. To this end, we propose calibration methods utilising multiplier bootstrap and regularised estimation of the large covariance matrix of the limiting Gaussian distribution. We demonstrate their good performance on simulated datasets as well as in an application to monthly state-level employment growth rates in the United States.
\end{abstract}
\noindent%
{\it Keywords:} approximate factor model, simultaneous confidence interval, functional dependence measure, Gaussian approximation.

\section{Introduction}

Approximate factor models \citep{chamberlain1983} are widely used in analysing large panels of time series.
Under such models, a fixed number of latent factors drive pervasive correlations across the cross-sections of the data, while the remaining spurious dependence is captured by the idiosyncratic components. 
Principal component analysis has been popularly adopted for estimation, and consistency of the estimators has been well-established as both the cross-sectional and temporal dimensions increase \citep{bai2003}. 
Factor modelling has been successfully applied to forecasting \citep{stock2002forecasting}, covariance matrix estimation \citep{fan2013large}, multiple change point analysis \citep{barigozzi2018simultaneous}, and network estimation and forecasting \citep{barigozzi2022fnets}. 

The literature on inference for large approximate factor models has largely focused on pointwise results. \citet{bai2003} derives the asymptotic distributions of the estimators of loadings, factors and common components at given cross-section or time stamp, and analogous results for maximum likelihood estimators are found in \citet{bai2016maximum}; see also \citet{barigozzi2022estimation} for a review of identification conditions and the asymptotic properties of principal component estimators.
There exist various approaches to capturing the uncertainty arising from estimating loadings and factors, via subsampling \citep{maldonado2021accurate} or by estimating the covariance of the limiting Gaussian distribution \citep{fresoli2024dealing}. In the related literature on factor-augmented regressions, \citet{gonccalves2020bootstrapping} develop a bootstrap procedure that allows for cross-sectional dependence in the idiosyncratic components. 

In applications of factor models, we are often interested in making inference on several loadings, factors or common components \emph{simultaneously}, rather than pointwise. For instance, in analysing state-level employment growth in the United States (US), it is of interest to identify all the states and the months associated with significantly negative or positive common components, which are related to  macroeconomic movements such as recession and recovery. As the number of series and sample size increases, so does the number of quantities of interest.
\citet{wang2020simultaneous} study simultaneous inference on the loadings when the factors are observed. They calibrate maximum-type tests using a multiplier bootstrap, assuming independence over time and sub-exponential-type tails for the factors and idiosyncratic components. 
While this work provides a first result enabling simultaneous inference under factor models, strong assumptions on the dependence and tail behaviour limits the practical applicability of the proposed method. 
Besides, typically the factors are latent and both the factors and loadings need to be estimated from the same panel.

In this paper, we establish non-asymptotic bounds on the Gaussian approximation of the maximum estimation error of the loadings, the factors and the factor-driven common components, under weak moment conditions while permitting serial and cross-sectional dependence as well as the latency of factors.
We adopt the functional dependence framework of \citet{wu2005}, which is applicable to a wide range of linear and nonlinear time series. In the high-dimensional setting, \citet{zhang2017gaussian} establish Gaussian approximation results for sums of dependent random vectors under functional dependence and finite-moment conditions, which form the basis of our theoretical investigation.

We first establish finite-sample bounds for the estimation errors of the principal component estimators of the loadings and factors, which explicitly characterise the dependence of the estimation rates on the moment conditions, sample size $n$ and dimension $p$, while the factor number $r$ is treated as being fixed. 
We then establish finite-sample bounds on approximating the distributions of the maximum estimation errors over all $pr$ entries of the loading matrix, all $nr$ coordinates of the factor sequence, or all $pn$ common components, with those of the element-wise maxima of Gaussian random vectors of matching dimensions.
It is worthwhile to note that, as is typical in the approximate factor modelling literature, loadings and factors are identifiable up to a data-dependent alignment matrix, and our inferential guarantees are for suitably aligned loading matrix and factors. 
On the other hand, the identification of the common components does not require such an alignment matrix, and thus the Gaussian approximation result enables direct inference about the common components.

The Gaussian approximations involve covariance matrices which are unknown in practice. To obtain data-driven critical values, we consider independent multiplier bootstrap \citep{chernozhukov2023nearly} and blockwise multiplier bootstrap \citep{zhang2014bootstrapping} for loading and factor inference, where the multipliers are applied over time for loading inference and across the cross-sections for factor inference. 
Additionally, we also propose a calibration method based on regularised estimation of the large covariance matrix of the limiting Gaussian distribution. 
We assess the coverage of the resulting simultaneous confidence intervals numerically on simulated datasets, and demonstrate their good performance in comparison with ``oracle'' benchmarks.
Also, we analyse the US employment data where simultaneous inference for common and idiosyncratic components sheds light on nationwide and state-specific movements in the labor market. 

The rest of the paper is organised as follows. Section~\ref{sec:model} introduces the factor model and the principal component estimators, and gives finite-sample estimation error bounds. Section~\ref{sec:simul_inf} develops the Gaussian approximation results which lay the foundation for simultaneous inference for the loadings, factors and common components. Section~\ref{sec:cv} presents calibration methods for constructing simultaneous confidence intervals about each inferential target, which are numerically investigated on simulated data in Section~\ref{sec:simu}. Section~\ref{sec:real} applies the proposed methods to US state employment growth. The supplementary appendix contains all the proofs and additional numerical results.

\paragraph{Notations.} 
We write $[n] = \{1, \ldots, n\}$ for any positive integer $n$.
For a random variable $X$ and $\nu \ge 1$, we write $\Vert X \Vert_\nu = \{\E(\vert X \vert^\nu) \}^{1/\nu}$.
For a vector $\mbf a = (a_1, \ldots, a_p)^\top$, we denote its $\ell_\infty$-norm by $\vert \mbf a \vert_\infty = \max_{i\in[p]} \vert a_i \vert$ and $\ell_2$-norm by $\vert \mbf a \vert_2 = \sqrt{\sum_{i = 1}^p a_i^2}$.
For a matrix $\mbf A = [A_{ii'}, \, i \in [m], \, i' \in [n]] \in\mathbb R^{m\times n}$, 
we denote by $\mbf A^\top$ its transpose, and by $\mbf A_{i \cdot}$ and $\mbf A_{\cdot i}$ the $i$-th row and column vectors.
We denote the spectral norm of $\mbf A$ by $\Vert \mbf A \Vert$, and write $\Vert \mbf A \Vert_1 = \max_{i'\in[n]} \sum_{i=1}^m \vert A_{ii'}\vert$ and $\Vert \mbf A \Vert_\infty = \max_{i\in[m]} \sum_{i'=1}^n \vert A_{ii'}\vert$.
For a symmetric matrix $\mbf A$, we denote its smallest and largest eigenvalues by $\mu_{\min}(\mbf A)$ and $\mu_{\max}(\mbf A)$, respectively. 
By $\mbf I$, we denote the identity matrix. 
We denote the vectorisation of $\mbf A$ as $\vecop(\mbf A) \in \R^{mn}$, which stacks the columns of $\mbf A$, and write $\vert \mbf A \vert_2 = \vert \vecop(\mbf A) \vert_2$ and $\vert \mbf A \vert_\infty = \vert \vecop(\mbf A) \vert_\infty$.
We denote the Kronecker product by $\otimes$.
Given two sequences $\{a_n\}$ and $\{b_n\}$, we write $a_n = O(b_n)$ or equivalently $a_n \lesssim b_n$ if, for some finite positive constant $C$
there exists $N \in \N_0 = \N \cup \{0\}$ such that
$|a_n| |b_n|^{-1} \le C$ for all $n \ge N$, and $a_n \asymp b_n$ if $a_n = O(b_n)$ and $b_n = O(a_n)$.
We write $a_n = o(b_n)$ if, for every $\varepsilon > 0$, there exists $N \in \N_0$ such that $|a_n| |b_n|^{-1} \le \varepsilon$ for all $n \ge N$.
By $O_P$ and $o_P$, we denote the probabilistic extensions of $O$ and~$o$, respectively.

\section{Model and estimation}
\label{sec:model}

\subsection{Factor model for vector time series}

We consider a sequence of mean-zero time series
$\{X_{it}, \, i \in \N, \, t \in \Z\}$ under a factor model
\begin{align}
\label{eq:vec:model}
X_{it} = \bm\lambda_i^\top \mbf F_t + \xi_{it} =: \chi_{it} + \xi_{it}, 
\end{align}
where $\mbf F_t = (F_{1t}, \ldots, F_{rt})^\top \in \R^r$ denotes the latent factor time series of fixed dimension $r$, and $\bm\lambda_i \in \R^{r}$ the loadings.
For fixed $n, p \in \N$, we observe a vector time series $\{\mbf X_t\}_{t \in [n]}$ with $\mbf X_t = (X_{1t}, \ldots, X_{pt})^\top$ which admits a decomposition into the factor-driven common component $\bm\chi_t = (\chi_{1t}, \ldots, \chi_{pt})^\top$ with the loading matrix $\bm\Lambda = [\bm\lambda_1, \ldots, \bm\lambda_p]^\top$, and the idiosyncratic component $\bm\xi_t = (\xi_{1t},\ldots, \xi_{pt})^\top$.
In investigating the asymptotic properties of the estimators under factor models, the standard approach is to let $n$ and $p$ diverge while~$r$ remains fixed; see, e.g.\ \citet{bai2003} and \citet{barigozzi2022estimation}.
Our aim lies in deriving non-asymptotic distributional results for loadings, factors and common components under~\eqref{eq:vec:model}.
Where there is no confusion, we use ``for all $p \in \N$'' and ``for all $p \ge r$'' interchangeably.

We allow both the factors and the idiosyncratic components to be serially dependent, and also permit weak cross-sectional dependence in the latter.
For the characterisation of the dependence, let us define the functional dependence measure for high-dimensional time series.
\begin{definition}[Functional dependence measures, \citealp{zhang2017gaussian}]\label{def:vec_fdm_main}
Let $\{\mbf Y_t\}_{t\in\Z}$ be a mean-zero process in $\R^d$ with $\mbf Y_t = (Y_{1t}, \ldots, Y_{dt})^\top$, $\sup_{t\in\Z}\Vert \mbf Y_t\Vert_q<\infty$ with some $q\ge 1$, and $\{\mbf Y_t\}_{t\in\Z}$ admits the causal representation $\mbf Y_t = \mbf g(\mc F_t)=(g_1(\mc F_t),\ldots,g_d(\mc F_t))^\top$, where $\{\bm\varepsilon_t\}_{t\in\Z}$ is a sequence of i.i.d.\ random elements and $\mc F_t=(\ldots,\bm\varepsilon_{t-1},\bm\varepsilon_t)$.
For any $s\in\Z$, let $\mc F_{t,\{s\}}=(\ldots,\bm\varepsilon_{s-1},\bm\varepsilon_s',\bm\varepsilon_{s+1},\ldots,\bm\varepsilon_t)$, where $\bm\varepsilon_s'$ is an i.i.d.\ copy of $\bm\varepsilon_s$, independent of $\{\bm\varepsilon_t\}_{t\in\Z}$. 
With this, we write $\mbf Y_{t,\{s\}} = \mbf g(\mc F_{t,\{s\}})$, and define the functional dependence measures for individual coordinates and the vector process as $\delta_{jt,q}(Y) = \Vert Y_{jt}-Y_{jt,\{0\}}\Vert_q$ and $\omega_{t,q}(\mbf Y) = \Vert\vert\mbf Y_t-\mbf Y_{t,\{0\}}\vert_\infty\Vert_q$, respectively.
For $\kappa\ge 0$, we define the corresponding dependence-adjusted norms as $\Vert Y_{j\cdot}\Vert_{q,\kappa} = \sup_{m\ge 0}(m+1)^\kappa\sum_{t=m}^\infty\delta_{jt,q}(Y)$ and $\Vert\vert\mbf Y_\cdot\vert_\infty\Vert_{q,\kappa} = \sup_{m\ge 0}(m+1)^\kappa\sum_{t=m}^\infty\omega_{t,q}(\mbf Y)$.
\end{definition}
This framework captures both the magnitude and the persistence of temporal dependence without imposing a specific parametric dependence structure.
Specifically, $\delta_{jt,q}(Y)$ measures the effect at time $t$ on $\{Y_{jt}\}_{t \in \Z}$, of replacing the innovation at time zero while keeping all other innovations unchanged. The corresponding dependence-adjusted norm $\Vert Y_{j\cdot}\Vert_{q,\kappa}$ aggregates the remaining effect of this perturbation from lag $m$ onwards and controls the rate at which such dependence decays. In particular, the finiteness of $\Vert Y_{j\cdot}\Vert_{q,\kappa}$ implies that $\sum_{t=m}^\infty \delta_{jt,q}(Y) = O((m+1)^{-\kappa})$, so that a larger value of $\kappa$ corresponds to faster decay of temporal dependence. 
The definitions $\omega_{t, q}(\mbf Y)$ and $\Vert\vert\mbf Y_\cdot\vert_\infty\Vert_{q,\kappa}$ account for high dimensionality.

With these definitions, we make the following assumptions that ensure identifiability under~\eqref{eq:vec:model} and describe the degree of dependence in $\{\bm\chi_t\}_{t\in \Z}$ and $\{\bm\xi_t\}_{t\in \Z}$.
\begin{assumption}
\label{assum:common}
\begin{enumerate}[label = (\roman*)]
\item \label{assum:common:loading}
There exist a positive definite matrix $\bm\Sigma_\Lambda \in \R^{r \times r}$ and a constant $C_\Lambda > 0$, such that
$\Vert p^{-1} \bm\Lambda^\top\bm\Lambda - \bm\Sigma_\Lambda \Vert \le {C_\Lambda}p^{-1/2}$ for all $p \in \N$.
Also, $\sup_{i \in \N} \vert \bm\lambda_i \vert_2 \le M_\Lambda$ for some $M_\Lambda \in (0, \infty)$.
\item \label{assum:common:fdm}
$\{\mbf{F}_t\}_{t\in\Z}$ is a mean-zero process admitting the causal representation in Definition~\ref{def:vec_fdm_main}.
Also, for some $q_F > 4$ and $\kappa_F >1/2 - 1/q_F$, there exists a constant $K_F > 0$ which only depends on $q_F$ and $\kappa_F$, such that $\max_{j\in[r]} \l\Vert  F_{j \cdot} \r\Vert_{q_F,\kappa_F} 
\le K_F$. 
\item \label{assum:common:GammaF}
The matrix
$\bm\Gamma_F = \E(\mbf F_t \mbf F_t^\top)$ is positive definite with $0 < m_F \le \mu_{\min}(\bm\Gamma_F) \le \mu_{\max}(\bm\Gamma_F) \le M_F <\infty$, for some $m_F, M_F \in (0, \infty)$ independent of $t$.
\end{enumerate}
\end{assumption}

\begin{assumption}
\label{assum:idio}
The following conditions hold for all $p \in \N$.
\begin{enumerate}[label = (\roman*)]
\item \label{assum:idio:fdm}
$\{\bm{\xi}_t\}_{t\in\Z}$ is a mean-zero process admitting the causal representation in Definition~\ref{def:vec_fdm_main}.
Also, for some $q_\xi > 4$ and $\kappa_\xi >1/2 - 1/q_\xi$, there exists a constant $K_\xi > 0$ which only depends on $q_\xi$ and $\kappa_\xi$, such that 
\[
\max\l\{\sup_{\mbf a=(a_1,\ldots,a_p)^\top\in\R^p:\,\vert \mbf a\vert_2=1} \l\Vert \sum_{h=1}^p a_h  \xi_{h\cdot} \r\Vert_{q_\xi,\kappa_\xi},\ \frac{\l\Vert \l\vert\bm\xi_\cdot \r\vert_\infty\r\Vert_{q_\xi,\kappa_\xi}}{p^{1/q_\xi}} \r\} \le K_\xi.
\]
\item \label{assum:idio:c-s}
For all $i, j \in [p]$ and $t, h \in \Z$, we write $\gamma_{\xi, ij}(h) = \E(\xi_{it} \xi_{j, t - h})$. Then, there exists some constant $M_\xi>0$ independent of $p$, such that
$\max_{i\in[p]} \sum_{{j=1, j\ne i}}^p \l\vert \gamma_{\xi, ij}(0)\r\vert \le M_\xi$.
\end{enumerate}
\end{assumption}

Assumption~\ref{assum:common}~\ref{assum:common:loading} and~\ref{assum:common:GammaF} imply the pervasiveness of the factors in the sense that the $r$ non-zero eigenvalues of the common component covariance matrix diverge linearly with $p$. Similar conditions are frequently found in the literature, see Assumption~B of \citet{bai2003} and Assumption~1~(a) of \cite{barigozzi2022estimation}. 
Assumption~\ref{assum:common}~\ref{assum:common:fdm} permits serially dependent factors in the functional dependence framework.
Assumption~\ref{assum:idio}~\ref{assum:idio:fdm} simultaneously controls the degree of temporal and cross-sectional dependence in $\{\bm\xi_t\}_{t\in \Z}$. 
Under Assumption~\ref{assum:idio}, the largest eigenvalue of the idiosyncratic covariance matrix is bounded uniformly in $p$, which is a standard requirement in approximate factor models; see e.g.\ \citet{fan2013large}.
We show that Assumption~\ref{assum:idio} holds for a class of linear processes; see Lemma~\ref{lem:verify:linear_xi} in Appendix~\ref{app:gauss:factor}. 

\begin{assumption}
\label{assum:indep}
The processes $\{\mbf F_t, \, t \in \Z \}$ and $\{\xi_{it}, \, i \in \N, \, t \in \Z \}$ are mutually independent.
\end{assumption}

We may relax this assumption and permit weak dependence between the factors and the idiosyncratic component, at the cost of imposing additional moment conditions on the processes formed by the products of $\mbf F_t$ and $\bm\xi_t$; we refer to \citet{barigozzi2022estimation} for an in-depth discussion on this point.

\subsection{Principal component estimation and finite-sample bounds}\label{sec:PCA}

Let us denote by $\wh{\bm\Gamma}_X = n^{-1} \sum_{t \in [n]} \mbf X_t \mbf X_t^\top$ the sample covariance matrix, and let $\wh{\mbf M} \in\R^{r\times r}$ denote the diagonal matrix containing the $r$ largest eigenvalues of $\wh{\bm\Gamma}_X$ and $\wh{\mbf V}\in\R^{p\times r}$ the matrix containing the corresponding normalised eigenvectors.
Adopting the principal component-based estimation of \citet{bai2003}, we set
\begin{align}
\label{eq:estimator}
\wh{\bm\lambda}_i = \wh{\mbf M}^{1/2}\wh{\mbf V}_{i\cdot}^\top, \quad  \wh{\mbf F}_t = \wh{\mbf M}^{-1/2} \wh{\mbf V}^\top \mbf X_t  \text{ \ and \ }\wh{\chi}_{it}=\wh{\bm\lambda}_i^\top\wh{\mbf F}_t \text{ \ for\ } i\in[p] \text{ and } t\in[n].
\end{align}
With $\wh{\bm\Lambda} = [\wh{\bm\lambda}_1,\ldots,\wh{\bm\lambda}_p]^\top$ and $\wh{\mbf F} = [\wh{\mbf F}_1,\ldots,\wh{\mbf F}_n]^\top$, the principal component estimators in~\eqref{eq:estimator} satisfy $n^{-1}\wh{\mbf F}^\top\wh{\mbf F} = \mbf I_r$ and $\wh{\bm\Lambda}^\top\wh{\bm\Lambda} = \wh{\mbf M}$.
These normalisations arise from the estimation method and do not impose corresponding restrictions on $\bm\Gamma_F$ and $\bm\Lambda$, see Assumption~\ref{assum:common}. 
For any invertible matrix $\mbf R\in\R^{r\times r}$, the transformation $(\bm\lambda_i,\mbf F_t)\mapsto(\mbf R^\top \bm\lambda_i,\mbf R^{-1}\mbf F_t)$ leaves the common component unchanged.
The loadings and factors are therefore identified only up to an invertible transformation, and their estimation errors are considered after a suitable alignment. 
To this end, we define 
\begin{align}
\label{eq:hat:H}
\wh{\mbf H} = \frac{\mbf F^\top\mbf F}{n} \frac{\bm\Lambda^\top\wh{\bm\Lambda}}{p}\l( \frac{\wh{\mbf M}}{p} \r)^{-1},
\end{align}
where $\mbf F = [\mbf F_1, \ldots, \mbf F_n]^\top \in\R^{n \times r}$.
Proposition~\ref{prop:hat} below establishes finite-sample bounds on the estimation errors of loading and factor estimators up to an alignment which, to our best knowledge, are new to the literature and of interest on their own.
Further, they form the basis for the Gaussian approximation results in Section~\ref{sec:simul_inf} that underpin the proposed simultaneous inferential tools, where the derivation of the non-asymptotic approximation bound cannot be achieved with the existing asymptotic results.

\begin{proposition}
\label{prop:hat}
Suppose that Assumptions~\ref{assum:common}, \ref{assum:idio} and \ref{assum:indep} hold, and let $q = \min(q_F, q_\xi)$ with $q_F$ and $q_\xi$ specified in Assumptions~\ref{assum:common}~\ref{assum:common:fdm} and~\ref{assum:idio}~\ref{assum:idio:fdm}.
Then, there exist constants $L_0, L_\Lambda, L_F > 0$, depending only on the constants in Assumptions~\ref{assum:common}, \ref{assum:idio} and \ref{assum:indep}, such that for all $n$, $p$ and $\delta\in(0,1)$ satisfying 
\begin{align}
\sqrt{\frac{\log(p/\delta)}{n}} + \frac{\log^2(p)}{n^{1-2/q}}\l(\frac{p}{\delta} \r)^{2/q} + \frac{1}{p} \le L_0,
\label{eq:small_error:prop1}
\end{align}
we have with probability at least $1-\delta$:
\begin{enumerate}[label = (\roman*)]
\item \label{prop:hat:H} The loading estimators $\wh{\bm\lambda}_i, \, i \in [p]$, satisfy
\begin{align*}
\l(\frac{1}{p} \sum_{i=1}^p \l\vert \wh{\bm\lambda}_i - \wh{\mbf H}^\top \bm\lambda_i \r\vert_2^2 \r)^{1/2}
&\le L_\Lambda\l\{ \sqrt{\frac{\log(p/\delta)}{n}} + \frac{\log^2(p)}{n^{1-2/q}}\l(\frac{p}{\delta}\r)^{2/q} + \frac{1}{p} \r\}.
\end{align*}
\item \label{prop:hat:F}
$\wh{\mbf H}$ is invertible and the factor estimators $\wh{\mbf F}_t, \, t \in [n]$, satisfy
\begin{align*}
\l(\frac1n \sum_{t=1}^n \l\vert \wh{\mbf F}_t - \wh{\mbf H}^{-1}\mbf F_t \r\vert_2^2 \r)^{1/2} 
\le L_F\l\{ \frac{1}{\sqrt{p}} + \l[ \sqrt{\frac{\log(p/\delta)}{n}} + \frac{\log^2(p)}{n^{1-2/q}}\l(\frac{p}{\delta} \r)^{2/q} \r]^{3/2} \r\}.
\end{align*}
\end{enumerate}
\end{proposition}

The estimation errors of the loadings and factors are primarily driven by the temporal averages $n^{-1}\sum_{t=1}^n \mbf F_t\xi_{it} $ and the cross-sectional averages of $p^{-1}\sum_{i=1}^p\bm\lambda_i \xi_{it}$, respectively.
The condition in~\eqref{eq:small_error:prop1} implies that $p\log^q(p) = o(n^{q/2-1})$; later in Section~\ref{sec:simul_inf}, we specify the requirements on the relative growth rates of $n$ and $p$ for establishing the key results enabling simultaneous inference.

Proposition~\ref{prop:hat}~\ref{prop:hat:H} yields, for any fixed $\delta \in (0, 1)$,
$p^{-1/2} \vert\wh{\bm\Lambda}-\bm\Lambda\wh{\mbf H}\vert_2 \lesssim \sqrt{\log(p)/n} + p^{-1}$ with probability greater than $1 - \delta$, provided that either $p\log^{3q/4}(p) = O(n^{q/4-1})$ or $p^{1+2/q}\log^2(p) = O(n^{1-2/q})$, 
which matches the known asymptotic rate of $O_p(n^{-1/2} + p^{-1})$ 
up to the factor of $\log(p)$, a price to pay for the non-asymptotic analysis.
Similarly, Proposition~\ref{prop:hat}~\ref{prop:hat:F} gives
$n^{-1/2} \vert\wh{\mbf F} - \mbf F (\wh{\mbf H}^{-1})^\top\vert_2 \lesssim p^{-1/2}$, provided that $p\log^{3/2}(p) = O(n^{3/2})$ and $p^{1/2+3/q}\log^3(p) = O(n^{3/2-3/q})$, 
which coincides with the known asymptotic rate of $O_P(p^{-1/2} + n^{-1})$ for such $p$ and $n$. 
In all above, the range of permitted $(n, p)$ grows wider with increasing $q$. 

\section{Gaussian approximation for simultaneous inference}
\label{sec:simul_inf}

We establish non-asymptotic bounds on the Kolmogorov distance between the distribution of the maximum estimation error of the loadings, factors and common components, and its Gaussian approximation (Sections~\ref{sec:simul:loading}--\ref{sec:simul:common}), building upon the literature on high-dimensional central limit theorems.
For this, we impose an additional 
condition on the eigenvalues of $\bm\Gamma_\chi = \E(\bm\chi_t\bm\chi_t^\top)$, the covariance matrix of $\bm\chi_t$, with $\mu_{\chi, j}$ denoting its $j$-th largest eigenvalue.

\begin{assumption}
\label{assum:eigval}
There exist pairs of fixed, positive constants $(\alpha_{\chi,\ell},\beta_{\chi,\ell}), \,\ell \in[r]$, such that for all $p \in \N$,
\begin{align*}
\beta_{\chi,1}\ge \frac{\mu_{\chi,1}}{p}\ge  \alpha_{\chi,1}>\beta_{\chi,2}\ge\ldots\ge\alpha_{\chi,r-1}>\beta_{\chi,r}\ge\frac{\mu_{\chi,r}}{p}\ge \alpha_{\chi,r}> 0.
\end{align*}
\end{assumption}

Assumption~\ref{assum:eigval}, combined with Assumptions~\ref{assum:common}~\ref{assum:common:loading} and~\ref{assum:common:GammaF}, indicate that the eigenvalues of $\bm\Gamma_F^{1/2}\bm\Sigma_\Lambda \bm\Gamma_F^{1/2}$ are distinct. 
Similar conditions are frequently found in the literature where the focus lies in establishing the pointwise asymptotic normality of $\wh{\bm\lambda}_i$ and $\wh{\mbf F}_t$, see e.g.\ \citet[Assumption~G]{bai2003}, \citet[Assumption~6]{baltagi2021estimating} and \citet[Assumption~3]{barigozzi2022estimation}.
As seen in Proposition~\ref{prop:hat}, the loading matrix and the factors are recoverable up to an alignment matrix $\wh{\mbf H}$. 
Assumption~\ref{assum:eigval} allows us to investigate the finite-sample properties of $\wh{\mbf H}$, which are required for deriving the non-asymptotic distributional properties of the estimators. 

\subsection{Loadings}
\label{sec:simul:loading}

With $\bm\Gamma_F$ and $\bm\Sigma_\Lambda$ defined in Assumption~\ref{assum:common}, we write the eigendecomposition of $\bm\Gamma_F^{1/2} \bm\Sigma_\Lambda \bm\Gamma_F^{1/2}$~as
\begin{align}
\bm\Gamma_F^{1/2} \bm\Sigma_\Lambda \bm\Gamma_F^{1/2} = \mbf V_0 \mbf M_0 \mbf V_0^\top,
\label{eq:decomp:FlamF}
\end{align}
where $\mbf M_0$ denotes the diagonal matrix with the eigenvalues on the diagonal in decreasing order, and $\mbf V_0$ the matrix of corresponding normalised eigenvectors. 
With these, let us define
\begin{align}
\bm\eta_{\Lambda,t} = \vecop\l( \mbf V_0^\top \bm\Gamma_F^{-1/2} \mbf F_t \bm\xi_t^\top \r) = (\mbf I_p \otimes \mbf V_0^\top \bm\Gamma_F^{-1/2}) \vecop(\mbf F_t\bm\xi_t^\top ) \in \R^{pr}.
\label{eq:eta_t}
\end{align}
Then, the following decomposition holds:
\begin{align}
\l(\mbf I_p\otimes \mbf J_0 \r)\sqrt{n} \l[\l(\wh{\bm\lambda}_1 - \wh{\mbf H}^\top \bm\lambda_1 \r)^\top,\ldots,\l(\wh{\bm\lambda}_p - \wh{\mbf H}^\top \bm\lambda_p \r)^\top \r]^\top
= \bm\eta_\Lambda +\mbf R_{\Lambda},\label{eq:load:decomp}
\end{align}
where $\bm\eta_\Lambda = n^{-1/2} \sum_{t=1}^n \bm\eta_{\Lambda,t}$, gives the leading contribution and $\mbf R_\Lambda$ is the remainder. 
Here, $\mbf J_0$ is an $r \times r$ diagonal matrix with entries $\pm 1$, and accounts for the sign indeterminacy of the sample and population eigenvectors (see also Lemma~\ref{lem:nonasym:H}).
Since multiplication by $\mbf I_p \otimes \mbf J_0$ leaves the $\ell_\infty$-norm unchanged, we show that $\vert \mbf R_\Lambda \vert_\infty$ is negligible while approximating the distribution of $\vert \bm\eta_\Lambda \vert_\infty$ by the element-wise maximum of a Gaussian random vector of the same dimension. 
To specify the limiting Gaussian distribution, let us define the long-run covariance matrix of $\{\bm\eta_{\Lambda,t}\}_{t\in\Z}$ and place the following condition:

\begin{assumption}
\label{assum:lrv}
Let $\bm\Theta_\Lambda = \l[\bm\Theta_{\Lambda,ih}\r]_{i,h\in[p]} \in \R^{pr\times pr}$ denote the long-run covariance matrix of $ \{\bm\eta_{\Lambda, t}\}_{t \in \Z}$, which
consists of $p^2$ blocks with its $(i,h)$-th block $\bm\Theta_{\Lambda,ih} = [\Theta_{\Lambda,ih, jk}]_{j, k \in [r]} \in\R^{r \times r}$, given by
\[
\bm\Theta_{\Lambda,ih} = \mbf V_0^\top \bm\Gamma_F^{-1/2} \l\{\lim_{n\to \infty} \frac{1}{n}\sum_{t,s = 1}^n \E\l(\mbf F_t \mbf F_s^\top\r) \E\l(\xi_{it} \xi_{h s} \r) \r\} \bm\Gamma_F^{-1/2} \mbf V_0 \text{ \  for \ } i,h\in[p].
\]
Then, we assume that the diagonal entries of $\bm\Theta_\Lambda$ satisfy, for all $p \in \N$,
\[
0 < \min_{i\in[p]}\min_{j\in[r]} \Theta_{\Lambda,ii,jj}
\le \max_{i\in[p]}\max_{j\in[r]}  \Theta_{\Lambda,ii,jj} < \infty.
\]
\end{assumption}
Assumption~\ref{assum:lrv} requires the variances of the coordinates of the leading term, $\bm\eta_{\Lambda}$, to be uniformly bounded away from zero and infinity. 
The covariance matrix $\bm\Theta_\Lambda$ is well-defined under Assumptions~\ref{assum:common}~\ref{assum:common:fdm} and~\ref{assum:idio}~\ref{assum:idio:fdm}, which ensures that for all $i,h\in[p]$ and $j,\ell \in[r]$, 
\begin{align*}
\frac{1}{n}\sum_{t,s = 1}^n \E\l(F_{jt}  F_{\ell s}\r) \E\l(\xi_{it} \xi_{h s} \r) &= \sum_{k=-(n-1)}^{n-1}\l(1-\frac{\vert k\vert}{n} \r)\E\l(F_{j0}  F_{\ell k}\r) \E\l(\xi_{i0} \xi_{h k} \r) \\
&\to \sum_{k\in\Z}\E\l(F_{j0}  F_{\ell k}\r) \E\l(\xi_{i0} \xi_{h k} \r) < \infty \quad \text{ as $n \to \infty$.}
\end{align*}

\begin{assumption}
\label{assum:dim}
We assume that $q = \min(q_F, q_\xi) > 8$, with $q_F$ and $q_\xi$ specified in Assumptions~\ref{assum:common}~\ref{assum:common:fdm} and~\ref{assum:idio}~\ref{assum:idio:fdm}, and 
$\sqrt{n\log(pn)} = o(p)$ and $p \log^{3q/4}(pn) = o(n^{q/4-1})$.
\end{assumption}

\begin{figure}[!t]
\centering
\includegraphics[width=0.65\linewidth]{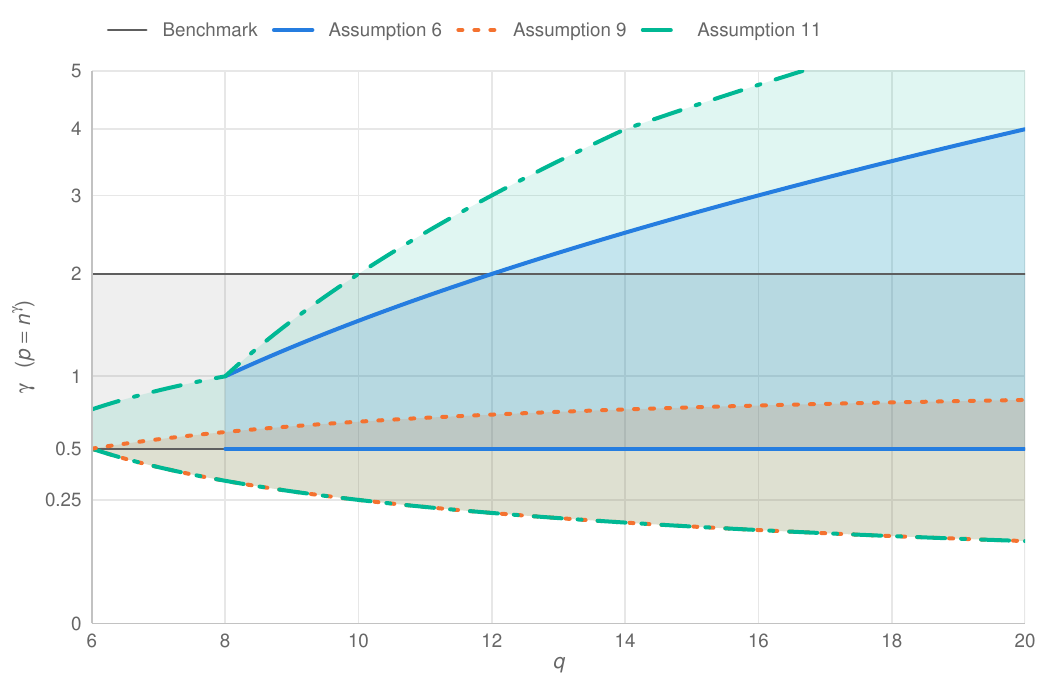}
\caption{Ranges of dimensions $(p, n)$. Writing $p = \lfloor n^\gamma \rfloor$, we plot the permitted ranges of $\gamma$ ($y$-axis) under Assumptions~\ref{assum:dim} (solid, blue), \ref{assum:dim:F} (dotted, orange) and \ref{assum:dim:cc} (dot-dashed, green),
as~$q$~therein varies ($x$-axis) which represents the number of existing moments in the data and satisfies $q > 6$. The $y$-axis is on a square root scale. 
We also present the requirement made in \cite{bai2003} for the pointwise asymptotic normality as a benchmark (solid, grey).}
\label{fig:gamma}
\end{figure}

\begin{remark}
The leading term in~\eqref{eq:load:decomp}, namely $\bm\eta_{\Lambda}$, has each of its coordinates given by a finite linear combination of the products $F_{jt}\xi_{it}$ which, by Hölder’s inequality, have finite $q/2$ moments under Assumptions~\ref{assum:common}~\ref{assum:common:fdm} and~\ref{assum:idio}~\ref{assum:idio:fdm}.
This underlies the requirement that $q > 8$, and also the upper-growth rate requirement on $p$ in Assumption~\ref{assum:dim}, under which we apply the Gaussian approximation result of \citet{zhang2017gaussian} developed in the functional dependence framework.
The lower-growth requirement on~$p$ therein controls the estimation error, and it nearly matches the requirement that $\sqrt n = o(p)$ for the pointwise asymptotic normality of the loading estimator \citep{bai2003}.
A sufficient condition for Assumption~\ref{assum:dim} is that $p = \lfloor n^{\gamma} \rfloor$ with $1/2 < \gamma < (q-4)/4$, where the admissible range is non-empty for $q > 8$ and increases with $q$. We refer to Figure~\ref{fig:gamma} for the visualisation of the range.
\end{remark}

\begin{theorem}
\label{thm:vec_simul_infer}
Suppose that Assumptions~\ref{assum:common}, \ref{assum:idio}, \ref{assum:indep}, \ref{assum:eigval}, \ref{assum:lrv} and~\ref{assum:dim} hold, and write $\kappa = \min(\kappa_F, \kappa_\xi)$, with $\kappa_F$ and $\kappa_\xi$ are specified in Assumptions~\ref{assum:common}~\ref{assum:common:fdm} and~\ref{assum:idio}~\ref{assum:idio:fdm}, respectively. 
Then there exists a Gaussian random vector $\bm\zeta_{\Lambda} \sim \mathcal{N}_{pr}(0,\bm\Theta_\Lambda)$ with $\bm\Theta_\Lambda$ defined in Assumption~\ref{assum:lrv}, such that 
\begin{align}
&\quad\; \sup_{z\ge 0}\l\vert \p\l( \max_{i\in[p]} \sqrt{n}\vert \wh{\bm\lambda}_i- \wh{\mbf H}^\top\bm\lambda_i\vert_\infty \le z \r)
-
\p\l( \vert \bm\zeta_\Lambda \vert_\infty \le z \r) \r\vert \nonumber\\
&\lesssim \l\{\frac{p\log^{3q/4}(pn)}{n^{q/4-1}}  \r\}^{2/(q+2)} + \frac{\log^{(9\kappa+2)/(11\kappa + 3)}(pn)}{n^{\kappa/(11\kappa + 3)}}  + \frac{\sqrt{n\log(pn)}}{p}
\label{eq:thm:vec_simul_infer}
\end{align}
for all $n, p \in \N$, and the right-hand side (RHS) of~\eqref{eq:thm:vec_simul_infer} tends to zero
as $\min(n, p) \to \infty$ under Assumption~\ref{assum:dim}.
\end{theorem}

To the best of our knowledge, the only result available for simultaneous inference on the loadings in high-dimensional factor models, is derived in \citet{wang2020simultaneous} when the factors are observed, under temporal independence and exponential-type tail conditions. 
Theorem~\ref{thm:vec_simul_infer} allows for a more general setting which permits serial dependence, heavier-tailed data under finite-moment conditions, as well as the latency of the factor time series. 

Non-asymptotic bounds for Gaussian approximation in high dimensions are available for both independent \citep{chernozhukov2023nearly} and dependent \citep{chang2024central} random vectors. 
Theorem~\ref{thm:vec_simul_infer} builds on \citet{zhang2017gaussian} who consider the problem of approximating sums of high-dimensional stationary time series by Gaussian vectors within the functional dependence framework.
The first two terms in the RHS of~\eqref{eq:thm:vec_simul_infer} are due to approximating the distribution of $\vert \bm\eta_{\Lambda} \vert_\infty$, while the third is from bounding $\vert \mbf R_{\Lambda} \vert_\infty$. 
As $q$ increases, the polynomial dependence on $p$ in the first term weakens. 
The second term is attributed to balancing between the truncation and other approximation errors, which arises from replacing the original process with its $m$-dependent approximation (see Theorem~7.4 of \citealp{zhang2017gaussian}).
With the parameter $\kappa$ governing the rate at which temporal dependence decays, it is made smaller as the temporal dependence weakens.

\subsection{Factors}
\label{sec:simul:factor}

Let us define $\bm\eta_F = (\bm\eta_{F, 1}^\top, \ldots, \bm\eta_{F, n}^\top)^\top$, where
\begin{align}
\bm\eta_{F,t} = \mbf M_0^{-1} \mbf V_0^\top \bm\Gamma_F^{1/2} \frac{1}{\sqrt{p}}\bm\Lambda^\top \bm\xi_t \in\R^r,\quad t\in[n].\label{eq:eta_F}
\end{align}
Then, we consider the following decomposition
\begin{align}
\l(\mbf I_n \otimes \mbf J_0 \r) \sqrt{p} \bmx \l( \wh{\mbf F}_1 - \wh{\mbf H}^{-1} \mbf F_1 \r)^\top & \dots & \l( \wh{\mbf F}_n - \wh{\mbf H}^{-1} \mbf F_n \r)^\top \emx^\top = \bm\eta_F + \mbf R_F, \label{eq:F:decomp}
\end{align}
where $\bm\eta_F$ leads the contribution to the error in factor estimation, $\mbf R_F$ denotes the remainder, and $\mbf J_0$ is defined in Section~\ref{sec:simul:loading}.
Unlike $\bm\eta_\Lambda$, which involves summation over time, $\bm\eta_F$ is driven by cross-sectional aggregation of the idiosyncratic components. As the cross-sections of $\mbf X_t$, and consequently $\bm\xi_t$, generally do not have a natural ordering, their dependence cannot be characterised in the same way as temporal dependence. We therefore impose the following Assumption~\ref{assum:linear:xi}, which provides a structural representation of $\bm\xi_t$.

\begin{assumption}
\label{assum:linear:xi}
We suppose that $\bm\xi_t = \sum_{s = 0}^\infty \mbf A_s \mbf u_{t-s}$, where $\mbf u_t = (u_{1t},\ldots,u_{pt})^{\top}, \, t \in \Z$, are i.i.d.\ random vectors with independent entries satisfying $\E(u_{it})=0$, $\E(u_{it}^2) = 1$
and $\max_{i\in[p]} \Vert u_{it} \Vert_{q_u} \le C_{u}$ for some constants $q_u > 4$ and $C_u > 0$.
Further, we assume that there exist constants $C_A>0$ and $\rho_A > 2$ such that for all $s \ge 0$ and $p \in \N$,
\[
\max\l\{\l\Vert \mbf A_s \r\Vert_1,\, \l\Vert \mbf A_s \r\Vert_\infty,\, \max_{i \in [p]} \vert \mbf A_{s, i \cdot} \vert_2 \r\} \le C_A(1+s)^{-\rho_A}.
\]
\end{assumption}

The conditions on the coefficient matrices $\mbf A_s$ allow for serial dependence that decays polynomially, 
while the uniform bounds on $\Vert\mbf A_s\Vert_1$ and $\Vert\mbf A_s\Vert_\infty$ are in line with the weak cross-sectional dependence imposed on $\bm\xi_t$ under Assumption~\ref{assum:idio}~\ref{assum:idio:c-s}.
A similar assumption is made by \citet{barigozzi2022fnets} in the context of high-dimensional vector autoregressive time series estimation.
Under Assumption~\ref{assum:linear:xi}, we can show that Assumption~\ref{assum:idio} on $\bm\xi_t$ holds (Lemma~\ref{lem:verify:linear_xi}) and, moreover, $\bm\eta_F$ can be expressed as a sum of independent random vectors, which enables the application of the high-dimensional central limit theorem of \citet{chernozhukov2023nearly} developed for independent data.

We next make the following assumptions on the covariance matrix of $\bm\eta_F$ and the relative growth of $n$ and $p$. 
\begin{assumption}
\label{assum:lrv_f}
Let $\bm\Theta_F = [\bm\Theta_{F,ts}]_{t,s\in[n]} \in \R^{nr\times nr}$ denote the covariance matrix of $\bm\eta_{F}$, which consists of $n^2$ blocks with its $(t, s)$-th block $\bm\Theta_{F,ts} = [\Theta_{F,ts,j \ell}]_{j,\ell\in[r]} \in \R^{r \times r}$, given by 
\begin{align*}
\bm\Theta_{F,ts} 
&= \l(\mbf M_0^{-1} \mbf V_0^\top \bm\Gamma_F^{1/2}\r) \l[\frac{1}{p} \bm \Lambda^\top \E\l(\bm\xi_t \bm\xi_s^\top \r) \bm \Lambda \r] \l(\mbf M_0^{-1} \mbf V_0^\top \bm\Gamma_F^{1/2}\r)^\top,
\text{ \ for \ } t, s \in [n].
\end{align*}
Then, we assume that there exists a constant $c_F > 0$, such that for all $n, p \in \N$, 
\[
\min\l\{\min_{t\in[n]} \min_{\ell\in[r]} \Theta_{F,tt,\ell \ell} ,\, \mu_{\min}\l(\diag^{-1/2}(\bm\Theta_F)\bm\Theta_F \diag^{-1/2}(\bm\Theta_F) \r) \r\} \ge c_F.
\]
\end{assumption}

\begin{assumption}
\label{assum:dim:F}
We assume that $q > 6$, where $q = \min(q_F, q_u)$ with $q_F$ and $q_u$ specified in Assumptions~\ref{assum:common}~\ref{assum:common:fdm} and~\ref{assum:linear:xi}.
Further, we assume that
\[
n^{2/(q-2)} \log^{3q/(q-2)}(pn) = o(p) \text{\ and\ }p\log^{2q/(q+2)}(pn) = o\l(n^{(q-2)/(q+2)}\r).
\]
\end{assumption}

\begin{remark} 
For pointwise asymptotic normality 
the loading and factor estimators,
\citet{bai2003} assumes that (i)~$\sqrt n/p = o(1)$ and (ii)~$\sqrt p/n = o(1)$, respectively.
By comparison, the first condition in Assumption~\ref{assum:dim:F}, which is attributed to approximating the distribution of $\vert \bm\eta_F \vert_\infty$, is weaker than~(i), for any fixed $q > 6$.
On the other hand, the second condition therein, which controls $\vert \mbf R_F \vert_\infty$, is always stronger than~(ii) regardless of $q$.
The ranges for $p$ and $n$ are non-empty if and only if $q > 6$, and they widen as $q$ increases; also, for $q > 8$, the upper-growth condition in Assumptions~\ref{assum:dim} is implied by Assumption~\ref{assum:dim:F}.
See Figure~\ref{fig:gamma} for a visualisation of the ranges.
\end{remark}

\begin{theorem}
\label{thm:vec_simul_F}
Suppose that Assumptions~\ref{assum:common}, \ref{assum:indep}, \ref{assum:eigval}, \ref{assum:linear:xi}, \ref{assum:lrv_f} and~\ref{assum:dim:F} hold. Then there exists a Gaussian random vector $\bm\zeta_F \sim \mathcal{N}_{nr}(0,\bm\Theta_F)$ with $\bm\Theta_F$ defined in Assumption~\ref{assum:lrv_f}, such that
\begin{align}
&\quad\;\sup_{z\ge 0} \l\vert \p\l(
\max_{t\in[n]} \sqrt{p}\l\vert\wh{\mbf F}_t - \wh{\mbf H}^{-1} \mbf F_t\r\vert_\infty \le z \r) -
\p\l( \vert \bm\zeta_F \vert_\infty \le z \r) \r\vert \nn \\
&\lesssim\l\{\frac{n^{2/(q-2)}\log^{3q/(q-2)}(pn)}{p}\r\}^{{(q-2)}/{[2(q+1)]}} + \l\{\frac{p\log^{2q/(q+2)}(pn)}{n^{(q-2)/(q+2)}}\r\}^{{(q+2)}/{[2(q+1)]}}
\label{eq:thm:vec_simul_F}
\end{align}
for all large enough $n, p \in \N$, and the RHS of~\eqref{eq:thm:vec_simul_F} tends to zero
as $\min(n, p) \to \infty$ under Assumption~\ref{assum:dim:F}.
\end{theorem}

To the best of our knowledge, the existing inferential theory for estimated factors in large approximate factor models treats each temporal coordinate $t$ separately. 
Theorem~\ref{thm:vec_simul_F} considers the uniform estimation error $\sqrt{p} \max_{t\in[n]}\vert \wh{\mbf F}_t - \wh{\mbf H}^{-1} \mbf F_t\vert_\infty$, while permitting both temporal and cross-sectional dependence in $\{\bm\xi_t\}_{t\in\Z}$ under Assumption~\ref{assum:linear:xi}. 

\subsection{Common components}
\label{sec:simul:common}

Theorems~\ref{thm:vec_simul_infer} and~\ref{thm:vec_simul_F} are interesting yet their practical utility may be limited,
due to that loadings and factors are identifiable up to the unknown alignment matrix $\wh{\mbf H}$.
In this section, we provide a result that enables simultaneous inference about $\chi_{it}$ across $i \in [p]$ and $t \in [n]$, 
based on its estimator $\wh\chi_{it} = \wh{\bm\lambda}_i^\top\wh{\mbf F}_t$,
without requiring the knowledge of $\wh{\mbf H}$.
Let us define 
\begin{align}
\bm\eta_{\chi,t} = \min(\sqrt{p},\sqrt{n}) \l\{ \bm\Lambda\l(\bm\Lambda^\top \bm\Lambda \r)^{-1} \bm\Lambda^\top\bm\xi_t + \sum_{s=1}^n \mbf F_t^\top \l(\mbf F^\top \mbf F \r)^{-1} \mbf F_s\bm\xi_s\r\} = \bm\eta_{\chi, t}^{(1)} + \bm\eta_{\chi, t}^{(2)}, 
\label{eq:eta_chi}
\end{align}
with which we write $\bm\eta_\chi = (\bm\eta_{\chi,1}^\top,\ldots,\bm\eta_{\chi,n}^\top)^\top \in\R^{pn}$ and $\bm\eta_\chi^{(1)}$ and $\bm\eta_\chi^{(2)}$ are analogously defined.
If $\mbf F^\top \mbf F$ is singular, we set $\bm\eta_{\chi,t} = \mbf 0$ for all $t\in[n]$; we show that the probability of such an event is negligible (see Lemma~\ref{lem:Fxi:concentration} in Appendix~\ref{app:prem}).
Then we have, for $\wh{\bm\chi}_t = (\wh\chi_{1t}, \ldots, \wh\chi_{pt})^\top$,
\begin{align}
\min(\sqrt{p},\sqrt{n})\bmx \l(\wh{\bm\chi}_1 - \bm\chi_1\r)^\top & \dots & \l(\wh{\bm\chi}_n - \bm\chi_n\r)^\top \emx^\top = \bm\eta_\chi + \mbf R_\chi = \bm\eta_\chi^{(1)} + \bm\eta_\chi^{(2)} + \mbf R_\chi,\nn
\end{align}
where $\bm\eta_\chi^{(1)}$ and $\bm\eta_\chi^{(2)}$ represent the leading contributions from estimating the factors and loadings, respectively, and $\mbf R_\chi$ denotes the remainder. 

We notice that $\bm\eta_\chi^{(2)}$ involves random weights that depend on the entire factor sequence, which makes it considerably challenging to analyse $\vert \bm\eta_\chi^{(2)} \vert_\infty$ in high dimensions. 
Therefore, we choose to study the distribution of $\bm\eta_\chi$ conditional on $\sigma(\mbf F)$, the sigma-algebra generated by $\{\mbf F_t\}_{t \in [n]}$, which then admits a representation as a sum of independent innovations under Assumptions~\ref{assum:indep} and~\ref{assum:linear:xi}. 
Let $\bm\Theta_\chi(\mbf F) = [\bm\Theta_{\chi,ts}(\mbf F)]_{t,s\in[n]}\in\R^{pn\times pn}$ denote the conditional covariance matrix of~$\bm\eta_\chi$, whose blocks are given by
$\bm\Theta_{\chi,ts}(\mbf F) = \E \l(\bm\eta_{\chi,t}\bm\eta_{\chi,s}^\top \vert \sigma(\mbf F)\r)\in\R^{p\times p}$.
We make the following assumption which is a conditional analogue of the marginal variance requirements in Assumptions~\ref{assum:lrv} and~\ref{assum:lrv_f}; we provide an illustrative example where Assumption~\ref{assum:lrv_cc} holds in Lemma~\ref{lem:thetachi:example} of Appendix~\ref{app:gauss:cc}. 
\begin{assumption}
\label{assum:lrv_cc}
There exists a constant $c_\chi > 0$, independent of $n$ and $p$, such that, almost surely on $\{\mu_{\min}({\mbf F^\top\mbf F}/{n}) \ge {m_F}/{2}\}$, we have $\min_{t\in[n]}\min_{i\in[p]} \Theta_{\chi,tt,ii}(\mbf F) \ge c_\chi$,
where $m_F$ is defined in Assumption~\ref{assum:common}~\ref{assum:common:GammaF}.
\end{assumption}

\begin{assumption}
\label{assum:dim:cc}
We assume that $q > 6$, where $q = \min(q_F, q_u)$ with $q_F$ and $q_u$ specified in Assumption~\ref{assum:common}~\ref{assum:common:fdm} and~\ref{assum:linear:xi}.
Further, we assume that
\begin{align*}
&n^{2/(q-2)}\log^{(3q-2)/(q-2)}(pn) = o(p), \\
&\min(p,n)p^{2/q}\log^{3-2/q}(pn) = o\l(n^{2-6/q}\r) 
\text{\ and\ } \min(p,n)p^{8/q}\log^{9}(pn) = o\l(n^{4-10/q}\r).
\end{align*}
\end{assumption}

Assumption~\ref{assum:dim:cc} is implied by either of Assumptions~\ref{assum:dim} and~\ref{assum:dim:F} and, in fact, is weaker than the typical requirements that $\sqrt{p} = o(n)$ and $\sqrt{n} = o(p)$ provided that $q > 10$, see Figure~\ref{fig:gamma}.
This is due to that conditional on $\sigma(\mbf F)$, both $\bm\eta_\chi^{(1)}$ and $\bm\eta_\chi^{(2)}$ are linear combinations of the idiosyncratic components with fixed coefficients and consequently, admit representations as sums of independent innovations under Assumption~\ref{assum:linear:xi} and possess the $q$-th moments rather than the $(q/2)$-th.

\begin{theorem}
\label{thm:vec_simul_cc}
Suppose that Assumptions~\ref{assum:common}, \ref{assum:indep}, \ref{assum:eigval}, \ref{assum:linear:xi}, \ref{assum:lrv_cc} and~\ref{assum:dim:cc} hold. 
Then there exists a random vector $\bm{\zeta}_\chi \in \R^{pn}$ satisfying $\bm{\zeta}_\chi \vert \sigma(\mbf F) \sim \mathcal{N}_{pn}(0,\bm{\Theta}_\chi(\mbf F))$, such that
\begin{align}
&\quad\; \E\l[ \sup_{z \ge 0}\l\vert \p\l(\min(\sqrt{p}, \sqrt{n})\max_{i \in [p], t \in [n]}\vert\wh\chi_{it} - \chi_{it}\vert \le z \mid \sigma(\mbf F) \r) - \p\l(\vert\bm\zeta_\chi\vert_\infty \le z \mid \sigma(\mbf F) \r)\r\vert \r] \nn \\
& \lesssim \l\{\frac{\log^5(pn)}{\min(p, n^{1 - 4/q})}\r\}^{1/4}
+ \l\{\frac{n^{2/(q-2)}\log^{(3q-2)/(q-2)}(pn)}{p}\r\}^{(q-2)/(2q)} \nn \\
& \qquad + \l\{\frac{\min(p, n)\, p^{2/q}\log^{3-2/q}(pn)}{n^{2-6/q}}\r\}^{1/2}
+ \l\{\frac{\min(p, n)\, p^{8/q}\log^9(pn)}{n^{4-10/q}}\r\}^{q/(2q + 10)} 
\label{eq:thm:vec_simul_cc}
\end{align}
for all large enough $n, p \in \N$, and the RHS of~\eqref{eq:thm:vec_simul_cc} tends to zero
as $\min(n, p) \to \infty$ under Assumption~\ref{assum:dim:cc}.
\end{theorem}

Unlike in Theorems~\ref{thm:vec_simul_infer} and~\ref{thm:vec_simul_F}, the covariance matrix $\bm\Theta_\chi(\mbf F)$ depends on the realised factors. 
From Theorem~\ref{thm:vec_simul_cc}, we can show that the unconditional approximation error is similarly bounded while it is of note that the random vector $\bm\zeta_\chi$ is not necessarily Gaussian unconditionally.
The following corollary for the idiosyncratic components follows directly from Theorem~\ref{thm:vec_simul_cc}, by noting that $\wh{\xi}_{it} - \xi_{it} = -(\wh{\chi}_{it} - \chi_{it})$ for $\wh{\xi}_{it} = X_{it} - \wh{\chi}_{it}$. 
\begin{corollary}
\label{cor:thm_cc}
Suppose that all the conditions in Theorem~\ref{thm:vec_simul_cc} hold. 
Then with $\bm\zeta_\chi$ defined in Theorem~\ref{thm:vec_simul_cc}, we have, as $\min(n, p) \to \infty$ under Assumption~\ref{assum:dim:cc},
\[
\E\l[ \sup_{z\ge 0}\l\vert \p\l(  \max_{i\in[p]} \max_{t\in[n]} \, \min(\sqrt{p}, \sqrt{n})\l\vert\wh{\xi}_{it} - \xi_{it} \r\vert \le z \mid \sigma(\mbf F) \r) - \p\l(\l\vert \bm\zeta_\chi \r\vert_\infty \le z \mid \sigma(\mbf F) \r) \r\vert \r] \to 0.
\]
\end{corollary}

\section{Construction of simultaneous confidence intervals}
\label{sec:cv}

\subsection{General method}

Motivated by the Gaussian approximation results established in Section~\ref{sec:simul_inf}, we propose to construct simultaneous confidence intervals (SCI).
Specifically, for any $\alpha \in (0, 1)$, let us define the $100(1-\alpha)\%$ SCIs for the loadings, as
\begin{align*}
\mc C_{\Lambda, ij}(\alpha) &= \l[\wh\lambda_{ij} -\frac{ c_{\Lambda,1-\alpha}}{\sqrt n} , \, \wh\lambda_{ij} + \frac{c_{\Lambda,1-\alpha}}{\sqrt n} \r] \text{\ for\ } i\in[p] \text{ and } j\in[r],
\end{align*}
with $c_{\Lambda, 1 - \alpha}$ denoting the $(1 - \alpha)$-quantile of $\vert \bm\zeta_\Lambda \vert_\infty$ in Theorem~\ref{thm:vec_simul_infer}.
Then, we have $\p\{ (\wh{\mbf H}^\top \bm\lambda_i)_j \in \mc C_{\Lambda, ij}(\alpha) \, \forall \, i \in [p], \, j \in [r]\} = 1 - \alpha + o(1)$ as $n \to \infty$.
Similarly, we consider
\begin{align}
\mc C_{F, jt}(\alpha) &= \l[\wh F_{jt} - \frac{c_{F,1-\alpha}}{\sqrt p} 
,\wh F_{jt} + \frac{c_{F,1-\alpha}}{\sqrt p} \r] \text{\ for\ } t\in[n] \text{ and } j\in[r], \quad \text{and} \nn\\
\mc C_{\chi, it}(\alpha) &= \l[\wh \chi_{it} - \frac{c_{\chi,1-\alpha}}{\min(\sqrt p,\sqrt{n})}, \, \wh \chi_{it} + \frac{c_{\chi,1-\alpha}}{\min(\sqrt p,\sqrt{n})} \r] \text{\ for\ } i\in[p] \text{ and } t\in[n],\nn
\end{align}
which target the entries of $\wh{\mbf H}^{-1}\mbf F_t$ and $\bm\chi_t$, respectively, with a distinction that $c_{\chi,1-\alpha}$ denotes the $(1-\alpha)$-quantile of the conditional distribution of $\vert \bm\zeta_\chi \vert_\infty$ given $\sigma(\mbf F)$, and we seek to achieve conditional simultaneous coverage with $\mc C_{\chi, it}(\alpha)$, see Theorem~\ref{thm:vec_simul_cc}.
Since the limiting distributions in Theorems~\ref{thm:vec_simul_infer}, \ref{thm:vec_simul_F} and~\ref{thm:vec_simul_cc} involve unknown covariance matrices, we present calibration methods for approximating $c_{\mathsf A, 1 - \alpha}$ for each target $\mathsf A \in \{\Lambda, F,\chi\}$, which broadly fall into two categories: (i) Approximation of the distribution of $\vert \bm\zeta_{\mathsf A} \vert_\infty$ via bootstrapping, and (ii) direct sampling from a Gaussian distribution with an estimator of $\bm\Theta_{\mathsf A}$ as its covariance.

For each calibration method, let $B$ denote the number of calibration draws, with $b\in[B]$ indexing the draws, and let $T_{\mathsf A,b},\ b\in[B]$, denote an approximation of $\vert \bm\zeta_{\mathsf A} \vert_\infty$ for each draw and $\mathsf A\in\{\Lambda,F,\chi\}$.
Then, we approximate $c_{\mathsf A, 1 - \alpha}$ by
\begin{align}
\label{eq:c:approx}
\wh{c}_{\mathsf A,1-\alpha} = \text{Quantile}_{1-\alpha}\l(T_{\mathsf A,1},\ldots,T_{\mathsf A,B}\r),
\end{align}
with which SCIs are constructed.
Sections~\ref{sec:cv_loading}--\ref{sec:cv_cc} describe the calibration methods designed for the inference on the loadings, factors and common components, respectively.

\subsection{Loadings}
\label{sec:cv_loading}

The decomposition in~\eqref{eq:load:decomp} motivates calibrating the maximum loading error through approximating the distribution of $\vert \bm\eta_\Lambda\vert_\infty$. We estimate $\bm\eta_{\Lambda,t}$ in~\eqref{eq:eta_t} by $\wh{\bm\eta}_{\Lambda,t} = \vecop( \wh{\mbf F}_t\wh{\bm\xi}_t^\top)$ where $\wh{\bm\xi}_t = \mbf X_t-\wh{\bm\Lambda}\wh{\mbf F}_t$.
Due to the orthogonality between $\wh{\mbf F}_t$ and $\wh{\bm\xi}_t$, we have $n^{-1}\sum_{t=1}^n\wh{\bm\eta}_{\Lambda,t} = \mbf 0$ by construction.
Below we describe a multiplier bootstrap procedure for generating $T_{\Lambda, b}$ that approximates $\vert \bm\zeta_\Lambda \vert_\infty$.

With $\ell \in [n]$ denoting the block length, we partition $[n]$ into $\lceil n/\ell\rceil$ consecutive non-overlapping blocks, allowing the last block to be shorter. 
For $j\in[\lceil n/\ell\rceil]$, let us define the block sums $\mbf B_{\Lambda,j} = \sum_{t=(j-1)\ell + 1}^{\min(j\ell, n)} \wh{\bm\eta}_{\Lambda,t}$.
Then for each draw $b\in[B]$, we independently generate $z_{j,b}\sim\mc N(0,1)$ and set
\begin{align}
T_{\Lambda,b} = \l\vert \mbf Z_{b}\r\vert_\infty \text{ \ where \ }
\mbf Z_{b} = \frac{1}{\sqrt{n}} \sum_{j=1}^{\lceil n/\ell \rceil} z_{j,b} \mbf B_{\Lambda,j}.
\label{eq:cv:loading}
\end{align}

\paragraph{Independent multiplier bootstrap ($\imb$).}
Setting the block size at $\ell=1$ in~\eqref{eq:cv:loading} reduces the procedure to the independent multiplier bootstrap \citep{chernozhukov2023nearly}, which applies an independent Gaussian multiplier to each $\wh{\bm\eta}_{\Lambda, t}$. This procedure captures the lag-zero covariance of $\{\bm\eta_{\Lambda, t}\}_{t \in [n]}$ but ignores the serial dependence therein. 

\paragraph{Blockwise multiplier bootstrap ($\bmb$).}
\label{sec:BMB}
With block length greater than one, applying a common multiplier to each block sum allows the procedure to capture within-block serial dependence. Typically, the choice of $\ell$ is made by balancing the errors from truncating off the dependence at lags greater than or equal to $\ell$, against retaining a sufficiently large number of blocks.
We set $\ell=\lfloor n^{1/3}\rfloor$ following \cite{zhang2014bootstrapping}. 

\subsection{Factors}
\label{sec:cv_factor}

\subsubsection{Multiplier bootstrap}
\label{sec:calib:factor:bootstrap}

The decomposition in~\eqref{eq:F:decomp} motivates calibrating $\wh c_{F, 1 - \alpha}$ through approximating the distribution of $\vert \bm\eta_F \vert_\infty$. 
A direct plug-in estimator gives $({\wh{\mbf M}}/{p} )^{-1}p^{-1/2} \wh{\bm\Lambda}^\top\wh{\bm\xi}_t = 0$, due to the orthogonality between $\wh{\bm\Lambda}$ and $\wh{\bm\xi}_t = \mbf X_t - \wh{\bm\Lambda} \wh{\mbf F}_t$ imposed by principal component-based estimation. 
Therefore we construct a multiplier bootstrap procedure that applies to the weighted cross-sections of $\wh{\bm\xi}_t$, for which we define 
\[
\wh{\mbf g}_{F,i} = 
\bmx
\l(\l(\frac{\wh{\mbf M}}{p} \r)^{-1} \wh{\bm\lambda}_i \wh\xi_{i1}\r)^\top & \dots & \l( \l(\frac{\wh{\mbf M}}{p} \r)^{-1} \wh{\bm\lambda}_i \wh\xi_{in}\r)^\top \emx^\top \in\R^{nr}, \quad i\in[p]. 
\]
Each $\wh{\mbf g}_{F,i}$ collects the estimated contribution of the $i$-th cross-section across time.
Denoting its population counterpart by $\mbf g_{F, i}$, we have $\bm\eta_F = p^{-1/2}\sum_{i = 1}^p \mbf g_{F, i}$.

With $\ell \in [p]$ as the block length, we partition $[p]$ into $\lceil p/\ell\rceil$ consecutive non-overlapping blocks, allowing the last block to be shorter. For $k\in[\lceil p/\ell\rceil]$, let us define the block sums $\mbf B_{F,k} = \sum_{i = (k-1)\ell + 1}^{\min(k\ell,p)} \wh{\mbf g}_{F,i}$. Then for every draw $b\in[B]$, we independently generate $z_{k,b} \sim \mc N(0,1)$ for $k\in[\lceil p/\ell \rceil]$, and set $T_{F,b} = \l\vert \mbf Z_{F,b} \r\vert_\infty$, where $\mbf Z_{F,b} = p^{-1/2} \sum_{k=1}^{\lceil p/\ell \rceil} z_{k,b} \mbf B_{F,k}$.
As in Section~\ref{sec:cv_loading}, we consider the independent multiplier bootstrap ($\imb$) with $\ell = 1$, and blockwise multiplier bootstrap ($\bmb$) with $\ell=\lfloor p^{1/3}\rfloor$.
The former ignores the cross-sectional dependence, while the latter supposes that the cross-sectional ordering is meaningful so that dependence between any two cross-sections weakens as the separation between their indices increases. 

\subsubsection{Direct sampling}
\label{sec:calib:factor:sampling}

We consider sampling directly from the limiting Gaussian distribution by estimating the covariance matrix $\bm\Theta_F \in \R^{nr \times nr}$ in Theorem~\ref{thm:vec_simul_F}, which involves the autocovariance matrices of $\{\bm\xi_t\}_{t \in [n]}$, namely $\bm\Gamma_\xi(h) = \E(\bm\xi_t \bm\xi_{t - h}^\top), \, h \in \{0, \pm 1, \ldots, \pm (n - 1)\}$.
Let us denote the plug-in estimator of $\bm\Gamma_\xi(h)$ for $h \in \{0, 1, \ldots, n - 1\}$, by
\[
\wh{\bm\Gamma}_\xi(h) = \frac{1}{n-h}\sum_{t=h+1}^n \wh{\bm\xi}_t\wh{\bm\xi}_{t-h}^\top = [\wh{\gamma}_{\xi,ij}(h)]_{i,j\in[p]},
\text{ \ with \ } \wh{\bm\Gamma}_\xi(-h) = \wh{\bm\Gamma}_\xi(h)^\top.
\]
Due to the orthogonality between $\wh{\bm\Lambda}$ and $\wh{\bm\xi}_t$ noted in Section~\ref{sec:calib:factor:bootstrap}, we cannot directly utilise $\wh{\bm\Gamma}_\xi(h)$ in the estimation of $\bm\Theta_F$.
Besides, their large dimensions call for regularisation-based estimation methods. 
We adopt popular techniques from the literature on high-dimensional covariance estimation; see \citet{lam2020high} for an overview.

Let $\wt{\bm\Gamma}_\xi(h)$ denote the proposed regularised estimator of lag~$h$ (auto)covariance matrix, which will be described shortly. 
Then, we estimate $\bm\Theta_{F, ts}$, the $(t, s)$-th block of $\bm\Theta_F$, by
\[
\wh{\bm\Theta}_{F, ts} = w_L(t-s) \l(\frac{\wh{\mbf M}}{p} \r)^{-1} \l(\frac{1}{p} \wh{\bm\Lambda}^\top \wt{\bm\Gamma}_{\xi}(t-s) \wh{\bm\Lambda}\r) \l(\frac{\wh{\mbf M}}{p}  \r)^{-1},
\]
whose construction is motivated by Proposition~\ref{prop:hat}~\ref{prop:hat:H} and Lemma~\ref{lem:nonasym:H}~\ref{item:nonasym:Mhat-Hhat}.
We use the trapezoidal flat-top taper $w_L(h)$ with bandwidth $L$, see Equation~(2.6) of \citet{jentsch2015covariance}, which downweights autocovariance matrices at large lags as estimation accuracy is expected to deteriorate with increasing $h$.
We select the bandwidth $L$ using the data-driven procedure of \citet{jentsch2015covariance}, see their Equation~(2.12)--(2.13). 
Then, we independently draw $\bm\zeta_{F, b}, \, b \in [B]$, from the mean-zero Gaussian distribution with $\wh{\bm\Theta}_{F}$ as the covariance, and set $T_{F, b} = \vert \bm\zeta_{F,b} \vert_\infty$.
We refer to the resultant direct sampling-based procedure as $\rce$.

\paragraph{Lag-zero covariance.} At $h = 0$, we consider a shrinkage estimator motivated by \citet{ledoit2004honey}.
We first estimate the correlation matrix of $\bm\xi_t$ of the form
$\wt{\mbf C}_\xi(0) = a_0 \mbf I_p + b_0 \mbf 1_p \mbf 1_p^\top$,
with weights satisfying $a_0 = 1 - b_0$ and $b_0\in[-(p-1)^{-1},1]$ to ensure positive semi-definiteness; we select $b_0$ by minimising a square loss function as described in Appendix~\ref{app:est:shrinkage} and set $a_0 = 1-b_0$.
Then, $\bm\Gamma_\xi(0)$ is estimated by
$\wt{\bm\Gamma}_{\xi}(0) = \diag(\wh{\bm\Gamma}_\xi(0))^{1/2} \wt{\mbf C}_\xi(0) \diag(\wh{\bm\Gamma}_\xi(0))^{1/2}$.
This enables $\wt{\mbf C}_\xi(0)$ to capture potentially weak but dense cross-sectional correlations in $\bm\xi_t$, while permitting the marginal variances to be heterogeneous.

\paragraph{Autocovariance at non-zero lags.}
For $h \ne 0$, we extend the adaptive thresholding procedure of \citet{cai2011adaptive} initially proposed for large covariance matrix estimation, combined with the data-driven threshold selection proposed by \cite{fresoli2024dealing}.
We take this approach rather than replicating the approach taken for $h = 0$ since, unlike $\bm\Gamma_\xi(0)$, autocovariance matrices at non-zero lags need not be symmetric.
Let us define for $h\in\{1,\ldots,n-1\}$,
\[
\tau_{ij}(h) = 2 \l( \wh{\vartheta}_{ij}(h)\frac{\log(p)}{n-h}\r)^{1/2}, \text{\ where\ } \wh{\vartheta}_{ij}(h) = \frac{1}{n-h}\sum_{t=h+1}^n  \l(\wh{\xi}_{it}\wh{\xi}_{j,t-h} - \wh{\gamma}_{\xi,ij}(h)\r)^2.
\]
We then set $\wt{\gamma}_{\xi,ij}(h) = 
\wh{\gamma}_{\xi,ij}(h) \cdot \mathbb I\{\vert\wh{\gamma}_{\xi,ij}(h) \vert \ge \tau_{ij}(h) \}$ for $i \ne j$, while $\wt{\gamma}_{\xi,ii}(h) = \wh{\gamma}_{\xi,ii}(h)$ for all $i \in [p]$, and define $\wt{\bm\Gamma}_{\xi}(h) = [\wt{\gamma}_{\xi,ij}(h)]_{i,j\in[p]}$.
The resultant estimator retains the autocovariances within each cross-section and sufficiently large lagged cross-covariances.

\subsection{Common components}
\label{sec:cv_cc}

As seen in~\eqref{eq:eta_chi}, the leading contribution to the estimation error in $\wh\chi_{it}$ consists of two components $\bm\eta_\chi^{(1)}$ and $\bm\eta_\chi^{(2)}$ which, conditionally on $\sigma(\mbf F)$, are dependent through $\{\bm\xi_t\}_{t \in [n]}$. 
To capture the complex dependence structure in $\bm\eta_\chi$, we adopt a direct sampling approach by estimating the conditional covariance matrix $\bm\Theta_\chi(\mbf F)$ in Theorem~\ref{thm:vec_simul_cc}. 
For this, we adopt $\wt{\bm\Gamma}_\xi(h)$, the regularised estimator of the (auto)covariance matrices of $\{\bm\xi_t\}_{t \in [n]}$, and the flat-top taper $w_L(h)$ given in Section~\ref{sec:calib:factor:sampling}, and construct
\begin{align*}
\wh{\bm\Theta}_{\chi} &= \min(p,n) \l[\mbf I_n \otimes \wh{\bm\Lambda}\l(\wh{\bm\Lambda}^\top \wh{\bm\Lambda} \r)^{-1} \wh{\bm\Lambda}^\top + \wh{\mbf F}\l(\wh{\mbf F}^\top \wh{\mbf F} \r)^{-1}\wh{\mbf F}^\top \otimes \mbf I_p \r]\\
&\qquad\qquad \times \l[w_L(t-s) \wt{\bm\Gamma}_{\xi}(t-s) \r]_{t,s=1}^n \, \l[ \mbf I_n \otimes \wh{\bm\Lambda}\l(\wh{\bm\Lambda}^\top \wh{\bm\Lambda} \r)^{-1} \wh{\bm\Lambda}^\top + \wh{\mbf F}\l(\wh{\mbf F}^\top \wh{\mbf F} \r)^{-1}\wh{\mbf F}^\top \otimes \mbf I_p \r]^\top.
\end{align*}
Then we independently generate $\bm\zeta_{\chi,b} \sim \mc N_{pn}(\mathbf 0,\wh{\bm\Theta}_{\chi})$ for $b \in [B]$, and calculate $T_{\chi,b} = \vert \bm\zeta_{\chi,b} \vert_\infty$.

\section{Numerical experiments}
\label{sec:simu}

\subsection{Setting}
\label{sec:simu:dgp}

\paragraph{Data generation.}
We generate observations from a vector factor model with $r\in\{1,2\}$.
For each replication, we generate a preliminary loading matrix $\wt{\bm\Lambda} = (\wt{\lambda}_{ij} )_{i\in[p], j\in[r]}$ with $\wt{\lambda}_{ij} \overset{\mathrm{i.i.d.}}{\sim} \mc N(1,1)$, then rotate its columns to obtain $\bm\Lambda$ such that $\bm\Lambda^\top\bm\Lambda$ is a diagonal matrix with distinct diagonal entries.
For the generation of $\mbf F_t$ and $\bm\xi_t$, we adopt the following autoregressive models
\[
{\mbf F}_t = \phi_f {\mbf F}_{t-1} + \sqrt{1-\phi_f^2} \,\mbf e_{f,t} \text{ \ and \ } \bm \xi_t = \phi_\xi \bm \xi_{t-1} + \sqrt{1-\phi_\xi^2}\, \bm\Sigma_{\xi}^{1/2 }\, \mbf e_{\xi,t},
\]
under which $\Cov({\mbf F}_t)=\mbf I_r$, $\Cov(\bm \xi_t)=\bm\Sigma_\xi$ and $\Cov(\bm\xi_t, \bm\xi_{t - h}) =\phi_\xi^{\vert  h \vert}\bm\Sigma_\xi$.
We consider six scenarios with varying $(\phi_f, \phi_\xi)$ and $\bm\Sigma_\xi$ as specified in Table~\ref{tab:simu_scenarios}.
\begin{table}[!ht]
\centering
\caption{Simulation scenarios with different dependence structures.}
\label{tab:simu_scenarios}
\begin{tabular}{lcc}
\toprule
Cross-sectional covariance $\bm\Sigma_\xi$
& $(\phi_f,\phi_\xi)=(0,0)$
& $(\phi_f,\phi_\xi)=(0.7,0.3)$ \\
\midrule
Identity, $\mbf I_p$
& \scenario{1} & \scenario{2} \\
Diagonal entries 1 and off-diagonal entries $1/p$
& \scenario{3} & \scenario{4} \\
Toeplitz, $(\bm\Sigma_\xi)_{ij}=0.3^{\vert i-j\vert}$
& \scenario{5} & \scenario{6} \\
\bottomrule
\end{tabular}
\end{table}

For $\{\mbf e_{f,t}\}$ and $\{\mbf e_{\xi,t}\}$, we consider:
\begin{enumerate}[label = (I\arabic*)]
\item \label{innov:one} Gaussian innovation: Entries of $\mbf e_{f, t}$ and $\mbf e_{\xi, t}$ are independently drawn from the standard Gaussian distribution. 
\item \label{innov:two} Standardised $t_9$ innovation: Entries of $\mbf e_{f, t}$ and $\mbf e_{\xi, t}$ are independently drawn from the $t_9$-distribution and scaled by $\sqrt{7/9}$, so that they have unit variance.
\end{enumerate}
For each setting, we consider $n,p\in\{100, 200, 300, 500\}$ and generate $R = 1000$ replications. 

\paragraph{Evaluation.} 
For each replication, we estimate the loadings and factors as in~\eqref{eq:estimator}. 
Recall that $\bm\Lambda$ and $\mbf F_t$ are estimated up to an alignment matrix $\wh{\mbf H}$ in~\eqref{eq:hat:H}, see Theorems~\ref{thm:vec_simul_infer} and~\ref{thm:vec_simul_F}, while for inferring on the common components, the knowledge of $\wh{\mbf H}$ is not required.
We directly calculate $\wh{\mbf H}$ on each realisation; throughout, we use the superscript $(m)$ to denote the replication-specific quantities.
For each $m \in [R]$, we calculate the maximum estimation errors:
\begin{multline*}
T_\Lambda^{(m)} = \sqrt{n} \max_{i\in[p]} \l\vert \wh{\bm\lambda}_i^{(m)} - \l( \wh{\mbf H}^{(m)}\r)^\top \bm\lambda_i^{(m)} \r\vert_\infty, \quad T_F^{(m)} = \sqrt{p} \max_{t\in[n]} \l\vert \wh{\mbf F}_t^{(m)} - \l(\wh{\mbf H}^{(m)} \r)^{-1} {\mbf F}_t^{(m)} \r\vert_\infty, 
\\
\text{and \ } T_\chi^{(m)} = \min (\sqrt{p},\sqrt{n}) \max_{i\in[p],t\in[n]} \l\vert \wh{\chi}_{it}^{(m)} - \chi_{it}^{(m)}  \r\vert.    
\end{multline*}
Then, for each target $\mathsf A \in \{\Lambda, F, \chi\}$ and calibration method $\mathsf M \in \{\imb, \bmb, \rce\}$ (where applicable) described in Section~\ref{sec:cv}, we report the empirical simultaneous coverage as measured by the proportion of replications in which all the entries of the target are covered, i.e.\
\begin{align}
\label{eq:esc}
\wh{\operatorname{SC}}_{\mathsf A,\mathsf M}(1-\alpha) = \frac1R\sum_{m=1}^R \mathbb I \l\{ T_{\mathsf A}^{(m)}  \le \wh{c}_{\mathsf A,\mathsf M,1-\alpha}^{(m)} \r\} \text{ \ with \ } \mathsf A\in\{\Lambda,F,\chi\},
\end{align}
where $\wh{c}_{\mathsf A,\mathsf M,1-\alpha}$ denotes the approximation of $c_{\mathsf A, 1 - \alpha}$ as in~\eqref{eq:c:approx} for each method $\mathsf M$.
For the loading inference, we consider $\imb$ and $\bmb$; for factors, $\imb$, $\bmb$ and $\rce$; for common components, we consider $\rce$, all applied with $B = 2000$ calibration samples per replication.

\paragraph{Oracle benchmarks.}
For each target $\mathsf A \in \{\Lambda, F, \chi\}$, we consider an oracle benchmark (referred to as $\orc$) which involves direct sampling from the limiting Gaussian distribution. 
For this, we calculate the covariance matrix $\bm\Theta_{\mathsf A}$ by making use of the data generating process, and the oracle approximation of $c_{\mathsf A, 1 - \alpha}$ is obtained by drawing $2000$ samples from the resultant Gaussian distribution and taking the $(1 - \alpha)$-quantile of their maximum absolute coordinates, see Appendix~\ref{app:oracle} for the complete description.
As well as serving as a benchmark to compare with the proposed calibration methods, the performance of $\orc$ provides an empirical assessment of the Gaussian approximation results given in Section~\ref{sec:simul_inf}.

\subsection{Results}

\begin{figure}[t!]
\centering
\includegraphics[width=.85\linewidth]{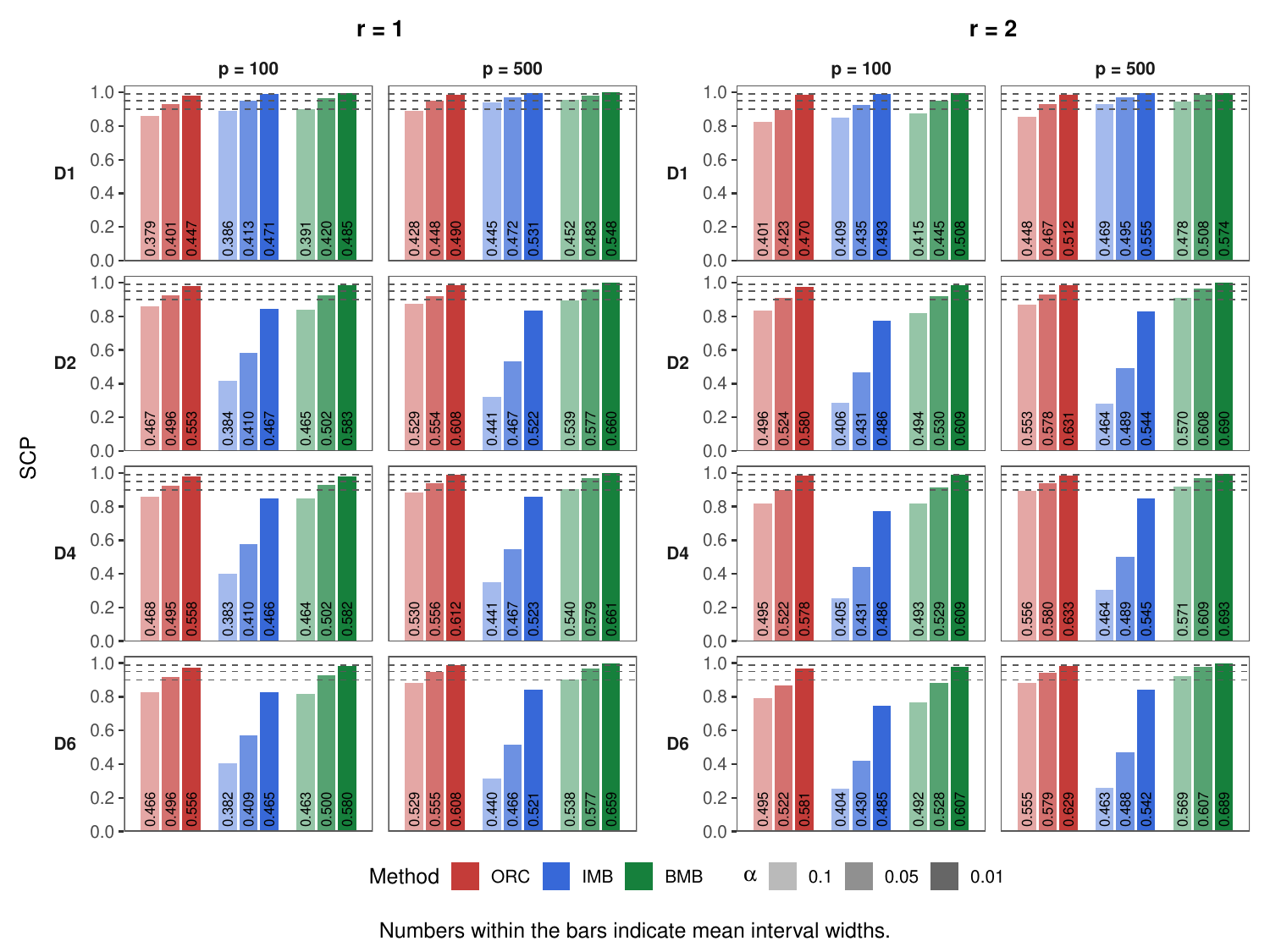}
\caption{Loading matrix: Empirical simultaneous coverage measured as in~\eqref{eq:esc} of $\imb$ and $\bmb$ against $\orc$ for varying $\alpha \in \{0.01, 0.05, 0.1\}$ under Scenarios~\eqref{scenario:D1}, \eqref{scenario:D2}, \eqref{scenario:D4} and~\eqref{scenario:D6} (top to bottom) with the innovation distribution in~\ref{innov:two}, when $n = 300$, $p \in \{100, 500\}$ and $r \in \{1, 2\}$ (left to right). 
We also report the mean interval widths of SCIs within the bars.
}
\label{fig:scp_loading_t9_n300}
\end{figure}

\begin{figure}[t!]
\centering
\includegraphics[width=.85\linewidth]{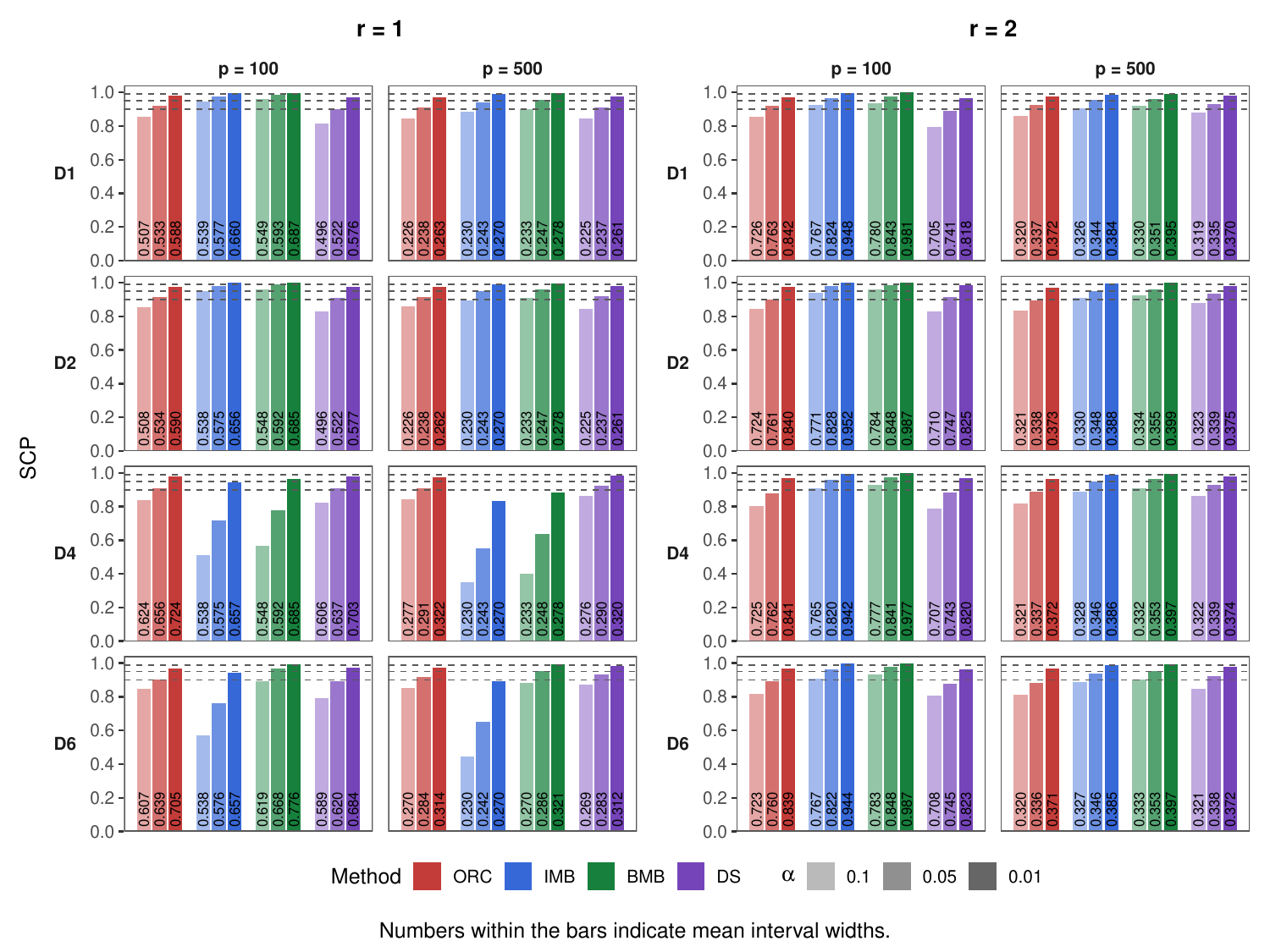}
\caption{Factor time series: Empirical simultaneous coverage measured as in~\eqref{eq:esc} of $\imb$, $\bmb$ and $\rce$ against $\orc$ for varying $\alpha \in \{0.01, 0.05, 0.1\}$ under Scenarios~\eqref{scenario:D1}, \eqref{scenario:D2}, \eqref{scenario:D4} and~\eqref{scenario:D6} (top to bottom) with the innovation distribution in~\ref{innov:two}, when $n = 300$, $p \in \{100, 500\}$ and $r \in \{1, 2\}$ (left to right). 
We also report the mean interval widths of SCIs within the bars.
}
\label{fig:scp_factor_t9_n300}
\end{figure}

\begin{figure}[t!]
\centering
\includegraphics[width=.85\linewidth]{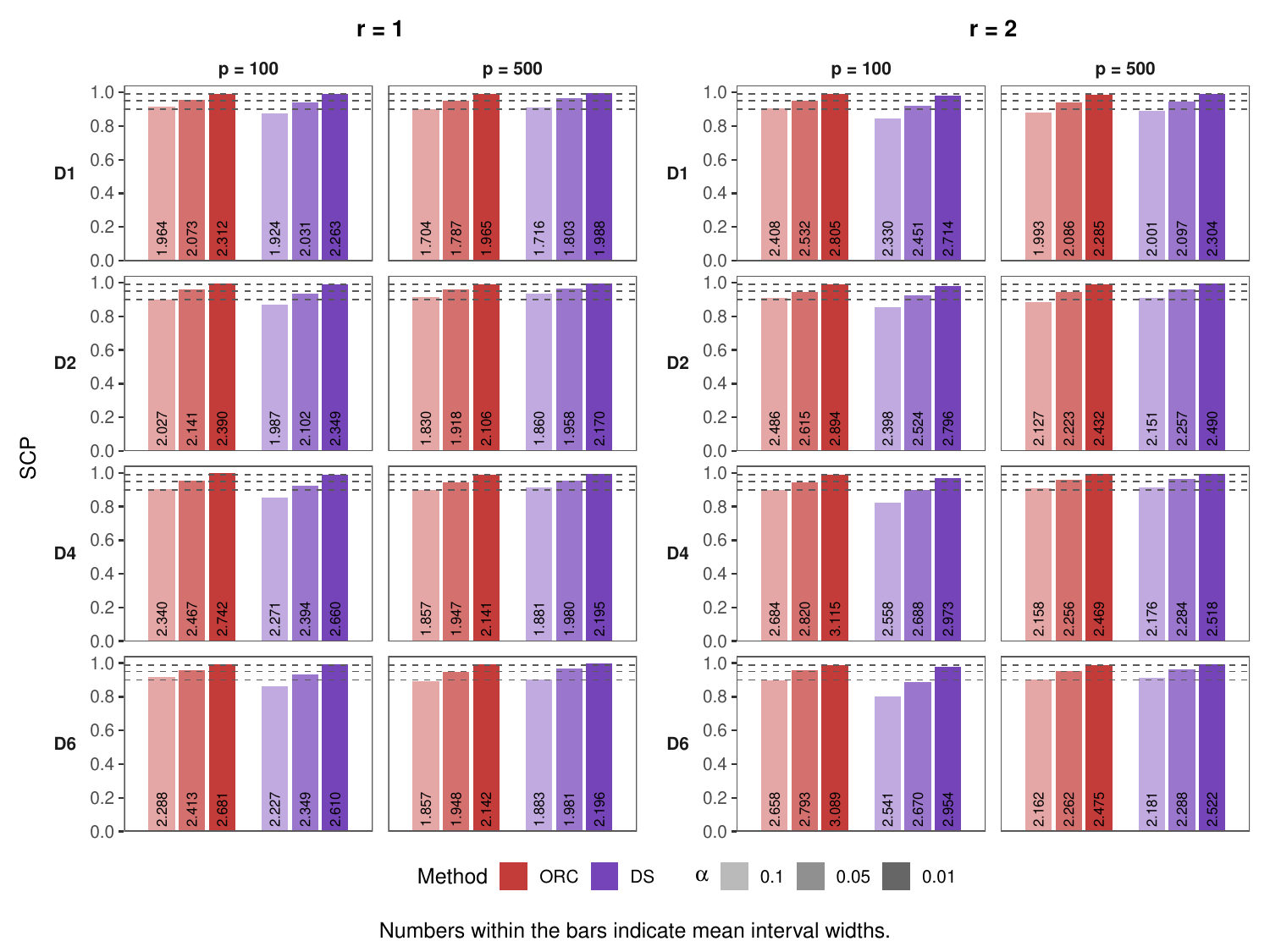}
\caption{Common components: Empirical simultaneous coverage measured as in~\eqref{eq:esc} of $\rce$ against $\orc$ for varying $\alpha \in \{0.01, 0.05, 0.1\}$ under Scenarios~\eqref{scenario:D1}, \eqref{scenario:D2}, \eqref{scenario:D4} and~\eqref{scenario:D6} (top to bottom) with the innovation distribution in~\ref{innov:two}, when $n = 300$, $p \in \{100, 500\}$ and $r \in \{1, 2\}$ (left to right). 
We also report the mean interval widths of SCIs within the bars.
}
\label{fig:scp_common_t9_n300}
\end{figure}

We assess the simultaneous coverage of SCIs for varying combinations of the targets and calibration methods, with $\alpha \in \{0.01, 0.05, 0.1\}$.
Figures~\ref{fig:scp_loading_t9_n300}--\ref{fig:scp_common_t9_n300} present the representative results obtained under~\eqref{scenario:D1}, \eqref{scenario:D2}, \eqref{scenario:D4} and~\eqref{scenario:D6} with innovations drawn from the scaled $t_9$-distribution (see~\ref{innov:two}), when $n=300$, $p\in\{100,500\}$ and $r\in\{1,2\}$. The bars indicate empirical simultaneous coverage measured as in~\eqref{eq:esc}, and the corresponding mean interval widths are reported within the bars.
We refer to Appendix~\ref{app:sim} for the complete simulation results under all the settings in consideration.

\paragraph{Results for loading inference.} 
When observations are serially independent (\eqref{scenario:D1}, \eqref{scenario:D3} and~\eqref{scenario:D5}), both $\imb$ and $\bmb$ attain coverage close to the nominal levels, the former producing slightly narrower SCIs than the latter.
In the presence of serial dependence (\eqref{scenario:D2}, \eqref{scenario:D4} and~\eqref{scenario:D6}), the coverage of $\imb$ substantially deteriorates, while 
$\bmb$ continues to attain good coverage; see Figure~\ref{fig:scp_loading_t9_n300}.
$\orc$ tends to have coverage slightly below the nominal level, particularly with heavier-tailed innovations under~\ref{innov:two}.
Increasing $p$ improves the coverage of both $\orc$ and $\bmb$ when $p$ is small relative to $n$, which is in line with Assumption~\ref{assum:dim}. 

\paragraph{Results for factor inference.}
$\imb$ attains coverage close to nominal in~\eqref{scenario:D1} and~\eqref{scenario:D2} where $\bm\Sigma_\xi = \mbf I_p$, but substantially undercovers in the remaining four scenarios.
$\bmb$ works well when $\bm\Sigma_\xi$ is a Toeplitz matrix (\eqref{scenario:D5} and~\eqref{scenario:D6}), with slight tendency to be conservative when the dimensions are small. 
Its performance worsens under~\eqref{scenario:D3} and~\eqref{scenario:D4} where the cross-sections are weakly but densely dependent. 
The Toeplitz structure provides a meaningful ordering of the cross-sectional units, and dependence therein is well-captured by $\bmb$, whereas $\bm\Sigma_\xi$ in~\eqref{scenario:D3} and~\eqref{scenario:D4} produce exchangeable cross-sections for $\bm\xi_t$ with weak but persistent dependence across all the cross-sections. 
Coverage of $\rce$ varies less across the six scenarios; while it slightly under-covers compared to $\bmb$ where the latter performs well, we also do not observe any drastic deterioration in the coverage of $\rce$ in other scenarios unlike $\bmb$, see Figure~\ref{fig:scp_factor_t9_n300}.
Generally, increasing $n$ for a fixed $p$ improves the coverage of all methods, which agrees with the upper-growth restriction on $p$ in Assumption~\ref{assum:dim:F}. 

Interestingly, the coverage of $\imb$ under cross-sectional dependence improves when $r=2$, and similar improvement is observed for $\bmb$ under~\eqref{scenario:D3} and~\eqref{scenario:D4}. This behaviour may be attributed to how the loadings are generated in Section~\ref{sec:simu:dgp} as discussed in Appendix~\ref{app:simu:factor}.

\paragraph{Results for common component inference.}
Both $\orc$ and $\rce$ give coverage close to the nominal levels across the six scenarios regardless of $r$ or the innovation distribution, as illustrated in Figure~\ref{fig:scp_common_t9_n300}. 
The coverage of $\rce$ improves with increasing $p$, nearly matching the performance of $\orc$ when $p = 500$; increasing $n$ has a similar effect. 
In the presence of serial or cross-sectional dependence or both, the two methods tend to produce wider SCIs, with their widths decreasing as $n$ or $p$ grows.

\section{Application to US employment data}
\label{sec:real}

\subsection{Data description and COVID-19 treatment}
\label{sec:real:covid}

We analyse monthly, state-level total nonfarm payroll employment in the US, which records the number of paid jobs in the US excluding farm work. The dataset has been obtained from the Federal Reserve Economic Data database maintained by the Federal Reserve Bank of St.~Louis, with the original data provided by the US Bureau of Labor Statistics.

Let $E_{it}$ denote the seasonally adjusted employment level, measured in thousands of persons, for state $i\in[p]$ at time $t\in[T]$. 
For each state $i$, we calculate the monthly employment growth rate and centre it to obtain
\begin{align}
X_{it} = 100 \l[ \log\l(\frac{E_{i, t + 1}}{E_{it}}\r) -\frac{1}{T - 1} \sum_{s=1}^{T - 1} \log\l(\frac{E_{i, s + 1}}{E_{is}}\r) \r], \quad t \in [T - 1]. 
\label{eq:real:centre}
\end{align}
The resultant dataset $\{X_{it}\}_{i \in [p], \ t \in [n]}$ contains observations from $p=51$ cross-sections consisting of 50 US states and the District of Columbia (hereafter collectively referred to as states), and $n = T - 1 = 440$ months from February 1990 to September 2026. 
When $X_{it} > 0$, it indicates that employment in state $i$ grew faster in month $t$ than its own historical average.

The sharp decline and subsequent rebound in employment during the COVID-19 pandemic produce extreme observations that dominate the estimated factor structure and inflate the critical value for simultaneous inference, masking employment movements in other periods. Such extreme observations are also likely to violate the moment and stationarity conditions imposed in our theoretical analysis.
According to \citeauthor{NBERBusinessCycleDating} (NBER), the COVID-19 recession is associated with a peak in economic activity in February 2020 and a trough in April 2020. 
To mitigate the influence of extreme observations, we apply data-driven truncation to the full sample. Our theoretical results do not directly account for these pre-processing steps.

Specifically, we apply element-wise truncation to reduce the influence of extreme observations, an approach motivated by \cite{barigozzi2025tail} in the context of high-dimensional tensor time series factor modelling. 
Let us write
$X_{it}(\varpi) = \sign(X_{it}) \min(\l\vert X_{it} \r\vert, \,\wh{\sigma}_i \varpi)$
with some truncation level $\varpi>0$,
where $\wh{\sigma}_i$ denotes the median absolute deviation (MAD) of $\{X_{it}\}_{t \in [n]}$ and accounts for differences in variability across the states.
When $\varpi=\infty$, no truncation is applied.
Following \cite{barigozzi2025tail}, we adopt cross-validation for the selection of $\varpi$, see Appendix~\ref{app:real:cv} for details.
We apply the selected truncation level to the full sample and re-centre each series after truncation.
This truncation step affects $287$ out of the $22440$ observations (1.3\%), of which $89$ fall between January and May 2020; this extends the period between the peak and trough identified by NBER by one month on either side. 
Where there is no confusion, we refer to the truncated and re-centred data by $X_{it}$.

In Appendix~\ref{app:real:li}, we consider linear interpolation of the seasonally adjusted employment level over a five-month window from January to May 2020, as a way of mitigating the impact of the extreme observations during the COVID-19.

\subsection{Results}

Our interest lies in performing inference on both the common and idiosyncratic components of the employment growth data. The common components embed broad economic movements shared across the $p$ states, while the idiosyncratic components capture the deviations from these common movements.
We aim to identify the states and time stamps at which either component is significantly different from zero.

\begin{figure}[!t]
\centering
\includegraphics[width=\linewidth]{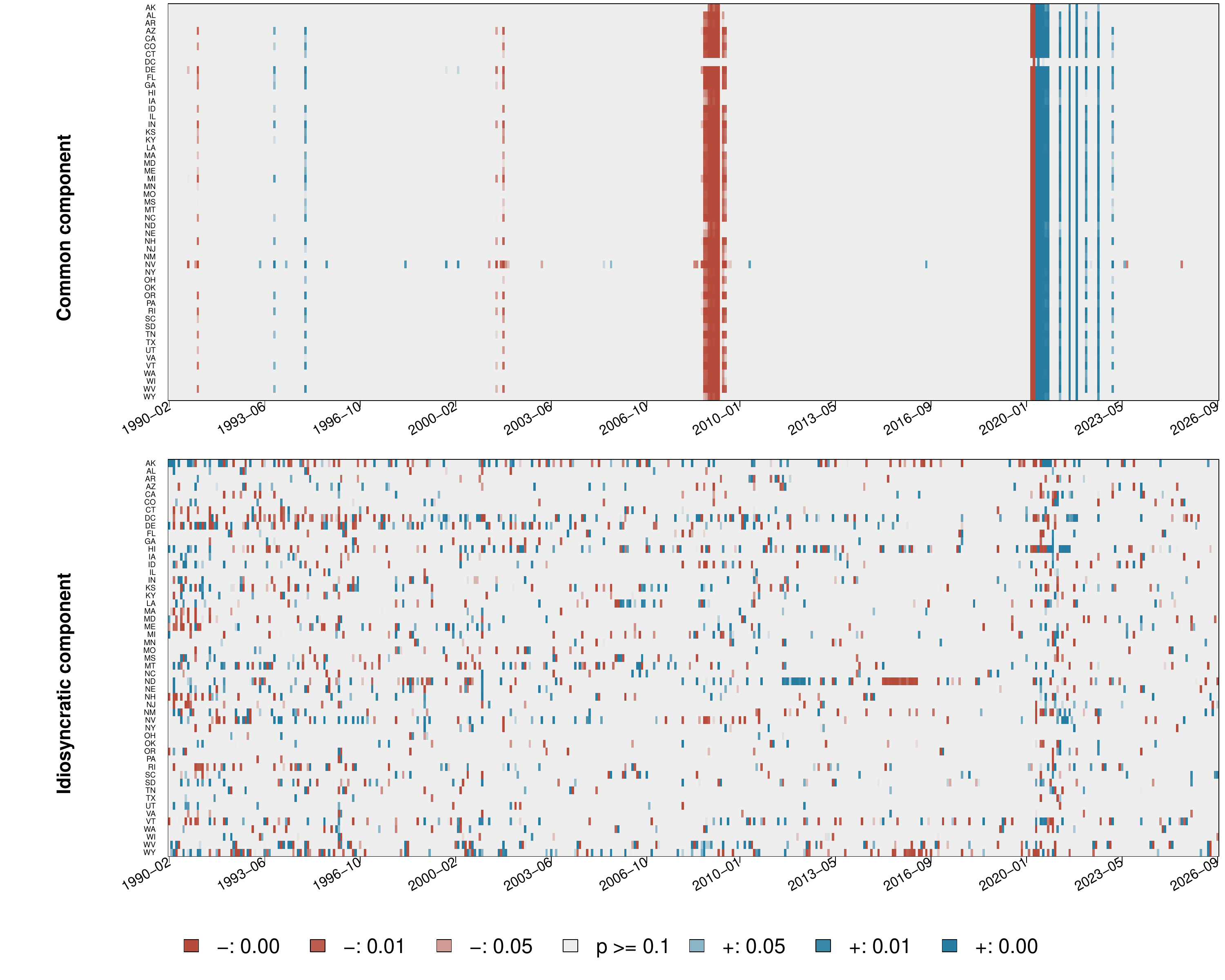}
\caption{Visualisation of the multiplicity-adjusted $p$-values for the common (top) and idiosyncratic (bottom) components of state-level employment growth, where the $x$-axis indicates time and $y$-axis the $p$ cross-sections. 
At the significance level $\alpha = 0.1$,
if $\wh{p}_{\mathsf A,it} \ge \alpha$, we mark the corresponding time-state cell in grey.
If $\wh{p}_{\mathsf A,it} < \alpha$ and $\wh{\mathsf A}_{it} < 0$, the time-state cell is marked in red; otherwise it is marked in blue.
Darker red and blue hues indicate that the corresponding $\wh{p}_{\mathsf A,it}$ are smaller.}
\label{fig:employment:heatmap:trunc}
\end{figure}

After the pre-processing step described in Section~\ref{sec:real:covid}, the first two eigenvalues of the sample covariance matrix account for 42.94\% and 4.72\% of the total variation, respectively. The eigenvalue ratio criterion of \citet{ahn2013} selects one factor, and accordingly we fit a one-factor model with which 90\% SCIs for the common components $\chi_{it}$ over all $pn= 22440$ state-month pairs, are constructed.
For this, we adopt $\rce$ in Section~\ref {sec:cv_cc} as the calibration method.
By Corollary~\ref{cor:thm_cc}, we can similarly construct the SCIs for the idiosyncratic components $\xi_{it}$ using the same calibration results.
The resultant 90\% SCIs have half-widths of 0.377 under truncation.
To visualise the results, let us define the following multiplicity-adjusted (approximate) $p$-values for each target $\mathsf A \in \{\chi, \xi\}$, as
\[
\wh{p}_{\mathsf A,it} = \frac{1}{B}\sum_{b=1}^B \mathbb I\l\{ T_{\chi,b} \ge \min(\sqrt{n},\sqrt{p}) \vert \wh{\mathsf A}_{it}\vert \r\} \text{\ for\ } i \in [p] \text{ and } t \in [n],
\]
where $T_{\chi, b}, \, b \in [B]$, are defined in Section~\ref{sec:cv_cc}.
They correspond to testing the following hypotheses
\[
H_{0,it}: \ \mathsf A_{it} = 0 \quad \text{\ vs.\ }\quad H_{1,it}: \ \mathsf A_{it} \ne 0,
\]
jointly across $i \in [p]$ and $t \in [n]$, and we have $\wh{p}_{\mathsf A,it} < \alpha$ if and only if the corresponding SCI excludes zero.
Figure~\ref{fig:employment:heatmap:trunc} shows widespread negative movements in the common components during the ``Great Recession'' (from the business cycle peak in December 2007 to the trough in June 2009, as dated by NBER), and positive movements during the recovery from the COVID-19 recession. 
For the idiosyncratic components, the occurrence of small $p$-values is more dispersed and heterogeneous across states and time. Similar patterns are observed when linear interpolation is employed (see Figure~\ref{fig:employment:heatmap:int}).
We note that more rejections are observed with data truncation, particularly for the idiosyncratic components (2099 in Figure~\ref{fig:employment:heatmap:trunc} vs.\ 1287 in Figure~\ref{fig:employment:heatmap:int}).

Next, we focus on the two periods exhibiting markedly different behaviour, namely Great Recession (December 2007 to June 2009) and the recovery period following the COVID-19 recession (July to December 2020).
Denoting each period by $\mc T$, for state $i\in[p]$ and target $\mathsf A\in\{\chi,\xi\}$, we calculate the period-specific aggregation of the $p$-values as $\wh{p}_{\mathsf A, i, \mc T} = \min_{t\in \mc T} \wh{p}_{\mathsf A,it}$; a small value of $\wh{p}_{\mathsf A, i, \mc T}$ indicates that for state $i$, there is strong evidence for $\mathsf A_{it} \ne 0$ at some $t \in \mc T$.
Adopting the same colour scheme as in Figure~\ref{fig:employment:heatmap:trunc}, the colour for each $i$-th state is determined by the sign of $\wh{\mathsf A}_{it}$ at the time stamp returning the minimum value of $\wh{p}_{\mathsf A,it}$ for $t \in \mc T$.
On this dataset, as all the estimated loadings share the same sign, the aggregated $p$-values $\wh{p}_{\chi,i,\mc T}$ for the common components indicate in which state the common economic movements are statistically significant during the period $\mc T$, while $\wh{p}_{\xi,i,\mc T}$ show significant departures from these movements.

\begin{figure}[h!t!p!]
\centering
\includegraphics[width=\textwidth]{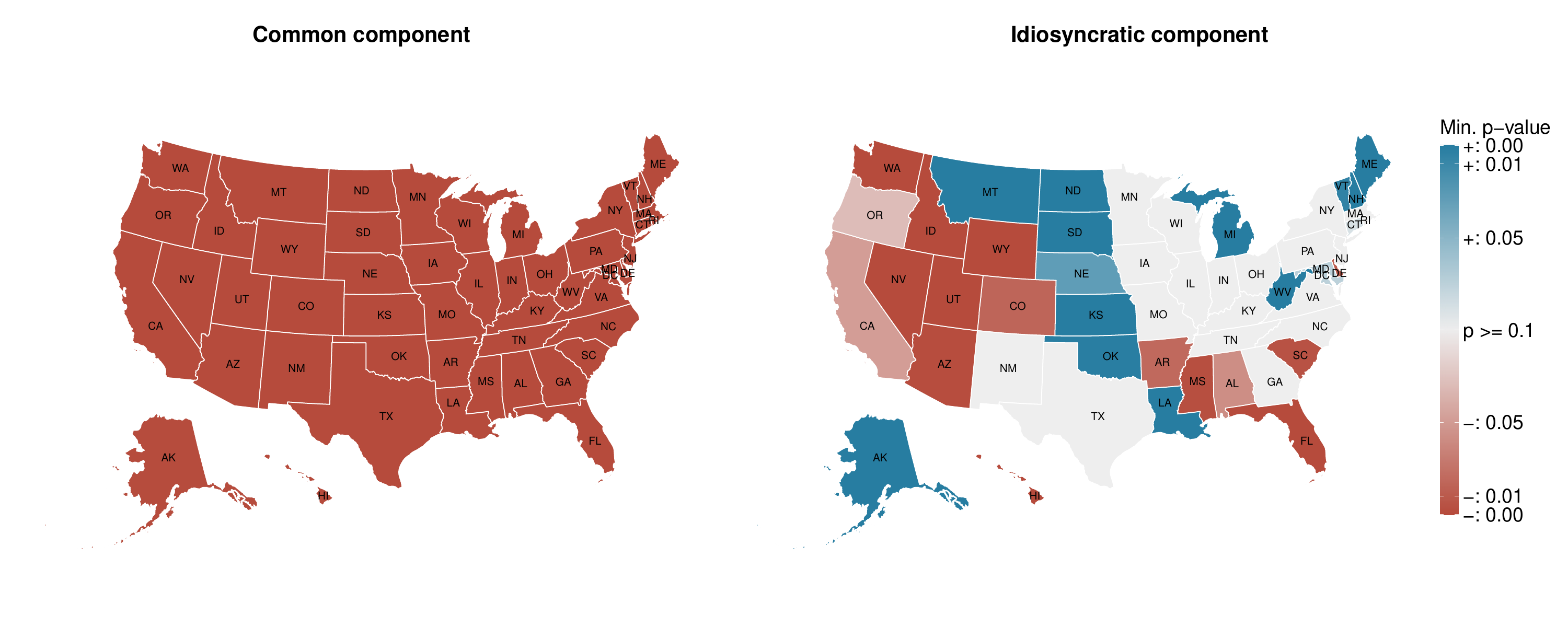}
\caption{Visualisation of the multiplicity-adjusted $p$-values for the common (left) and idiosyncratic (right) components of state-level employment growth from December 2007 to June 2009.
Shaded areas mark the states, with the colours indicating the aggregation of the multiplicity-adjusted $p$-values over the period for each state at $\alpha = 0.1$. 
See the text for the full description.}
\label{fig:employment:map:crisis:trunc}
\end{figure}

\begin{figure}[h!t!b!p!]
\centering
\includegraphics[width=\textwidth]{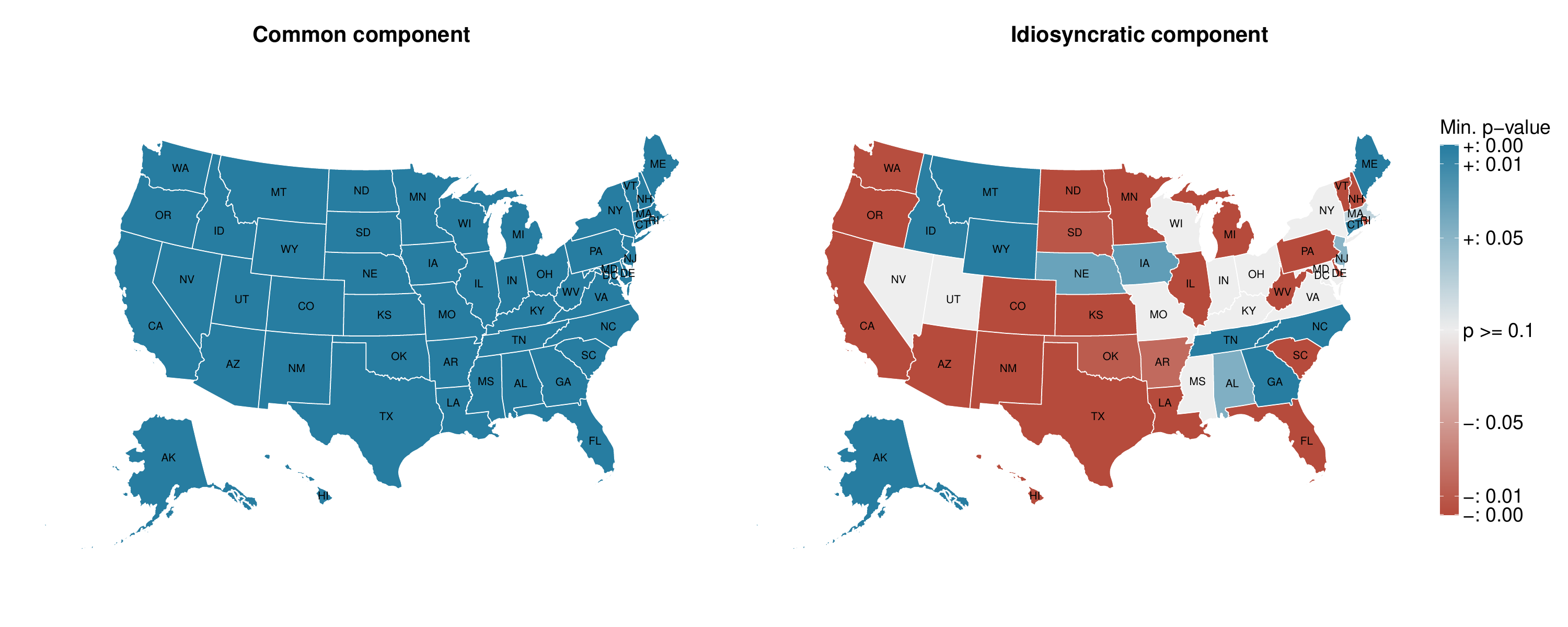}
\caption{Visualisation of the multiplicity-adjusted $p$-values for the common (left) and idiosyncratic (right) components of state-level employment growth from July 2020 to December 2020.}
\label{fig:employment:map:recovery:trunc}
\end{figure}

Figures~\ref{fig:employment:map:crisis:trunc} and~\ref{fig:employment:map:recovery:trunc} plot the thus-aggregated $p$-values for the periods of Great Recession and post-Covid-19 recovery, respectively.
The former shows significantly negative common components across all $51$ states, which is consistent with the widespread decline in employment during the Great Recession. The idiosyncratic components exhibit considerable geographical variation. The most extreme idiosyncratic deviations are significantly negative in states such as Washington, Nevada and Arizona, and significantly positive in Alaska, Kansas, North Dakota and South Dakota. Overall, in $32$ states, significant idiosyncratic deviations were observed during this period, of which $11$ experienced significant deviations in both directions. 
Figure~\ref{fig:employment:map:recovery:trunc} shows significantly positive common components across all $51$ states, with the most extreme estimates occurring in August 2020. Significant idiosyncratic deviations are found in 40 states, with the most extreme deviations being negative in $26$ states and positive in $14$.
This indicates substantial heterogeneity in employment growth even after accounting for differences in exposure to the common factor.
We may account for such heterogeneity by differences in industrial composition and also in states' response to the pandemic \citep{albert2021employment}. The largest negative idiosyncratic deviation is found in Hawaii in September 2020. The state relies heavily on tourism, and stay-at-home restrictions were reintroduced on Oahu in late August \citep{albert2021employment,mak2021labor}. In Minnesota, the most extreme deviation is negative and occurs in December 2020, when renewed restrictions on restaurants and bars were accompanied by substantial employment losses in leisure and hospitality \citep{senf2021highlights}. Idaho, on the other hand, exhibits a significantly positive deviation in December, with employment gains concentrated in trade, transportation and utilities, and leisure and hospitality \citep{wolkenhauer2021idaho}.
We envision that better understanding of these idiosyncratic deviations can be gained by further analysis of industry-level data.

\section{Conclusion}\label{sec:conclusion}

In this paper, we have studied simultaneous inference on the loadings, factors and common components of high-dimensional approximate factor models. 
Permitting both serial and cross-sectional dependence in the functional dependence framework, we derive finite-sample error bounds for the principal component estimators and establish Gaussian approximations for their maximum estimation errors, building upon high-dimensional central limit theorems. 
Based on these theoretical developments, we propose calibration methods for constructing simultaneous confidence intervals, and investigate their numerical performance both on simulated datasets and US employment data. 

Our numerical experiments highlight the importance of accounting for serial dependence in loading inference and cross-sectional dependence in factor inference when calibrating the critical values using multiplier bootstrap methods. Direct sampling based on regularised estimates of the idiosyncratic autocovariance matrices offers an alternative that performs well uniformly across the scenarios in consideration.
In the analysis of US state-level employment growth, we identified significant common movements across all states during the Great Recession and the recovery following the COVID-19 recession, alongside considerable heterogeneity in the timing and direction of significant idiosyncratic deviations.

{\small
\bibliographystyle{apalike}
\bibliography{fbib_full}
}

\clearpage
\appendix

\numberwithin{equation}{section}
\numberwithin{figure}{section}
\numberwithin{table}{section}
\numberwithin{theorem}{section}
\numberwithin{definition}{section}
\numberwithin{assumption}{section}
\numberwithin{lemma}{section}
\numberwithin{proposition}{section}

\appendixpage

\startcontents[appendix]
\printcontents[appendix]{l}{1}{\setcounter{tocdepth}{2}}

\clearpage

\section{Proofs for Section~\ref{sec:model}}\label{app:proof:s2}

Throughout, we write $a \vee b = \max(a, b)$ and $a \wedge b = \min(a, b)$ for any two real numbers $a$ and $b$.
In addition to the existing definition in the main text, we further define the covariance matrices as below:
\begin{align}
&\bm\Gamma_X = \E\l(\mbf X_t\mbf X_t^\top \r),\label{eq:pop_cov_x}\\
&\wh{\bm\Gamma}_F = \frac1n\sum_{t=1}^n\mbf F_t\mbf F_t^\top = \frac{\mbf F^\top\mbf F}{n},\label{eq:samp_cov_F}\\
&\bm\Gamma_\xi = \E\l(\bm\xi_t\bm\xi_t^\top \r),\quad \wh{\bm\Gamma}_\xi = \frac1n\sum_{t=1}^n \bm\xi_t \bm\xi_t^\top = \frac{\bm\Xi^\top\bm\Xi}{n} \label{eq:pop_samp_cov_xi}.
\end{align}

We also define some notations used throughout the proof in addition to those given in the Introduction.
For any $n\in\N$, and $i\in[n]$, by $\mbf e_i \in\R^n$, we denote the standard basis vector, whose $i$-th element is one and whose remaining elements are zero.
For a general matrix $\mbf A$, we denote its smallest singular value by $\sigma_{\min}(\mbf A)$.

Let us write $\bm\Xi = [\bm\xi_1, \ldots, \bm\xi_n]^\top \in\R^{n \times p}$, and
\[
\bm\Gamma_\chi = \bm\Lambda\bm\Gamma_F\bm\Lambda^\top =
\mbf V_\chi\mbf M_\chi\mbf V_\chi^\top,
\]
with $\mbf V_\chi = [\mbf v_{\chi, 1}, \ldots, \mbf v_{\chi, r}]$ and $\mbf M_\chi = \diag(\mu_{\chi, 1}, \ldots, \mu_{\chi, r})$.
Recalling that $\wh{\bm\Gamma}_X = n^{-1} \mbf X^\top\mbf X$ as defined in Section~\ref{sec:PCA}, is the sample covariance matrix. For $j \ge 1$, denote by $(\wh\mu_j, \wh{\mbf v}_j)$ the pair of the $j$-th largest eigenvalue of $\wh{\bm\Gamma}_X$ and the corresponding eigenvectors, respectively.
Further we write $\wh{\mbf V} = \wh{\mbf V}_{1:r} = [\wh{\mbf v}_1, \ldots, \wh{\mbf v}_r]$ and $\wh{\mbf M} = \wh{\mbf M}_{1:r} = \diag(\wh\mu_1, \ldots, \wh\mu_r)$ contain the leading $r$ eigenvectors and eigenvalues of $\wh{\bm\Gamma}_X$.
Recalling that $\mbf M_0$ and $\mbf V_0$ are defined in~\eqref{eq:decomp:FlamF}, we further write $\mbf M_0 = \diag(\mu_{0,1},\ldots,\mu_{0,r})$ as the diagonal matrix with the eigenvalues on the diagonal in decreasing order, and $\mbf V_0$ the matrix of the eigenvectors. 

Let us denote the covariance matrix of $\bm\chi_t$ by $\bm\Gamma_\chi = \E(\bm\chi_t\bm\chi_t^\top)$, and recall that its eigenvalues are $\mu_{\chi, j}, \, j \in [r]$.
Under Assumptions~\ref{assum:common}~\ref{assum:common:loading} and~\ref{assum:common:GammaF}, noting that $\mu_{\chi, j}, \, j \in [r]$, coincide with those of $\bm\Gamma_F^{1/2}\bm\Lambda^\top\bm\Lambda\bm\Gamma_F^{1/2}$, we have
\begin{align}
\frac{\mu_{\chi,r}}{p} \ge m_F \mu_{\min} \l(\frac{\bm\Lambda^\top\bm\Lambda}{p}\r) \ge m_F\l\{ \mu_{\min}(\bm\Sigma_\Lambda) -\frac{C_\Lambda}{\sqrt p} \r\} \ge \frac{m_F}{2}
\mu_{\min}(\bm\Sigma_\Lambda)>0,\nn
\end{align}
for all sufficiently large $p$, and
\[
\frac{\mu_{\chi,1}}{p} \le M_F \l\Vert\frac{\bm\Lambda^\top\bm\Lambda}{p}\r\Vert \le M_FM_\Lambda^2.
\]
Therefore, there exist fixed positive constants $\alpha_{\chi,r}$ and $\beta_{\chi,1}$ independent of $p$ such that
\begin{align}
0<\alpha_{\chi,r} \leq\frac{\mu_{\chi,r}}{p} \leq\frac{\mu_{\chi,1}}{p} \leq\beta_{\chi,1}<\infty.
\label{eq:exist:alpha}
\end{align}
for all sufficiently large $p$. 

We introduce additional definitions related to functional dependence measures, extending Definition~\ref{def:vec_fdm_main}.

\begin{definition}[Functional dependence measures, \citealp{zhang2017gaussian}]\label{def:vec_fdm}
Let $\{\bm\varepsilon_t\}_{t\in\Z}$ be a sequence of i.i.d.\ random elements, and define $\mc F_t=(\ldots,\bm\varepsilon_{t-1},\bm\varepsilon_t)$. Let $\{\mbf Y_t\}_{t\in\Z}$ be a mean-zero process in $\R^d$ with $\mbf Y_t = (Y_{1t}, \ldots, Y_{dt})^\top$, $\sup_{t\in\Z}\Vert \mbf Y_t\Vert_q<\infty$ with some $q\ge 1$, and suppose that $\{\mbf Y_t\}_{t\in\Z}$ admits the causal representation $\mbf Y_t = \mbf g(\mc F_t)=(g_1(\mc F_t),\ldots,g_d(\mc F_t))^\top$. For any $s\in\Z$, let $\mc F_{t,\{s\}}=(\ldots,\bm\varepsilon_{s-1},\bm\varepsilon_s',\bm\varepsilon_{s+1},\ldots,\bm\varepsilon_t)$, where $\bm\varepsilon_s'$ is an i.i.d.\ copy of $\bm\varepsilon_s$, independent of $\{\bm\varepsilon_t\}_{t\in\Z}$. With this, we define $\mbf Y_{t,\{s\}} = (Y_{1t,\{s\}}, \ldots, Y_{dt,\{s\}})^\top = \mbf g(\mc F_{t,\{s\}})$, and define the functional dependence measure as
\[
\delta_{jt,q}(Y) = \Vert Y_{jt}- Y_{jt,\{0\}}\Vert_q \text{ \ and \ } \omega_{t,q}(\mbf Y) = \l\Vert\vert\mbf Y_t-\mbf Y_{t,\{0\}}\vert_\infty\r\Vert_q, 
\]
with which we write
\[
\Delta_{j,m,q}(Y)=\sum_{t=m}^\infty \delta_{jt,q}(Y) \text{\ and\ } \Omega_{m,q}(\mbf Y)=\sum_{t=m}^\infty \omega_{t,q}(\mbf Y), \quad m\ge 0.
\]
Also, for some $\kappa\ge 0$, we define the dependence-adjusted norms as
\[
\Vert Y_{j \cdot}\Vert_{q,\kappa} = \sup_{m\ge 0}(m+1)^\kappa \Delta_{j,m,q}(Y) \text{\ and \ } \l\Vert \vert\mbf Y_{\cdot}\vert_\infty\r\Vert_{q,\kappa} = \sup_{m\ge 0}(m+1)^\kappa \Omega_{m,q}(\mbf Y).
\]
Finally, we write
\[
\Vert \mbf Y\Vert_{q,\kappa} = \max_{j\in[d]}\Vert  Y_{j\cdot}\Vert_{q,\kappa} \text{\ and \ } \Upsilon_{q,\kappa}(\mbf Y) = \l(\sum_{j=1}^d \Vert  Y_{j\cdot}\Vert_{q,\kappa}^q\r)^{1/q}.
\]
\end{definition}

\subsection{Preliminary results}
\label{app:prem}

\begin{lemma}
\label{lem:fdm_UV}
For any two mean-zero scalar causal processes $\{U_t\}_{t\in\Z}$ and $\{V_t\}_{t\in\Z}$ satisfying Definition~\ref{def:vec_fdm}. 
Then for some $q\ge 2$ and $\kappa \ge 0$, we have
\[
\Vert U_{\cdot}V_{\cdot}\Vert_{q/2,\kappa}  \le 2\Vert U_{\cdot}\Vert_{q,\kappa}  \Vert V_{\cdot}\Vert_{q,\kappa} .
\]
\end{lemma}

\begin{proof}[Proof of Lemma~\ref{lem:fdm_UV}]
Let $U_t^{(0)}$ and $V_t^{(0)}$ denote their coupled versions.
Then, we have
\[
U_tV_t -U_t^{(0)}V_t^{(0)}  = U_t (V_t - V_t^{(0)}) + V_t^{(0)} (U_t - U_t^{(0)}).
\]
H\"older's inequality gives
\[
\delta_{t,q/2}(UV)\le \Vert U_t\Vert_{q}\,\delta_{t,q}(V) +  \Vert V_t\Vert_{q}\,\delta_{t,q}(U).
\]
From Definition~\ref{def:vec_fdm}, we have
\begin{align*}
\Delta_{m,q/2}(UV)&\le \sum_{t=m}^\infty \Vert U_t\Vert_{q}\,\delta_{t,q}(V) + \sum_{t=m}^\infty  \Vert V_t\Vert_{q}\,\delta_{t,q}(U) \\
&\le \sup_{t\in\Z}\Vert U_t \Vert_q \Delta_{m,q}(V) + \sup_{t\in\Z}\Vert V_t \Vert_q \Delta_{m,q}(U).
\end{align*}
Further, for some $\kappa \ge 0$, the dependence-adjusted norm for $U_tV_t$ satisfies
\begin{align}
\nonumber
\Vert U_{\cdot}V_{\cdot}\Vert_{q/2,\kappa} &\le  \sup_{m\ge 0}(m+1)^\kappa\l(\sup_{t\in\Z}\Vert U_t \Vert_q \Delta_{m,q}(V) + \sup_{t\in\Z}\Vert V_t \Vert_q \Delta_{m,q}(U)\r) \\
&\le 
\sup_{t\in\Z}\Vert U_t \Vert_q \Vert V_{\cdot}\Vert_{q,\kappa} + \sup_{t\in\Z}\Vert V_t \Vert_q \Vert U_{\cdot}\Vert_{q,\kappa}.\nonumber
\end{align}
Since $\sup_{t\in\Z}\Vert U_t \Vert_q \le \Delta_{0,q}(U) \le \Vert U_{\cdot}\Vert_{q,\kappa}$ and similarly for $V$, we finally have
\[
\Vert U_{\cdot}V_{\cdot}\Vert_{q/2,\kappa}  \le 2\Vert U_{\cdot}\Vert_{q,\kappa}  \Vert V_{\cdot}\Vert_{q,\kappa}.
\]
\end{proof}

\begin{lemma}[Proposition~3.3~(i) of \cite{zhang2021convergence}]
\label{lem:thm6.4:ZW}
Let $\{\mbf Y_t\}_{t\in\Z}$ be a mean-zero process in $\R^d$ satisfying Definition~\ref{def:vec_fdm}, and define $\wh{\bm\Gamma}_Y = n^{-1}\sum_{t=1}^n \mbf Y_t\mbf Y_t^\top$, $\bm\Gamma_Y = \E(\mbf Y_t\mbf Y_t^\top)$ and $\ell_d = 1\vee \log(d)$. For some $q > 4$ and $\kappa > 1/2-1/q$, assume $\Vert \vert \mbf Y_\cdot \vert_\infty \Vert_{q,\kappa} < \infty$, then there exist some constant $M_{q,\kappa}^{(1)}$, $M^{(2)}$ and $M_{\kappa}^{(3)}$ depending only on their subscripts such that, for any $y > 0$,
\begin{align*}
&\quad\;\p\l( \l\vert\wh{\bm\Gamma}_Y - {\bm\Gamma}_Y \r\vert_\infty > y\r) \\
&\le M_{q,\kappa}^{(1)}n^{1-q/2}y^{-q/2}\ell_d^q \Vert \vert \mbf Y_\cdot \vert_\infty \Vert_{q,\kappa}^q + M^{(2)} d^2\exp\l(-\frac{ny^2}{M_{\kappa}^{(3)} \Vert \mbf Y\Vert_{4,\kappa}^4} \r).
\end{align*}
Consequently, for any $\delta\in(0,1)$ and some constant $C_Y > 0$ independent of $n,d$ and $\delta$, we have
\begin{align*}
\l\vert\wh{\bm\Gamma}_Y - {\bm\Gamma}_Y \r\vert_\infty \le C_Y\l\{ \Vert \mbf Y\Vert_{4,\kappa}^2\sqrt{\frac{\log(4d^2/\delta)}{n}} + \ell_d^2 \Vert \vert \mbf Y_\cdot \vert_\infty \Vert_{q,\kappa}^2 n^{2/q-1}\l(\frac{4}{\delta}\r)^{2/q}\r\},
\end{align*}
with probability greater than $1-\delta$.
\end{lemma}

\begin{proof}[Proof of Lemma~\ref{lem:thm6.4:ZW}]
By Definition~\ref{def:vec_fdm}, $\{\mbf Y_t\}_{t\in\Z}$ is a stationary causal process. By the Cauchy--Schwarz inequality, since $\Vert \vert \mbf Y_\cdot \vert_\infty \Vert_{q,\kappa} < \infty$, we have
\begin{align}
\l(\sum_{j=1}^d \Vert  Y_{j\cdot}\Vert_{q,\kappa}^{q/2}\r)^{2/q} \le d^{1/q} \Upsilon_{q,\kappa}(\mbf Y) \le d^{2/q} \Vert \mbf Y \Vert_{q,\kappa} \le d^{2/q}\Vert \vert \mbf Y_\cdot \vert_\infty \Vert_{q,\kappa} <\infty.
\label{eq:prop3.3zhang:cond}
\end{align}
Thus, the condition $\Theta_{q,\alpha} < \infty$ in \cite{zhang2021convergence} is satisfied under~\eqref{eq:prop3.3zhang:cond}, with $p=d$ and $\alpha = \kappa$.
We apply their Proposition~3.3~(i) with $T=n$, $b_T = T^{-1}$, $m=1$ and $\beta = 0$, so that $M=2$ and only lag zero is considered. Since $\kappa > 1/2-1/q > 1/2-2/q$, we have $H_{T,m}^* = 1$. Noting that $\E(\wh{\bm\Gamma}_Y) = \bm\Gamma_Y$, and bounding the minimum in \citet[Eq.(3.9)]{zhang2021convergence} therein by its first argument, we obtain
\begin{align*}
&\quad\;\p\l( \l\vert\wh{\bm\Gamma}_Y - {\bm\Gamma}_Y \r\vert_\infty > y\r) \\
&\le M_{q,\kappa}^{(1)}n^{1-q/2}y^{-q/2}\ell_d^q \Vert \vert \mbf Y_\cdot \vert_\infty \Vert_{q,\kappa}^q + M^{(2)} d^2\exp\l(-\frac{ny^2}{M_{\kappa}^{(3)} \Vert \mbf Y\Vert_{4,\kappa}^4} \r).
\end{align*}
For a sufficiently large constant $C_Y >0$, let
\[
y = C_Y\l\{\Vert \mbf Y\Vert_{4,\kappa}^2 \sqrt{\frac{\log(4d^2/\delta)}{n}} + \ell_d^2 \Vert \vert \mbf Y_\cdot \vert_\infty \Vert_{q,\kappa}^2 n^{2/q-1}\l(\frac{4}{\delta}\r)^{2/q}\r\},
\]
it follows that
\begin{align*}
\l\vert\wh{\bm\Gamma}_Y - {\bm\Gamma}_Y \r\vert_\infty \le C_Y\l\{ \Vert \mbf Y\Vert_{4,\kappa}^2\sqrt{\frac{\log(4d^2/\delta)}{n}} + \ell_d^2 \Vert \vert \mbf Y_\cdot \vert_\infty \Vert_{q,\kappa}^2 n^{2/q-1}\l(\frac{4}{\delta}\r)^{2/q}\r\},
\end{align*}
with probability greater than $1-\delta$.
\end{proof}

\begin{lemma}
\label{lem:X:concentration}
Suppose that Assumptions~\ref{assum:common}, 
\ref{assum:idio} and~\ref{assum:indep} hold and let $q = \min(q_F,q_\xi)$ and $\kappa = \min(\kappa_F,\kappa_\xi)$, where $q_F$, $\kappa_F$, $q_\xi$ and $\kappa_\xi$ are specified in Assumption~\ref{assum:common}~\ref{assum:common:fdm} and Assumption~\ref{assum:idio}~\ref{assum:idio:fdm}.
For $\delta\in(0,1)$ and some constant $C_X^* >0 $ independent of $n$, $p$ and $\delta$, recalling that $\wh{\bm\Gamma}_X$ and $\bm\Gamma_\chi$ are defined in Section~\ref{sec:model}, we write
\begin{align}
&\mc E_1(\delta) = \l\{\frac{1}{p} \l\Vert \wh{\bm\Gamma}_X - \bm\Gamma_\chi \r\Vert \le \eps_1(\delta) \r\},\quad\text{ with\ } \label{eq:event:X}\\
&\eps_1(\delta) = C_X^* \l\{\sqrt{\frac{\log(4p^2/\delta)}{n}} + n^{2/q-1} [1\vee \log(p)]^2\l(\frac{4p}{\delta} \r)^{2/q} + \frac{1}{p}\r\}.\nonumber
\end{align}
Then for every $\delta \in(0,1)$, 
\[
\p\l(\mc E_1(\delta) \r) \ge 1-\delta.
\]
\end{lemma}

\begin{proof}[Proof of Lemma~\ref{lem:X:concentration}]
By Assumptions~\ref{assum:common}~\ref{assum:common:fdm} and~\ref{assum:idio}~\ref{assum:idio:fdm}, $\{\mbf X_t\}_{t\in[n]}$ is a mean-zero process. For any $i\in[p]$, by Definition~\ref{def:vec_fdm}, we have
\[
\Vert X_{i\cdot}\Vert_{q,\kappa} \le \sum_{j=1}^r \vert \lambda_{ij}\vert \Vert F_{j\cdot}\Vert_{q,\kappa} + \Vert \xi_{i\cdot}\Vert_{q,\kappa} \le \vert \bm\lambda_i\vert_1 K_F+K_\xi \le \sqrt{r}\vert \bm\lambda_i\vert_2 K_F+K_\xi \le \sqrt{r}M_\Lambda K_F + K_\xi.
\]
Since $q > 4$, we have
\[
\Vert \mbf X\Vert_{4,\kappa} \le \max_{i\in[p]}\Vert X_{i\cdot}\Vert_{q,\kappa} \le \sqrt{r}M_\Lambda K_F + K_\xi.
\]
It follows from Definition~\ref{def:vec_fdm}, Assumptions~\ref{assum:common}~\ref{assum:common:loading}--\ref{assum:common:fdm} and~\ref{assum:idio}~\ref{assum:idio:fdm} that
\begin{align*}
\Vert \vert \mbf X_{\cdot} \vert_\infty \Vert_{q,\kappa} &\le M_\Lambda \sum_{j=1}^r \Vert F_{j\cdot} \Vert_{q,\kappa} + \Vert \vert \bm\xi_{\cdot}\vert_\infty\Vert_{q,\kappa}\\
&\le rM_\Lambda K_F + p^{1/q_\xi}K_\xi \le p^{1/q} \l(rM_\Lambda K_F + K_\xi \r).
\end{align*}
Then applying Lemma~\ref{lem:thm6.4:ZW} with $\mbf Y_t = \mbf X_t$ and $d=p$, recalling that $\bm\Gamma_X$ is defined in~\eqref{eq:pop_cov_x}, we have
\begin{align}
&\quad\;\l\vert \wh{\bm\Gamma}_X - {\bm\Gamma}_X\r\vert_\infty \nonumber\\
&\le C_X\l\{ \l(rM_\Lambda K_F + K_\xi \r)^2\sqrt{\frac{\log(4p^2/\delta)}{n}} +  [1\vee \log(p)]^2p^{2/q} \l(rM_\Lambda K_F + K_\xi \r)^2 n^{2/q-1}\l(\frac{4}{\delta}\r)^{2/q} \r\}\nonumber\\
&\le C_X \l(rM_\Lambda K_F + K_\xi \r)^2\l\{\sqrt{\frac{\log(4p^2/\delta)}{n}} +  [1\vee \log(p)]^2 n^{2/q-1}\l(\frac{4p}{\delta}\r)^{2/q} \r\}\nonumber\\
&=: C_X^*\l\{\sqrt{\frac{\log(4p^2/\delta)}{n}} +  [1\vee \log(p)]^2 n^{2/q-1}\l(\frac{4p}{\delta}\r)^{2/q} \r\},
\nonumber
\end{align}
with probability greater than $1-\delta$.
Since $p^{-1}\Vert \wh{\bm\Gamma}_X - {\bm\Gamma}_X\Vert \le \vert \wh{\bm\Gamma}_X - {\bm\Gamma}_X\vert_\infty$, under this preceding event, we also have  
\[
\frac{1}{p} \l\Vert \wh{\bm\Gamma}_X - {\bm\Gamma}_X\r\Vert \le C_X^*\l\{\sqrt{\frac{\log(4p^2/\delta)}{n}} +  [1\vee \log(p)]^2 n^{2/q-1}\l(\frac{4p}{\delta}\r)^{2/q} \r\},
\]
with probability greater than $1-\delta$.
By Assumption~\ref{assum:idio}~\ref{assum:idio:fdm}, for any $\mbf a \in\R^p$ with $\vert \mbf a \vert_2 = 1$, we have $\mbf a^\top \bm\Gamma_\xi \mbf a = \E[(\mbf a^\top \bm\xi_t )^2]$. Since $\mbf a^\top \bm\xi_t $ has mean-zero, we have
\[
\l\Vert \mbf a^\top \bm\xi_t  \r\Vert_q \le \l\Vert \mbf a^\top \bm\xi_t  \r\Vert_{q,\kappa } \le K_\xi.
\]
Then taking the supremum over all $\mbf a$ with $\vert \mbf a \vert_2 = 1$, we have $\Vert \bm\Gamma_\xi \Vert \le K_{\xi}^2$, where $\bm\Gamma_\xi$ is defined in~\eqref{eq:pop_samp_cov_xi}.
Consequently, we have
\begin{align*}
\frac{1}{p} \l\Vert \wh{\bm\Gamma}_X - \bm\Gamma_\chi \r\Vert &\le \frac{1}{p} \l\Vert \wh{\bm\Gamma}_X - \bm\Gamma_X \r\Vert + \frac{1}{p}\l\Vert \bm\Gamma_\xi\r\Vert \\
&\le C_X^*\l\{\sqrt{\frac{\log(4p^2/\delta)}{n}} +  [1\vee \log(p)]^2 n^{2/q-1}\l(\frac{4p}{\delta}\r)^{2/q} \r\}  + \frac{K_\xi^2}{p}\\
&\le C_X^*\l\{\sqrt{\frac{\log(4p^2/\delta)}{n}} +  [1\vee \log(p)]^2 n^{2/q-1}\l(\frac{4p}{\delta}\r)^{2/q} +\frac{1}{p}\r\} =: \eps_1(\delta),
\end{align*}
with probability greater than $1-\delta$.
\end{proof}

\begin{lemma}
\label{lem:Fxi:concentration}
Suppose that Assumptions~\ref{assum:common}, \ref{assum:idio} and~\ref{assum:indep} hold. Let $q=\min(q_F,q_\xi)$ and $\kappa=\min(\kappa_F,\kappa_\xi)$, where $q_F$, $\kappa_F$, $q_\xi$ and $\kappa_\xi$ are specified in Assumption~\ref{assum:common}~\ref{assum:common:fdm} and Assumption~\ref{assum:idio}~\ref{assum:idio:fdm}.
Then there exist constants $C_{F}^*,C_{F\xi}^*,C_\xi^*>0$ independent of $n$, $p$ and $\delta$, such that for every $\delta\in(0,1)$, we define
\begin{align}
\mc E_2(\delta) &= \l\{\l\Vert \wh{\bm\Gamma}_F-\bm\Gamma_F \r\Vert \le \eps_2(\delta) \r\} \text{\ with}\nonumber\\
\eps_2(\delta) &= C_F^* \l\{ \sqrt{\frac{\log(4r^2/\delta)}{n}} + \l[1\vee \log(r)\r]^2n^{2/q_F-1} \l(\frac{4r}{\delta}\r)^{2/q_F} \r\},\label{eq:event:F}\\
\mc E_3(\delta) &= \l\{ \l\vert \wh{\bm\Gamma}_\xi - {\bm\Gamma}_\xi\r\vert_\infty \le \eps_3(\delta)\text{\ and\ } \frac{1}{p}\l\Vert \wh{\bm\Gamma}_\xi - {\bm\Gamma}_\xi\r\Vert \le \eps_3(\delta)\r\},\text{\ with}\nonumber\\
\eps_3(\delta) &= C_\xi^* \l\{ \sqrt{\frac{\log(4p^2/\delta)}{n}} +  [1\vee \log(p)]^2n^{2/q_\xi-1} \l(\frac{4p}{\delta}\r)^{2/q_\xi} \r\},\label{eq:event:xi}\\
\mc E_4(\delta) &= \l\{\max_{i\in[p]} \l\vert  \frac1n\sum_{t=1}^n \mbf F_t\xi_{it} \r\vert_2 \le \eps_4(\delta)\r\},\text{\ with}\nonumber\\
\eps_4(\delta)
&= C_{F\xi}^* \l\{ \sqrt{\frac{\log(4(p+r)^2/\delta)}{n}} + \log^2(p+r) n^{2/q-1} \l(\frac{4(p+r)}{\delta}\r)^{2/q} \r\}.\label{eq:event:Fxi}
\end{align}
Then for every $\delta\in(0,1)$, we have 
\begin{enumerate}[label = (\roman*)]
\item \label{item:concen:F}
$\p\l(\mc E_2(\delta) \r) \ge 1-\delta$.
\item $\p\l(\mc E_3(\delta) \r) \ge 1-\delta$.
\label{item:concen:xi}
\item \label{item:concen:Fxi}
$\p\l(\mc E_4(\delta) \r) \ge 1-\delta$.
\end{enumerate}
\end{lemma}

\begin{proof}[Proof of Lemma~\ref{lem:Fxi:concentration}~\ref{item:concen:F}]
By Assumption~\ref{assum:common}~\ref{assum:common:fdm} and Definition~\ref{def:vec_fdm}, we have
\[
\Vert \vert \mbf F_{\cdot} \vert_\infty \Vert_{q_F,\kappa_F} \le \sum_{j=1}^r \l\Vert F_{j\cdot} \r\Vert_{q_F,\kappa_F} \le r K_F.
\]
Also, for every $j\in[r]$, Assumption~\ref{assum:common}~\ref{assum:common:fdm} and Definition~\ref{def:vec_fdm} implies
\[
\Vert \mbf F \Vert_{4,\kappa_F} \le \max_{j\in[r]}\Vert F_{j \cdot} \Vert_{q_F,\kappa_F} \le K_F.
\]

Applying Lemma~\ref{lem:thm6.4:ZW} with $\mbf Y_t = \mbf F_t$ and $d=r$, we have
\begin{align*}
\l\vert \wh{\bm\Gamma}_F- \bm\Gamma_F  \r\vert_\infty &\le C_F\l\{ K_F^2\sqrt{\frac{\log(4r^2/\delta)}{n}} + \l[1\vee \log(r)\r]^2 r^2K_F^2 n^{2/q_F-1}\l(\frac{4}{\delta}\r)^{2/q_F}\r\}\\
&\le C_FK_F^2 r^{2-2/q_F}\l\{\sqrt{\frac{\log(4r^2/\delta)}{n}} + \l[1\vee \log(r)\r]^2  n^{2/q_F-1}\l(\frac{4r}{\delta}\r)^{2/q_F}\r\}\\
&=: C_F^*\l\{\sqrt{\frac{\log(4r^2/\delta)}{n}} + \l[1\vee \log(r)\r]^2  n^{2/q_F-1}\l(\frac{4r}{\delta}\r)^{2/q_F}\r\}.
\end{align*}
with probability at least $1-\delta$.
For every $r\times r$ matrix $\mbf A$, we have $r^{-1}\Vert \mbf A\Vert \le \vert \mbf  A\vert_\infty$.
Absorbing the constant $r$ into $C_F^*$, we conclude the proof.
\end{proof}

\begin{proof}[Proof of Lemma~\ref{lem:Fxi:concentration}~\ref{item:concen:xi}]
By Assumption~\ref{assum:idio}~\ref{assum:idio:fdm}, we have $\Vert \vert \bm \xi_{\cdot} \vert_\infty \Vert_{q_\xi,\kappa_\xi}  \le p^{1/q_\xi} K_\xi$.
Also, for every $i\in[p]$, Assumption~\ref{assum:idio}~\ref{assum:idio:fdm} (taking $\mbf a = \mbf e_i$) and Definition~\ref{def:vec_fdm} implies
\[
\Vert \bm \xi \Vert_{4,\kappa_\xi} \le \max_{i\in[p]}\Vert \xi_{i \cdot} \Vert_{q_\xi,\kappa_\xi} \le K_\xi.
\]
We then apply Lemma~\ref{lem:thm6.4:ZW} with $\mbf Y_t = \bm\xi_t$ and $d=p$, which yields
\begin{align*}
\l\vert \wh{\bm\Gamma}_\xi - \bm\Gamma_\xi \r\vert_\infty &\le C_\xi \l\{ K_\xi^2\sqrt{\frac{\log(4p^2/\delta)}{n}} +  [1\vee \log(p)]^2 p^{2/q_\xi} K_\xi^2 n^{2/q_\xi-1}\l(\frac{4}{\delta}\r)^{2/q_\xi}\r\}\\
&\le C_\xi K_\xi^2\l\{ \sqrt{\frac{\log(4p^2/\delta)}{n}} +  [1\vee \log(p)]^2 n^{2/q_\xi-1}\l(\frac{4p}{\delta}\r)^{2/q_\xi}\r\}\\
&=: C_\xi^* \l\{ \sqrt{\frac{\log(4p^2/\delta)}{n}} +  [1\vee \log(p)]^2 n^{2/q_\xi-1}\l(\frac{4p}{\delta}\r)^{2/q_\xi}\r\}.
\end{align*}
with probability at least $1-\delta$.
Since $p^{-1}\Vert\wh{\bm\Gamma}_\xi - {\bm\Gamma}_\xi\Vert \le \vert \wh{\bm\Gamma}_\xi - {\bm\Gamma}_\xi\vert_\infty$, the conclusion follows.
\end{proof}

\begin{proof}[Proof of Lemma~\ref{lem:Fxi:concentration}~\ref{item:concen:Fxi}]
For $i\in[p]$ and $j\in[r]$, define $\mbf Z_t = ( \mbf F_t^\top, \bm\xi_t^\top)^\top \in\R^{p+r}$ and $\wh{\bm \Gamma}_Z=n^{-1}\sum_{t=1}^n \mbf Z_t \mbf Z_t^\top$. 
By independence between $\{\mbf F_t\}_{t \in [n]}$ and $\{\bm\xi_t\}_{t \in [n]}$, we have $\E(F_{jt}\xi_{it})=0$, so
\[
\l[\wh{\bm \Gamma}_Z-\E\l(\widehat{\bm \Gamma}_Z\r)\r]_{j,\,r+i} =\frac{1}{n}\sum_{t=1}^n F_{jt}\xi_{it}.
\]
Then by Assumptions~\ref{assum:common}~\ref{assum:common:fdm} and~\ref{assum:idio}~\ref{assum:idio:fdm}, we have
\[
\l\Vert \mbf Z_{\cdot} \r\Vert_{q,\kappa} 
\le \l\Vert \mbf F_{\cdot} \r\Vert_{q,\kappa}  + \l\Vert \bm \xi_{\cdot} \r\Vert_{q,\kappa} \le \l\Vert \mbf F_{\cdot} \r\Vert_{q_F,\kappa_F}  + \l\Vert \bm \xi_{\cdot} \r\Vert_{q_\xi,\kappa_\xi} \le K_F + K_\xi .
\]
Since $q = \min(q_F, q_\xi)$, monotonicity of $L^q$ norms also gives
\[
\l\Vert \mbf Z_{\cdot} \r\Vert_{4,\kappa} \le \l\Vert \mbf Z_{\cdot} \r\Vert_{q,\kappa} \le K_F + K_\xi.
\]
By Definition~\ref{def:vec_fdm}, Assumptions~\ref{assum:common}~\ref{assum:common:fdm} and~\ref{assum:idio}~\ref{assum:idio:fdm}, we have 
\begin{align}
\l\Vert \l\vert \mbf Z_{\cdot} \r\vert_\infty\r\Vert_{q,\kappa}  &\le 
\l\Vert \l\vert \mbf F_{\cdot} \r\vert_\infty\r\Vert_{q,\kappa}  + \l\Vert \l\vert \bm \xi_{\cdot} \r\vert_\infty\r\Vert_{q,\kappa}
\nonumber\\
&\le rK_F + p^{1/q_\xi}K_\xi  \le (p+r)^{1/q} (rK_F + K_\xi).\nonumber
\end{align}

Applying Lemma~\ref{lem:thm6.4:ZW} with $\mbf Y_t = \mbf Z_t$ and $d = (p+r)$ yields
\begin{align*}
&\quad\;\l\vert \wh{\bm\Gamma}_Z - \E\l(\wh{\bm\Gamma}_Z \r) \r\vert_\infty \\
&\le C_{F\xi}\l\{ (K_F+K_\xi)^2\sqrt{\frac{\log(4(p+r)^2/\delta)}{n}} + \log^2(p+r) (p+r)^{2/q} (rK_F + K_\xi)^2 n^{2/q-1}\l(\frac{4}{\delta}\r)^{2/q}\r\}\\
&\le C_{F\xi}(rK_F+K_\xi)^2\l\{ \sqrt{\frac{\log(4(p+r)^2/\delta)}{n}} + \log^2(p+r) n^{2/q-1}\l(\frac{4(p+r)}{\delta}\r)^{2/q}\r\}\\
&=: C_{F\xi}^*\l\{ \sqrt{\frac{\log(4(p+r)^2/\delta)}{n}} + \log^2(p+r) n^{2/q-1}\l(\frac{4(p+r)}{\delta}\r)^{2/q}\r\}.
\end{align*}
Finally,
\[
\max_{i\in[p]}\l\vert \frac1n\sum_{t=1}^n\mbf F_t\xi_{it} \r\vert_2 \le \sqrt r \max_{i\in[p],j\in[r]} \l\vert \frac1n\sum_{t=1}^nF_{jt}\xi_{it} \r\vert \le \sqrt{r} \l\vert \wh{\bm\Gamma}_Z - \E\l(\wh{\bm\Gamma}_Z \r) \r\vert_\infty,
\]
and the constant $\sqrt r$ is absorbed into $C_{F\xi}^*$. Thus Lemma~\ref{lem:Fxi:concentration}~\ref{item:concen:Fxi} holds.
\end{proof}

\begin{lemma}
\label{lem:weighted:concentration}
Suppose that Assumptions~\ref{assum:common}, \ref{assum:idio} and~\ref{assum:indep} hold. Let $q = \min(q_F,q_\xi)$ and $\kappa = \min(\kappa_F,\kappa_\xi)$, where $q_F$, $\kappa_F$, $q_\xi$ and $\kappa_\xi$ are specified in Assumption~\ref{assum:common}~\ref{assum:common:fdm} and Assumption~\ref{assum:idio}~\ref{assum:idio:fdm}, and define
\begin{align}
&\mc E_5(\delta) = \l\{\l\Vert \frac{\mbf F^\top\bm\Xi\bm\Lambda}{pn} \r\Vert \le  \eps_5(\delta)\r\} \text{\ with}\nonumber\\
&\eps_5(\delta) = C_{F\xi\Lambda}^*\frac{1}{\sqrt{p}}\l\{\sqrt{\frac{\log(16r^2/\delta)}{n}} + \l[1\vee \log(2r) \r]^2 n^{2/q-1} \l(\frac{4r}{\delta} \r)^{2/q} \r\},
\label{eq:event:F_xi_lam}\\
&\mc E_6(\delta) = \l\{\l\Vert \frac{ \bm\Lambda^\top (\bm\Xi^\top\bm\Xi/n-\bm\Gamma_\xi) \bm\Lambda }{p^2} \r\Vert \le  \eps_6(\delta)\r\} \text{\ with}\nonumber\\
&\eps_6(\delta) = C_{\Lambda\xi\xi}^* \frac{1}{p}\l\{\sqrt{\frac{\log(4r^2/\delta)}{n}} + \l[1\vee \log(r) \r]^2 n^{2/q_\xi-1} \l(\frac{4r}{\delta} \r)^{2/q_\xi} \r\}.
\label{eq:event:xi_lam}
\end{align}
Then for every $\delta\in(0,1)$, we have
\begin{enumerate}[label = (\roman*)]
\item \label{item:weighted:concen:F_xi_lam}
$\p\l(\mc E_5(\delta) \r) \ge 1-\delta$.
\item 
\label{item:weighted:concen:xi_lam}
$\p\l(\mc E_6(\delta) \r)\ge 1-\delta$.
\end{enumerate}
\end{lemma}

\begin{proof}[Proof of Lemma~\ref{lem:weighted:concentration}~\ref{item:weighted:concen:F_xi_lam}]
For every $j\in[r]$, by Assumption~\ref{assum:common}~\ref{assum:common:loading}, we have
\begin{align}
\frac{\l\vert \bm\Lambda_{\cdot j}\r\vert_2^2}{p} = \mbf e_j^\top \frac{\bm\Lambda^\top\bm\Lambda}{p} \mbf e_j \le \l\Vert \frac{\bm\Lambda^\top\bm\Lambda}{p} \r\Vert \le \Vert \bm\Sigma_\Lambda\Vert + \frac{C_\Lambda}{\sqrt p} \le \Vert \bm\Sigma_\Lambda\Vert +C_\Lambda.
\label{eq:lam_j_p_op}
\end{align}
Therefore, Assumption~\ref{assum:idio}~\ref{assum:idio:fdm} implies
\begin{align}
\max_{j\in[r]}\l\Vert \frac{ \bm\Lambda_{\cdot j}^\top\bm\xi_\cdot }{\sqrt p} \r\Vert_{q_\xi,\kappa_\xi} \le K_\xi \sqrt{\Vert\bm\Sigma_\Lambda\Vert+C_\Lambda},
\label{eq:weighted:concen:fdm}
\end{align}
and
\begin{align}
\l\Vert \l\vert \frac{ \bm\Lambda^\top\bm\xi_\cdot }{\sqrt p} \r\vert_\infty\r\Vert_{q_\xi,\kappa_\xi} \le \sum_{j=1}^r \l\Vert \frac{ \bm\Lambda_{\cdot j}^\top\bm\xi_\cdot }{\sqrt p} \r\Vert_{q_\xi,\kappa_\xi}  \le rK_\xi \sqrt{\Vert\bm\Sigma_\Lambda\Vert+C_\Lambda}.
\label{eq:weighted:concen:fdm:2}
\end{align}

Let $\mbf R_t = [\mbf F_t^\top, (p^{-1/2}\bm\Lambda^\top\bm\xi_t)^\top]^\top \in\R^{2r}$. By Assumptions~\ref{assum:common}~\ref{assum:common:fdm}, \ref{assum:idio}~\ref{assum:idio:fdm} and~\ref{assum:indep}, $\{\mbf R_t\}$ is mean-zero and $\E(\mbf F_t(p^{-1/2}\bm\Lambda^\top\bm\xi_t)^\top)=0$.
By the monotonicity of dependence-adjusted norms and~\eqref{eq:weighted:concen:fdm}, we have
\[
\l\Vert \mbf R \r\Vert_{4,\kappa } \le K_F + K_\xi \sqrt{\Vert\bm\Sigma_\Lambda\Vert+C_\Lambda},
\]
and
\[
\l\Vert \l\vert \mbf R_\cdot \r\vert_\infty \r\Vert_{q,\kappa}  \le r K_F + rK_\xi \sqrt{\Vert\bm\Sigma_\Lambda\Vert+C_\Lambda} .
\]
By Assumption~\ref{assum:common}~\ref{assum:common:loading}, we have
\begin{align}
\Vert \bm\Sigma_\Lambda\Vert \le \l\Vert \frac{\bm\Lambda^\top\bm\Lambda}{p} \r\Vert + \frac{C_\Lambda}{\sqrt p} \le p^{-1} \Vert \bm\Lambda \Vert^2 +  \frac{C_\Lambda}{\sqrt p} \le  p^{-1} \vert \bm\Lambda \vert_2^2 +  \frac{C_\Lambda}{\sqrt p} \le M_\Lambda^2+  \frac{C_\Lambda}{\sqrt p} .
\label{eq:Sigma_upper}
\end{align}

Applying Lemma~\ref{lem:thm6.4:ZW} to $\{\mbf R_t\}$ with $d=2r$, together with~\eqref{eq:Sigma_upper}, yields,
\begin{align}
&\quad\;\l\vert \frac1n \sum_{t=1}^n \mbf R_t\mbf R_t^\top - \E\l(\mbf R_t\mbf R_t^\top \r) \r\vert_\infty\nonumber\\
&\le C_{F\xi\Lambda}\l(rK_F + rK_\xi \sqrt{M_\Lambda^2+2C_\Lambda}\r)^2\l\{ \sqrt{\frac{\log(16r^2/\delta)}{n}} + \l[1\vee \log(2r) \r]^2  n^{2/q-1}\l(\frac{4r}{\delta}\r)^{2/q}\r\}\nonumber\\
&=: C_{F\xi\Lambda}^*\l\{ \sqrt{\frac{\log(16r^2/\delta)}{n}} + \l[1\vee \log(2r) \r]^2   n^{2/q-1}\l(\frac{4r}{\delta}\r)^{2/q}\r\}.\label{eq:cov:Y}
\end{align}

The upper-right $r\times r$ block of the matrix on the LHS of~\eqref{eq:cov:Y} is 
\[
\frac{1}{n}\sum_{t=1}^n \mbf F_t\l(\frac1{\sqrt{p}}\bm\Lambda^\top\bm\xi_t\r)^\top = \frac{\mbf F^\top \bm\Xi \bm\Lambda}{n\sqrt{p}}.
\]
Consequently,
\begin{align*}
\l\Vert \frac{\mbf F^\top \bm\Xi \bm\Lambda}{pn} \r\Vert = \frac{1}{\sqrt{p}} \l\Vert \frac{1}{n}\sum_{t=1}^n \mbf F_t\l(\frac1{\sqrt{p}}\bm\Lambda^\top\bm\xi_t\r)^\top \r\Vert \le \frac{r}{\sqrt{p}}\l\vert \frac1n \sum_{t=1}^n \mbf R_t\mbf R_t^\top - \E\l(\mbf R_t\mbf R_t^\top \r) \r\vert_\infty,
\end{align*}
the fixed constant $r$ is absorbed into $C_{F\xi\Lambda}^*$ and hence yields the claimed result.
\end{proof}

\begin{proof}[Proof of Lemma~\ref{lem:weighted:concentration}~\ref{item:weighted:concen:xi_lam}]
By~\eqref{eq:weighted:concen:fdm}, we have
\[
\l\Vert \frac{\bm\Lambda^\top\bm\xi}{\sqrt{p}}\r\Vert_{4,\kappa_\xi} \le K_\xi \sqrt{\Vert \bm\Sigma_\Lambda \Vert + C_\Lambda}.
\]
Applying Lemma~\ref{lem:thm6.4:ZW} to $\{p^{-1/2}\bm\Lambda^\top\bm\xi_t\}$ with $d=r$, together with~\eqref{eq:weighted:concen:fdm:2} and~\eqref{eq:Sigma_upper}, give
\begin{align*}
&\quad\;\l\vert \frac{ \bm\Lambda^\top (\bm\Xi^\top\bm\Xi/n-\bm\Gamma_\xi) \bm\Lambda }{p} \r\vert_\infty \\
&\le C_{\Lambda\xi\xi} \l(rK_\xi \sqrt{ M_\Lambda^2 + 2C_\Lambda} \r)^2 \l\{\sqrt{\frac{\log(4r^2/\delta)}{n}} + \l[1 \vee \log(r) \r]^2  n^{2/q_\xi-1}\l(\frac{4r}{\delta}\r)^{2/q_\xi}\r\}\\
&=: C_{\Lambda\xi\xi}^* \l\{\sqrt{\frac{\log(4r^2/\delta)}{n}} + \l[1 \vee \log(r) \r]^2 n^{2/q_\xi-1}\l(\frac{4r}{\delta}\r)^{2/q_\xi}\r\},
\end{align*}
with probability greater than $1-\delta$.
Noticing that
\[
\l\Vert \frac{ \bm\Lambda^\top (\bm\Xi^\top\bm\Xi/n-\bm\Gamma_\xi) \bm\Lambda }{p^2} \r\Vert \le \frac{r}{p}\l\vert \frac{ \bm\Lambda^\top (\bm\Xi^\top\bm\Xi/n-\bm\Gamma_\xi) \bm\Lambda }{p} \r\vert_\infty,
\]
then absorbing the constant $r$ into $C_{\Lambda\xi\xi}^*$ gives the claimed result.
\end{proof}

\begin{lemma}
\label{lem:nonasym:pca}
Suppose that Assumptions~\ref{assum:common}, \ref{assum:idio} and~\ref{assum:indep} hold. For $\delta\in(0,1)$, suppose further that
\begin{align}
0 < \eps_1(\delta) \le \frac{\alpha_{\chi,r}}{4},
\label{eq:pca:small_error_1'}
\end{align}
with $\alpha_{\chi,r}$ defined in~\eqref{eq:exist:alpha}.
Then on the event $\mc E_1(\delta)$ defined in~\eqref{eq:event:X}, the following statements hold:
\begin{enumerate}[label = (\roman*)]
\item \label{item:pca:eigenvalues}
\[
\max_{j\in[r]} \l\vert \frac{\wh\mu_j}{p} - \frac{\mu_{\chi,j}}{p} \r\vert \le \eps_1(\delta).
\]
\item \label{item:pca:inverse}
The matrix $\wh{\mbf M}$ is invertible and in particular, we have
\[
\l\Vert \left(\frac{\wh{\mbf M}}p\right)^{-1} \r\Vert \le \frac{4}{3\alpha_{\chi,r}} \text{ \ and \ } \l\Vert \l(\frac{\wh{\mbf M}}p\r)^{-1} - \l(\frac{\mbf M_\chi}p\r)^{-1} \r\Vert \le \frac{4}{3\alpha_{\chi,r}^2} \eps_1(\delta).
\]
\end{enumerate}
\end{lemma}

\begin{proof}[Proof of Lemma~\ref{lem:nonasym:pca}~\ref{item:pca:eigenvalues}]
Let $\mu_j(\cdot)$ denote the $j$-th largest eigenvalue of a matrix. Then applying Weyl's inequality to Lemma~\ref{lem:X:concentration} and event~\eqref{eq:event:X}, we have
\[
\max_{j\in[p]} \l\vert \mu_j\l(\frac{\wh{\bm\Gamma}_X}{p}\r) - \mu_j\l(\frac{\bm\Gamma_\chi}{p}\r) \r\vert \le \eps_1(\delta).
\] 
Therefore,
\[
\max_{j\in[r]} \l\vert \frac{\wh\mu_j}{p} - \frac{\mu_{\chi,j}}{p} \r\vert \le \eps_1(\delta).
\]
\end{proof}

\begin{proof}[Proof of Lemma~\ref{lem:nonasym:pca}~\ref{item:pca:inverse}]
By Lemma~\ref{lem:nonasym:pca}~\ref{item:pca:eigenvalues} and on~\eqref{eq:pca:small_error_1'}, we have
\[
\frac{\wh\mu_r}{p} \ge \frac{\mu_{\chi,r}}p-\eps_1(\delta) \ge \frac34\frac{\mu_{\chi,r}}p \ge \frac34 \alpha_{\chi,r} .
\]
It follows that
\[
\l\Vert \l(\frac{\wh{\mbf M}}p\r)^{-1} \r\Vert = \l(\frac{\wh\mu_r}{p}\r)^{-1} \le  \frac{4}{3\alpha_{\chi,r}},
\]
proving the first result in Lemma~\ref{lem:nonasym:pca}~\ref{item:pca:inverse}.
Furthermore,
\begin{align*}
\l\Vert \l(\frac{\wh{\mbf M}}p\r)^{-1} - \l(\frac{\mbf M_\chi}p\r)^{-1} \r\Vert = \max_{j\in[r]} \frac{ \l\vert\wh\mu_j/p-\mu_{\chi,j}/p\r\vert }{ (\wh\mu_j/p)(\mu_{\chi,j}/p) } 
\le \frac{\eps_1(\delta)}{\alpha_{\chi,r}\l(\alpha_{\chi,r}- \eps_1(\delta) \r)}
\le \frac{4}{3\alpha_{\chi,r}^2} \eps_1(\delta),
\end{align*}
which proves the second result in Lemma~\ref{lem:nonasym:pca}~\ref{item:pca:inverse}).
\end{proof}

\subsection{Consistency of the loading estimation}

\begin{proof}[Proof of Proposition~\ref{prop:hat}~\ref{prop:hat:H}]
Since $r$ is fixed and $q=\min(q_F,q_\xi)$, it follows from~\eqref{eq:event:X}--\eqref{eq:event:Fxi} that, 
\[
\max_{j\in[4]}\eps_j(\delta/6) + \frac{1}{p} \lesssim \sqrt{\frac{\log(p/\delta)}{n}}  +\log^2(p)n^{2/q-1}\l(\frac{p}{\delta}\r)^{2/q} +\frac{1}{p}.
\]
Choose $L_0 > 0$ sufficiently small, depending only on the constants in Assumptions~\ref{assum:common}, \ref{assum:idio} and~\ref{assum:indep}, such that~\eqref{eq:small_error:prop1} ensures $\eps_1(\delta/6) \le \alpha_{\chi,r}/4 $, $\eps_2(\delta/6) \le 1 \wedge m_F/4$ and $\eps_3(\delta/6) + (M_\xi + K_\xi^2)/p \le 3 \alpha_{\chi,r} / 8$. Moreover, since $p^{-1} \le L_0$, taking $L_0$ sufficiently small also ensures that $C_\Lambda p^{-1/2} \le C_\Lambda L_0^{1/2} \le \mu_{\min}(\bm\Sigma_\Lambda)/2$ . Hence, \eqref{eq:exist:alpha} holds. 
Since $\eps_j(\delta/4) \le \eps_j(\delta/6)$ for $j\in[4]$, conditions~\eqref{eq:pca:small_error_1'} of Lemma~\ref{lem:nonasym:pca} and~\eqref{eq:pca:small_error_3} of Lemma~\ref{prop:nonasym:loading} hold with each $\eps_j$ evaluated at either $\delta/4$ or $\delta/6$.

By Lemmas~\ref{lem:X:concentration}, \ref{lem:Fxi:concentration} and the Bonferroni correction, the event $\cap_{j=1}^4 \mc E_j(\delta/4)$ holds with probability at least $1-\delta$. On this event, Lemma~\ref{prop:nonasym:loading}~\ref{item:nonasymp:loading} yields
\begin{align*}
\l(\frac{1}{p} \sum_{i=1}^p \l\vert \wh{\bm\lambda}_i - \wh{\mbf H}^\top \bm\lambda_i \r\vert_2^2 \r)^{1/2} &=\frac1{\sqrt p} \l\vert \wh{\bm\Lambda}-\bm\Lambda\wh{\mbf H} \r\vert_2 \\
&\le L_\Lambda \l\{ \sqrt{\frac{\log(p/\delta)}{n}} +\log^2(p)n^{2/q-1}\l(\frac{p}{\delta}\r)^{2/q} +\frac{1}{p} \r\},
\end{align*}
with probability at least $1-\delta$, where $L_\Lambda>0$ is independent of $n$, $p$ and $\delta$. This completes the proof.
\end{proof}

\subsubsection{Supporting Lemmas}
\begin{lemma}
\label{prop:nonasym:loading}
Under Assumptions~\ref{assum:common}, \ref{assum:idio} and~\ref{assum:indep}, we work on the joint event $\mc E_1(\delta/4) \cap \mc E_2(\delta/4) \cap \mc E_3(\delta/4) \cap \mc E_4(\delta/4)$ as defined in~\eqref{eq:event:X}, \eqref{eq:event:F}, \eqref{eq:event:xi} and~\eqref{eq:event:Fxi}, respectively. Suppose that for $\delta\in(0,1)$, \eqref{eq:pca:small_error_1'} of Lemma~\ref{lem:nonasym:pca} holds with probability level $\delta/4$, and suppose further that
\begin{align}
0 < \eps_2(\delta/4) \le 1\wedge\frac{m_F}{4}\text{ \ and \ } 0< \eps_3(\delta/4)  \le \frac{3\alpha_{\chi,r}}{8} - \frac{M_\xi + K_\xi^2}{p},
\label{eq:pca:small_error_3}
\end{align}
with $\alpha_{\chi,r}$ defined in~\eqref{eq:exist:alpha}.
Then the following statements hold.
\begin{enumerate}[label = (\roman*)]
\item We have
\label{item:nonasymp:Hhat}
\[
\l\Vert \wh{\mbf H}\r\Vert \le \frac{2\sqrt{5}M_\Lambda(M_F+1)\sqrt{\beta_{\chi,1}}}{3\alpha_{\chi,r}},
\]
and $\wh{\mbf H}$ is invertible with
\[
\l\Vert \wh{\mbf H}^{-1} \r\Vert \le \frac{2}{\sqrt{m_F}}.
\]
\item 
\label{item:nonasymp:loading_i}
Let us define
\begin{align*}
C_{\Lambda H,1} = &\max\l\{\frac{8\sqrt{5}M_\Lambda\sqrt{\beta_{\chi,1}}}{3\alpha_{\chi,r}}, \frac{16\sqrt{5}M_\Lambda^2(M_F+1)\sqrt{\beta_{\chi,1}}}{9\alpha_{\chi,r}^2}, \r.\\
&\l.\qquad\qquad\qquad\qquad\frac{16\sqrt{5}M_\Lambda^2(M_F+1)\sqrt{\beta_{\chi,1}}}{9\alpha_{\chi,r}^2}\l( M_\xi + K_\xi^2\r) \r\},
\end{align*}
which is a constant independent of $n$, $p$ and $\delta$. Then we have
\begin{align*}
&\quad\;\max_{i\in[p]} \l\vert \wh{\bm\lambda}_i - \wh{\mbf H}^{\top}\bm\lambda_i \r\vert_2 \\
&\le  \frac{16\sqrt{5}M_\Lambda^2(M_F+1)\sqrt{\beta_{\chi,1}}}{9\alpha_{\chi,r}^2}\l\{ \eps_3(\delta/4) + \frac{M_\xi + K_\xi^2}{p}\r\}
+ \frac{8\sqrt{5}M_\Lambda\sqrt{\beta_{\chi,1}}}{3\alpha_{\chi,r}}\eps_4(\delta/4) \\
&\le C_{\Lambda H,1} \l\{\eps_3(\delta/4)  + \eps_4(\delta/4)   +\frac{1}{p}\r\}.
\end{align*}
\item 
\label{item:nonasymp:loading}
We have
\begin{align*}
\frac1{\sqrt p} \l\vert \wh{\bm\Lambda} - \bm\Lambda\wh{\mbf H} \r\vert_2 
\le C_{\Lambda H,1} \l\{\eps_3(\delta/4)  + \eps_4(\delta/4)   +\frac{1}{p}\r\}.
\end{align*}
\end{enumerate}
\end{lemma}

\begin{proof}[Proof of Lemma~\ref{prop:nonasym:loading}~\ref{item:nonasymp:Hhat}]
Throughout the proof of the proposition, we operate on the event $\mc E_1(\delta/4) \cap \mc E_2(\delta/4) \cap \mc E_4(\delta/4) \cap \mc E_3(\delta/4)$. By
Lemma~\ref{lem:nonasym:pca}~\ref{item:pca:eigenvalues} and~\eqref{eq:exist:alpha}, we have
\[
\frac{\wh{\mu}_1}{p} \le \frac{\mu_{\chi,1}}{p} + \eps_1(\delta/4) \le \beta_{\chi,1} + \frac{\alpha_{\chi,r}}{4} \le \frac{5}{4}\beta_{\chi,1},
\]
which implies
\begin{align}
\frac{1}{\sqrt{p}} \Vert \wh{\bm\Lambda} \Vert \le  \sqrt{\frac{5}{4}\beta_{\chi,1}}.
\label{eq:LambdaHat_op}
\end{align}
Then it follows from Assumption~\ref{assum:common}~\ref{assum:common:loading} that
\begin{align}
\frac{1}{p} \l\Vert \bm\Lambda^\top \wh{\bm\Lambda} \r\Vert \le  \frac{1}{p} \l\vert \bm\Lambda  \r\vert_2 \Vert \wh{\bm\Lambda} \Vert  \le M_\Lambda\sqrt{\frac{\wh{\mu}_1}{p}} \le M_\Lambda\sqrt{\frac{5}{4}\beta_{\chi,1}}.
\label{eq:lamlamhat_op}
\end{align}

By Assumption~\ref{assum:common}~\ref{assum:common:loading}, Lemma~\ref{lem:Fxi:concentration}~\ref{item:concen:F} and~\eqref{eq:pca:small_error_3}, we have
\begin{align}
\l\Vert \frac{\mbf F^\top\mbf F}{n} \r\Vert \le M_F+\eps_2(\delta/4) \le M_F+1 \text{ \ and \ } \mu_{\min}\l(\frac{\mbf F^\top\mbf F}{n} \r) \ge m_F-\eps_2(\delta/4) \ge \frac34m_F.
\label{eq:FF_upper'}
\end{align}
Together with Lemma~\ref{lem:nonasym:pca}~\ref{item:pca:inverse}, recalling the definition of $\wh{\mbf H}$ in~\eqref{eq:hat:H}, we have
\[
\l\Vert \wh{\mbf H} \r\Vert \le \l\Vert \frac{\mbf F^\top\mbf F}{n}\r\Vert  \l\Vert \frac{\bm\Lambda^\top\wh{\bm\Lambda}}p\r\Vert \l\Vert \l(\frac{\wh{\mbf M}}p \r)^{-1} \r\Vert \le \frac{2\sqrt{5}M_\Lambda(M_F+1)\sqrt{\beta_{\chi,1}}}{3\alpha_{\chi,r}}.
\]

Since $\wh{\bm\Lambda} = \wh{\mbf V}\wh{\mbf M}^{1/2}$, we have
\[
\wh{\mbf H} = \frac{\mbf F^\top\mbf F}{n} \bm\Lambda^\top \wh{\mbf V}\wh{\mbf M}^{-1/2} = \frac{\mbf F^\top\mbf F}{n} \bm\Gamma_F^{-1/2} \bm\Gamma_F^{1/2}\bm\Lambda^\top \wh{\mbf V}\wh{\mbf M}^{-1/2}.
\]
By Assumption~\ref{assum:common}~\ref{assum:common:GammaF}, Lemma~\ref{lem:Fxi:concentration}~\ref{item:concen:F} and~\eqref{eq:pca:small_error_3}, and the singular value perturbation inequality, we have
\begin{align}
\sigma_{\min}\l(\frac{\mbf F^\top\mbf F}{n} \bm\Gamma_F^{-1/2}  \r) &\ge \sigma_{\min} \l( \bm\Gamma_F^{1/2}\r) - \l\Vert \l(\frac{\mbf F^\top\mbf F}{n} - \bm\Gamma_F \r)\bm\Gamma_F^{-1/2} \r\Vert\nn\\
&\ge \sqrt{m_F} - \frac{\eps_2(\delta/4)}{\sqrt{m_F}} \ge \frac{3}{4}\sqrt{m_F}.
\label{eq:hinverse:1}
\end{align}
Also, noting that $\wh{\mbf V}^\top \wh{\bm\Gamma}_X \wh{\mbf V} = \wh{\mbf M}$, it follows from Lemmas~\ref{lem:X:concentration} and~\ref{lem:nonasym:pca}~\ref{item:pca:inverse} that
\begin{align*}
\l\Vert \wh{\mbf M}^{-1/2} \wh{\mbf V}^\top {\bm\Gamma}_\chi \wh{\mbf V} \wh{\mbf M}^{-1/2} - \mbf I_r \r\Vert &= \l\Vert \wh{\mbf M}^{-1/2} \wh{\mbf V}^\top \l({\bm\Gamma}_\chi - \wh{\bm\Gamma}_X \r) \wh{\mbf V} \wh{\mbf M}^{-1/2}\r\Vert\\
&\le \l\Vert\l(\frac{\wh{\mbf M}}{p} \r)^{-1} \r\Vert \l\Vert\frac{{\bm\Gamma}_\chi - \wh{\bm\Gamma}_X}{p} \r\Vert \le \frac{4}{3\alpha_{\chi,r} }\eps_1(\delta/4) \le \frac13.
\end{align*}
Since $\bm\Gamma_\chi = \bm\Lambda \bm\Gamma_F \bm\Lambda^\top$, by the relationship between singular values and eigenvalues and Weyl's inequality, we have
\begin{align}
\l[\sigma_{\min}\l(\bm\Gamma_F^{1/2}\bm\Lambda^\top \wh{\mbf V}\wh{\mbf M}^{-1/2} \r) \r]^2= \mu_{\min}\l(\wh{\mbf M}^{-1/2} \wh{\mbf V}^\top {\bm\Gamma}_\chi \wh{\mbf V} \wh{\mbf M}^{-1/2} \r) \ge \frac23.
\label{eq:hinverse:2}
\end{align}

Combining~\eqref{eq:hinverse:1} and~\eqref{eq:hinverse:2}, by the multiplicative inequality for the smallest singular value, we have
\begin{align*}
\sigma_{\min} (\wh{\mbf H}) \ge \sigma_{\min}\l(\bm\Gamma_F^{1/2}\bm\Lambda^\top \wh{\mbf V}\wh{\mbf M}^{-1/2} \r) \cdot \sigma_{\min}\l(\frac{\mbf F^\top\mbf F}{n} \bm\Gamma_F^{-1/2}  \r) \ge \frac{\sqrt{6}}{4}\sqrt{m_F}\ge \frac{\sqrt{m_F}}{2}.
\end{align*}
Consequently, $\wh{\mbf H}$ is invertible with
\[
\l\Vert \wh{\mbf H}^{-1} \r\Vert = \frac{1}{\sigma_{\min}(\wh{\mbf H})} \le \frac2{\sqrt{m_F}} .
\]
\end{proof}

\begin{proof}[Proof of Lemma~\ref{prop:nonasym:loading}~\ref{item:nonasymp:loading_i}]
From $n^{-1}\mbf X^\top\mbf X\wh{\bm\Lambda} = \wh{\bm\Lambda}\wh{\mbf M}$ and $\mbf X=\mbf F\bm\Lambda^\top+\bm\Xi$, we have
\begin{align*}
\wh{\bm\Lambda}\frac{\wh{\mbf M}}p &= \bm\Lambda \frac{\mbf F^\top\mbf F}{n} \frac{\bm\Lambda^\top\wh{\bm\Lambda}}p + \frac{1}{p} \l[ \bm\Lambda\frac{\mbf F^\top\bm\Xi}{n} +  \l(\frac{\mbf F^\top\bm\Xi}{n}\r)^\top\bm\Lambda^\top + \frac{\bm\Xi^\top\bm\Xi}{n} \r] \wh{\bm\Lambda}.
\end{align*}
By the definition of $\wh{\mbf H}$ in~\eqref{eq:hat:H}, we have
\begin{align}
\wh{\bm\Lambda}-\bm\Lambda\wh{\mbf H} &= \frac{1}{p} \l[ \bm\Lambda\frac{\mbf F^\top\bm\Xi}{n} + \l( \frac{\mbf F^\top\bm\Xi}{n}\r)^\top\bm\Lambda^\top + \frac{\bm\Xi^\top\bm\Xi}{n} \r] \wh{\bm\Lambda} \l( \frac{\wh{\mbf M}}p\r)^{-1}\nn\\
&= \frac{1}{p}\bm\Lambda\frac{\mbf F^\top\bm\Xi}{n}\wh{\bm\Lambda} \l( \frac{\wh{\mbf M}}p\r)^{-1} + \frac{1}{p} \l( \frac{\mbf F^\top\bm\Xi}{n}\r)^\top\bm\Lambda^\top \wh{\bm\Lambda} \l( \frac{\wh{\mbf M}}p\r)^{-1} + \frac{1}{p}\frac{\bm\Xi^\top\bm\Xi}{n}\wh{\bm\Lambda} \l( \frac{\wh{\mbf M}}p\r)^{-1}\nn\\
&=: \mc I_1 + \mc I_2 + \mc I_3.
\label{eq:decom:lam-h}
\end{align}

To bound $\mc I_1$ in~\eqref{eq:decom:lam-h}, by Lemma~\ref{lem:Fxi:concentration}~\ref{item:concen:Fxi}, we have
\begin{align*}
\l\vert\frac{\mbf F^\top\bm\Xi}{n} \r\vert_2^2 = \sum_{h=1}^p \l\vert \frac{1}{n}\sum_{t=1}^n \mbf  F_t\xi_{ht} \r\vert_2^2 \le p\,\eps_4^2(\delta/4).
\end{align*}
Therefore, by Assumption~\ref{assum:common}~\ref{assum:common:loading}, Lemma~\ref{lem:nonasym:pca}~\ref{item:pca:inverse} and~\eqref{eq:LambdaHat_op}, uniformly over $i\in[p]$
\begin{align*}
\l\vert \mbf e_i^\top\mc I_1 \r\vert_2 = \frac{1}{p} \l\vert \bm\lambda_i^\top \frac{\mbf F^\top\bm\Xi}{n}\wh{\bm\Lambda}\l(\frac{\wh{\mbf M}}p \r)^{-1} \r\vert_2 
&\le \frac{1}{p}{ \vert \bm\lambda_i\vert_2 \l\vert\frac{\mbf F^\top\bm\Xi}{n}\r\vert_2 \l\Vert \wh{\bm\Lambda}\r\Vert \l\Vert\l(\frac{\wh{\mbf M}}p \r)^{-1}\r\Vert}\\
&\le
\frac{2\sqrt{5}M_\Lambda \sqrt{\beta_{\chi,1}}}{3\alpha_{\chi,r}}\eps_4(\delta/4).
\end{align*}
Similarly, by Lemmas~\ref{lem:Fxi:concentration}~\ref{item:concen:Fxi}, \ref{lem:nonasym:pca}~\ref{item:pca:inverse} and~\eqref{eq:lamlamhat_op}, uniformly over $i\in[p]$, we have
\begin{align*}
\l\vert \mbf e_i^\top\mc I_2 \r\vert_2  = \frac{1}{p} \l\vert \mbf e_i^\top \l( \frac{\mbf F^\top\bm\Xi}{n}\r)^\top\bm\Lambda^\top \wh{\bm\Lambda}\l(\frac{\wh{\mbf M}}p \r)^{-1} \r\vert_2 &\le \l\vert \frac1n\sum_{t=1}^n \mbf F_t\xi_{it} \r\vert_2 \l\Vert \frac{\bm\Lambda^\top\wh{\bm\Lambda}}p \r\Vert \l\Vert\l(\frac{\wh{\mbf M}}p \r)^{-1}\r\Vert \\
&\le 
\frac{2\sqrt{5}M_\Lambda \sqrt{\beta_{\chi,1}}}{3\alpha_{\chi,r}}\eps_4(\delta/4).
\end{align*}

To bound $\mc I_3$ in~\eqref{eq:decom:lam-h}, note that under Assumption~\ref{assum:idio}~\ref{assum:idio:fdm} and~\ref{assum:idio:c-s}, we have
\begin{align}
\l\Vert \bm\Gamma_\xi\r\Vert_\infty =\max_{i\in[p]}\sum_{h=1}^p \l\vert \E\l(\xi_{it}\xi_{ht} \r)  \r\vert \le M_{\xi} + \max_{i\in[p]} \l\vert \E\l(\xi_{it}^2 \r)  \r\vert \le M_\xi + K_\xi^2 = O(1).
\label{eq:Exixi}
\end{align}
By Lemma~\ref{lem:Fxi:concentration}~\ref{item:concen:xi} and~\eqref{eq:Exixi}, we have
\[
\frac{1}{p}\max_{i\in[p]} \sum_{h=1}^p \l\vert \l(\frac{\bm\Xi^\top\bm\Xi}{n}\r)_{ih} \r\vert \le \eps_3(\delta/4) + \frac{M_\xi + K_\xi^2}{p}.
\]
Also,
\begin{align*}
\max_{h\in[p]}\l\vert \wh{\bm\lambda}_h\r\vert_2 &\le \max_{h\in[p]} \l\vert \wh{\mbf H}^\top\bm\lambda_h\r\vert_2 + \max_{i\in[p]} \l\vert \wh{\bm\lambda}_i - \wh{\mbf H}^{\top}\bm\lambda_i \r\vert_2 \\
&\le
M_\Lambda\l\Vert \wh{\mbf H}\r\Vert + \max_{i\in[p]} \l\vert \wh{\bm\lambda}_i - \wh{\mbf H}^{\top}\bm\lambda_i \r\vert_2 .
\end{align*}
Together with Lemma~\ref{lem:nonasym:pca}~\ref{item:pca:inverse} and Lemma~\ref{prop:nonasym:loading}~\ref{item:nonasymp:Hhat}, we have
\begin{align*}
&\quad\;\l\vert \mbf e_i^\top\mc I_3 \r\vert_2 \\
&=\frac{1}{p} \l\vert \mbf e_i^\top \frac{\bm\Xi^\top\bm\Xi}{n} \wh{\bm\Lambda} \l(\frac{\wh{\mbf M}}p \r)^{-1} \r\vert_2 \\
&\le \frac{4}{3\alpha_{\chi,r}} \l\{\eps_3(\delta/4) + \frac{M_\xi + K_\xi^2}{p} \r\}\cdot \l\{\frac{2\sqrt{5}M_\Lambda^2(M_F+1)\sqrt{\beta_{\chi,1}}}{3\alpha_{\chi,r}} + \max_{i\in[p]} \l\vert \wh{\bm\lambda}_i - \wh{\mbf H}^{\top}\bm\lambda_i \r\vert_2\r\}.
\end{align*}

Combining the bounds on $\mc I_1$, $\mc I_2$ and $\mc I_3$, we obtain from~\eqref{eq:decom:lam-h} that
\begin{align*}
&\quad\;\max_{i\in[p]} \l\vert \wh{\bm\lambda}_i - \wh{\mbf H}^{\top}\bm\lambda_i \r\vert_2 \\
&\le \frac{4\sqrt{5}M_\Lambda \sqrt{\beta_{\chi,1}}}{3\alpha_{\chi,r}}\eps_4(\delta/4) \\
&\qquad + \frac{4}{3\alpha_{\chi,r}} \l\{\eps_3(\delta/4) + \frac{M_\xi + K_\xi^2}{p} \r\}\cdot \l\{\frac{2\sqrt{5}M_\Lambda^2(M_F+1)\sqrt{\beta_{\chi,1}}}{3\alpha_{\chi,r}} + \max_{i\in[p]} \l\vert \wh{\bm\lambda}_i - \wh{\mbf H}^{\top}\bm\lambda_i \r\vert_2\r\}.
\end{align*}
Under~\eqref{eq:pca:small_error_3}, we have
\[
\frac{4}{3\alpha_{\chi,r}}\l\{ \eps_3(\delta/4) + \frac{M_\xi + K_\xi^2}{p}\r\} \le \frac{1}{2}.
\]
Hence solving the inequality above gives
\begin{align*}
&\quad\;\max_{i\in[p]} \l\vert \wh{\bm\lambda}_i - \wh{\mbf H}^{\top}\bm\lambda_i \r\vert_2 \\
&\le 
\frac{8\sqrt{5}M_\Lambda\sqrt{\beta_{\chi,1}}}{3\alpha_{\chi,r}}\eps_4(\delta/4) + \frac{16\sqrt{5}M_\Lambda^2(M_F+1)\sqrt{\beta_{\chi,1}}}{9\alpha_{\chi,r}^2}\l\{ \eps_3(\delta/4) + \frac{M_\xi + K_\xi^2}{p}\r\}\\
&\le C_{\Lambda H,1} \l\{\eps_3(\delta/4)  + \eps_4(\delta/4)   +\frac{1}{p}\r\}.
\end{align*}
\end{proof}

\begin{proof}[Proof of Lemma~\ref{prop:nonasym:loading}~\ref{item:nonasymp:loading}]
Noting that
\begin{align*}
\frac1{\sqrt p} \l\vert \wh{\bm\Lambda}-\bm\Lambda\wh{\mbf H}\r\vert_2 &= \l\{ \frac{1}{p} \sum_{i=1}^p \l\vert \wh{\bm\lambda}_i - \wh{\mbf H}^\top\bm\lambda_i \r\vert_2^2 \r\}^{1/2}\le \max_{i\in[p]} \l\vert \wh{\bm\lambda}_i - \wh{\mbf H}^{\top}\bm\lambda_i \r\vert_2,
\end{align*}
applying Lemma~\ref{prop:nonasym:loading}~\ref{item:nonasymp:loading_i} gives the claimed result.
\end{proof}

\subsection{Consistency of the factor estimation}

\begin{proof}[Proof of Proposition~\ref{prop:hat}~\ref{prop:hat:F}]
As established in the proof of Proposition~\ref{prop:hat}~\ref{prop:hat:H}, condition~\eqref{eq:small_error:prop1} ensures that~\eqref{eq:exist:alpha} holds and that the small-error conditions~\eqref{eq:pca:small_error_1'} of Lemma~\ref{lem:nonasym:pca} and~\eqref{eq:pca:small_error_3} of Lemma~\ref{prop:nonasym:loading} are satisfied with each $\eps_j$ evaluated at $\delta/6$. Moreover, by~\eqref{eq:small_error:prop1}, \eqref{eq:event:F_xi_lam} and~\eqref{eq:event:xi_lam}, we have
\begin{align}
\sqrt{p}\,\eps_5(\delta/6) + p\,\eps_6(\delta/6) \lesssim \sqrt{\frac{\log(p/\delta)}{n}} + \log^2(p) n^{2/q-1}\l(\frac{p}{\delta} \r)^{2/q} \lesssim 1.
\label{eq:proof:prop2}
\end{align}
By Lemmas~\ref{lem:X:concentration}--\ref{lem:weighted:concentration} and the Bonferroni correction, the joint event $\cap_{j=1}^6\mc E_j(\delta/6)$ holds with probability at least $1-\delta$. We work on this event throughout the proof.

Throughout the proof, we apply Lemma~\ref{prop:nonasym:loading} with $\delta$ replaced by $2\delta/3$. In particular, $\wh{\mbf H}$ is invertible on this event by Lemma~\ref{prop:nonasym:loading}~\ref{item:nonasymp:Hhat}.
By~\eqref{eq:estimator}, we have $\wh{\mbf F}_t = \wh{\mbf M}^{-1}\wh{\bm\Lambda}^{\top}\mbf X_t$. Hence,
\[
\wh{\mbf F}_t - \wh{\mbf H}^{-1}\mbf F_t = \l(\wh{\mbf M}^{-1} \wh{\bm\Lambda}^\top\bm\Lambda - \wh{\mbf H}^{-1} \r)\mbf F_t + \wh{\mbf M}^{-1}\wh{\mbf H}^\top \bm\Lambda^\top\bm\xi_t + \wh{\mbf M}^{-1} \l(\wh{\bm\Lambda} - \bm\Lambda\wh{\mbf H} \r)^\top\bm\xi_t.
\]
Equivalently,
\[
\wh{\mbf F} - \mbf F \l(\wh{\mbf H}^{-1} \r)^\top = \mbf F\l[\bm\Lambda^\top \wh{\bm\Lambda}\wh{\mbf M}^{-1} -  \l(\wh{\mbf H}^{-1} \r)^\top  \r] + \bm\Xi\bm\Lambda\wh{\mbf H}\wh{\mbf M}^{-1} + \bm\Xi\l(\wh{\bm\Lambda} - \bm\Lambda\wh{\mbf H} \r)\wh{\mbf M}^{-1}.
\]
By the triangle inequality,
\begin{align*}
&\quad\;\l(\frac1n \sum_{t=1}^n \l\vert \wh{\mbf F}_t - \wh{\mbf H}^{-1}\mbf F_t \r\vert_2^2 \r)^{1/2} =\frac1{\sqrt{n}}\l\vert \wh{\mbf F} - \mbf F \l(\wh{\mbf H}^{-1} \r)^\top  \r\vert_2\\
&\le \frac{\vert \mbf F\vert_2}{\sqrt{n}} \l\Vert \wh{\mbf M}^{-1}\wh{\bm\Lambda}^\top \bm\Lambda -  \wh{\mbf H}^{-1}\r\Vert + \frac{1}{\sqrt{n}} \l\vert \bm\Xi\bm\Lambda\wh{\mbf H}\wh{\mbf M}^{-1} \r\vert_2 + \frac{1}{\sqrt{n}}\l\vert \bm\Xi\l(\wh{\bm\Lambda} - \bm\Lambda\wh{\mbf H} \r)\wh{\mbf M}^{-1} \r\vert_2.
\end{align*}

By Lemma~\ref{lem:Fxi:concentration}~\ref{item:concen:F}, we have
\[
\frac{\vert \mbf F\vert_2}{\sqrt{n}}  = \l[\tr\l(\frac{\mbf F^\top\mbf F}{n} \r) \r]^{1/2} \le \l[r\l(M_F + \eps_2(\delta/6) \r) \r]^{1/2} \lesssim1.
\]
Recalling that $\wh{\bm\Lambda}^\top\wh{\bm\Lambda} = \wh{\mbf M}$, then by Lemma~\ref{lem:nonasym:loading:lam}~\ref{item:nonasym:lam-H}, we have
\[
\l\Vert \wh{\mbf M}^{-1}\wh{\bm\Lambda}^\top \bm\Lambda -  \wh{\mbf H}^{-1}\r\Vert \lesssim \eps_5(\delta/6) + \eps_6(\delta/6) + \frac{1}{p} + \l[\eps_3(\delta/6) + \eps_4(\delta/6) + \frac{1}{p} \r]^2.
\]
Thus we have
\begin{align}
\frac{\vert \mbf F\vert_2}{\sqrt{n}} \l\Vert \wh{\mbf M}^{-1}\wh{\bm\Lambda}^\top \bm\Lambda -  \wh{\mbf H}^{-1}\r\Vert \lesssim \eps_5(\delta/6) + \eps_6(\delta/6) + \frac{1}{p} + \l[\eps_3(\delta/6) + \eps_4(\delta/6) + \frac{1}{p} \r]^2.
\label{eq:proof:prop2:3}
\end{align}

It follows from Lemma~\ref{lem:weighted:concentration}~\ref{item:weighted:concen:xi_lam}, Assumption~\ref{assum:common}~\ref{assum:common:loading} and~\eqref{eq:Exixi} that
\begin{align*}
\frac{\vert \bm\Xi\bm\Lambda \vert_2^2}{np^2} = \tr\l(\frac{\bm\Lambda^\top\bm\Xi^\top\bm\Xi\bm\Lambda}{np^2} \r) &\le r \l\Vert \frac{\bm\Lambda^\top\bm\Xi^\top\bm\Xi\bm\Lambda}{np^2} \r\Vert \\
&\le r \l\Vert \frac{\bm\Lambda^\top(\bm\Xi^\top\bm\Xi/n-\bm\Gamma_\xi)\bm\Lambda}{p^2} \r\Vert +  r \l\Vert \frac{\bm\Lambda^\top\bm\Gamma_\xi\bm\Lambda}{p^2} \r\Vert\\
&\le r\eps_6(\delta/6) + \frac{rM_\Lambda^2(M_\xi+K_\xi^2)}{p}\lesssim\eps_6(\delta/6) + \frac{1}{p}.
\end{align*}
Therefore,
\[
\frac{\vert \bm\Xi\bm\Lambda \vert_2}{p\sqrt{n}} \lesssim \l\{\eps_6(\delta/6) + \frac{1}{p} \r\}^{1/2}.
\]
Hence, together with Lemma~\ref{lem:nonasym:pca}~\ref{item:pca:inverse} and Lemma~\ref{prop:nonasym:loading}~\ref{item:nonasymp:Hhat}, we have
\begin{align}
\frac{1}{\sqrt{n}} \l\vert \bm\Xi\bm\Lambda\wh{\mbf H}\wh{\mbf M}^{-1} \r\vert_2 \le \frac{\vert \bm\Xi\bm\Lambda \vert_2}{p\sqrt{n}} \Vert \wh{\mbf H} \Vert \l\Vert \l(\frac{\wh{\mbf M}}{p} \r)^{-1} \r\Vert \lesssim \frac{\vert \bm\Xi\bm\Lambda \vert_2}{p\sqrt{n}} \lesssim \l\{\eps_6(\delta/6) + \frac{1}{p} \r\}^{1/2}.
\label{eq:proof:prop2:1}
\end{align}
Since~\eqref{eq:proof:prop2} gives $\eps_6(\delta/6) \lesssim p^{-1}$, it follows from~\eqref{eq:proof:prop2:1} that
\begin{align}
\frac{1}{\sqrt{n}} \l\vert \bm\Xi\bm\Lambda\wh{\mbf H}\wh{\mbf M}^{-1} \r\vert_2 \lesssim \frac1{\sqrt{p}}.
\label{eq:proof:prop2:2}
\end{align}

By Lemma~\ref{lem:nonasym:pca}~\ref{item:pca:inverse} and Lemma~\ref{prop:nonasym:loading}~\ref{item:nonasymp:loading}, we have
\begin{align*}
\frac{1}{\sqrt{n}}\l\vert \bm\Xi\l(\wh{\bm\Lambda} - \bm\Lambda\wh{\mbf H} \r)\wh{\mbf M}^{-1} \r\vert_2 &\le \frac{\Vert \bm\Xi\Vert }{\sqrt{pn}} \frac{\l\vert\wh{\bm\Lambda} - \bm\Lambda\wh{\mbf H}  \r\vert_2}{\sqrt{p}}\l\Vert \l(\frac{\wh{\mbf M}}{p} \r)^{-1} \r\Vert \\
&\lesssim \frac{\Vert \bm\Xi\Vert }{\sqrt{pn}} \l[\eps_3(\delta/6) + \eps_4(\delta/6) + \frac{1}{p} \r]
\end{align*}
By Lemma~\ref{lem:Fxi:concentration}~\ref{item:concen:xi} and~\eqref{eq:Exixi}, we have
\[
\frac{\Vert \bm\Xi\Vert ^2}{{pn}} = \frac{\Vert \wh{\bm\Gamma}_\xi\Vert}{p} \le \frac{\Vert \wh{\bm\Gamma}_\xi -{\bm\Gamma}_\xi \Vert}{p} + \frac{\Vert {\bm\Gamma}_\xi\Vert}{p} \le \eps_3(\delta/6) + \frac{M_\xi + K_\xi^2}{p} \lesssim \eps_3(\delta/6) + \frac{1}{p}.
\]
It follows that
\begin{align}
\frac{1}{\sqrt{n}}\l\vert \bm\Xi\l(\wh{\bm\Lambda} - \bm\Lambda\wh{\mbf H} \r)\wh{\mbf M}^{-1} \r\vert_2  \lesssim \l[\eps_3(\delta/6) + \eps_4(\delta/6) + \frac{1}{p} \r]^{3/2}.
\label{eq:proof:prop2:4}
\end{align}

Combining~\eqref{eq:proof:prop2:3}, \eqref{eq:proof:prop2:2} and~\eqref{eq:proof:prop2:4}, we have
\begin{align*}
&\quad\;\frac1{\sqrt{n}}\l\vert \wh{\mbf F} - \mbf F \l(\wh{\mbf H}^{-1} \r)^\top  \r\vert_2  \\
&\lesssim \frac1{\sqrt{p}}  + \eps_5(\delta/6) + \eps_6(\delta/6) + \frac{1}{p} + \l[\eps_3(\delta/6) + \eps_4(\delta/6) + \frac{1}{p} \r]^{2} + \l[\eps_3(\delta/6) + \eps_4(\delta/6) + \frac{1}{p} \r]^{3/2}.
\end{align*}
By~\eqref{eq:proof:prop2}, we have $\eps_5(\delta/6) \lesssim p^{-1/2}$ and $\eps_6(\delta/6) \lesssim p^{-1}$. Moreover, condition~\eqref{eq:small_error:prop1} ensures that $\eps_3(\delta/6) + \eps_4(\delta/6) + p^{-1} \lesssim 1$. Hence 
\begin{align*}
\frac1{\sqrt{n}}\l\vert \wh{\mbf F} - \mbf F \l(\wh{\mbf H}^{-1} \r)^\top  \r\vert_2 \lesssim \frac1{\sqrt{p}} +  \l[\eps_3(\delta/6) + \eps_4(\delta/6) + \frac{1}{p} \r]^{3/2} \lesssim \frac1{\sqrt{p}} +  \l[\eps_3(\delta/6) + \eps_4(\delta/6) \r]^{3/2},
\end{align*}
where the last inequality follows from 
$(a+b)^{3/2} \le \sqrt{2}(a^{3/2} + b^{3/2})$ for $a,b\ge 0$ and $p^{-3/2} \le p^{-1/2}$. Therefore, by~\eqref{eq:event:xi} and~\eqref{eq:event:Fxi}, we have 
\begin{align*}
\l(\frac1n \sum_{t=1}^n \l\vert \wh{\mbf F}_t - \wh{\mbf H}^{-1}\mbf F_t \r\vert_2^2 \r)^{1/2} &= \frac1{\sqrt{n}}\l\vert \wh{\mbf F} - \mbf F \l(\wh{\mbf H}^{-1} \r)^\top  \r\vert_2 \\
&\le L_F\l\{ \frac{1}{\sqrt{p}} + \l[ \sqrt{\frac{\log(p/\delta)}{n}} + \frac{p^{2/q}\log^2(p)}{n^{1 - 2/q}\delta^{2/q}} \r]^{3/2} \r\},
\end{align*}
with probability at least $1-\delta$, where $L_F>0$ is independent of $n$, $p$ and $\delta$. This completes the proof.
\end{proof}

\subsubsection{Supporting Lemmas}

\begin{lemma}
\label{lem:nonasym:loading:lam}
Suppose that Assumptions~\ref{assum:common}, \ref{assum:idio} and~\ref{assum:indep} hold. We work on the joint event $\cap_{j=1}^6\mc E_j(\delta/6)$
as defined in~\eqref{eq:event:X}, \eqref{eq:event:F}, \eqref{eq:event:xi}, \eqref{eq:event:Fxi}, \eqref{eq:event:F_xi_lam} and~\eqref{eq:event:xi_lam}, respectively. Suppose further that for $\delta\in(0,1)$, \eqref{eq:pca:small_error_1'} of Lemma~\ref{lem:nonasym:pca} and~\eqref{eq:pca:small_error_3} of Lemma~\ref{prop:nonasym:loading} hold with probability level $\delta/6$.
Let us write
\begin{align*}
C_{\Lambda H,2}  &= \max\l\{\frac{8\sqrt{5}M_\Lambda^3 (M_F+1) \sqrt{\beta_{\chi,1}}}{9\alpha_{\chi,r}^2} + \frac{2\sqrt{5}M_\Lambda\sqrt{\beta_{\chi,1}}}{3\alpha_{\chi,r}} ,\r.\\
&\qquad\qquad \l. \frac{8\sqrt{5}M_\Lambda (M_F+1) \sqrt{\beta_{\chi,1}}}{9\alpha_{\chi,r}^2},\r.\\
&\qquad\qquad \l. \frac{8\sqrt{5}M_\Lambda^3 (M_F+1) \sqrt{\beta_{\chi,1}}}{9\alpha_{\chi,r}^2}\l(M_\xi + K_\xi^2 \r) ,\r.\\
&\qquad\qquad \l. \frac{4M_\Lambda^2 C_{\Lambda H,1}}{3\alpha_{\chi,r}} + \frac{4M_\Lambda C_{\Lambda H,1}}{3\alpha_{\chi,r}} \max\l(1, M_\xi + K_\xi^2 \r)\r\},
\end{align*}
and
\[
C_{\Lambda H,3} = \frac{8}{3\alpha_{\chi,r}\sqrt{m_F}}\l(\frac{2\sqrt{5}M_\Lambda (M_F+1) \sqrt{\beta_{\chi,1}}}{3\alpha_{\chi,r}} C_{\Lambda H,2} + C_{\Lambda H,1}^2 \r).
\]
which are independent of $n$, $p$ and $\delta$.
Then we have
\begin{enumerate}[label = (\roman*)]
\item \begin{align*}
\l\Vert \frac{ \bm\Lambda^\top \l( \wh{\bm\Lambda} - \bm\Lambda\wh{\mbf H} \r) }{p} \r\Vert \le C_{\Lambda H,2} \l\{\eps_5(\delta/6) + \eps_6(\delta/6) +\frac{1}{p} + \l( \eps_3(\delta/6) + \eps_4(\delta/6) +\frac{1}{p} \r)^2\r\}.
\end{align*}
\label{item:nonasym:loading:lam}
\item \begin{align*}
&\quad\;\l\Vert \l( \wh{\bm\Lambda}^{\top}\wh{\bm\Lambda} \r)^{-1}  \wh{\bm\Lambda}^{\top}\bm\Lambda - \wh{\mbf H}^{-1} \r\Vert \\
&\le  C_{\Lambda H,3}  \l\{\eps_5(\delta/6) + \eps_6(\delta/6) +\frac{1}{p} +  \l( \eps_3(\delta/6) + \eps_4(\delta/6) + \frac{1}{p} \r)^2\r\}.
\end{align*}
\label{item:nonasym:lam-H}
\end{enumerate}
\end{lemma}

\begin{proof}[Proof of Lemma~\ref{lem:nonasym:loading:lam}~\ref{item:nonasym:loading:lam}]
Throughout the proof, we apply Lemma~\ref{prop:nonasym:loading} with $\delta$ replaced by $2\delta/3$, so that its conclusions hold on $\cap_{j=1}^4\mc E_j(\delta/6)$.
Multiplying~\eqref{eq:decom:lam-h} by $\bm\Lambda^\top/p$ yields
\begin{align}
\frac{ \bm\Lambda^\top \l( \wh{\bm\Lambda}-\bm\Lambda\wh{\mbf H} \r)}{p} &= \frac{\bm\Lambda^\top\bm\Lambda}{p} \frac{\mbf F^\top\bm\Xi\wh{\bm\Lambda}}{pn} \l( \frac{\wh{\mbf M}}p \r)^{-1} \nonumber\\
&\quad\quad+ \frac{\bm\Lambda^\top\bm\Xi^\top\mbf F}{pn} \frac{\bm\Lambda^\top\wh{\bm\Lambda}}p \l( \frac{\wh{\mbf M}}p \r)^{-1} + \frac{ \bm\Lambda^\top\bm\Xi^\top\bm\Xi \wh{\bm\Lambda} }{np^2} \l( \frac{\wh{\mbf M}}p \r)^{-1} \nn\\
&=\mc J_1 + \mc J_2 + \mc J_3.
\label{eq:decomp:loading:lam}
\end{align}

We consider $\mc J_1$ in~\eqref{eq:decomp:loading:lam}.
By Assumption~\ref{assum:common}~\ref{assum:common:loading}, Lemmas~\ref{lem:Fxi:concentration}~\ref{item:concen:Fxi}, \ref{lem:weighted:concentration}~\ref{item:weighted:concen:F_xi_lam}, \ref{lem:nonasym:pca}~\ref{item:pca:inverse} and Lemma~\ref{prop:nonasym:loading}~\ref{item:nonasymp:Hhat} and~\ref{item:nonasymp:loading}, we have
\begin{align}
\l\Vert \mc J_1 \r\Vert&= \l\Vert \frac{\bm\Lambda^\top\bm\Lambda}{p} \frac{\mbf F^\top\bm\Xi\wh{\bm\Lambda}}{pn} \l( \frac{\wh{\mbf M}}p \r)^{-1} \r\Vert \nonumber\\
&\le \l\Vert \frac{\bm\Lambda^\top\bm\Lambda}{p}  \r\Vert \l(\l\Vert \frac{\mbf F^\top\bm\Xi\bm\Lambda}{pn} \r\Vert \l\Vert\wh{\mbf H} \r\Vert + \frac{ \l\vert \mbf F^\top\bm\Xi/n\r\vert_2}{\sqrt p} \frac{ \l\vert \wh{\bm\Lambda}-\bm\Lambda\wh{\mbf H}\r\vert_2}{\sqrt p} \r) \l\Vert \l( \frac{\wh{\mbf M}}p \r)^{-1} \r\Vert \nonumber\\
&\le \frac{4}{3\alpha_{\chi,r}}\frac{2\sqrt{5}M_\Lambda^3 (M_F+1) \sqrt{\beta_{\chi,1}}}{3\alpha_{\chi,r}} \, \eps_5(\delta/6) \nonumber \\
&\qquad + \frac{4}{3\alpha_{\chi,r}}M_\Lambda^2  C_{\Lambda H,1} \l\{\eps_4^2(\delta/6)  + \eps_3(\delta/6) \eps_4(\delta/6)  +\frac{1}{p}\eps_4(\delta/6)\r\}.
\label{eq:first-projected-term}
\end{align}

For $\mc J_2$ in~\eqref{eq:decomp:loading:lam}, by Lemmas~\ref{lem:weighted:concentration}~\ref{item:weighted:concen:F_xi_lam}, \ref{lem:nonasym:pca}~\ref{item:pca:inverse} and~\eqref{eq:lamlamhat_op}, we have
\begin{align}
\l\Vert \mc J_2 \r\Vert = \l\Vert \frac{\bm\Lambda^\top\bm\Xi^\top\mbf F}{pn} \frac{\bm\Lambda^\top\wh{\bm\Lambda}}p \l( \frac{\wh{\mbf M}}p \r)^{-1} \r\Vert &\le \l\Vert \frac{\bm\Lambda^\top\bm\Xi^\top\mbf F}{pn}\r\Vert \l\Vert \frac{\bm\Lambda^\top\wh{\bm\Lambda}}p \r\Vert \l\Vert\l( \frac{\wh{\mbf M}}p \r)^{-1} \r\Vert\nonumber\\
&\le \frac{4}{3\alpha_{\chi,r}}\sqrt{\frac{5\beta_{\chi,1}}{4}}M_\Lambda\,\eps_5(\delta/6).
\label{eq:second-projected-term}
\end{align}

We then bound $\mc J_3$ in~\eqref{eq:decomp:loading:lam}. By Assumptions~\ref{assum:common}~\ref{assum:common:loading}, \ref{assum:idio}, Lemma~\ref{lem:weighted:concentration}~\ref{item:weighted:concen:xi_lam} and~\eqref{eq:Exixi}, we have
\begin{align*}
\l\Vert \frac{ \bm\Lambda^\top\bm\Xi^\top\bm\Xi\bm\Lambda}{np^2} \r\Vert &\le \l\Vert \frac{ \bm\Lambda^\top (\bm\Xi^\top\bm\Xi/n-\bm\Gamma_\xi) \bm\Lambda }{p^2} \r\Vert + \l\Vert \frac{ \bm\Lambda^\top\bm\Gamma_\xi\bm\Lambda }{p^2} \r\Vert \\
&\le \eps_6(\delta/6) + \frac{M_\Lambda^2}{p}\l\Vert \bm\Gamma_\xi\r\Vert_\infty \le   \eps_6(\delta/6) + \frac{M_\Lambda^2\l(M_\xi + K_\xi^2 \r)}{p}.
\end{align*}
Lemma~\ref{lem:Fxi:concentration}~\ref{item:concen:xi} and~\eqref{eq:Exixi} give
\begin{align*}
\frac{1}{p} \l\Vert \frac{\bm\Xi^\top\bm\Xi}{n} \r\Vert \le \eps_3(\delta/6) + \frac{1}{p} \l\Vert \bm\Gamma_\xi\r\Vert_\infty \le \eps_3(\delta/6) + \frac{M_\xi + K_\xi^2 }{p}.
\end{align*}
It follows from the preceding inequalities and Assumption~\ref{assum:common}~\ref{assum:common:loading}, Lemmas~\ref{lem:nonasym:pca}~\ref{item:pca:inverse}, \ref{prop:nonasym:loading}~\ref{item:nonasymp:Hhat} and \ref{item:nonasymp:loading} that
\begin{align}
\l\Vert \mc J_3 \r\Vert&=\l\Vert \frac{ \bm\Lambda^\top\bm\Xi^\top\bm\Xi \wh{\bm\Lambda} }{np^2} \l( \frac{\wh{\mbf M}}p \r)^{-1}\r\Vert \nonumber \\
&\le \l\Vert \frac{ \bm\Lambda^\top\bm\Xi^\top\bm\Xi {\bm\Lambda}  }{np^2} \r\Vert \l\Vert \wh{\mbf H}\r\Vert \l\Vert\l( \frac{\wh{\mbf M}}p \r)^{-1}\r\Vert 
+ \l\Vert\frac{\bm\Lambda}{\sqrt{p}} \r\Vert \l\Vert \frac{\ \wh{\bm\Lambda} - {\bm\Lambda} \wh{\mbf H}}{\sqrt{p}}\r\Vert \l\Vert \frac{\bm\Xi^\top\bm\Xi  }{pn} \r\Vert \l\Vert \l( \frac{\wh{\mbf M}}p \r)^{-1}\r\Vert \nonumber \\
&\le \l(\eps_6(\delta/6) + \frac{M_\Lambda^2\l(M_\xi + K_\xi^2 \r)}{p}\r)\frac{2\sqrt{5}M_\Lambda (M_F+1) \sqrt{\beta_{\chi,1}}}{3\alpha_{\chi,r}}\frac{4}{3\alpha_{\chi,r}}\nonumber\\
&\qquad + \frac{4}{3\alpha_{\chi,r}}M_\Lambda C_{\Lambda H,1}\l(\eps_3(\delta/6) + \eps_4(\delta/6) + \frac{1}{p} \r) \l(\eps_3(\delta/6) + \frac{M_\xi + K_\xi^2 }{p} \r)
\label{eq:third-projected-term}
\end{align}
Combining~\eqref{eq:first-projected-term}, \eqref{eq:second-projected-term} and~\eqref{eq:third-projected-term}, we have
\begin{align*}
&\quad\; \l\Vert \frac{ \bm\Lambda^\top \l( \wh{\bm\Lambda} - \bm\Lambda\wh{\mbf H} \r) }{p} \r\Vert\\
&\le \frac{4}{3\alpha_{\chi,r}}\frac{2\sqrt{5}M_\Lambda^3 (M_F+1) \sqrt{\beta_{\chi,1}}}{3\alpha_{\chi,r}} \, \eps_5(\delta/6) \nonumber \\
&\qquad + \frac{4}{3\alpha_{\chi,r}}M_\Lambda^2  C_{\Lambda H,1} \l\{\eps_4^2(\delta/6)  + \eps_3(\delta/6) \eps_4(\delta/6)  +\frac{1}{p}\eps_4(\delta/6)\r\}\\
&\qquad + \frac{4}{3\alpha_{\chi,r}}\sqrt{\frac{5\beta_{\chi,1}}{4}}M_\Lambda\,\eps_5(\delta/6)\\
&\qquad + \l(\eps_6(\delta/6) + \frac{M_\Lambda^2\l(M_\xi + K_\xi^2 \r)}{p}\r)\frac{2\sqrt{5}M_\Lambda (M_F+1) \sqrt{\beta_{\chi,1}}}{3\alpha_{\chi,r}}\frac{4}{3\alpha_{\chi,r}}\\
&\qquad + \frac{4}{3\alpha_{\chi,r}}M_\Lambda C_{\Lambda H,1}\l(\eps_3(\delta/6) + \eps_4(\delta/6) + \frac{1}{p} \r) \l(\eps_3(\delta/6) + \frac{M_\xi + K_\xi^2 }{p} \r)\\
&\le C_{\Lambda H,2} \l\{\eps_5(\delta/6) + \eps_6(\delta/6) +\frac{1}{p} + \l( \eps_3(\delta/6) + \eps_4(\delta/6) +\frac{1}{p} \r)^2\r\}.
\end{align*}
\end{proof}

\begin{proof}[Proof of Lemma~\ref{lem:nonasym:loading:lam}~\ref{item:nonasym:lam-H}]
By Lemma~\ref{prop:nonasym:loading}~\ref{item:nonasymp:Hhat}, applied with $\delta$ replaced by $2\delta/3$, we have
\begin{align}
\l\Vert\wh{\mbf H}^{-1}\r\Vert \le \frac{2}{ \sqrt{m_F} }.
\nonumber
\end{align}

Then together with Lemmas~\ref{lem:nonasym:pca}~\ref{item:pca:inverse}, \ref{lem:nonasym:loading:lam}~\ref{item:nonasym:loading:lam}, Lemma~\ref{prop:nonasym:loading}~\ref{item:nonasymp:Hhat} and~\ref{item:nonasymp:loading}
\begin{align}
&\quad\;\l\Vert \l( \wh{\bm\Lambda}^\top\wh{\bm\Lambda} \r)^{-1} \wh{\bm\Lambda}^\top\bm\Lambda - \wh{\mbf H}^{-1} \r\Vert \nonumber\\
&\le \l\Vert \l( \frac{\wh{\mbf M}}p \r)^{-1} \r\Vert \l\Vert \frac{ \wh{\bm\Lambda}^\top \l( \wh{\bm\Lambda} - \bm\Lambda\wh{\mbf H} \r) }{p} \r\Vert \l\Vert \wh{\mbf H}^{-1}\r\Vert \nonumber\\
&\le \l\Vert \l( \frac{\wh{\mbf M}}p \r)^{-1} \r\Vert \l(\l\Vert \wh{\mbf H}^{\top} \r\Vert \l\Vert \frac{ \bm\Lambda^\top \l( \wh{\bm\Lambda} - \bm\Lambda\wh{\mbf H} \r) }{p}\r\Vert  + \l\Vert\frac{ \wh{\bm\Lambda} - \bm\Lambda\wh{\mbf H} }{\sqrt p} \r\Vert^2\r) \l\Vert \wh{\mbf H}^{-1}\r\Vert \nonumber\\
&\le \frac{4}{3\alpha_{\chi,r}} \frac{2}{\sqrt{m_F}} \l\{\frac{2\sqrt{5}M_\Lambda (M_F+1) \sqrt{\beta_{\chi,1}}}{3\alpha_{\chi,r}} C_{\Lambda H,2} \l[\eps_5(\delta/6) + \eps_6(\delta/6) +\frac{1}{p}\r.\r. \nonumber\\
&\qquad\qquad\qquad\qquad\qquad\qquad\qquad\qquad\qquad\qquad\quad \l.\l. + \l( \eps_3(\delta/6) + \eps_4(\delta/6) +\frac{1}{p} \r)^2\r] \r. \nonumber\\
&\qquad\qquad\qquad\qquad \l. + C_{\Lambda H,1}^2\l( \eps_3(\delta/6) + \eps_4(\delta/6) +\frac{1}{p} \r)^2\r\} \nonumber\\
&\le \frac{8}{3\alpha_{\chi,r}\sqrt{m_F}} \l(\frac{2\sqrt{5}M_\Lambda (M_F+1) \sqrt{\beta_{\chi,1}}}{3\alpha_{\chi,r}} C_{\Lambda H,2} +  C_{\Lambda H,1}^2 \r)\l( \eps_3(\delta/6) + \eps_4(\delta/6) +\frac{1}{p} \r)^2 \nonumber\\
&\qquad + \frac{8}{3\alpha_{\chi,r}\sqrt{m_F}} \frac{2\sqrt{5}M_\Lambda (M_F+1) \sqrt{\beta_{\chi,1}}}{3\alpha_{\chi,r}} C_{\Lambda H,2} \l(\eps_5(\delta/6) + \eps_6(\delta/6) +\frac{1}{p} \r)\nonumber\\
&\le C_{\Lambda H,3} \l\{\eps_5(\delta/6) + \eps_6(\delta/6) +\frac{1}{p} + \l( \eps_3(\delta/6) + \eps_4(\delta/6) +\frac{1}{p} \r)^2\r\}.\nonumber
\end{align}
\end{proof}

\section{Proofs for Section~\ref{sec:simul_inf}}\label{app:proof:s3}

\subsection{Preliminary results for Gaussian approximation}

\begin{lemma}
\label{lem:pca:eigenvectors}
Suppose that Assumptions~\ref{assum:common}, \ref{assum:idio}, \ref{assum:indep} and~\ref{assum:eigval} hold. For $\delta\in(0,1)$, suppose further that
\begin{align}
0 < \eps_1(\delta) \le \frac14  \min_{j\in[r]} \l({\alpha_{\chi,j}-\beta_{\chi,j+1}}\r).
\label{eq:pca:small_error_1}
\end{align}
Then on the event $\mc E_1(\delta)$ defined in~\eqref{eq:event:X}, there exists an $r\times r$ diagonal matrix $\mbf J$ with $\pm 1$ on its diagonals such that
\[
\l\vert \wh{\mbf V}-\mbf V_\chi\mbf J\r\vert_2 \le \frac{ 2\sqrt{2r}\,\eps_1(\delta) }{ \min_{j\in[r]} \l(\alpha_{\chi,j}-\beta_{\chi,j+1} \r)}.
\]
\end{lemma}

\begin{proof}[Proof of Lemma~\ref{lem:pca:eigenvectors}]
Since $\text{rank}(\bm\Gamma_\chi) = r$ under Assumption~\ref{assum:eigval}, we have $\mu_{\chi,0}=\infty$ and $\mu_{\chi,r+1}=0$ for $p > r$. For notation convenience, we set $\beta_{\chi,r+1} = 0$.
For each $j\in[r]$, apply Corollary~1 of \cite{yu2015} with $\bm\Sigma={\bm\Gamma_\chi}/{p}$ and $\wh{\bm\Sigma}={\wh{\bm\Gamma}_X}/{p}$ therein, 
which shows that there exists $s_j\in\{-1,1\}$ satisfying
\begin{align*}
\l\vert \wh{\mbf v}_j-s_j\mbf v_{\chi,j}\r\vert_2 &\le \frac{ 2^{3/2} \l\Vert \wh{\bm\Gamma}_X/p-\bm\Gamma_\chi/p \r\Vert }{ \min\l\{ (\mu_{\chi,j-1}-\mu_{\chi,j})/p,\, (\mu_{\chi,j}-\mu_{\chi,j+1})/p \r\}}.
\end{align*}
On the event $\mc E_1(\delta)$ defined in~\eqref{eq:event:X}, it follows that
\begin{align*}
\l\vert \wh{\mbf v}_j-s_j\mbf v_{\chi,j}\r\vert_2 &\le \frac{ 2^{3/2}\eps_1(\delta) }{  \min_{j\in[r]} \l(\alpha_{\chi,j}-\beta_{\chi,j+1} \r)}.
\end{align*}
Let $\mbf J=\diag(s_1,\ldots,s_r)$, where
\[
s_j = \begin{cases}
1,\quad &\wh{\mbf v}_j^\top \mbf v_{\chi,j} \ge 0,\\
-1,\quad & \wh{\mbf v}_j^\top \mbf v_{\chi,j} < 0,
\end{cases}\quad \text{\ for \ } j\in[r].
\]
Then
\begin{align*}
\l\vert\wh{\mbf V}-\mbf V_\chi\mbf J\r\vert_2^2 &= \sum_{j=1}^r \l\vert \wh{\mbf v}_j-s_j\mbf v_{\chi,j}\r\vert_2^2\le \frac{ 8r\,\eps_1^2(\delta) }{ \min_{j\in[r]} \l(\alpha_{\chi,j}-\beta_{\chi,j+1} \r)^2}.
\end{align*}
Therefore,
\[
\l\vert \wh{\mbf V}-\mbf V_\chi\mbf J\r\vert_2 \le \frac{2\sqrt{2r}\,\eps_1(\delta) }{ \min_{j\in[r]} \l(\alpha_{\chi,j}-\beta_{\chi,j+1} \r)}.
\]
\end{proof}

\begin{proposition}
\label{prop:nonasymp:curly_H}
Suppose that all the conditions in Lemma~\ref{lem:pca:eigenvectors} hold.
Let $\mbf K \in \R^{r \times r}$ be an invertible matrix satisfying
\begin{align}
\bm\Lambda \bm\Gamma_F^{1/2} \mbf K = \mbf V_\chi (\mbf M_\chi)^{1/2},
\label{eq:K}
\end{align}
namely $\mbf K = \bm\Gamma_F^{-1/2} (\bm\Lambda^\top\bm\Lambda)^{-1} \bm\Lambda^\top\mbf V_\chi (\mbf M_\chi)^{1/2}$.
Let us define 
\begin{align}
\label{eq:curly:H}
\mc H = \bm\Gamma_F^{1/2} \mbf K \mbf J,
\end{align}
where $\mbf J\in \R^{r \times r}$ is a diagonal matrix defined in Lemma~\ref{lem:pca:eigenvectors} with $\pm 1$ on the diagonal.
Then, for $\delta\in(0,1)$, we have the following statements hold
\begin{align*}
\frac1{\sqrt p} \l\vert \wh{\bm\Lambda}-\bm\Lambda\mathcal H\r\vert_2 & \le \l\{ \frac{ 2\sqrt{2r\beta_{\chi,1}} }{ \min_{j\in[r]} \l(\alpha_{\chi,j}-\beta_{\chi,j+1} \r)} + \frac{\sqrt{r}}{\sqrt{\alpha_{\chi,r}- \eps_1(\delta)} + \sqrt{\alpha_{\chi,r}}} \r\} \eps_1(\delta)\\
&\le \l\{ \frac{ 2\sqrt{2r\beta_{\chi,1}} }{ \min_{j\in[r]} \l(\alpha_{\chi,j}-\beta_{\chi,j+1} \r)} + \sqrt{\frac{r}{\alpha_{\chi,r}}} \r\} \eps_1(\delta).
\end{align*}
\end{proposition}

\begin{proof}[Proof of Proposition~\ref{prop:nonasymp:curly_H}]
By~\eqref{eq:K}, we have
\[
\frac1{\sqrt p}\bm\Lambda\bm\Gamma_F^{1/2}\mbf K = \mbf V_\chi \l(\frac{\mbf M_\chi}{p}\r)^{1/2}.
\]
Then since $\mbf J$ commutes with the diagonal matrix $\mbf M_\chi$, together with the definition of $\mc H$, we have
\begin{align}
\frac1{\sqrt p}\bm\Lambda\mc H = \mbf V_\chi \l(\frac{\mbf M_\chi}{p}\r)^{1/2} \mbf J = \mbf V_\chi\mbf J \l(\frac{\mbf M_\chi}{p}\r)^{1/2}.
\nonumber
\end{align}
Also,
\[
\frac1{\sqrt p}\wh{\bm\Lambda} = \wh{\mbf V} \l(\frac{\wh{\mbf M}}p\r)^{1/2}.
\]
It follows that
\begin{align}
\frac1{\sqrt p} \l\vert\wh{\bm\Lambda}-\bm\Lambda\mathcal H\r\vert_2 \le \l\vert\wh{\mbf V}-\mbf V_\chi\mbf J\r\vert_2 \l\Vert \l(\frac{\mbf M_\chi}p\r)^{1/2} \r\Vert +
\l\vert \l(\frac{\wh{\mbf M}}p\r)^{1/2} - \l(\frac{\mbf M_\chi}p\r)^{1/2} \r\vert_2.
\label{eq:pca:load_decomp}
\end{align}

By Lemma~\ref{lem:nonasym:pca}~\ref{item:pca:eigenvalues}, we have
\begin{align*}
\l\vert \sqrt{\frac{\wh\mu_j}{p}} - \sqrt{\frac{\mu_{\chi,j}}p} \r\vert &= \frac{ \l\vert \wh\mu_j/p-\mu_{\chi,j}/p\r\vert }{ \sqrt{\wh\mu_j/p}+\sqrt{\mu_{\chi,j}/p} }\le \frac{\eps_1(\delta)}{\sqrt{\alpha_{\chi,r}- \eps_1(\delta)} + \sqrt{\alpha_{\chi,r}}} .
\end{align*} 
Thus
\[
\l\vert \l(\frac{\wh{\mbf M}}p\r)^{1/2} - \l(\frac{\mbf M_\chi}p\r)^{1/2} \r\vert_2 \le \frac{\sqrt{r}\,\eps_1(\delta)}{\sqrt{\alpha_{\chi,r}- \eps_1(\delta)} + \sqrt{\alpha_{\chi,r}}}.
\]
Together with Lemma~\ref{lem:pca:eigenvectors}, substituting the terms in~\eqref{eq:pca:load_decomp}, the conclusion follows.
\end{proof}

\begin{lemma}
\label{lem:nonasym:H}
Suppose that all the conditions in Lemma~\ref{lem:pca:eigenvectors} hold with probability level $\delta/2$, for $\delta\in(0,1)$, and suppose further that
\begin{align}
0 < \eps_2(\delta/2) \le 1\wedge\frac12 m_F.
\label{eq:pca:small_error_2}
\end{align}
Then the following statements~\ref{item:nonasym:V0M0}, \ref{item:nonasym:H-pop-bound} and~\ref{item:nonasym:limit-bound} hold deterministically, while~\ref{item:nonasym:Hhat-adjusted}, \ref{item:nonasym:Hhat-approx} and~\ref{item:nonasym:Mhat-Hhat} hold on the joint event $\mc E_1(\delta/2) \cap \mc E_2(\delta/2)$ defined in~\eqref{eq:event:X} and~\eqref{eq:event:F}, respectively:
\begin{enumerate}[label = (\roman*)]
\item \label{item:nonasym:V0M0}
There exists an $r\times r$ diagonal matrix $\mbf J_K$ with $\pm1$ on its diagonal such that
\[
\l\Vert \frac{\mbf M_\chi}{p}-\mbf M_0 \r\Vert \le \frac{M_FC_\Lambda}{\sqrt p} \text{\ and \ }\l\vert\mbf K-\mbf V_0\mbf J_K \r\vert_2 \le \frac{ 2\sqrt{2r}\,M_FC_\Lambda }{\min_{j\in[r]} (\alpha_{\chi,j}-\beta_{\chi,j+1})} \frac1{\sqrt p}.
\]
\item \label{item:nonasym:H-pop-bound}
$\Vert \mc H \Vert \le \sqrt{M_F}$ and $\Vert \mc H^{-1}\Vert \le m_F^{-1/2}$. 

\item
\label{item:nonasym:Hhat-adjusted}
Let us write
\begin{align*}
C_{H,1} &= \max\l\{\frac{4}{3\alpha_{\chi,r}} \l\{M_\Lambda\l( \frac{ 2\sqrt{2r\beta_{\chi,1}} }{ \min_{j\in[r]} \l(\alpha_{\chi,j}-\beta_{\chi,j+1} \r)} + \sqrt{\frac{r}{\alpha_{\chi,r}}} \r) +\frac{1}{\sqrt{m_F}} \r\}, \r.\\
&\l.\qquad\qquad\quad\frac{2\sqrt{2r}M_FC_\Lambda}{\sqrt{m_F}\min_{j\in[r]} \l(\alpha_{\chi,j}-\beta_{\chi,j+1} \r)}\r\},
\end{align*}
which is independent of $n$, $p$ and $\delta$. Then
\begin{align*}
\l\Vert \wh{\mbf H}^\top \l(\frac{\mbf F^\top\mbf F}{n}\r)^{-1} - \mbf J_0\mbf V_0^\top\bm\Gamma_F^{-1/2} \r\Vert \le C_{H,1} \l(\eps_1(\delta/2) + \frac{1}{\sqrt{p}} \r).
\end{align*}
\item
\label{item:nonasym:Hhat-approx}
Let us write
\[
C_{H,2} = \max\l\{\l(M_F + 1  \r) C_{H,1}, \frac{1}{\sqrt{m_F}} \r\},
\]
which is independent of $n$, $p$ and $\delta$. Let $\mbf J_0 = \mbf J\mbf J_K \in\R^{r\times r}$, where $\mbf J$ is as defined in Proposition~\ref{prop:nonasymp:curly_H} and $\mbf J_K$ is as defined in Lemma~\ref{lem:nonasym:H}~\ref{item:nonasym:V0M0}, such that
\[
\l\Vert \wh{\mbf H}^\top - \mbf J_0\mbf V_0^\top\bm\Gamma_F^{1/2} \r\Vert \le C_{H,2}\l\{ \eps_1(\delta/2) + \eps_2(\delta/2) + \frac1{\sqrt p} \r\},
\]
and
\[
\l\Vert \wh{\mbf H} \r\Vert \le \sqrt{M_F} + C_{H,2}\l\{ \eps_1(\delta/2) + \eps_2(\delta/2) + \frac1{\sqrt p} \r\}.
\]
\item
\label{item:nonasym:Mhat-Hhat}
Let us write
\[
C_{H,3} = \frac{4C_{H,2}}{3\alpha_{\chi,r}} + \max \l\{\frac{4\sqrt{M_F}}{3\alpha_{\chi,r}^2},\, \frac{M_F^{3/2}C_\Lambda}{\alpha_{\chi,r}^2  }\r\},
\]
which is independent of $n$, $p$ and $\delta$. Then
\[
\l\Vert \l(\frac{\wh{\mbf M}}p\r)^{-1} \wh{\mbf H}^\top - \mbf M_0^{-1} \mbf J_0\mbf V_0^\top\bm\Gamma_F^{1/2} \r\Vert \le C_{H,3}\l\{ \eps_1(\delta/2) + \eps_2(\delta/2) + \frac1{\sqrt p} \r\}.
\]
\item
\label{item:nonasym:limit-bound}
$\Vert \mbf M_0^{-1} \mbf J_0\mbf V_0^\top\bm\Gamma_F^{1/2} \Vert \le \sqrt{M_F} / \alpha_{\chi,r}$.
\end{enumerate}
\end{lemma}

\begin{proof}[Proof of Lemma~\ref{lem:nonasym:H}~\ref{item:nonasym:V0M0}]
By the definition of $\mbf K$ in~\eqref{eq:K}, we have
\begin{align}
\bm\Gamma_F^{1/2} \frac{\bm\Lambda^\top\bm\Lambda}{p} \bm\Gamma_F^{1/2} = \mbf K \frac{\mbf M_\chi}{p} \mbf K^\top.
\label{eq:KM_chi}
\end{align}
Then, by Assumption~\ref{assum:common},
\begin{align*}
\l\Vert \mbf K\frac{\mbf M_\chi}{p}\mbf K^\top - \mbf V_0\mbf M_0\mbf V_0^\top \r\Vert = \l\Vert \bm\Gamma_F^{1/2} \l( \frac{\bm\Lambda^\top\bm\Lambda}{p} - \bm\Sigma_\Lambda \r) \bm\Gamma_F^{1/2} \r\Vert \le \Vert \bm\Gamma_F\Vert \l\Vert \frac{\bm\Lambda^\top\bm\Lambda}{p} - \bm\Sigma_\Lambda \r\Vert \le
\frac{M_FC_\Lambda}{\sqrt p}.
\end{align*}
Consequently, Weyl's inequality yields
\[
\l\Vert \frac{\mbf M_\chi}{p}-\mbf M_0 \r\Vert = \max_{j\in[r]} \l\vert \frac{\mu_{\chi,j}}{p}-\mu_{0,j} \r\vert \le \frac{M_FC_\Lambda}{\sqrt p}.
\]
Since Assumption~\ref{assum:eigval} holds uniformly in $p$, taking limits gives
\begin{align}
\mu_{0,j} \ge \alpha_{\chi,j} \text{\ and \ }  \mu_{0,j+1} \le \beta_{\chi,j+1},\label{eq:M0eigval}
\end{align}
and hence
\[
\mu_{0,j}-\mu_{0,j+1} \ge \alpha_{\chi,j}-\beta_{\chi,j+1},
\]
for $j\in[r-1]$.
For $r=1$, since $\mbf K$ and $\mbf V_0$ are orthogonal, we can choose $\mbf J_K $ such that $\mbf K = \mbf V_0 \mbf J_K$.
Thus, the claimed bound holds trivially. For $r\ge2$, applying Corollary~1 of \citet{yu2015} to $\bm\Gamma_F^{1/2} \l({p^{-1}}{\bm\Lambda^\top\bm\Lambda} \r)\bm\Gamma_F^{1/2}$ and $\bm\Gamma_F^{1/2} \bm\Sigma_\Lambda \bm\Gamma_F^{1/2}$, there exists a diagonal matrix $\mbf J_K = \diag(s_{K,1},\ldots,s_{K,r})$, where
\[
s_{K,j} = \begin{cases}
1 & \text{if } \mbf K_{\cdot j}^\top (\mbf V_0)_{\cdot j} \ge 0,\\
-1 & \text{if } \mbf K_{\cdot j}^\top (\mbf V_0)_{\cdot j} < 0,
\end{cases}\quad \text{\ for \ } j\in[r],
\]
such that
\[
\l\vert\mbf K-\mbf V_0\mbf J_K \r\vert_2 \le \frac{ 2\sqrt{2r}\,M_FC_\Lambda }{\min_{j\in[r-1]} (\mu_{0,j}-\mu_{0,j+1})} \frac1{\sqrt p} \le \frac{ 2\sqrt{2r}\,M_FC_\Lambda }{\min_{j\in[r]} (\alpha_{\chi,j}-\beta_{\chi,j+1})} \frac1{\sqrt p}.
\]
\end{proof}

\begin{proof}[Proof of Lemma~\ref{lem:nonasym:H}~\ref{item:nonasym:H-pop-bound}]
By~\eqref{eq:K}, since $\mbf K$ and $\mbf J$ are orthogonal, it follows that
\[
\Vert \mc H\Vert = \l\Vert \bm\Gamma_F^{1/2}\mbf K\mbf J \r\Vert = \l\Vert \bm\Gamma_F^{1/2} \r\Vert \le \sqrt{M_F},
\]
and 
\[
\Vert \mc H^{-1}\Vert = \l\Vert \mbf J\mbf K^\top \bm\Gamma_F^{-1/2}\r\Vert = \l\Vert \bm\Gamma_F^{-1/2} \r\Vert \le \frac{1}{\sqrt{m_F}}.
\]
\end{proof}

\begin{proof}[Proof of Lemma~\ref{lem:nonasym:H}~\ref{item:nonasym:Hhat-adjusted}]
Recalling that $\mc H$ defined in Proposition~\ref{prop:nonasymp:curly_H} and $\wh{\mbf H}$ defined in~\eqref{eq:hat:H}, together with~\eqref{eq:KM_chi}, we have
\begin{align*}
\mc H^\top \frac{\bm\Lambda^\top\bm\Lambda}{p} = \mbf J\mbf K^\top\bm\Gamma_F^{1/2} \frac{\bm\Lambda^\top\bm\Lambda}{p}= \frac{\mbf M_\chi}{p} \mbf J\mbf K^\top\bm\Gamma_F^{-1/2}.
\end{align*}
Note that here we have used the fact that $\mbf J$ and $\mbf M_\chi$ are diagonal and hence commute.
Therefore,
\begin{align*}
\wh{\mbf H}^\top \l(\frac{\mbf F^\top\mbf F}{n}\r)^{-1} - \mbf J\mbf K^\top\bm\Gamma_F^{-1/2} = \l(\frac{\wh{\mbf M}}p\r)^{-1} \frac{ (\wh{\bm\Lambda}-\bm\Lambda\mathcal H)^\top \bm\Lambda }{p} +  \l(\frac{\wh{\mbf M}}p\r)^{-1} \l( \frac{\mbf M_\chi}{p} - \frac{\wh{\mbf M}}p \r) \mbf J\mbf K^\top\bm\Gamma_F^{-1/2}.
\end{align*}
By Lemma~\ref{lem:nonasym:pca}~\ref{item:pca:eigenvalues}, applied with $\delta$ replaced by $\delta/2$ and with probability at least $1-\delta/2$, we have
\[
\l\Vert \frac{\wh{\mbf M}}{p} - \frac{\mbf M_\chi}{p} \r\Vert = \max_{j\in[r]} \l\vert \frac{\wh\mu_j}{p} - \frac{\mu_{\chi,j}}{p} \r\vert \le \eps_1(\delta/2).
\]
Then by Lemmas~\ref{lem:nonasym:pca}~\ref{item:pca:inverse} and Proposition~\ref{prop:nonasymp:curly_H}, together with Assumption~\ref{assum:common}~\ref{assum:common:loading}, 
\begin{align*}
&\quad\;\l\Vert \wh{\mbf H}^\top \l(\frac{\mbf F^\top\mbf F}{n}\r)^{-1} - \mbf J\mbf K^\top\bm\Gamma_F^{-1/2} \r\Vert \\
&\le \frac{4}{3\alpha_{\chi,r}} \l\{M_\Lambda\l( \frac{ 2\sqrt{2r\beta_{\chi,1}} }{ \min_{j\in[r]} \l(\alpha_{\chi,j}-\beta_{\chi,j+1} \r)} + \sqrt{\frac{r}{\alpha_{\chi,r}}} \r) +\frac{1}{\sqrt{m_F}} \r\}\eps_1(\delta/2).
\end{align*}
Recalling that $\mbf J_0 = \mbf J \mbf J_K$, where $\mbf J$ is as defined in Proposition~\ref{prop:nonasymp:curly_H} and $\mbf J_K$ is as defined in Lemma~\ref{lem:nonasym:H}~\ref{item:nonasym:V0M0}, we then have 
\[
\l\Vert \mbf J\mbf K^\top-\mbf J_0\mbf V_0^\top\r\Vert \le \frac{2\sqrt{2r}M_FC_\Lambda}{\min_{j\in[r]} \l(\alpha_{\chi,j}-\beta_{\chi,j+1} \r)}\frac1{\sqrt p}.
\]
Therefore, we have
\begin{align*}
&\quad\;\l\Vert \wh{\mbf H}^\top \l(\frac{\mbf F^\top\mbf F}{n}\r)^{-1} - \mbf J_0\mbf V_0^\top\bm\Gamma_F^{-1/2} \r\Vert \\
&\le \frac{4}{3\alpha_{\chi,r}} \l\{M_\Lambda\l( \frac{ 2\sqrt{2r\beta_{\chi,1}} }{ \min_{j\in[r]} \l(\alpha_{\chi,j}-\beta_{\chi,j+1} \r)} + \sqrt{\frac{r}{\alpha_{\chi,r}}} \r) +\frac{1}{\sqrt{m_F}} \r\}\eps_1(\delta/2) \\
&\qquad+ \frac{2\sqrt{2r}M_FC_\Lambda}{\sqrt{m_F}\min_{j\in[r]} \l(\alpha_{\chi,j}-\beta_{\chi,j+1} \r)}\frac1{\sqrt p}.
\end{align*}
\end{proof}

\begin{proof}[Proof of Lemma~\ref{lem:nonasym:H}~\ref{item:nonasym:Hhat-approx}]
By the definition of $\wh{\mbf H}$ in~\eqref{eq:hat:H}, we have
\begin{align*}
&\quad\;\l\Vert \wh{\mbf H}^\top - \mbf J_0\mbf V_0^\top\bm\Gamma_F^{1/2} \r\Vert \\
&\le \l\Vert \wh{\mbf H}^\top \l(\frac{\mbf F^\top\mbf F}{n}\r)^{-1} - \mbf J_0\mbf V_0^\top\bm\Gamma_F^{-1/2} \r\Vert \l\Vert \frac{\mbf F^\top\mbf F}{n} \r\Vert + \l\Vert \mbf J_0\mbf V_0^\top\bm\Gamma_F^{-1/2} \r\Vert \l\Vert \frac{\mbf F^\top\mbf F}{n}-\bm\Gamma_F \r\Vert.
\end{align*}
By Lemma~\ref{lem:Fxi:concentration}~\ref{item:concen:F} and~\eqref{eq:pca:small_error_2}, we have
\begin{align}
\l\Vert \frac{\mbf F^\top\mbf F}{n} \r\Vert \le M_F+\eps_2(\delta/2) \le M_F+1.
\label{eq:FF_upper}
\end{align}
Together with Lemma~\ref{lem:nonasym:H}~\ref{item:nonasym:Hhat-adjusted}, we have
\begin{align*}
\l\Vert \wh{\mbf H}^\top - \mbf J_0\mbf V_0^\top\bm\Gamma_F^{1/2} \r\Vert &\le \l(M_F + 1  \r) C_{H,1}\l\{ \eps_1(\delta/2)  + \frac1{\sqrt p} \r\} + \frac{1}{\sqrt{m_F}}\eps_2(\delta/2)\\
&\le C_{H,2}\l\{ \eps_1(\delta/2) + \eps_2(\delta/2) + \frac1{\sqrt p} \r\}.
\end{align*}
Moreover, since
\begin{align}
\l\Vert \mbf J_0\mbf V_0^\top\bm\Gamma_F^{1/2} \r\Vert \le \sqrt{M_F},
\label{eq:j0v0f}
\end{align}
we have the second claim hold.
\end{proof}

\begin{proof}[Proof of Lemma~\ref{lem:nonasym:H}~\ref{item:nonasym:Mhat-Hhat}]

By Assumption~\ref{assum:eigval}, Lemma~\ref{lem:nonasym:H}~\ref{item:nonasym:V0M0} and~\eqref{eq:M0eigval}, we have
\[
\l\Vert \l(\frac{\mbf M_\chi}{p}\r)^{-1} - \mbf M_0^{-1} \r\Vert \le \l\Vert \l(\frac{\mbf M_\chi}{p}\r)^{-1} \r\Vert \l\Vert \frac{\mbf M_\chi}{p} - \mbf M_0\r\Vert \l\Vert \mbf M_0^{-1} \r\Vert \le \frac{M_FC_\Lambda}{\alpha_{\chi,r}^2 \sqrt p }.
\]
Together with Lemma~\ref{lem:nonasym:pca}~\ref{item:pca:inverse},
\begin{align*}
\l\Vert \l(\frac{\wh{\mbf M}}p\r)^{-1} - \mbf M_0^{-1} \r\Vert &\le \l\Vert \l(\frac{\wh{\mbf M}}p\r)^{-1} - \l(\frac{\mbf M_\chi}{p}\r)^{-1} \r\Vert + \l\Vert \l(\frac{\mbf M_\chi}{p}\r)^{-1} - \mbf M_0^{-1} \r\Vert \\
&\le \frac{4}{3\alpha_{\chi,r}^2}\eps_1(\delta/2) + \frac{M_FC_\Lambda}{\alpha_{\chi,r}^2 \sqrt p }.
\end{align*}
Consequently, again by Lemmas~\ref{lem:nonasym:pca}~\ref{item:pca:inverse} and~\ref{lem:nonasym:H}~\ref{item:nonasym:Hhat-approx}, we have
\begin{align*}
&\quad\;\l\Vert \l(\frac{\wh{\mbf M}}p\r)^{-1} \wh{\mbf H}^\top - \mbf M_0^{-1} \mbf J_0\mbf V_0^\top\bm\Gamma_F^{1/2} \r\Vert \\
&\le \l\Vert \l(\frac{\wh{\mbf M}}p\r)^{-1} \r\Vert \l\Vert \wh{\mbf H}^\top - \mbf J_0\mbf V_0^\top\bm\Gamma_F^{1/2} \r\Vert + \l\Vert \l(\frac{\wh{\mbf M}}p\r)^{-1} - \mbf M_0^{-1} \r\Vert \l\Vert \mbf J_0\mbf V_0^\top\bm\Gamma_F^{1/2} \r\Vert\\
&\le \frac{4}{3\alpha_{\chi,r}}C_{H,2}\l\{ \eps_1(\delta/2) + \eps_2(\delta/2) + \frac1{\sqrt p} \r\} + \l(\frac{4}{3\alpha_{\chi,r}^2}\eps_1(\delta/2) + \frac{M_FC_\Lambda}{\alpha_{\chi,r}^2 \sqrt p } \r)\sqrt{M_F}\\
&\le \l\{\frac{4C_{H,2}}{3\alpha_{\chi,r}}+\frac{4\sqrt{M_F}}{3\alpha_{\chi,r}^2} \r\}\eps_1(\delta/2) + \frac{4C_{H,2}}{3\alpha_{\chi,r}}\eps_2(\delta/2) +  \l\{ \frac{4C_{H,2}}{3\alpha_{\chi,r}} + \frac{M_F^{3/2}C_\Lambda}{\alpha_{\chi,r}^2  } \r\}\frac{1}{\sqrt p}\\
&\le C_{H,3} \l\{\eps_1(\delta/2) + \eps_2(\delta/2) + \frac{1}{\sqrt p} \r\}.
\end{align*}
\end{proof}

\begin{proof}[Proof of Lemma~\ref{lem:nonasym:H}~\ref{item:nonasym:limit-bound}]
Finally, since $\mbf J_0$ and $\mbf V_0$ are orthogonal,
\begin{align*}
\l\Vert \mbf M_0^{-1} \mbf J_0\mbf V_0^\top\bm\Gamma_F^{1/2} \r\Vert
\le \l\Vert \mbf M_0^{-1}\r\Vert \Vert \mbf J_0\Vert \Vert \mbf V_0\Vert \l\Vert\bm\Gamma_F^{1/2}\r\Vert \le
\l\Vert \mbf M_0^{-1}\r\Vert \sqrt{M_F}.
\end{align*}
Together with~\eqref{eq:M0eigval}, we have
\[
\l\Vert \mbf M_0^{-1} \mbf J_0\mbf V_0^\top\bm\Gamma_F^{1/2} \r\Vert \le \frac{\sqrt{M_F} }{\alpha_{\chi,r}}.
\]
\end{proof}

\subsection{Gaussian approximation of the loading matrix estimation error}

\begin{proof}[Proof of Theorem~\ref{thm:vec_simul_infer}]
By the decomposition of $\sqrt{n}(\wh{\bm\lambda}_i-\wh{\mbf H}^\top\bm\lambda_i)$, for each $i\in[p]$,
\begin{align}
\sqrt{n}\l( \wh{\bm\lambda}_i - \wh{\mbf H}^\top\bm\lambda_i \r) =
& \, \l( \frac{\wh{\mbf M}}{p} \r)^{-1} \frac{(\wh{\bm\Lambda} - \bm\Lambda \mc H)^\top \bm\Lambda}{p} \frac{1}{\sqrt n} \sum_{t=1}^n \mbf F_t \xi_{it} 
\nn \\
& \, + \l( \frac{\wh{\mbf M}}{p} \r)^{-1} \frac{(\bm\Lambda \mc H)^\top}{p} \frac{1}{\sqrt n} \sum_{t=1}^n \bm\xi_t \mbf F_t^\top \bm\lambda_i 
\nn \\
& \, + \l( \frac{\wh{\mbf M}}{p} \r)^{-1} \frac{(\wh{\bm\Lambda} - \bm\Lambda \mc H)^\top}{p} \frac{1}{\sqrt n} \sum_{t=1}^n  \bm\xi_t \mbf F_t^\top \bm\lambda_i
\nn \\
& \, + \l( \frac{\wh{\mbf M}}{p} \r)^{-1} \frac{(\bm\Lambda \mc H)^\top}{p} \frac{1}{\sqrt n} \sum_{t=1}^n \bm\xi_t \xi_{it} 
\nn \\ 
& \, + \l( \frac{\wh{\mbf M}}{p} \r)^{-1} \frac{(\wh{\bm\Lambda} - \bm\Lambda \mc H)^\top}{p} \frac{1}{\sqrt n} \sum_{t=1}^n \bm\xi_t \xi_{it}
\nn \\
& \,+\l( \frac{\wh{\mbf M}}{p} \r)^{-1} \frac{(\bm\Lambda \mc H)^\top \bm\Lambda}{p} \frac{1}{\sqrt n} \sum_{t=1}^n \mbf F_t \xi_{it} 
\nn \\
=:& \,  R_{\Lambda,i,1} + R_{\Lambda,i,2} + R_{\Lambda,i,3} + R_{\Lambda,i,4} + R_{\Lambda,i,5} + R_{\Lambda,i,6}.
\label{eq:decomp_T}
\end{align}
We consider the event $\mc E_\Lambda(\delta)$ defined in~\eqref{eq:event:joint:Lambda} below, which holds with probability at least $1-\delta$.
On this event, we have 
\begin{align}
&\quad\; \max_{i\in[p]} \left\vert \sqrt{n}(\wh{\bm\lambda}_i-\wh{\mbf H}^\top\bm\lambda_i) - \mbf J_0 \mbf V_0^\top \bm\Gamma_F^{-1/2} \left( \frac{1}{\sqrt{n}}\sum_{t=1}^n \mbf F_t \xi_{it} \right) \right\vert_\infty \nonumber\\
&\le
\max_{i\in[p]} \left| R_{\Lambda,i,6} - \mbf J_0 \mbf V_0^\top \bm\Gamma_F^{-1/2} \left( \frac{1}{\sqrt{n}}\sum_{t=1}^n \mbf F_t \xi_{it} \right) \right\vert_2
+ \sum_{\ell=1}^5 \max_{i\in[p]} \vert R_{\Lambda,i,\ell}\vert_2 \nonumber\\
&\le C_{H,1} \sqrt{n}\,\eps_4(\delta/7)\l(\eps_1(\delta/7) + \frac{1}{\sqrt{p}} \r)\nonumber\\
&\qquad + 2C_1 \sqrt{n}\, \eps_1(\delta/7)\eps_4(\delta/7) \nonumber\\
&\qquad + C_2 \sqrt{n}\, \eps_5(\delta/7)\nonumber\\
&\qquad + C_4 \sqrt{n}\l( \eps_7(\delta/7)  + \frac{1}{p} \r)\nonumber\\
&\qquad + C_5\sqrt{n}\,\eps_1(\delta/7)\l(\eps_3(\delta/7) + \frac{1}{\sqrt p} \r)
=: \eps_{\Lambda,n,p}(\delta/7),
\label{eq:T_all_1}
\end{align}
where we used the bounds established in Lemmas~\ref{lem:T2}, \ref{lem:T3}, \ref{lem:T4}, \ref{lem:T5}, \ref{lem:T6} and~\ref{lem:T1}.
Substituting~\eqref{eq:event:X}, \eqref{eq:event:F}, \eqref{eq:event:xi}, \eqref{eq:event:Fxi}, \eqref{eq:event:F_xi_lam}, \eqref{eq:event:xi_lam} and~\eqref{eq:event:lam_xixi} into $\eps_{\Lambda,n,p}(\delta/7)$, we have
\begin{align}
\eps_{\Lambda,n,p}(\delta/7) \lesssim \frac{\log(4(p+r)^2/\delta)}{n^{1/2}} + \frac{p^{4/q}\log^4(pn)}{n^{3/2-4/q}} \delta^{-4/q} + \frac{n^{1/2}}{p}.
\label{eq:loading:eps}
\end{align}

With $\bm\eta_{\Lambda,t}$ defined in~\eqref{eq:eta_t} and $\bm\eta_{\Lambda,it}\in\R^r$ denoting its $i$-th block of length $r$, noting that $\mbf J_0^2 = \mbf I_r$ and multiplication by $\mbf J_0$ leaves the $\ell_\infty$-norm unchanged, we re-write~\eqref{eq:T_all_1} as
\begin{align}
&\quad\;\max_{i\in[p]}\l\vert \sqrt{n}\, \mbf J_0 \l( \wh{\bm\lambda}_i- \wh{\mbf H}^\top\bm\lambda_i\r) - \frac{1}{\sqrt{n}}\sum_{t=1}^n \bm\eta_{\Lambda,it} \r\vert_\infty 
\le \eps_{\Lambda,n,p}(\delta/7).
\label{eq:Lam-eta}
\end{align}

For every $z\ge 0$, we have
\begin{align*}
&\quad\; \l\{ \l\vert \frac{1}{\sqrt{n}}\sum_{t=1}^n \bm\eta_{\Lambda,t} \r\vert_\infty \le z-\eps_{\Lambda,n,p}(\delta/7) \r\}\\
&\qquad\qquad\cap
\l\{ \max_{i\in[p]}\l\vert \sqrt{n}\, \mbf J_0 \l( \wh{\bm\lambda}_i- \wh{\mbf H}^\top\bm\lambda_i\r) - \frac{1}{\sqrt{n}}\sum_{t=1}^n \bm\eta_{\Lambda,it} \r\vert_\infty  \le \eps_{\Lambda,n,p}(\delta/7)
\r\}\\
&\subset \left\{ \sqrt{n}\max_{i\in[p]}\vert \wh{\bm\lambda}_i- \wh{\mbf H}^\top\bm\lambda_i\vert_\infty \le z \right\},
\end{align*}
while
\begin{align*}
&\quad\; \l\{
\sqrt{n}\max_{i\in[p]}\vert \wh{\bm\lambda}_i- \wh{\mbf H}^\top\bm\lambda_i\vert_\infty\le z
\r\}\\
&\qquad\qquad\cap
\l\{
\max_{i\in[p]}\l\vert \sqrt{n}\, \mbf J_0 \l( \wh{\bm\lambda}_i- \wh{\mbf H}^\top\bm\lambda_i\r) - \frac{1}{\sqrt{n}}\sum_{t=1}^n \bm\eta_{\Lambda,it} \r\vert_\infty \le \eps_{\Lambda,n,p}(\delta/7)
\r\}\\
&\subset \l\{ \l\vert \frac{1}{\sqrt{n}}\sum_{t=1}^n \bm\eta_{\Lambda,t} \r\vert_\infty \le z+\eps_{\Lambda,n,p}(\delta/7) \r\}.
\end{align*}
This gives
\begin{align}
&\quad\;\p\l( \l\vert \frac{1}{\sqrt{n}}\sum_{t=1}^n \bm\eta_{\Lambda,t} \r\vert_\infty \le z-\eps_{\Lambda,n,p}(\delta/7) \r)\nonumber\\
&\qquad-
\p\l(\max_{i\in[p]}\l\vert \sqrt{n}\, \mbf J_0 \l( \wh{\bm\lambda}_i- \wh{\mbf H}^\top\bm\lambda_i\r) - \frac{1}{\sqrt{n}}\sum_{t=1}^n \bm\eta_{\Lambda,it} \r\vert_\infty>\eps_{\Lambda,n,p}(\delta/7) \r) \nonumber\\
&\le
\p\left( \sqrt{n}\max_{i\in[p]}\vert \wh{\bm\lambda}_i- \wh{\mbf H}^\top\bm\lambda_i\vert_\infty \le z\right)\nonumber\\
&\le
\p\l( \l\vert \frac{1}{\sqrt{n}}\sum_{t=1}^n \bm\eta_{\Lambda,t} \r\vert_\infty \le z+\eps_{\Lambda,n,p}(\delta/7) \r)\nonumber\\
&\qquad +
\p\l(\max_{i\in[p]}\l\vert \sqrt{n}\, \mbf J_0 \l( \wh{\bm\lambda}_i- \wh{\mbf H}^\top\bm\lambda_i\r) - \frac{1}{\sqrt{n}}\sum_{t=1}^n \bm\eta_{\Lambda,it} \r\vert_\infty > \eps_{\Lambda,n,p}(\delta/7)\r).\nonumber
\end{align}

Therefore, combining the preceding lower and upper bounds with the Gaussian approximation result in Lemma~\ref{lem:gauss_approx:lam}, there exists a Gaussian vector $\bm\zeta_\Lambda \sim \mc N_{pr}(0,\bm\Theta_\Lambda)$ with $\bm\Theta_\Lambda$ defined in Assumption~\ref{assum:lrv} such that
\begin{align}
&\quad\; \sup_{z\ge 0}\l\vert \p\l( \sqrt{n}\max_{i\in[p]}\vert \wh{\bm\lambda}_i- \wh{\mbf H}^\top\bm\lambda_i\vert_\infty \le z \r)
-
\p\l( \vert \bm\zeta_\Lambda \vert_\infty \le z \r) \r\vert \nonumber\\
& \le \sup_{z\ge 0} \l\vert \p\l( \l\vert \frac{1}{\sqrt{n}}\sum_{t=1}^n \bm\eta_{\Lambda,t} \r\vert_\infty \le z \r) - \p\left(\vert \bm\zeta_\Lambda \vert_\infty \le z\right) \r\vert \nonumber\\
&\quad + \sup_{z\ge 0} \l\vert \p\l( \vert\bm\zeta_\Lambda \vert_\infty \le z+ \eps_{\Lambda,n,p}(\delta/7) \r)
-
\p\l( \vert \bm\zeta_\Lambda \vert _\infty \le z-\eps_{\Lambda,n,p}(\delta/7) \r) \r\vert \nonumber\\
& \quad + \p\l(\max_{i\in[p]}\l\vert \sqrt{n}\, \mbf J_0 \l( \wh{\bm\lambda}_i- \wh{\mbf H}^\top\bm\lambda_i\r) - \frac{1}{\sqrt{n}}\sum_{t=1}^n \bm\eta_{\Lambda,it} \r\vert_\infty > \eps_{\Lambda,n,p}(\delta/7) \r)\nonumber\\
&\le \rho_{\Lambda,n} + \delta + \sup_{z\ge 0} \l\vert \p\l( \vert\bm\zeta_\Lambda \vert_\infty \le z+ \eps_{\Lambda,n,p}(\delta/7) \r)
-
\p\l( \vert \bm\zeta_\Lambda \vert _\infty \le z-\eps_{\Lambda,n,p}(\delta/7) \r) \r\vert ,
\label{eq:Thm_all}
\end{align}
where $\rho_{\Lambda,n}$ is defined in Lemma~\ref{lem:gauss_approx:lam}.

By Lemma~\ref{lem:anti-concen}, we have
\begin{align}
&\quad\;\sup_{z\ge 0} \l\vert \p\l( \vert\bm\zeta_\Lambda \vert_\infty \le z+\eps_{\Lambda,n,p}(\delta/7) \r)
-
\p\l( \vert \bm\zeta_\Lambda \vert _\infty \le z-\eps_{\Lambda,n,p}(\delta/7) \r) \r\vert \nn \\
&\le 2 C_{\zeta_\Lambda}\sqrt{\log(pr)} \eps_{\Lambda,n,p}(\delta/7).
\label{eq:lam-anti}
\end{align}

Substituting~\eqref{eq:lam-anti} and~\eqref{eq:loading:eps} into~\eqref{eq:Thm_all}, by Lemma~\ref{lem:gauss_approx:lam}, for every $\delta\in(0,1)$, we have
\begin{align}
&\quad\; \sup_{z\ge 0}\l\vert \p\l( \sqrt{n}\max_{i\in[p]}\vert \wh{\bm\lambda}_i- \wh{\mbf H}^\top\bm\lambda_i\vert_\infty \le z \r)
-
\p\l( \vert \bm\zeta_\Lambda \vert_\infty \le z \r) \r\vert \nonumber\\
&\le \rho_{\Lambda,n} + \delta +2 C_{\zeta_\Lambda}\sqrt{\log(pr)} \eps_{\Lambda,n,p}(\delta/7) \nn\\
&\lesssim \l\{\frac{(pr)\log^{3q/4}(pnr)}{n^{q/4-1}}  \r\}^{2/(q+2)} + n^{-\kappa/(11\kappa + 3)}\log^{(9\kappa+2)/(11\kappa + 3)}(pnr)+ \delta \nn \\
&\qquad  + \sqrt{\log(pr)}\frac{\log(4(p+r)^2/\delta)}{n^{1/2}} + \sqrt{\log(pr)}\frac{p^{4/q}\log^4(pn)}{n^{3/2-4/q}} \delta^{-4/q} + \sqrt{\log(pr)}\frac{n^{1/2}}{p} \nn\\
&\lesssim \l\{\frac{p\log^{3q/4}(pn)}{n^{q/4-1}}  \r\}^{2/(q+2)} + n^{-\kappa/(11\kappa + 3)}\log^{(9\kappa+2)/(11\kappa + 3)}(pn)+ \delta \nn \\
&\qquad + \frac{n^{1/2}\log^{1/2}(pn)}{p} + \frac{\log^{1/2}(pn)}{n^{1/2}} \log(4p^2/\delta) + \frac{p^{4/q}\log^{9/2}(pn)}{n^{3/2-4/q}} \delta^{-4/q}.\label{eq:loading:1}
\end{align}

Balancing the terms involving $\delta$ in~\eqref{eq:loading:1}, we take 
\begin{align}
\delta = \frac{\log^{1/2}(pn)}{n^{1/2}} \ \vee\ \l\{\frac{p^{4/q}\log^{9/2}(pn)}{n^{3/2-4/q}}  \r\}^{q/(q+4)}.
\label{eq:loading:delta}
\end{align}
Then~\eqref{eq:loading:1} can be simplified as 
\begin{align}
&\quad\; \sup_{z\ge 0}\l\vert \p\l( \sqrt{n}\max_{i\in[p]}\vert \wh{\bm\lambda}_i- \wh{\mbf H}^\top\bm\lambda_i\vert_\infty \le z \r)
-
\p\l( \vert \bm\zeta_\Lambda \vert_\infty \le z \r) \r\vert \nonumber\\
&\lesssim \l\{\frac{p\log^{3q/4}(pn)}{n^{q/4-1}}  \r\}^{2/(q+2)} + \frac{\log^{(9\kappa+2)/(11\kappa + 3)}(pn)}{n^{\kappa/(11\kappa + 3)}}  + \frac{n^{1/2}\log^{1/2}(pn)}{p}.\nn
\end{align}

Finally, under Assumption~\ref{assum:dim}, 
we have
\begin{align*}
\sup_{z\ge 0}\l\vert \p\l(\sqrt{n}\max_{i\in[p]}\vert \wh{\bm\lambda}_i- \wh{\mbf H}^\top\bm\lambda_i\vert_\infty \le z \r) -
\p\l( \vert \bm\zeta_\Lambda \vert_\infty \le z \r) \r\vert \to 0.
\end{align*}
\end{proof}

\subsubsection{Supporting lemmas}
\label{app:suplem:thm1}

\begin{lemma}
\label{lem:lam_xixi:concentration}
Suppose that Assumptions~\ref{assum:common}, \ref{assum:idio} and~\ref{assum:indep} hold. Define
\begin{align}
&\mc E_7(\delta) = \l\{\max_{i\in[p]}\l\vert \frac{\bm\Lambda^\top}{p} \l( \frac{\bm\Xi^\top\bm\Xi}{n}-\bm\Gamma_\xi\r) \mbf e_i \r\vert_2 \le  \eps_7(\delta)\r\}, \text{\ where} \label{eq:event:lam_xixi} \\
&\eps_7(\delta) = C_{\Lambda\xi}^* \sqrt{\frac{r}{p}}\l\{ \sqrt{\frac{\log(4(p+r)^2/\delta)}{n}} + \log^2(p+r) n^{2/q_\xi-1}\l(\frac{4(p+r)}{\delta}\r)^{2/q_\xi}\r\},
\nonumber
\end{align}
for some constant $C_{\Lambda\xi}^* > 0$ independent of $n$, $p$ and $\delta$.
Then for every $\delta\in(0,1)$, we have
\[
\p\l(\mc E_7(\delta)  \r) \ge 1-\delta.
\]
\end{lemma}

\begin{proof}[Proof of Lemma~\ref{lem:lam_xixi:concentration}]
Let $\mbf W_t = [(p^{-1/2}\bm\Lambda^\top\bm\xi_t)^\top, \bm\xi_t^\top]^\top \in\R^{p+r}$. By Assumption~\ref{assum:idio}~\ref{assum:idio:fdm}, \eqref{eq:weighted:concen:fdm}, \eqref{eq:weighted:concen:fdm:2} and~\eqref{eq:Sigma_upper}, we have
\[
\max_{\ell\in[p+r]} \l\Vert W_{\ell\cdot} \r\Vert_{4,\kappa_\xi} \le K_\xi\sqrt{M_\Lambda^2 + 2C_\Lambda},
\]
and
\begin{align}
\l\Vert \l\vert \mbf W_{\cdot} \r\vert_\infty\r\Vert_{q_\xi,\kappa_\xi}& \le 
\l\Vert \l\vert \frac{ \bm\Lambda^\top\bm\xi_\cdot }{\sqrt p} \r\vert_\infty\r\Vert_{q_\xi,\kappa_\xi} + \Vert \vert \bm\xi_\cdot \vert_\infty \Vert_{q_\xi,\kappa_\xi}\nn  \\
&\le rK_\xi\sqrt{M_\Lambda^2 + 2C_\Lambda} + p^{1/q_\xi}K_\xi \le (p+r)^{1/q_\xi} K_\xi\l(r\sqrt{M_\Lambda^2 + 2C_\Lambda} + 1\r).\nn
\end{align}
Applying Lemma~\ref{lem:thm6.4:ZW} to $\{\mbf W_t\}$ with $d=p+r$ yields
\begin{align*}
&\quad\;\l\vert \frac1n\sum_{t=1}^n \mbf W_t \mbf W_t^\top - \E\l(\mbf W_t \mbf W_t^\top \r) \r\vert_\infty \\
&\le C_{\Lambda\xi}\l[K_\xi\l(r\sqrt{M_\Lambda^2 + 2C_\Lambda} + 1\r)\r]^2\\
&\qquad\times \l\{ \sqrt{\frac{\log(4(p+r)^2/\delta)}{n}} + \log^2(p+r) n^{2/q_\xi-1}\l(\frac{4(p+r)}{\delta}\r)^{2/q_\xi}\r\}\\
&=: C_{\Lambda\xi}^*\l\{ \sqrt{\frac{\log(4(p+r)^2/\delta)}{n}} + \log^2(p+r) n^{2/q_\xi-1}\l(\frac{4(p+r)}{\delta}\r)^{2/q_\xi}\r\},
\end{align*}
with probability greater than $1-\delta$.
The upper-right $r\times p$ block of the above equation is 
\[
\frac1n \sum_{t=1}^n \l[\frac{\bm\Lambda^\top \bm\xi_t}{\sqrt{p}}\bm\xi_t^\top - \E\l(\frac{\bm\Lambda^\top \bm\xi_t}{\sqrt{p}}\bm\xi_t^\top \r) \r]= \frac{\bm\Lambda^\top}{\sqrt{p}}\l(\frac{\bm\Xi^\top\bm\Xi}{n} - \bm\Gamma_\xi \r).
\]
Consequently,
\begin{align*}
&\quad\;\max_{i\in[p]} \l\vert \frac{\bm\Lambda^\top}{p} \l( \frac{\bm\Xi^\top\bm\Xi}{n}-\bm\Gamma_\xi\r) \mbf e_i \r\vert_2 \\
&\le \sqrt{\frac{r}{p}}\l\vert \frac1n\sum_{t=1}^n \mbf W_t \mbf W_t^\top - \E\l(\mbf W_t \mbf W_t^\top \r) \r\vert_\infty \\
&\le C_W^*\sqrt{\frac{r}{p}}\l\{ \sqrt{\frac{\log(4(p+r)^2/\delta)}{n}} + \log^2(p+r) n^{2/q_\xi-1}\l(\frac{4(p+r)}{\delta}\r)^{2/q_\xi}\r\},
\end{align*}
with probability greater than $1-\delta$.
\end{proof}

Throughout this section, we assume that $q = \min(q_F, q_\xi)$ and that $\kappa = \min(\kappa_F, \kappa_\xi)$, with $q_F$, $\kappa_F$, $q_\xi$ and $\kappa_\xi$ are specified in Assumption~\ref{assum:common}~\ref{assum:common:fdm} and Assumption~\ref{assum:idio}~\ref{assum:idio:fdm}. By Assumption~\ref{assum:common}~\ref{assum:common:fdm} and Assumption~\ref{assum:idio}~\ref{assum:idio:fdm}, we have $\kappa > 1/2-1/q$.

For $\delta\in(0,1)$, we work on the joint event in Lemmas~\ref{lem:T2}, \ref{lem:T3}, \ref{lem:T4}, \ref{lem:T5}, \ref{lem:T6} and~\ref{lem:T1}, namely,
\begin{align}
\mc E_\Lambda(\delta) = \bigcap_{i\in[7]}\mc E_i(\delta/7).
\label{eq:event:joint:Lambda}
\end{align}
The events $\mc E_i(\delta/7), i\in[7]$, are defined in~\eqref{eq:event:X}, \eqref{eq:event:F}, \eqref{eq:event:xi}, \eqref{eq:event:Fxi}, \eqref{eq:event:F_xi_lam}, \eqref{eq:event:xi_lam} and~\eqref{eq:event:lam_xixi}, respectively. Note that Lemma~\ref{lem:gauss_approx:lam} does not require these events.
It suffices to consider $n$ and $p$ for which the RHS of Theorem~\ref{thm:vec_simul_infer} is smaller than a sufficiently small fixed constant, since the distributional distance is bounded by one. For the choice of $\delta$ in~\eqref{eq:loading:delta}, we have $\sqrt{n\log(pn)}[n^{2/q-1}p^{2/q}\log^2(pn)\delta^{-2/q}]^2 \le \delta$. Moreover, $\log(p/\delta) = O(\log(n))$. It follows that~\eqref{eq:pca:small_error_3} of Lemma~\ref{prop:nonasym:loading}, \eqref{eq:pca:small_error_1} of Lemma~\ref{lem:pca:eigenvectors} and~\eqref{eq:pca:small_error_2} of Lemma~\ref{lem:nonasym:H} hold at level $\delta/7$ for all sufficiently large $n$ and $p$.

\begin{lemma}[Nazarov’s inequality; Lemma~A.1 of \cite{chernozhukov2017central}]
\label{lem:anti-concen}
Let $\bm\zeta = (\zeta_1,\ldots, \zeta_p)^\top \in\R^p$ be a centred
Gaussian random vector such that $\E\l( \zeta_i^2\r) \ge K_\zeta$ for $i\in[p]$ and some constant $K_\zeta > 0$. Then for every $z \in \R$ and $a > 0$
\[
\l\vert \p\l(\l\vert \bm\zeta \r\vert_\infty \le z+a\r) - \p\l(\l\vert \bm\zeta \r\vert_\infty \le z\r) \r\vert \le aC_\zeta \sqrt{[1\vee \log(p)]}
\]
where $C_\zeta > 0$ is a constant that depends only on $K_\zeta$.
\end{lemma}

\begin{lemma}
\label{lem:T2}
Suppose that Assumptions~\ref{assum:common}, \ref{assum:idio}, \ref{assum:indep} and~\ref{assum:eigval} hold.
For $\delta\in(0,1)$, we work on the joint event $\mc E_\Lambda(\delta) $ as defined in~\eqref{eq:event:joint:Lambda}, and further we suppose that~\eqref{eq:pca:small_error_3} of Lemma~\ref{prop:nonasym:loading}, \eqref{eq:pca:small_error_1} of Lemma~\ref{lem:pca:eigenvectors} and~\eqref{eq:pca:small_error_2} of Lemma~\ref{lem:nonasym:H} hold with probability level $\delta/7$. 
Let
\[
C_1 = \frac{4M_\Lambda}{3\alpha_{\chi,r}} \l\{ \frac{ 2\sqrt{2r\beta_{\chi,1}} }{ \min_{j\in[r]} \l(\alpha_{\chi,j}-\beta_{\chi,j+1} \r)} + \sqrt{\frac{r}{\alpha_{\chi,r}}} \r\},
\]
which is independent of $n$, $p$ and $\delta$.
Then we have
\[
\max_{i\in[p]} \l\vert R_{\Lambda,i,1} \r\vert_2 \le C_1 \sqrt{n}\, \eps_1(\delta/7)\eps_4(\delta/7).
\]
\end{lemma}

\begin{proof}[Proof of Lemma~\ref{lem:T2}]
Recalling the definition of $R_{\Lambda,i,1}$ in~\eqref{eq:decomp_T}, by Assumption~\ref{assum:common}~\ref{assum:common:loading}, Lemmas~\ref{lem:Fxi:concentration}~\ref{item:concen:Fxi}, \ref{lem:nonasym:pca}~\ref{item:pca:inverse} and Proposition~\ref{prop:nonasymp:curly_H}, we have
\begin{align*}
\max_{i\in[p]}\l\vert R_{\Lambda,i,1} \r\vert_2 &= \max_{i\in[p]}\l\vert \l( \frac{\wh{\mbf M}}{p} \r)^{-1} \frac{(\wh{\bm\Lambda} - \bm\Lambda \mc H)^\top \bm\Lambda}{p} \frac{1}{\sqrt n} \sum_{t=1}^n \mbf F_t \xi_{it}\r\vert_2\\
&\le  \l\Vert \l( \frac{\wh{\mbf M}}{p} \r)^{-1} \r\Vert \l\vert \frac{\wh{\bm\Lambda} - \bm\Lambda \mc H}{\sqrt p} \r\vert_2 \l\Vert \frac{ \bm\Lambda}{\sqrt{p}} \r\Vert \max_{i\in[p]}\l\vert\frac{1}{\sqrt n} \sum_{t=1}^n \mbf F_t \xi_{it}\r\vert_2\\
&\le \frac{4M_\Lambda}{3\alpha_{\chi,r}} \l\{ \frac{ 2\sqrt{2r\beta_{\chi,1}} }{ \min_{j\in[r]} \l(\alpha_{\chi,j}-\beta_{\chi,j+1} \r)} + \sqrt{\frac{r}{\alpha_{\chi,r}}} \r\} \sqrt{n}\, \eps_1(\delta/7)\eps_4(\delta/7).
\end{align*}
\end{proof}

\begin{lemma}
\label{lem:T3}
Suppose all the conditions in Lemma~\ref{lem:T2} hold. Let 
\[
C_2 = \frac{4M_\Lambda\sqrt{M_F}}{3\alpha_{\chi,r}},
\]
independent of $n$, $p$ and $\delta$.
Then we have
\[
\max_{i\in[p]} \l\vert R_{\Lambda,i,2} \r\vert_2 \le C_2 \sqrt{n}\, \eps_5(\delta/7).
\]
\end{lemma}

\begin{proof}[Proof of Lemma~\ref{lem:T3}]
Recalling the definition of $R_{\Lambda,i,2}$ in~\eqref{eq:decomp_T}, by Assumption~\ref{assum:common}~\ref{assum:common:loading}, Lemmas~\ref{lem:weighted:concentration}~\ref{item:weighted:concen:F_xi_lam}, \ref{lem:nonasym:pca}~\ref{item:pca:inverse} and~\ref{lem:nonasym:H}~\ref{item:nonasym:H-pop-bound}
\begin{align*}
\max_{i\in[p]} \l\vert R_{\Lambda,i,2} \r\vert_2 &=\max_{i\in[p]} \l\vert\l( \frac{\wh{\mbf M}}{p} \r)^{-1} \frac{(\bm\Lambda \mc H)^\top}{p} \frac{1}{\sqrt n} \sum_{t=1}^n \bm\xi_t \mbf F_t^\top \bm\lambda_i \r\vert\\
&=\max_{i\in[p]} \l\vert \sqrt{n}\l( \frac{\wh{\mbf M}}{p} \r)^{-1} \mc H^\top \l(\frac{1}{pn} \sum_{t=1}^n \mbf F_t \bm\xi_t^\top \bm\Lambda \r)^\top \bm\lambda_i\r\vert\\
&\le \sqrt{n}\l\Vert \l( \frac{\wh{\mbf M}}{p} \r)^{-1} \r\Vert \l\Vert \mc H \r\Vert \l\Vert \frac{1}{pn} \sum_{t=1}^n \mbf F_t \bm\xi_t^\top \bm\Lambda  \r\Vert \max_{i\in[p]} \vert \bm\lambda_i \vert_2\\
&\le \frac{4M_\Lambda\sqrt{M_F}}{3\alpha_{\chi,r}} \sqrt{n}\, \eps_5(\delta/7).
\end{align*}
\end{proof}

\begin{lemma}
\label{lem:T4}
Suppose that all the conditions in Lemma~\ref{lem:T2} hold, and with $C_1$ defined in Lemma~\ref{lem:T2}, we have the following statement hold
\[
\max_{i\in[p]} \l\vert R_{\Lambda,i,3} \r\vert_2 \le C_1 \sqrt{n}\,\eps_1(\delta/7) \eps_4(\delta/7).
\]
\end{lemma}

\begin{proof}[Proof of Lemma~\ref{lem:T4}]
By the definition of $R_{\Lambda,i,3}$ in~\eqref{eq:decomp_T}, together with Assumption~\ref{assum:common}~\ref{assum:common:loading}, Lemmas~\ref{lem:Fxi:concentration}~\ref{item:concen:Fxi}, \ref{lem:nonasym:pca}~\ref{item:pca:inverse} and Proposition~\ref{prop:nonasymp:curly_H},
\begin{align*}
\max_{i\in[p]} \l\vert R_{\Lambda,i,3} \r\vert_2  &= \max_{i\in[p]} \l\vert \l( \frac{\wh{\mbf M}}{p} \r)^{-1} \frac{(\wh{\bm\Lambda} - \bm\Lambda \mc H)^\top}{p} \frac{1}{\sqrt n} \sum_{t=1}^n  \bm\xi_t \mbf F_t^\top \bm\lambda_i\r\vert_2\\
&\le \l\Vert\l( \frac{\wh{\mbf M}}{p} \r)^{-1} \r\Vert \l\vert \frac{\wh{\bm\Lambda} - \bm\Lambda \mc H}{\sqrt p}  \r\vert_2 \frac{\sqrt n}{\sqrt{p}} \l(\sum_{i=1}^p\l\vert \frac{1}n \sum_{t=1}^n   \mbf F_t \xi_{it}\r\vert_2^2\r)^{1/2} \max_{i\in[p]}  \vert \bm\lambda_i \vert_2\\
&\le \frac{4M_\Lambda}{3\alpha_{\chi,r}} \l\{ \frac{ 2\sqrt{2r\beta_{\chi,1}} }{ \min_{j\in[r]} \l(\alpha_{\chi,j}-\beta_{\chi,j+1} \r)} + \sqrt{\frac{r}{\alpha_{\chi,r}}} \r\} \sqrt{n}\,\eps_1(\delta/7) \eps_4(\delta/7) .
\end{align*}
\end{proof}

\begin{lemma}
\label{lem:T5}
Suppose all the conditions in Lemma~\ref{lem:T2} hold. Let 
\[
C_4 =  \frac{4\sqrt{M_F}}{3\alpha_{\chi,r}} \cdot \max\l\{ 1, M_\Lambda\l(M_\xi + K_\xi^2 \r)\r\},
\]
independent of $n$, $p$ and $\delta$. Then we have
\[
\max_{i\in[p]} \l\vert R_{\Lambda,i,4} \r\vert_2 \le C_4 \sqrt{n}\l( \eps_7(\delta/7)  + \frac{1}{p} \r).
\]
\end{lemma}

\begin{proof}[Proof of Lemma~\ref{lem:T5}]
By the definition of $R_{\Lambda,i,4}$ in~\eqref{eq:decomp_T}, together with Assumption~\ref{assum:common}~\ref{assum:common:loading}, Lemmas~\ref{lem:lam_xixi:concentration}, \ref{lem:nonasym:pca}~\ref{item:pca:inverse}, \ref{lem:nonasym:H}~\ref{item:nonasym:H-pop-bound} and~\eqref{eq:Exixi}, we have
\begin{align*}
\max_{i\in[p]} \l\vert R_{\Lambda,i,4} \r\vert_2 &= \max_{i\in[p]} \l\vert\l( \frac{\wh{\mbf M}}{p} \r)^{-1} \frac{(\bm\Lambda \mc H)^\top}{p} \frac{1}{\sqrt n} \sum_{t=1}^n \bm\xi_t \xi_{it} \r\vert_2\\
&\le \l\Vert\l( \frac{\wh{\mbf M}}{p} \r)^{-1} \r\Vert \Vert \mc H\Vert \sqrt{n} \l(\max_{i\in[p]} \l\vert \frac{\bm\Lambda^\top}{p} \l( \frac{\bm\Xi^\top\bm\Xi}{n}-\bm\Gamma_\xi\r) \mbf e_i  \r\vert_2 + \max_{i\in[p]} \l\vert \frac{\bm\Lambda^\top \bm\Gamma_\xi \mbf e_i}{p}\r\vert_2\r)\\
&\le \frac{4\sqrt{M_F}}{3\alpha_{\chi,r}}  \sqrt{n} \l(\eps_7(\delta/7) + \frac{M_\Lambda (M_\xi + K_\xi^2)}{p} \r)\\
&\le \frac{4\sqrt{M_F}}{3\alpha_{\chi,r}}  \sqrt{n}\, \eps_7(\delta/7)  + \frac{4M_\Lambda\sqrt{M_F}}{3\alpha_{\chi,r}} \l(M_\xi + K_\xi^2 \r) \frac{\sqrt{n}}{p}.
\end{align*}
\end{proof}

\begin{lemma}
\label{lem:T6}
Suppose all the conditions in Lemma~\ref{lem:T2} hold. Let
\[
C_5 = \frac{4}{3\alpha_{\chi,r}} \l\{ \frac{ 2\sqrt{2r\beta_{\chi,1}} }{ \min_{j\in[r]} \l(\alpha_{\chi,j}-\beta_{\chi,j+1} \r)} + \sqrt{\frac{r}{\alpha_{\chi,r}}} \r\} \max\l(1,M_\xi + K_\xi^2 \r),
\]
which is independent of $n$, $p$ and $\delta$. Then we have
\begin{align*}
\max_{i\in[p]} \l\vert R_{\Lambda,i,5} \r\vert_2 \le C_5\sqrt{n}\,\eps_1(\delta/7)\l(\eps_3(\delta/7) + \frac{1}{\sqrt p} \r).
\end{align*}
\end{lemma}

\begin{proof}[Proof of Lemma~\ref{lem:T6}]
Recalling that the definition of $R_{\Lambda,i,5}$ in~\eqref{eq:decomp_T}, by Lemmas~\ref{lem:Fxi:concentration}~\ref{item:concen:xi}, \ref{lem:nonasym:pca}~\ref{item:pca:inverse}, Proposition~\ref{prop:nonasymp:curly_H} and~\eqref{eq:Exixi}, we have
\begin{align*}
\max_{i\in[p]} \l\vert R_{\Lambda,i,5} \r\vert_2 & = \max_{i\in[p]} \l\vert \l( \frac{\wh{\mbf M}}{p} \r)^{-1} \frac{(\wh{\bm\Lambda} - \bm\Lambda \mc H)^\top}{p} \frac{1}{\sqrt n} \sum_{t=1}^n \bm\xi_t \xi_{it} \r\vert_2\\
&\le \l\Vert \l( \frac{\wh{\mbf M}}{p} \r)^{-1} \r\Vert \l\vert \frac{\wh{\bm\Lambda} - \bm\Lambda \mc H}{\sqrt p} \r\vert_2 \sqrt{\frac np}
\max_{i\in[p]}
\l\vert\frac1n\sum_{t=1}^n\bm\xi_t\xi_{it}\r\vert_2\\
&\le \frac{4}{3\alpha_{\chi,r}} \l\{ \frac{ 2\sqrt{2r\beta_{\chi,1}} }{ \min_{j\in[r]} \l(\alpha_{\chi,j}-\beta_{\chi,j+1} \r)} + \sqrt{\frac{r}{\alpha_{\chi,r}}} \r\} \sqrt{\frac np}\,\eps_1(\delta/7)\\
&\qquad\qquad\qquad\cdot\l( \max_{i\in[p]}  \l\vert \l(\wh{\bm\Gamma}_\xi - \bm\Gamma_\xi \r)\mbf e_i  \r\vert_2 + \max_{i\in[p]} \l\vert \bm\Gamma_\xi \mbf e_i  \r\vert_2\r)\\
&\le \frac{4}{3\alpha_{\chi,r}} \l\{ \frac{ 2\sqrt{2r\beta_{\chi,1}} }{ \min_{j\in[r]} \l(\alpha_{\chi,j}-\beta_{\chi,j+1} \r)} + \sqrt{\frac{r}{\alpha_{\chi,r}}} \r\} \sqrt{\frac np}\,\eps_1(\delta/7)\\
&\qquad\qquad\qquad\cdot\l(\sqrt{p}\eps_3(\delta/7)  + {M_\xi + K_\xi^2 } \r)\\
&\le \frac{4}{3\alpha_{\chi,r}} \l\{ \frac{ 2\sqrt{2r\beta_{\chi,1}} }{ \min_{j\in[r]} \l(\alpha_{\chi,j}-\beta_{\chi,j+1} \r)} + \sqrt{\frac{r}{\alpha_{\chi,r}}} \r\} \sqrt{n}\,\eps_1(\delta/7)\eps_3(\delta/7)\\
&\qquad + \frac{4}{3\alpha_{\chi,r}} \l\{ \frac{ 2\sqrt{2r\beta_{\chi,1}} }{ \min_{j\in[r]} \l(\alpha_{\chi,j}-\beta_{\chi,j+1} \r)} + \sqrt{\frac{r}{\alpha_{\chi,r}}} \r\} \l(M_\xi + K_\xi^2 \r)\sqrt{\frac{{n}}{{p}} }\,\eps_1(\delta/7).
\end{align*}
\end{proof}

\begin{lemma}
\label{lem:T1}
Suppose all the conditions in Lemma~\ref{lem:T2} hold, and recall $C_{H,1}$ defined in Lemma~\ref{lem:nonasym:H}~\ref{item:nonasym:Hhat-adjusted}. Then we have the following statement hold
\[
\max_{i\in[p]} \left\vert R_{\Lambda,i,6} - \mbf J_0 \mbf V_0^\top \bm\Gamma_F^{-1/2} \left( \frac{1}{\sqrt{n}}\sum_{t=1}^n \mbf F_t \xi_{it} \right) \right\vert_2 \le  C_{H,1} \sqrt{n}\,\eps_4(\delta/7)\l(\eps_1(\delta/7) + \frac{1}{\sqrt{p}} \r).
\]
\end{lemma}

\begin{proof}[Proof of Lemma~\ref{lem:T1}]
Recalling from~\eqref{eq:decomp_T} that
\[
R_{\Lambda,i,6} = \wh{\mbf H}^\top \left(\frac{\mbf F^\top \mbf F}{n}\right)^{-1} \left( \frac{1}{\sqrt{n}}\sum_{t=1}^n \mbf F_t \xi_{it} \right),
\]
by Lemmas~\ref{lem:Fxi:concentration}~\ref{item:concen:Fxi} and \ref{lem:nonasym:H}~\ref{item:nonasym:Hhat-adjusted}, we have
\begin{align}
&\quad\; \max_{i\in[p]} \left\vert R_{\Lambda,i,6} - \mbf J_0 \mbf V_0^\top \bm\Gamma_F^{-1/2} \left( \frac{1}{\sqrt{n}}\sum_{t=1}^n \mbf F_t \xi_{it} \right) \right\vert_2\nonumber\\
&\le
\left\Vert \wh{\mbf H}^\top \left(\frac{\mbf F^\top \mbf F}{n}\right)^{-1} - \mbf J_0 \mbf V_0^\top \bm\Gamma_F^{-1/2} \right\Vert \cdot
\max_{i\in[p]} \left\vert \frac{1}{\sqrt{n}}\sum_{t=1}^n \mbf F_t \xi_{it} \right\vert_2\nonumber\\
&\le C_{H,1} \sqrt{n}\,\eps_4(\delta/7)\l(\eps_1(\delta/7) + \frac{1}{\sqrt{p}} \r).\nonumber
\end{align}
\end{proof}

\begin{lemma}
\label{lem:gauss_approx:lam}
Suppose that Assumptions~\ref{assum:common}, \ref{assum:idio}, \ref{assum:indep}, \ref{assum:eigval} and~\ref{assum:lrv} hold, and suppose that $q =\min(q_F, q_\xi) > 8$ and write $\kappa = \min(\kappa_F, \kappa_\xi)$, where $q_F$, $\kappa_F$, $q_\xi$ and $\kappa_\xi$ are given in Assumption~\ref{assum:common}~\ref{assum:common:fdm} and Assumption~\ref{assum:idio}~\ref{assum:idio:fdm}. Suppose further that
\begin{align}
n^{-\kappa/(11\kappa+3)}\log^{(9\kappa+2)/(11\kappa+3)}(pnr) \lesssim 1.
\label{eq:ZW_dim}
\end{align}
For a Gaussian random vector $\bm\zeta_\Lambda \sim \mc N_{pr}(0,\bm\Theta_\Lambda)$ with $\bm\Theta_\Lambda = \l(\bm\Theta_{\Lambda,ih}\r)_{i,h\in[p]}$ defined as in Assumption~\ref{assum:lrv}, and recalling the definition of $\bm\eta_{\Lambda,t}$ in~\eqref{eq:eta_t},
let us write
\[
\rho_{\Lambda,n} = \sup_{z\ge 0} \left\vert \p\left( \left\vert \frac{1}{\sqrt{n}}\sum_{t=1}^n \bm\eta_{\Lambda,t} \right\vert_\infty \le z \right) - \p\left(\vert \bm\zeta_\Lambda\vert_\infty \le z\right) \right\vert.
\]
Then we have
\[
\rho_{\Lambda,n} \lesssim \l\{\frac{(pr)\log^{3q/4}(pnr)}{n^{q/4-1}}  \r\}^{2/(q+2)} + n^{-\kappa/(11\kappa + 3)}\log^{(9\kappa+2)/(11\kappa + 3)}(pnr).
\]
\end{lemma}

\begin{proof}[Proof of Lemma~\ref{lem:gauss_approx:lam}]
By Assumption~\ref{assum:common}~\ref{assum:common:fdm} and~\ref{assum:idio}~\ref{assum:idio:fdm}, $\{(\mbf F_t^\top,\bm \xi_t^\top)^\top\}_{t\in\Z}$ is a stationary causal process. 
Hence $\bm\eta_{\Lambda,t}$ also admits a stationary causal representation, with each of its components being of the form
\[
\eta_{\Lambda,t,\iota(i,j)} = \sum_{k=1}^r \l(\mbf V_0^\top\bm\Gamma_F^{-1/2} \r)_{jk} F_{kt}\xi_{it},
\]
where $\iota(i,j) = (i-1)r+j$, for $i\in[p]$ and $j\in[r]$.
Consequently, $\bm\eta_{\Lambda,t}$ is also stationary and causal.
Applying Lemma~\ref{lem:fdm_UV} with $U_t = F_{jt}$ and $V_t = \xi_{it}$, together with Assumptions~\ref{assum:common}~\ref{assum:common:fdm} and~\ref{assum:idio}~\ref{assum:idio:fdm}, yields
\[
\Vert \mbf F_t \bm\xi_t^\top\Vert_{q/2,\kappa} = \max_{i\in[p],j\in[r]} \l\Vert F_{j\cdot}\xi_{i\cdot} \r\Vert_{q/2,\kappa} \le 2K_F K_\xi,
\]
for any $i\in[p]$ and $j\in [r]$.
Moreover, by Assumption~\ref{assum:common}~\ref{assum:common:GammaF} and~\eqref{eq:j0v0f}, we have
\[
\max_{j \in[r]}\sum_{\ell=1}^r \l\vert \l( \mbf V_0^\top \bm \Gamma_F^{-1/2} \r)_{j\ell}\r\vert \le  \sqrt{r} \l\Vert \mbf V_0^\top \bm \Gamma_F^{-1/2} \r\Vert  = \sqrt{r} \l\Vert \mbf J_0 \mbf V_0^\top \bm \Gamma_F^{-1/2} \r\Vert \le \sqrt{\frac{r}{m_F}}.
\]
Then by the triangle inequality, 
\begin{align*}
\Vert \bm\eta_\Lambda \Vert_{q/2,\kappa} = \max_{d\in[pr]} \Vert \eta_{\Lambda, \cdot,d}\Vert_{q/2,\kappa} &= \max_{i\in[p], j\in[r]} \l\Vert \sum_{\ell=1}^r \l( \mbf V_0^\top \bm \Gamma_F^{-1/2} \r)_{j\ell} F_{\ell \cdot}\xi_{i \cdot}\r\Vert_{q/2,\kappa} \\
&\le \max_{j\in[r]}\sum_{\ell=1}^r \l\vert \l(\mbf V_0^\top \bm \Gamma_F^{-1/2} \r)_{j\ell}\r\vert \max_{i\in[p],j\in[r]} \l\Vert F_{j \cdot}\xi_{i  \cdot}\r\Vert_{q/2,\kappa} \\
&\le  2\sqrt{\frac{r}{m_F}}K_F K_\xi,
\end{align*}
and then
\begin{align*}
\Upsilon_{q/2,\kappa}(\bm\eta_\Lambda) =  \l(\sum_{d=1}^{pr} \Vert \eta_{\Lambda,d, \cdot}\Vert_{q/2,\kappa}^{q/2}  \r)^{2/q} \le 2\sqrt{\frac{r}{m_F}}K_F K_\xi(pr)^{2/q},
\end{align*}
which yields
\begin{align}
\Theta_{q/2,\kappa} = \Upsilon_{q/2,\kappa}(\bm\eta_\Lambda) \wedge (\Vert \vert \bm\eta_{\Lambda\cdot} \vert_\infty \Vert_{q/2,\kappa} \log^{3/2}(pr)) \le 2\sqrt{\frac{r}{m_F}}K_F K_\xi(pr)^{2/q}.
\label{eq:ZW_Theta}
\end{align}

By Definition~\ref{def:vec_fdm}, since $q/2\ge 4$, for $q' = 2,3,4$, we have $\Vert \bm\eta_\Lambda\Vert_{q',\kappa} \le \Vert \bm\eta_\Lambda \Vert_{q/2,\kappa}$. Also, since $\kappa>0$, we have $\Vert \bm\eta_\Lambda \Vert_{q',0} \le \Vert \bm\eta_\Lambda \Vert_{q',\kappa}$. Hence, $\Vert \bm\eta_\Lambda \Vert_{2,\kappa}, \Vert \bm\eta_\Lambda \Vert_{2,0}, \Vert \bm\eta_\Lambda \Vert_{3,0}$ and $\Vert \bm\eta_\Lambda \Vert_{4,0}$ are all bounded above by $2\sqrt{r/m_F}K_F K_\xi$.
Also, by Assumptions~\ref{assum:common}~\ref{assum:common:fdm}, \ref{assum:idio}~\ref{assum:idio:fdm} and~\ref{assum:indep}, we have $\E(F_{jt}\xi_{it}) = \E(F_{jt})\E(\xi_{it}) = 0$ for all $i\in[p]$ and $j\in[r]$, which yields $\E(\bm\eta_{\Lambda,t})=0$.

We follow the proof of Theorem~7.4~(i) of \cite{zhang2017gaussian} with the diagonal matrix $D=\mbf I_{pr}$ and Assumption~\ref{assum:lrv} in Lemmas~7.2 and~7.3.
Since the moment order of $\bm\eta_{\Lambda,t}$ is $q/2$, we have $\kappa > 1/2-1/q > 1/2-2/q$, so the weaker-dependence condition in Theorem~7.4~(i) of \cite{zhang2017gaussian} is satisfied.
In \cite{zhang2017gaussian}, $m$ denotes the truncation lag in the $m$-dependent approximation, $M$ denotes the length of each large block, and $w$ denotes the number of alternating large- and small-block pairs, so that $M \ge m$ and $n=(M+m)w$. 
In addition, $\lambda\in(0,1)$ represents the probability parameter appearing in the independent block Gaussian approximation of Lemma~7.2, and $\eta>0$ (in our proof, to avoid notation clash we use $\nu$ to replace $\eta$ hereafter) is the approximation tolerance appearing in Theorem~7.4.
Then in our notation (replacing $\eta$ by $\nu$, $p$ by $pr$ and $q$ by $q/2$ therein) under~\eqref{eq:ZW_Theta}, Theorem~7.4 of \citet{zhang2017gaussian} gives
\begin{align}
\rho_{\Lambda,n} &\lesssim f^*\l(\sqrt{n}\nu \r) + \nu\sqrt{\log(pr)} + h\l(\lambda,u_m^*(\lambda) \r) + \pi\l(\chi(m,M) \r) \nonumber \\
&=: R_1 + R_2 + R_3 + R_4,
\label{eq:ZW_rho_1}
\end{align}
for every $\lambda\in(0,1)$ and $\nu > 0$, where each term will be unpacked below.

\cite{zhang2017gaussian} do not specify explicit orders for parameters $m$, $M$ and $w$. In the proof of their Theorem~3.2, they derive lower and upper restrictions on these parameters and show under their condition~(7.16) that admissible choices exist. Here, to obtain an explicit Gaussian approximation rate, we make concrete choices by balancing the principal terms in~\eqref{eq:ZW_rho_1}.

We first deal with $R_3$ in~\eqref{eq:ZW_rho_1}. Here $h(\lambda,u_m^*(\lambda))$ is defined in Lemma~7.2 of \cite{zhang2017gaussian}, which controls the Gaussian approximation of the independent block sums, and $u_m^*(\lambda)$ is defined in their~(7.7). From the earlier discussion on upper bounds for $\Vert \bm\eta_\Lambda \Vert_{3,0}$ and $\Vert \bm\eta_\Lambda \Vert_{4,0}$, it follows from \citet[Lemma~7.2]{zhang2017gaussian} that
\[
h(\lambda,u_m^*(\lambda)) \lesssim w^{-1/8}\log^{7/8}(prw/\lambda) + w^{-1/2}\log^{3/2}(prw/\lambda) u_m^*(\lambda) + \lambda.
\]
Since the term $\Vert \bm\eta_\Lambda \Vert_{2,\kappa} < \infty$, substituting the bound on $\Theta_{q/2,\kappa}$ in~\eqref{eq:ZW_Theta} into the definition of $u_m^*(\lambda)$ yields
\[
u_m^*(\lambda) \lesssim \max\l\{(pr)^{2/q}\l(\lambda^{-1} w\r)^{2/q}M^{2/q-1/2}, \sqrt{\log(prw/\lambda)} \r\}.
\]
Recalling that $n=(M+m)w$ and $M \gg m$, we have $M\asymp n/w$. Then using $\max\{a,b\} \le a+b$, we have
\begin{align}
h(\lambda,u_m^*(\lambda)) &\lesssim w^{-1/8}\log^{7/8}(prw/\lambda) + w^{-1/2}\log^{3/2}(prw/\lambda)(pr)^{2/q}\l(\lambda^{-1}w \r)^{2/q}M^{2/q-1/2}\nonumber\\ 
&\qquad+ w^{-1/2}\log^2(prw/\lambda)+ \lambda\nonumber\\
&\asymp w^{-1/8}\log^{7/8}(prw/\lambda) + (pr)^{2/q}n^{2/q-1/2}\log^{3/2}(prw/\lambda)\lambda^{-2/q}\nonumber\\
&\qquad + w^{-1/2}\log^2(prw/\lambda)+ \lambda.\label{eq:h(lam,u)}
\end{align} 
Notice that the second term in~\eqref{eq:h(lam,u)} decreases as $\lambda$ increases. Therefore, to obtain the smallest order from~\eqref{eq:h(lam,u)}, we choose $\lambda$ so that these two competing terms have the same order, i.e.\
\[
(pr)^{2/q}n^{2/q-1/2}\log^{3/2}(prw/\lambda)\lambda^{-2/q} \asymp \lambda,
\]
which yields
\[
\lambda \asymp \l\{ \frac{(pr)\log^{3q/4}(prw/\lambda)}{n^{q/4-1}}\r\}^{2/(q+2)}.
\]
Rather than solving the implicit relation exactly, we choose
\begin{align}
\lambda \asymp \l\{ \frac{(pr)\log^{3q/4}(pnr)}{n^{q/4-1}}\r\}^{2/(q+2)}.
\label{eq:lam_choice}
\end{align}
We now verify that, under this choice of $\lambda$, we have $\log(prw/\lambda) \lesssim \log(pnr)$. By the block construction, we have $w\le n$. Moreover, since $pr\ge 1$ and $\log(pnr)\ge 1$ for sufficiently large $n$, the chosen value of $\lambda$ in~\eqref{eq:lam_choice} satisfies $\lambda^{-1} \lesssim n^{(q/2-2)/(q+2)}$. Therefore, $\log(\lambda^{-1})\lesssim \log(n) \le \log(pnr)$. It follows that $\log(prw/\lambda) \lesssim \log(pnr)$. This verification justifies replacing every occurrence of $\log(prw/\lambda)$ by an upper bound of order $\log(pnr)$.
We additionally require that 
\begin{align}
w \gtrsim \log^7(pnr),
\label{eq:w_lower}
\end{align}
so that
\[
\frac{w^{-1/2}\log^2(pnr)}{w^{-1/8}\log^{7/8}(pnr)} =  \l( w^{-1/8}\log^{7/8}(pnr)\r)^3\log^{-3/2}(pnr) =o(1),
\]
and therefore $w^{-1/2}\log^2(pnr) =o( {w^{-1/8}\log^{7/8}(pnr)})$. 
We impose this requirement provisionally and verify its compatibility with the choice of $w$ derived below after~\eqref{eq:w_asymp}.
Combining the above, we have
\begin{align}
h(\lambda,u_m^*(\lambda)) &\lesssim w^{-1/8}\log^{7/8}(pnr) + (pr)^{2/q}n^{2/q-1/2}\log^{3/2}(pnr)\lambda^{-2/q} + w^{-1/2}\log^2(pnr) + \lambda\nonumber\\
&\lesssim w^{-1/8}\log^{7/8}(pnr) + \lambda.
\label{eq:h(lam,u)_new}
\end{align}

We next consider $R_4$ in~\eqref{eq:ZW_rho_1}. Lemma~7.3 of \citet{zhang2017gaussian} defines $\pi(\chi(m,M))$ where
\[
\pi(x) = x^{1/3} \l[1\vee \log\l(\frac{pr}{x} \r) \r]^{2/3 } \text{\ and\ }\chi(m,M) = \Vert \bm\eta_\Lambda \Vert_{2,\kappa}\Vert \bm\eta_\Lambda \Vert_{2,0}[m^{-\kappa}+v(M)] +\frac{wm}{n}.
\]
The term $\pi(\chi(m,M))$ controls the gap between the normalised blockwise Gaussian approximation and the target Gaussian random vector whose covariance matrix is $\bm\Theta_\Lambda$. 
In the definition of $\chi(m,M)$, the terms involving $m$ are $m^{-\kappa}$ and $wm/n$. The first quantity decreases as $m$ increases, while the second increases as $m$ increases. We therefore balance them with the same order $m^{-\kappa} \asymp wm/n $, which yields $m \asymp \l({n}/{w} \r)^{1/(\kappa + 1)}$.
Since the block construction requires $M \asymp n/w$, this also gives $M \asymp m^{\kappa + 1}$. We then verify $v(M)$. From Corollary~5.3 of \citet{zhang2017gaussian}, we have
\[
v(M) = \begin{cases}
M^{-1} \asymp m^{-(\kappa + 1)} = o(m^{-\kappa}),\quad &\kappa > 1,\\
M^{-1}\log(M) \asymp m^{-2}\log(m) = o(m^{-1}), \quad &\kappa = 1,\\
M^{-\kappa}\asymp m^{-\kappa(\kappa + 1)}=o(m^{-\kappa}), \quad &0 < \kappa < 1.\\
\end{cases}
\]
Therefore $m^{-\kappa} + v(M) + wm/n \asymp m^{-\kappa}$, and since $m < n$ and $\kappa$ is fixed, we finally have
\begin{align}
\pi(\chi(m,M)) &\lesssim m^{-\kappa/3}\log^{2/3}(prm^{\kappa}) 
\nonumber \\
&\lesssim  m^{-\kappa/3}\log^{2/3}(pnr) \asymp \l( \frac{w}{n}\r)^{\kappa/(3\kappa+3)}\log^{2/3}(pnr).
\label{eq:pi_upper_w}
\end{align}

The first term in~\eqref{eq:h(lam,u)_new} decreases with $w$ as $w^{-1/8}\log^{7/8}(pnr)$, as it represents the independent block Gaussian approximation error which decreases as the number of block pairs $w$, increases. On the other hand, the covariance-comparison error in~\eqref{eq:pi_upper_w} increases with $w$, which implies that a larger number of blocks increases the cumulative covariance-comparison error. Since the bound in~\eqref{eq:ZW_rho_1} contains both of the two terms, we set 
\[
\l( \frac{w}{n}\r)^{\kappa/(3\kappa+3)}\log^{2/3}(pnr) \asymp  w^{-1/8}\log^{7/8}(pnr),
\]
which gives
\begin{align}
w \asymp  n^{8\kappa/(11\kappa + 3)}\log^{5(\kappa+1)/(11\kappa + 3)}(pnr).
\label{eq:w_asymp}
\end{align}
It remains to verify that the choice of $w$ in~\eqref{eq:w_asymp} satisfies~\eqref{eq:w_lower}. Indeed,
\begin{align*}
\frac{w}{\log^7(pnr)} &\asymp n^{8\kappa/(11\kappa+3)}\log^{5(\kappa+1)/(11\kappa+3)-7}(pnr) \\
&= n^{8\kappa/(11\kappa+3)}\log^{-8(9\kappa+2)/(11\kappa+3)}(pnr) = \l(\frac{n^\kappa}{\log^{9\kappa+2}(pnr)} \r)^{8/(11\kappa+3)} \gtrsim1,
\end{align*}
the last inequality holds under the dimensionality condition~\eqref{eq:ZW_dim} in the statement. 
Subsequently, we choose
\begin{align}
m &\asymp n^{3/(11\kappa + 3)}\log^{-5/(11\kappa + 3)}(pnr),\label{eq:m_asymp}\\
M &\asymp n^{3(\kappa+1)/(11\kappa + 3)}\log^{-5(\kappa+1)/(11\kappa + 3)}(pnr),\label{eq:M_asymp}
\end{align}
and we conclude
\begin{align}
\pi(\chi(m,M)) \lesssim n^{-\kappa/(11\kappa + 3)}\log^{(9\kappa+2)/(11\kappa+3)}(pnr).
\label{eq:pi_upper}
\end{align}

We next bound $R_1$ and $R_2$ in~\eqref{eq:ZW_rho_1}. \cite{zhang2017gaussian} define $f^* = f_1^* + f_2^*$ in their~(7.3)--(7.5) which controls the $m$-dependent and block approximation errors. For $\kappa > 1/2-2/q$, together with~\eqref{eq:ZW_Theta}, their~(7.4) gives
\begin{align*}
f_1^*\l(\sqrt{n}\nu \r) &= \l(\sqrt{n}\nu \r)^{-q/2} n m^{q/4-1-\kappa q/2} \Theta_{q/2,\kappa}^{q/2} + pr\exp\l(-\frac{C_{q,\kappa}{n}\nu^2 m^{2\kappa}}{n \l\Vert \bm\eta_{\Lambda} \r\Vert_{2,\kappa}^2} \r)\\
&\lesssim (pr)n^{1-q/4}\nu^{-q/2} m^{-q(\kappa-1/2+2/q)/2} + pr\exp\l(-C_{q,\kappa} \nu^2 m^{2\kappa}\r).
\end{align*}
For $f_2^*$, we use Eq~(7.5) in \cite{zhang2017gaussian}. Then under~\eqref{eq:ZW_Theta}, we have
\begin{align*}
f_2^*\l(\sqrt{n}\nu \r) &= \l(\sqrt{n}\nu \r)^{-q/2} wm\Theta_{q/2,\kappa}^{q/2} + pr\exp\l(-\frac{C_{q,\kappa}{n}\nu^2}{mw \l\Vert \bm\eta_{\Lambda} \r\Vert_{2,\kappa}^2} \r)\\
&\lesssim (pr)n^{1-q/4}\nu^{-q/2}\frac{wm}{n} + pr\exp\l(-\frac{C_{q,\kappa}{n}\nu^2}{mw} \r).
\end{align*}
Combining $f^*_1$ and $f_2^*$ with $R_2$ in~\eqref{eq:ZW_rho_1}, both of which depend on $\nu$, together with~\eqref{eq:w_asymp}, \eqref{eq:m_asymp} and~\eqref{eq:M_asymp} we have
\begin{align}
f^*\l(\sqrt{n}\nu \r) + \nu\sqrt{\log(pr)} &\lesssim prn^{1-q/4}\nu^{-q/2} \l(m^{-q(\kappa-1/2+2/q)/2} + \frac{wm}{n}\r) + \nu\sqrt{\log(pr)}\nn\\
&\qquad + pr\exp\l(-C_{q,\kappa} \nu^2m^{2\kappa} \r) + pr\exp\l(-\frac{C_{q,\kappa}{n}\nu^2}{mw} \r)\nn\\
&\lesssim pr n^{1-q/4} \nu^{-q/2} m^{-\kappa} + \nu\sqrt{\log(pr)}\nn\\
&\qquad + pr\exp\l(-C_{q,\kappa} \nu^2m^{2\kappa} \r) + pr\exp\l(-\frac{C_{q,\kappa}{n}\nu^2}{mw} \r)\nn\\
&=: R_{11} +R_{12} + R_{13} + R_{14}.
\label{eq:f*+anti}
\end{align}
Balancing $R_{11}$ and $R_{12}$ gives
\begin{align}
\nu \asymp \l( pr n^{1-q/4} m^{-\kappa} \log^{-1/2}(pnr)  \r)^{2/(q+2)},
\label{eq:nu_asymp}
\end{align}
and since $m^{-\kappa} \le 1 \le \log^{q/2}(pnr)$, we have
\begin{align}
\nu\sqrt{\log(pr)} &\lesssim \nu\sqrt{\log(pnr)}\nn\\
&\asymp \l( pr n^{1-q/4} m^{-\kappa} \log^{q/4}(pnr)  \r)^{2/(q+2)} \lesssim \l(pr n^{1-q/4} \log^{3q/4}(pnr) \r)^{2/(q+2)} \asymp \lambda.
\label{eq:R2_upper}
\end{align}
Supposing that
\begin{align}
\nu \gtrsim \sqrt{\log(pnr)}\sqrt{\frac{wm}{n}},
\label{eq:nu_lower}
\end{align}
both of the exponential terms $R_{13}$ and $R_{14}$ in~\eqref{eq:f*+anti} are bounded by $(pnr)^{-c_0}$ where $c_0$ can be chosen arbitrarily large. 
We choose $c_0 > \kappa/(11\kappa + 3)$ so that
\begin{align}
\max\l(R_{13}, R_{14} \r) \le (pnr)^{-c_0} \lesssim n^{-\kappa/(11\kappa+3)}\log^{(9\kappa+2)/(11\kappa+3)}(pnr).
\label{eq:f*_exp}
\end{align}

Under the choice of $w$, $m$ and $M$ specified in~\eqref{eq:w_asymp}, \eqref{eq:m_asymp} and~\eqref{eq:M_asymp}, we have
\begin{align}
\frac{wm}{n} \asymp m^{-\kappa }\asymp n^{-3\kappa/(11\kappa+3)}\log^{5\kappa/(11\kappa+3)}(pnr).
\label{eq:wmn}
\end{align}

Combining~\eqref{eq:nu_asymp} and~\eqref{eq:nu_lower}, together with~\eqref{eq:wmn}, the requirement of $\nu$ is given by 
\begin{align}
\nu \asymp &\max\l\{ n^{-3\kappa/2(11\kappa+3)}\log^{(16\kappa+3)/2(11\kappa+3)}(pnr) , \r. \nn\\ 
&\qquad\qquad\l.(pr)^{2/(q+2)} n^{-(q-4)/2(q+2) - 6\kappa/(11\kappa+3)(q+2)} \log^{-(\kappa+3)/(11\kappa+3)(q+2)}(pnr)  \r\}.\nn
\end{align}
Then by~\eqref{eq:R2_upper} and~\eqref{eq:f*_exp}, we have
\begin{align}
f^*\l(\sqrt{n}\nu \r) + \nu\sqrt{\log(pr)} &\lesssim\lambda  +n^{-\kappa/(11\kappa+3)}\log^{(9\kappa+2)/(11\kappa+3)}(pnr).
\label{eq:f*_upper}
\end{align}

Therefore, substituting~\eqref{eq:lam_choice}, \eqref{eq:h(lam,u)_new}, \eqref{eq:pi_upper} and~\eqref{eq:f*_upper} into~\eqref{eq:ZW_rho_1}, we have
\begin{align*}
\rho_{\Lambda,n} &\lesssim \l\{\frac{(pr)\log^{3q/4}(pnr)}{n^{q/4-1}}  \r\}^{2/(q+2)} + n^{-\kappa/(11\kappa + 3)}\log^{(9\kappa+2)/(11\kappa + 3)}(pnr).
\end{align*}
\end{proof}

\subsection{Gaussian approximation of the factor time series estimation error}
\label{app:gauss:factor}

\begin{proof}[Proof of Theorem~\ref{thm:vec_simul_F}]
By the decomposition of $\sqrt{p} ( \wh{\mbf F}_t - \wh{\mbf H}^{-1} \mbf F_t )$ and recalling the definition of $\bm\eta_{F,t}$ in~\eqref{eq:eta_F}, for each $t\in[n]$, we have
\begin{align}
\sqrt{p} \l( \wh{\mbf F}_t - \wh{\mbf H}^{-1} \mbf F_t \r) &= \mbf J_0\bm\eta_{F,t} +\l( \frac{\wh{\mbf M}}{p} \r)^{-1}\frac{
(\wh{\bm \Lambda} - \bm\Lambda\wh{\mbf H})^\top}{\sqrt{p}} \bm\xi_t  \nn \\
&\qquad +\sqrt{p}\l[ \l( \frac{\wh{\mbf M}}{p} \r)^{-1}\frac{\wh{\bm \Lambda}^\top \bm\Lambda}{p} - \wh{\mbf H}^{-1} \r]\mbf F_t \nn\\
&\qquad + \l( \frac{\wh{\mbf M}}{p} \r)^{-1} \frac{(\bm \Lambda \wh{\mbf H})^\top}{\sqrt{p}}\bm\xi_t - \mbf J_0\bm\eta_{F,t}\nn\\
& =: \mbf J_0\bm\eta_{F,t} + R_{F,t,1} + R_{F,t,2}  + R_{F,t,3}. \label{eq:decomp:R}
\end{align}
We consider the event $\mc E_F(\delta)$ defined in~\eqref{eq:event:joint:F} below, which holds with probability at least $1-\delta$.
On this event, by Lemmas~\ref{lem:W2}, ~\ref{lem:W3} and~\ref{lem:W1}, we have 
\begin{align}
&\quad\; \max_{t\in[n]} \l\vert  \sqrt{p} \l( \wh{\mbf F}_t - \wh{\mbf H}^{-1} \mbf F_t \r) - \mbf J_0\bm\eta_{F,t}\r\vert_\infty 
\nonumber \\
&\le \max_{t\in[n]}\l\vert R_{F,t,1}\r\vert_\infty + \max_{t\in[n]}\l\vert R_{F,t,2}\r\vert_\infty + \max_{t\in[n]}\l\vert R_{F,t,3}\r\vert_\infty \nonumber\\
&\le \sqrt{r} C_{H,3}\eps_{14}(\delta/9)\l\{ \eps_1(\delta/9) + \eps_2(\delta/9) + \frac1{\sqrt p} \r\} \nn\\
&\qquad+ \frac{4C_{\Lambda H,1} }{3\alpha_{\chi,r}}\sqrt{p} \,\eps_{12}(\delta/9)\l\{\eps_3(\delta/9)  + \eps_4(\delta/9)   +\frac{1}{p}\r\} \nn\\
&\qquad + \sqrt{r}C_{\Lambda H,3} \sqrt{p}\,\eps_{13}(\delta/9) \l\{\eps_5(\delta/9) + \eps_6(\delta/9) +\frac{1}{p} \r. \nn\\
&\qquad\qquad\qquad\qquad\qquad\qquad\qquad \l.+ \l( \eps_3(\delta/9) + \eps_4(\delta/9) +\frac{1}{p} \r)^2\r\} =: \eps_{F,n,p}(\delta/9).
\label{eq:pf:thm:two:resd}
\end{align}

Substituting the bounds in~\eqref{eq:event:X}--\eqref{eq:event:xi_lam} and~\eqref{eq:event:xi_single}--\eqref{eq:event:lam_u} into~\eqref{eq:pf:thm:two:resd}, we have
\begin{align}
\eps_{F,n,p}(\delta/9) \lesssim \sqrt{p}(pn)^{1/q}\delta^{-1/q} \l\{\sqrt{\frac{\log(4(p+r)^2/\delta)}{n}} + \frac{1}{p} + \frac{p^{2/q}\log^2(pn) \delta^{-2/q}}{n^{1-2/q}} \r\}.\label{eq:f:eps}
\end{align}

With $\bm\eta_{F,t}$ defined in~\eqref{eq:eta_F}, we re-write~\eqref{eq:pf:thm:two:resd} as
\begin{align}
\max_{t\in[n]} \l\vert  \sqrt{p} \,\mbf J_0\l( \wh{\mbf F}_t - \wh{\mbf H}^{-1} \mbf F_t \r) - \bm\eta_{F,t}\r\vert_\infty  \le \eps_{F,n,p}(\delta/9).
\label{eq:F-eta}
\end{align}
For any fixed $z\ge 0$, we have
\begin{align*}
&\quad\;\l\{ \max_{t\in[n]}\l\vert \bm\eta_{F,t}\r\vert_\infty \le z-\eps_{F,n,p}(\delta/9) \r\} \cap  \l\{  \max_{t\in[n]}\l\vert \sqrt{p} \,\mbf J_0 \l( \wh{\mbf F}_t - \wh{\mbf H}^{-1} \mbf F_t \r) - \bm\eta_{F,t} \r\vert_\infty \le \eps_{F,n,p}(\delta/9) \r\}\\
&\subset
\l\{ \sqrt{p}  \max_{t\in[n]}\l\vert \wh{\mbf F}_t - \wh{\mbf H}^{-1} \mbf F_t  \r\vert_\infty \le z\r\} \\
&\subset
\l\{ \max_{t\in[n]}\l\vert \bm\eta_{F,t}\r\vert_\infty \le z + \eps_{F,n,p}(\delta/9) \r\} \cup  \l\{ \max_{t\in[n]}\l\vert \sqrt{p} \,\mbf J_0 \l( \wh{\mbf F}_t - \wh{\mbf H}^{-1} \mbf F_t \r) - \bm\eta_{F,t}\r\vert_\infty > \eps_{F,n,p}(\delta/9) \r\}.
\end{align*}
This gives,
\begin{align*}
&\quad\;\p\l( \max_{t\in[n]}\l\vert \bm\eta_{F,t} \r\vert_\infty \le z-\eps_{F,n,p}(\delta/9) \r) \\
&\qquad -  \p\l(  \max_{t\in[n]}\l\vert \sqrt{p} \,\mbf J_0 \l( \wh{\mbf F}_t - \wh{\mbf H}^{-1} \mbf F_t \r) - \bm\eta_{F,t} \r\vert_\infty > \eps_{F,n,p}(\delta/9) \r)\\
&\le
\p\l(\sqrt{p}\max_{t\in[n]}\l\vert \wh{\mbf F}_t - \wh{\mbf H}^{-1} \mbf F_t \r\vert_\infty\le z\r) \\
&\le
\p\l(\max_{t\in[n]}\l\vert  \bm\eta_{F,t} \r\vert_\infty \le z+\eps_{F,n,p}(\delta/9) \r) \\
&\qquad +  \p\l( \max_{t\in[n]}\l\vert \sqrt{p} \,\mbf J_0 \l( \wh{\mbf F}_t - \wh{\mbf H}^{-1} \mbf F_t \r) - \bm\eta_{F,t} \r\vert_\infty > \eps_{F,n,p}(\delta/9) \r).
\end{align*}

Therefore, combining the preceding lower and upper bounds with the Gaussian approximation result in Lemma~\ref{lem:F_gaussian}, there exists a Gaussian vector $\bm\zeta_F \sim \mc N_{nr}(0,\bm\Theta_F)$ with $\bm\Theta_F$ defined in Assumption~\ref{assum:lrv_f} such that by~\eqref{eq:pf:thm:two:resd},
\begin{align}
&\quad\;\sup_{z\ge 0}\l\vert \p\l(  \sqrt{p} \max_{t\in[n]}\l\vert \wh{\mbf F}_t - \wh{\mbf H}^{-1} \mbf F_t \r\vert_\infty \le z \r) - \p\l(\l\vert \bm\zeta_F \r\vert_\infty \le z\r) \r\vert \nn\\
&\le \sup_{z\ge 0} \l\vert \p\l(\max_{t\in[n]} \l\vert \bm\eta_{F,t} \r\vert_\infty \le z \r) - \p\l( \l\vert \bm\zeta_F \r\vert_\infty \le z \r)\r\vert\nn\\
&\quad + \sup_{z\ge 0} \l\vert \p\l(z-\eps_{F,n,p}(\delta/9) < \l\vert \bm\zeta_F \r\vert_\infty \le z+\eps_{F,n,p}(\delta/9)  \r) \r\vert\nn\\
&\qquad + \p\l( \max_{t\in[n]}\l\vert \sqrt{p} \,\mbf J_0 \l( \wh{\mbf F}_t - \wh{\mbf H}^{-1} \mbf F_t \r) - \bm\eta_{F,t} \r\vert_\infty > \eps_{F,n,p}(\delta/9) \r) \nn\\
&\le \frac{n^{1/q} \log^{5/2}(pn)}{\sqrt{p}}+ \frac{n^{2/q} \log^3(pn)}{p^{1-2/q}} + \l\{ \frac{n \log^{3q/2-2}(pn)}{p^{q/2-1}}\r\}^{1/(q-2)} + \delta \nonumber\\
&\quad + \sup_{z\ge 0} \l\vert \p\l(z-\eps_{F,n,p}(\delta/9) < \l\vert \bm\zeta_F \r\vert_\infty \le z+\eps_{F,n,p}(\delta/9)  \r) \r\vert.
\label{eq:Thm_all_F}
\end{align}

By Lemma~\ref{lem:anti-concen}, we have
\begin{align}
\sup_{z\ge 0} \l\vert \p\l(z-\eps_{F,n,p}(\delta/9) < \l\vert \bm\zeta_F \r\vert_\infty \le z+\eps_{F,n,p}(\delta/9)  \r) \r\vert \le 2 C_{\zeta_F}\sqrt{\log(nr)} \eps_{F,n,p}(\delta/9).\label{eq:F-anti}
\end{align}

Substituting~\eqref{eq:f:eps}, \eqref{eq:F-eta} and~\eqref{eq:F-anti} into~\eqref{eq:Thm_all_F}, since all constants are independent of $n$, $p$ and $\delta$, we have
\begin{align}
&\quad\;\sup_{z\ge 0}\l\vert \p\l(\sqrt{p}   \max_{t\in[n]}\l\vert  \wh{\mbf F}_t - \wh{\mbf H}^{-1} \mbf F_t \r\vert_\infty \le z \r) - \p\l(\l\vert \bm\zeta_F \r\vert_\infty \le z\r) \r\vert\nn \\
&\lesssim \frac{n^{1/q} \log^{5/2}(pn)}{\sqrt{p}}+ \frac{n^{2/q} \log^3(pn)}{p^{1-2/q}} + \l\{ \frac{n \log^{3q/2-2}(pn)}{p^{q/2-1}}\r\}^{1/(q-2)} + \delta \nn\\
&\qquad + \sqrt{\log(nr)} \sqrt{p}(pn)^{1/q}\delta^{-1/q} \l\{\sqrt{\frac{\log(4(p+r)^2/\delta)}{n}} + \frac{1}{p} + \frac{p^{2/q}\log^2(pn) \delta^{-2/q}}{n^{1-2/q}} \r\}.\label{eq:thm2:add}
\end{align}

Since the distributional distance is bounded by 1, it suffices to consider $n$, $p$ for which the RHS of~\eqref{eq:thm2:add} is smaller than a sufficiently small fixed constant. In particular, we have $n^{2/(q-2)}\log^{3q/(q-2)}(pn) \le p$ and $p\log^{2q/(q+2)}(pn)\le n^{(q-2)/(q+2)}$. Balancing the terms involving $\delta$, we take
\begin{align}
\delta  
= \l(\frac{p^{1/q+1/2} \log(pn)}{n^{1/2-1/q}} + \frac{n^{1/q}\log^{1/2}(pn)}{p^{1/2-1/q}} \r)^{q/(q+1)}.
\label{eq:f:delta}
\end{align}
 
Since $r$ is fixed, all factors involving $r$ are absorbed into the constants, which leads to
\begin{align}
&\quad\;\sup_{z\ge 0}\l\vert \p\l(  \sqrt{p} \max_{t\in[n]}\l\vert  \wh{\mbf F}_t - \wh{\mbf H}^{-1} \mbf F_t \r\vert_\infty \le z \r) - \p\l(\l\vert \bm\zeta_F \r\vert_\infty \le z\r) \r\vert \nonumber\\
&\lesssim \frac{n^{2/q} \log^3(pn)}{p^{1-2/q}} + \frac{n^{1/(q-2)}\log^{(3q-4)/(2q-4)}(pn)}{p^{1/2}} \nn\\
&\qquad + \l(\frac{p^{1/q+1/2} \log(pn)}{n^{1/2-1/q}} + \frac{n^{1/q}\log^{1/2}(pn)}{p^{1/2-1/q}} \r)^{q/(q+1)}\nn\\
&\lesssim \frac{n^{2/q} \log^3(pn)}{p^{1-2/q}} + \frac{n^{1/(q-2)}\log^{(3q-4)/(2q-4)}(pn)}{p^{1/2}} \nn\\
&\qquad + \frac{p^{(q+2)/2(q+1)} \log^{q/(q+1)}(pn)}{n^{(q-2)/2(q+1)}} + \frac{n^{1/(q+1)}\log^{q/2(q+1)}(pn)}{p^{(q-2)/2(q+1)}}.\nn
\end{align}

Therefore, under Assumption~\ref{assum:dim:F}, we have
\begin{align*}
&\quad\;\sup_{z\ge 0}\l\vert \p\l( \sqrt{p}  \max_{t\in[n]}\l\vert \wh{\mbf F}_t - \wh{\mbf H}^{-1} \mbf F_t  \r\vert_\infty \le z \r) - \p\l(\l\vert \bm\zeta_F \r\vert_\infty \le z\r) \r\vert \\
&\lesssim \l\{\frac{n^{2/(q-2)}\log^{3q/(q-2)}(pn)}{p}\r\}^{(q-2)/{[2(q+1)]}} + \l\{\frac{p\log^{2q/(q+2)}(pn)}{n^{(q-2)/(q+2)}}\r\}^{{(q+2)}/{[2(q+1)]}}
\to 0.
\end{align*}
\end{proof}

\subsubsection{Supporting lemmas}

Throughout this section, we assume that $q = \min(q_F, q_u)$ with $q_F$ and $q_u$ are specified in Assumption~\ref{assum:common}~\ref{assum:common:fdm} and Assumption~\ref{assum:linear:xi}. 

\begin{lemma}[\cite{rosenthal1970subspaces}]
\label{lem:rosenthal}
Let $q > 2$, and let $\{U_s\}$ be a sequence of independent, mean-zero random variables in $L^q$. Suppose that
\begin{align}
\sum_{s=0}^\infty \l\Vert U_s \r\Vert_q^q < \infty \text{\ and\ } \sum_{s=0}^\infty \l\Vert U_s \r\Vert_2^2 < \infty.
\label{eq:rosenthal:cond}
\end{align}
Then there exists a constant $K_q > 0$ depending only on $q$ such that
\[
\l\Vert \sum_{s=0}^\infty U_s \r\Vert_q \le K_q \l\{ \l(\sum_{s=0}^\infty\l\Vert  U_s \r\Vert_q^q \r)^{1/q} + \l(\sum_{s=0}^\infty\l\Vert  U_s \r\Vert_2^2 \r)^{1/2} \r\}.
\]
\end{lemma}

\begin{proof}[Proof of Lemma~\ref{lem:rosenthal}]
For any integer $0\le m \le M <\infty$, the finite-sum Rosenthal inequality \citep[Theorem 3]{rosenthal1970subspaces} gives
\begin{align*}
\l\Vert \sum_{s=0}^M U_s - \sum_{s=0}^{m-1} U_s \r\Vert_q & =\l\Vert \sum_{s=m}^M U_s \r\Vert_q \\
&\le K_q \l\{ \l(\sum_{s=m}^M\l\Vert  U_s \r\Vert_q^q \r)^{1/q} + \l(\sum_{s=m}^M\l\Vert  U_s \r\Vert_2^2 \r)^{1/2} \r\}\\
&\le K_q \l\{ \l(\sum_{s=m}^\infty\l\Vert  U_s \r\Vert_q^q \r)^{1/q} + \l(\sum_{s=m}^\infty\l\Vert  U_s \r\Vert_2^2 \r)^{1/2} \r\} = O(1),
\end{align*}
the last equation holds under \eqref{eq:rosenthal:cond}, which implies that the tails of the two series converge to zero as $m\to \infty$, and therefore, 
\[
\sup_{M\ge m} \l\Vert \sum_{s=0}^M U_s - \sum_{s=0}^{m-1} U_s \r\Vert_q \to 0.
\]
It follows that $\l\{ \sum_{s=0}^M U_s\r\}_{M\ge 0}$ is a Cauchy sequence in $L^q$. Since $L^q$ is complete, every Cauchy sequence has a unique limit. Thus there exists $U\in L_q$ such that $\sum_{s=0}^M U_s \to U$ in $L^q$ as $M\to \infty$.
We then denote this limit by $U = \sum_{s=0}^\infty U_s$. 

For each $M\ge 0$, \citet[Theorem 3]{rosenthal1970subspaces} yields
\begin{align*}
\l\Vert \sum_{s=0}^M U_s \r\Vert_q \le K_q \l\{ \l(\sum_{s=0}^M\l\Vert  U_s \r\Vert_q^q \r)^{1/q} + \l(\sum_{s=0}^M\l\Vert  U_s \r\Vert_2^2 \r)^{1/2} \r\}.
\end{align*}
Letting $M\to \infty$, using $\sum_{s=0}^M U_s \to U$ in $L^q$ and the monotone convergence of the two sums on the RHS, we have
\[
\l\Vert U \r\Vert_q  = \l\Vert \sum_{s=0}^\infty U_s \r\Vert_q \le K_q \l\{ \l(\sum_{s=0}^\infty\l\Vert  U_s \r\Vert_q^q \r)^{1/q} + \l(\sum_{s=0}^\infty\l\Vert  U_s \r\Vert_2^2 \r)^{1/2} \r\}.
\]
\end{proof}

\begin{lemma}
\label{lem:verify:linear_xi}
Suppose that Assumption~\ref{assum:linear:xi} holds. 
For some $\kappa_u \in (1/2 - 1/q_u, \rho_A-1)$, we have
\begin{enumerate}[label = (\roman*)]
\item 
\[
\max_{i\in[p]} \l\Vert  \xi_{i \cdot} \r\Vert_{q_u,\kappa_u} \le K_{q_u}C_uC_A \l(1+ \frac{1}{\rho_A-1} \r)
\]
\item 
\[
\sup_{\mbf a=(a_1,\ldots,a_p)^\top\in\R^p:\,\vert \mbf a\vert_2=1} \l\Vert \sum_{h=1}^p a_h  \xi_{h\cdot} \r\Vert_{q_u,\kappa_u} \le K_{q_u}C_uC_A \l(1+ \frac{1}{\rho_A-1} \r).
\]
\item 
\[
\l\Vert \l\vert \bm\xi_\cdot \r\vert_\infty \r\Vert_{q_u,\kappa_u} \le K_{q_u} C_uC_A \l(1+\frac{1}{\rho_A-1} \r) p^{1/q_u}.
\]
\item 
\[
\max\l\{ \l\Vert \bm\Gamma_\xi(h)\r\Vert_1, \l \Vert\bm\Gamma_\xi(h)\r\Vert_\infty \r\} \le C_A^2\l(1+ \frac{1}{\rho_A-1} \r)(1+\vert h\vert )^{-\rho_A}.
\]
Consequently,
\begin{align*}
\max_{i\in[p]} \sum_{{j=1, j\ne i}}^p \l\vert \gamma_{\xi, ij}(0)\r\vert &\le C_A^2\l(1+ \frac{1}{\rho_A-1} \r) \text{ \ and\ }\\
\frac{1}{p} \sum_{i=1}^p \sum_{{j=1, j\ne i}}^p \sum_{{h\ne0}} \l\vert \gamma_{\xi, ij}(h)\r\vert &\le \frac{2C_A^2}{{\rho_A-1}}\l(1+ \frac{1}{\rho_A-1} \r).
\end{align*}
\end{enumerate}
Therefore, by taking 
\begin{align*}
&K_\xi = K_{q_u}C_uC_A \l(1+ \frac{1}{\rho_A-1} \r) \text{\ and\ } \\
&M_\xi = \max\l\{C_A^2\l(1+ \frac{1}{\rho_A-1} \r), \frac{2C_A^2}{{\rho_A-1}}\l(1+ \frac{1}{\rho_A-1} \r) \r\},
\end{align*}
Assumption~\ref{assum:linear:xi} implies all the conditions in Assumption~\ref{assum:idio}. Consequently, all lemmas established under Assumption~\ref{assum:idio} remain valid under Assumption~\ref{assum:linear:xi}.
\end{lemma}

\begin{proof}[Proof of Lemma~\ref{lem:verify:linear_xi}~(i)]
By Definition~\ref{def:vec_fdm} and Lemma~\ref{lem:rosenthal}, there exists some constant $K_{q_u} > 0$ depends only on $q_u$ such that
\begin{align}
\delta_{it,{q_u}}(\xi) = \l\Vert \sum_{h=1}^p A_{t,ih} \l(u_{h0} - u'_{h 0} \r) \r\Vert_{q_u} \le K_{q_u} C_u \l(\sum_{h=1}^p \l\vert A_{t,ih} \r\vert^2 \r)^{1/2} \le K_{q_u}C_uC_A (1+t)^{-\rho_A},
\label{eq:A2:addFDM}
\end{align}
where $C_u$ and $C_A$ are defined in Assumption~\ref{assum:linear:xi}.
Hence, for any $1/2-1/{q_u} < \kappa_u < \rho_A-1$, which is not an empty set since $\rho_A > 2$, we have
\begin{align*}
\max_{i\in[p]} 
\l\Vert \xi_{i\cdot} \r\Vert_{{q_u},\kappa_u} &= \max_{i\in[p]} \sup_{s \ge 0} (s+1)^{\kappa_u} \sum_{t=s}^\infty \delta_{it,{q_u}}(\xi)\\
&\le  \sup_{s \ge 0} (s+1)^{\kappa_u} \sum_{t=s}^\infty \max_{i\in[p]}\delta_{it,{q_u}}(\xi) \\
&\le K_{q_u} C_u C_A \l(1+ \frac{1}{\rho_A-1} \r) \sup_{s \ge 0} (s+1)^{\kappa_u + 1 - \rho_A}\\
&\le K_{q_u} C_u C_A  \l(1+ \frac{1}{\rho_A-1} \r).
\end{align*}
\end{proof}

\begin{proof}[Proof of Lemma~\ref{lem:verify:linear_xi}~(ii)]
For any $\mbf a=(a_1,\ldots,a_p)^\top\in\R^p$ with $\vert \mbf a\vert_2=1$, we have $\mbf a^\top \bm\xi_t = \sum_{s=0}^\infty \mbf a^\top \mbf A_s \mbf u_{t-s}$. Applying Lemma~\ref{lem:rosenthal}, for some constants $K_{q_u} > 0$ depends only on $q$, we have
\[
\delta_{t,{q_u}}\l(\mbf a^\top \bm\xi_{\cdot}\r) \le K_{q_u}C_u \l\vert \mbf a^\top \mbf A_t\r\vert_2  \le K_{q_u} C_u \l\vert \mbf a\r\vert_2 \Vert \mbf A_t\Vert \le K_{q_u} C_uC_A (1+t)^{-\rho_A}.
\]
Then, similarly to the arguments in the proof of Lemma~\ref{lem:verify:linear_xi}~(i), we derive
\[
\sup_{\mbf a=(a_1,\ldots,a_p)^\top\in\R^p:\,\vert \mbf a\vert_2=1} \l\Vert \sum_{h=1}^p a_h  \xi_{h\cdot} \r\Vert_{{q_u},\kappa_u} \le K_{q_u} C_u C_A  \l(1+ \frac{1}{\rho_A-1} \r),
\]
for any $1/2-1/{q_u} < \kappa_u < \rho_A-1$.
\end{proof}

\begin{proof}[Proof of Lemma~\ref{lem:verify:linear_xi}~(iii)]
By Definition~\ref{def:vec_fdm} and~\eqref{eq:A2:addFDM}, for each $t\in[n]$, we have
\[
\omega_{t,q_u}(\bm\xi) \le \l\{ \sum_{i=1}^p \l[\delta_{it,q_u}(\xi)\r]^{q_u} \r\}^{1/q_u} \le K_{q_u}C_uC_A p^{1/q_u}(1+t)^{-\rho_A}.
\]
Hence, for $1/2-1/q_u < \kappa_u <\rho_A - 1$, we have
\begin{align*}
\l\Vert \l\vert \bm\xi_\cdot \r\vert_\infty \r\Vert_{q_u,\kappa_u} &\le K_{q_u}C_uC_A p^{1/q_u} \sup_{m\ge 0}(m+1)^{\kappa_u} \sum_{t=m}^\infty (1+t)^{-\rho_A}\\
&\le K_{q_u}C_uC_A \l(1+\frac{1}{\rho_A-1} \r)p^{1/q_u}.
\end{align*}
\end{proof}

\begin{proof}[Proof of Lemma~\ref{lem:verify:linear_xi}~(iv)]
For $h\ge0$, Assumption~\ref{assum:linear:xi} gives
\[
\bm\Gamma_\xi(h) = \sum_{s=0}^{\infty}\mbf A_{s+h}\mbf A_s^\top.
\]
Hence,
\begin{align*}
\l\Vert\bm\Gamma_\xi(h)\r\Vert_\infty &\le
\sum_{s=0}^{\infty} \l\Vert \mbf A_{s+h}\r\Vert _\infty \l\Vert \mbf A_s\r\Vert_1\\
&\le C_A^2 \sum_{s=0}^{\infty} (1+s+h)^{-\rho_A}(1+s)^{-\rho_A} \le C_A^2\l(1+ \frac{1}{\rho_A-1} \r)(1+h)^{-\rho_A}.
\end{align*}
The same argument, with the roles of the induced $\ell_1$- and $\ell_\infty$-norms interchanged, gives
\[
\l\Vert \bm\Gamma_\xi(h)\r\Vert _1 \le C_A^2\l(1+ \frac{1}{\rho_A-1} \r)(1+h)^{-\rho_A}.
\]
Since $\bm\Gamma_\xi(-h)=\bm\Gamma_\xi(h)^\top$, the claimed bound holds for all $h\in\mathbb Z$. Therefore,
\[
\max_{i\in[p]} \sum_{j=1,j\ne i}^p \l\vert\gamma_{\xi, ij}(0)\r\vert \le \l\Vert \bm\Gamma_\xi(0)\r\Vert_\infty \le C_A^2\l(1+ \frac{1}{\rho_A-1} \r),
\]
and
\begin{align*}
\frac{1}{p}\sum_{i=1}^p\sum_{j=1, j\ne i}^p\sum_{h\ne0} \vert \gamma_{\xi, ij}(h)\vert  &\le \sum_{h\ne0}\l\Vert \bm\Gamma_\xi(h)\r\Vert_\infty\\
&\le C_A^2\l(1+ \frac{1}{\rho_A-1} \r)\sum_{h\ne0}(1+\vert h\vert)^{-\rho_A} \le \frac{2C_A^2}{{\rho_A-1}}\l(1+ \frac{1}{\rho_A-1} \r),
\end{align*}
where the last equality follows from $\rho_A>2$.
\end{proof}

\begin{lemma}
\label{lem:verify:ass8}
Under Assumptions~\ref{assum:common} and~\ref{assum:linear:xi}, we have
\begin{enumerate}[label = (\roman*)]
\item \[
\max_{i\in[p]}\l(\sum_{s=0}^\infty \sum_{h=1}^p \l\vert  A_{s,ih} \r\vert^2 \r) \le C_A^2\l(1+\frac{1}{2\rho_A-1} \r).
\]
\item \[
\max_{j\in[r]} \sum_{s=0}^\infty \sum_{h=1}^p \l\vert \frac{1}{\sqrt{p}}\l(\bm\Lambda^\top \mbf A_s \r)_{j h} \r\vert^2 \le M_\Lambda^2C_A^2\l(1+\frac{1}{2\rho_A-1} \r).
\]
\item 
\[
\max_{j\in[r]}\sum_{s=0}^{\infty} \l\{ \sum_{h=1}^{p} \l\vert \frac{1}{\sqrt{p}}\l(\bm\Lambda^\top \mbf A_s \r)_{jh} \r\vert^2 \r\}^{1/2} \le M_\Lambda C_A \l(1+\frac{1}{\rho_A-1} \r).
\]
\item \[
\max_{j\in[r],h\in[p]}\sum_{s=0}^\infty \l\vert \l(\bm\Lambda^\top \mbf A_s \r)_{j h} \r\vert^2 \le M_\Lambda^2C_A^2\l(1+\frac{1}{2\rho_A-1} \r).
\]
\end{enumerate}
\end{lemma}

\begin{proof}[Proof of Lemma~\ref{lem:verify:ass8}~(i)]
Since
\[
\sum_{h=1}^p \l\vert A_{s,ih} \r\vert^2 \le \l(\sum_{h=1}^p \l\vert A_{s,ih} \r\vert \r)^2 \le \l\Vert \mbf A_s \r\Vert_\infty^2,
\]
we have
\[
\max_{i\in[p]} \l(\sum_{s=0}^\infty \sum_{h=1}^p \l\vert A_{s,ih} \r\vert^2 \r) \le \sum_{s=0}^\infty \l\Vert \mbf A_s \r\Vert_\infty^2 \le C_A^2 \sum_{s=0}^\infty (1+s)^{-2\rho_A} \le C_A^2\l(1+\frac{1}{2\rho_A-1} \r).
\]
\end{proof}

\begin{proof}[Proof of Lemma~\ref{lem:verify:ass8}~(ii)]
For each $j\in[r]$, we have 
\[
\sum_{h=1}^p\l\vert \frac{1}{\sqrt{p}}\l(\bm\Lambda^\top \mbf A_s \r)_{j h} \r\vert^2 = \l\vert \frac{1}{\sqrt{p}} \bm\Lambda_{\cdot j}^\top \mbf A_s\r\vert_2^2 \le \frac{1}{p} \l\vert \bm\Lambda_{\cdot j} \r\vert_2^2 \l\Vert \mbf A_s \r\Vert^2.
\]
By Assumption~\ref{assum:linear:xi}, we have
\[
\l\Vert \mbf A_s \r\Vert \le \l\Vert \mbf A_s \r\Vert_1^{1/2}\l\Vert \mbf A_s \r\Vert_\infty^{1/2}\le C_A(1+s)^{-\rho_A}.
\]
Together with Assumption~\ref{assum:common}~\ref{assum:common:loading}, we have
\begin{align}
\max_{j\in[r]} \l\vert \frac{1}{\sqrt{p}}\l(\bm\Lambda^\top \mbf A_s \r)_{j h} \r\vert^2 \le M_\Lambda^2C_A^2 \frac{1}{p}(1+s)^{-2\rho_A}, \label{eq:ass8:A2}
\end{align}
then,
\[
\max_{j\in[r]} \sum_{s=0}^\infty \sum_{h=1}^p \l\vert \frac{1}{\sqrt{p}}\l(\bm\Lambda^\top \mbf A_s \r)_{j h} \r\vert^2 \le M_\Lambda^2C_A^2\l(1+\frac{1}{2\rho_A-1} \r).
\]
\end{proof}

\begin{proof}[Proof of Lemma~\ref{lem:verify:ass8}~(iii)]
By~\eqref{eq:ass8:A2}, we have
\begin{align}
\max_{j\in[r]}\l\{ \sum_{h=1}^{p} \l\vert \frac{1}{\sqrt{p}}\l(\bm\Lambda^\top \mbf A_s \r)_{jh} \r\vert^2\r\}^{1/2} \le M_\Lambda C_A (1+s)^{-\rho_A},
\nonumber
\end{align}
thus
\begin{align*}
\max_{j\in[r]}\sum_{s=0}^{\infty} \l\{ \sum_{h=1}^{p} \l\vert \frac{1}{\sqrt{p}}\l(\bm\Lambda^\top \mbf A_s \r)_{jh} \r\vert^2 \r\}^{1/2} &\le M_\Lambda C_A \sum_{s=0}^{\infty} (1+s)^{-\rho_A} \\
&= M_\Lambda C_A \l(1 + \frac{1}{\rho_A-1} \r).
\end{align*}
\end{proof}

\begin{proof}[Proof of Lemma~\ref{lem:verify:ass8}~(iv)]
By~\eqref{eq:ass8:A2}, for any $j\in[r]$ and $h\in[p]$, we have
\[
\l\vert\l(\bm\Lambda^\top \mbf A_s \r)_{jh} \r\vert  \le M_\Lambda C_A (1+s)^{-\rho_A}.
\]
Then,
\[
\max_{j\in[r],h\in[p]}\sum_{s=0}^\infty \l\vert \l(\bm\Lambda^\top \mbf A_s \r)_{j h} \r\vert^2 \le M_\Lambda^2 C_A^2 \sum_{s=0}^\infty (1+s)^{-2\rho_A} \le M_\Lambda^2C_A^2\l(1+\frac{1}{2\rho_A-1} \r).
\]
\end{proof}

\begin{lemma}
\label{lem:concen:F_xi_lamAu}
Suppose Assumptions~\ref{assum:common} and \ref{assum:linear:xi} hold, and let $q=\min(q_F,q_u)$ where $q_F$ and $q_u$ are specified in Assumption~\ref{assum:common}~\ref{assum:common:fdm} and Assumption~\ref{assum:linear:xi}.
For $\delta\in(0,1)$, we define
\begin{align}
&\mc E_{12} = \l\{\max_{t\in[n]} \l\vert \bm\xi_t\r\vert_\infty \le \eps_{12}(\delta)\r\} \text{\ with}\nonumber\\
&\eps_{12}(\delta)=  K_q(1+C_u)C_A \l(1+\frac{1}{2\rho_A-1} \r)^{1/2} \l(\frac{pn}{\delta}\r)^{1/q},
\label{eq:event:xi_single}\\
&\mc E_{13} = \l\{\max_{t\in[n]} \l\vert \mbf F_t\r\vert_\infty \le \eps_{13}(\delta)\r\} \text{\ with\ } \eps_{13}(\delta)=  K_F \l(\frac{nr}{\delta}\r)^{1/q},
\label{eq:event:F_single}\\
&\mc E_{14} = \l\{\max_{t\in[n]}\l\vert \sum_{s=0}^\infty  \frac{1}{\sqrt{p}} \bm\Lambda^\top \mbf A_s \mbf u_{t-s} \r\vert_\infty \le \eps_{14}(\delta)\r\} \text{\ with}\nonumber\\
&\eps_{14}(\delta)=   K_q(1+C_u)M_\Lambda C_A\l(1+\frac{1}{\rho_A-1} \r) \l(\frac{nr}{\delta}\r)^{1/q}.
\label{eq:event:lam_u}
\end{align}
Then for every $\delta\in(0,1)$, each of the following statements holds:
\begin{enumerate}[label = (\roman*)]
\item \label{item:event:xi_single}
$\p\l(\mc E_{12} \r) \ge 1-\delta$.
\item \label{item:event:F_single}
$\p\l(\mc E_{13} \r) \ge 1-\delta$.
\item \label{item:event:lam_u}
$\p\l(\mc E_{14} \r) \ge 1-\delta$.
\end{enumerate}
\end{lemma}

\begin{proof}[Proof of Lemma~\ref{lem:concen:F_xi_lamAu}~\ref{item:event:xi_single}]
For each $t\in[n]$ and $i\in[p]$, by the linear process expansion of $\bm\xi_t$ in Assumption~\ref{assum:linear:xi},  Lemmas~\ref{lem:rosenthal} and~\ref{lem:verify:ass8}~(i), we have
\begin{align*}
&\quad\;\max_{i\in[p]} \max_{t\in[n]}\l\Vert \xi_{it}\r\Vert_q \\
&\le \max_{i\in[p]} \max_{t\in[n]}K_q \l\{ \l(\sum_{s=0}^\infty \sum_{h=1}^p \l\vert A_{s,ih} \r\vert^q \l\Vert u_{h,t-s}\r\Vert_q^q \r)^{1/q}+ \l(\sum_{s=0}^\infty \sum_{h=1}^p \l\vert A_{s,ih} \r\vert^2 \l\Vert u_{h,t-s}\r\Vert_2^2 \r)^{1/2} \r\}\\
&\le \max_{i\in[p]}K_q \l\{ C_u\l(\sum_{s=0}^\infty \sum_{h=1}^p \l\vert A_{s,ih} \r\vert^q \r)^{1/q} + \l(\sum_{s=0}^\infty \sum_{h=1}^p \l\vert A_{s,ih} \r\vert^2  \r)^{1/2} \r\}\\
&\le \max_{i\in[p]}K_q(1+C_u) \l(\sum_{s=0}^\infty \sum_{h=1}^p \l\vert A_{s,ih} \r\vert^2  \r)^{1/2}\\
&\le K_q(1+C_u)C_A \l(1+\frac{1}{2\rho_A-1} \r)^{1/2},
\end{align*}
where $K_q$ is defined in Lemma~\ref{lem:rosenthal} depend only on $q$.
Applying the Bonferroni correction and Markov’s inequality, for every $x> 0$, we have 
\begin{align*}
\p\l(\max_{t\in[n]} \l\vert \bm \xi_t \r\vert_\infty >x \r) &\le \sum_{t=1}^n \sum_{i=1}^p \p\l( \l\vert \xi_{it} \r\vert >x \r) \\
&\le \sum_{t=1}^n \sum_{i=1}^p \frac{\E\l(\l\vert \xi_{it} \r\vert^q\r)}{x^q} \\
&\le \l\{ K_q(1+C_u)C_A \l(1+\frac{1}{2\rho_A-1} \r)^{1/2} \r\}^q  np x^{-q}.
\end{align*} 
Taking 
\[
x = \eps_{12}(\delta) = K_q(1+C_u)C_A \l(1+\frac{1}{2\rho_A-1} \r)^{1/2} \l(\frac{pn}{\delta}\r)^{1/q}.
\]
We therefore have
\[
\max_{t\in[n]} \l\vert \bm \xi_t \r\vert_\infty \le \eps_{12}(\delta),
\]
with probability at least $1-\delta$.
\end{proof}

\begin{proof}[Proof of Lemma~\ref{lem:concen:F_xi_lamAu}~\ref{item:event:F_single}]
By Assumption~\ref{assum:common}~\ref{assum:common:fdm} and Bonferroni correction, we have
\begin{align*}
\p\l(\max_{t\in[n]} \l\vert \mbf F_t \r\vert_\infty >x \r) \le \sum_{t=1}^n \sum_{j=1}^r \p\l( \l\vert F_{jt} \r\vert >x \r)  \le \sum_{t=1}^n \sum_{j=1}^r \frac{\E(\l\vert F_{jt} \r\vert^q)}{x^q} \le nrK_F^q x^{-q}
\end{align*}
Taking 
\[
x = \eps_{13}(\delta) = K_F \l(\frac{nr}{\delta} \r)^{1/q},
\]
thus have
\[
\max_{t\in[n]} \l\vert \mbf F_t \r\vert_\infty \le \eps_{13}(\delta),
\]
with probability at least $1-\delta$.
\end{proof}

\begin{proof}[Proof of Lemma~\ref{lem:concen:F_xi_lamAu}~\ref{item:event:lam_u}]
By Lemmas~\ref{lem:rosenthal} and~\ref{lem:verify:ass8}~(iii), for any $j\in[r]$, there exists some constant $K_q> 0$ which depends only on $q$ such that
\begin{align*}
&\quad\;\max_{t\in[n]} \l\Vert  \sum_{s=0}^\infty \sum_{h=1}^p \frac{1}{\sqrt{p}}  \l(\bm\Lambda^\top \mbf A_s \r)_{j h} u_{h,t-s} \r\Vert_q \\
&\le K_q \max_{t\in[n]} \l\{ C_u\l[ \sum_{s=0}^\infty \sum_{h=1}^p \l\vert \frac{1}{\sqrt{p}}  \l(\bm\Lambda^\top \mbf A_s \r)_{j h} \r\vert^q \r]^{1/q} +\l[ \sum_{s=0}^\infty \sum_{h=1}^p \l\vert \frac{1}{\sqrt{p}}  \l(\bm\Lambda^\top \mbf A_s \r)_{j h} \r\vert^2 \r]^{1/2}\r\}\\
&\le K_q(1+C_u) \max_{t\in[n]} \l\{ \sum_{s=0}^\infty \sum_{h=1}^p \l\vert \frac{1}{\sqrt{p}}  \l(\bm\Lambda^\top \mbf A_s \r)_{j h} \r\vert^2 \r\}^{1/2}\\
&\le K_q(1+C_u)\max_{t\in[n]}\sum_{s=0}^\infty \l\{ \sum_{h=1}^p \l\vert \frac{1}{\sqrt{p}}  \l(\bm\Lambda^\top \mbf A_s \r)_{j h} \r\vert^2 \r\}^{1/2} \\
&\le K_q(1+C_u)M_\Lambda C_A \l(1+\frac{1}{\rho_A-1} \r) .
\end{align*}
Therefore, by Markov's inequality and the Bonferroni correction, we have
\[
\p\l( \max_{t\in[n]}\l\vert \sum_{s=0}^\infty  \frac{1}{\sqrt{p}} \bm\Lambda^\top \mbf A_s \mbf u_{t-s} \r\vert_\infty > x\r)
\le nr \l[2K_qM_\Lambda C_A \l(1+\frac{1}{\rho_A-1} \r) \r]^q x^{-q},
\]
from which we take
\[
x = \eps_{14}(\delta)= K_q(1+C_u)M_\Lambda C_A \l(1+\frac{1}{\rho_A-1} \r) \l(\frac{nr}{\delta}\r)^{1/q},
\]
then
\begin{align}
\max_{t\in[n]}\l\vert \sum_{s=0}^\infty  \frac{1}{\sqrt{p}} \bm\Lambda^\top \mbf A_s \mbf u_{t-s} \r\vert_\infty \le \eps_{14}(\delta),\nonumber
\end{align}
with probability at least $1-\delta$.
\end{proof}

\medskip

By Lemma~\ref{lem:verify:linear_xi}, Assumption~\ref{assum:linear:xi} implies Assumption~\ref{assum:idio}. Therefore, all results established under Assumption~\ref{assum:idio} continue to hold under Assumption~\ref{assum:linear:xi}.
Hence, for $\delta\in(0,1)$, we work on the joint event $\mc E_F(\delta)$ in the following Lemmas~\ref{lem:W2}, \ref{lem:W3} and~\ref{lem:W1}, where
\begin{align}
\mc E_F(\delta) = \bigcap_{i\in[14]\backslash\{7,8,9,10,11\}} \mc E_i(\delta/9). 
\label{eq:event:joint:F}
\end{align}
The events $\mc E_i(\delta/9), i\in[14]\backslash\{7,8,9,10,11\}$ are defined in~\eqref{eq:event:X}, \eqref{eq:event:F}, \eqref{eq:event:xi}, \eqref{eq:event:Fxi}, \eqref{eq:event:F_xi_lam}, \eqref{eq:event:xi_lam}, \eqref{eq:event:xi_single}, \eqref{eq:event:F_single} and~\eqref{eq:event:lam_u}, respectively. Note that the Gaussian approximation result in Lemma~\ref{lem:F_gaussian} does not require these events.
For the choice of $\delta$ in~\eqref{eq:f:delta}, the calculation following~\eqref{eq:f:delta} gives
\[
\max_{j\in[4]}\eps_j(\delta/9) + \frac{1}{p} \lesssim \sqrt{\frac{\log(pn)}{n}} + \frac{1}{p}.
\]
Since $p\le n^{(q-2)/(q+2)}$, the RHS tends to zero as $n,p\to \infty$. Hence the small-error conditions in~\eqref{eq:pca:small_error_3} of Lemma~\ref{prop:nonasym:loading}, \eqref{eq:pca:small_error_1} of Lemma~\ref{lem:pca:eigenvectors} and~\eqref{eq:pca:small_error_2} of Lemma~\ref{lem:nonasym:H} hold with probability level $\delta/9$, for all sufficiently large $n$ and $p$.

\begin{lemma}
\label{lem:W2}
Suppose that Assumptions~\ref{assum:common}, \ref{assum:indep}, \ref{assum:eigval} and~\ref{assum:linear:xi} hold. Let us write $q = \min(q_F, q_u)$ with $q_F$ and $q_u$ which are specified in Assumption~\ref{assum:common}~\ref{assum:common:fdm} and Assumption~\ref{assum:linear:xi}. 
For $\delta\in(0,1)$, we work on the joint event $\mc E_{F}(\delta)$ as defined in~\eqref{eq:event:joint:F}, and suppose that~\eqref{eq:pca:small_error_3} of Lemma~\ref{prop:nonasym:loading}, \eqref{eq:pca:small_error_1} of Lemma~\ref{lem:pca:eigenvectors} and~\eqref{eq:pca:small_error_2} of Lemma~\ref{lem:nonasym:H} hold with the probability level $\delta/9$. 
Then we have
\[
\max_{t\in[n]} \vert R_{F,t,1} \vert_\infty \le\frac{4C_{\Lambda H,1} }{3\alpha_{\chi,r}}\sqrt{p} \,\eps_{12}(\delta/9)\l\{\eps_3(\delta/9)  + \eps_4(\delta/9)   +\frac{1}{p}\r\}.
\]
\end{lemma}

\begin{proof}[Proof of Lemma~\ref{lem:W2}]
Recalling the definition of $R_{F,t,1}$ in~\eqref{eq:decomp:R}, by Lemmas~\ref{lem:concen:F_xi_lamAu}~\ref{item:event:xi_single}, \ref{lem:nonasym:pca}~\ref{item:pca:inverse} and Lemma~\ref{prop:nonasym:loading}~\ref{item:nonasymp:loading}, we have
\begin{align*}
\max_{t\in[n]}\l\vert R_{F,t,1} \r\vert_\infty &=\max_{t\in[n]}\l\vert\l( \frac{\wh{\mbf M}}{p} \r)^{-1}\frac{
(\wh{\bm \Lambda} - \bm\Lambda\wh{\mbf H})^\top}{\sqrt{p}} \bm\xi_t \r\vert_\infty\\
&\le \sqrt{p}\l\Vert \l( \frac{\wh{\mbf M}}{p} \r)^{-1} \r\Vert \l\vert \frac{
\wh{\bm \Lambda} - \bm\Lambda\wh{\mbf H}}{\sqrt{p}} \r\vert_2 \max_{t\in[n]}\l\vert\bm\xi_t \r\vert_\infty\\
&\le \frac{4C_{\Lambda H,1} }{3\alpha_{\chi,r}}\sqrt{p} \,\eps_{12}(\delta/9)\l\{\eps_3(\delta/9)  + \eps_4(\delta/9)   +\frac{1}{p}\r\}.
\end{align*}
\end{proof}

\begin{lemma}
\label{lem:W3}
Let all conditions in Lemma~\ref{lem:W2} hold. Then we have
\begin{align*}
&\quad\;\max_{t\in[n]} \l\vert R_{F,t,2} \r\vert_\infty \\
&\le \sqrt{r}C_{\Lambda H,3} \sqrt{p}\,\eps_{13}(\delta/9) \l\{\eps_5(\delta/9) + \eps_{6}(\delta/9) +\frac{1}{p} + \l( \eps_3(\delta/9) + \eps_4(\delta/9) +\frac{1}{p} \r)^2\r\}.
\end{align*}
\end{lemma}

\begin{proof}[Proof of Lemma~\ref{lem:W3}]
By the definition of $R_{F,t,2}$ in~\eqref{eq:decomp:R}, and Lemmas~\ref{lem:nonasym:loading:lam}~\ref{item:nonasym:lam-H} and~\ref{lem:concen:F_xi_lamAu}~\ref{item:event:F_single}, we have
\begin{align*}
&\quad\;\max_{t\in[n]} \l\vert R_{F,t,2} \r\vert_\infty \\
&= \max_{t\in[n]} \l\vert \sqrt{p}\l[ \l( \frac{\wh{\mbf M}}{p} \r)^{-1}\frac{\wh{\bm \Lambda}^\top \bm\Lambda}{p} - \wh{\mbf H}^{-1} \r]\mbf F_t \r\vert_\infty\\
&= \max_{t\in[n]} \l\vert \sqrt{p} \l[\l(\wh{\bm\Lambda}^\top \wh{\bm\Lambda}\r)^{-1}\wh{\bm \Lambda}^\top \bm\Lambda - \wh{\mbf H}^{-1}\r] \mbf F_t\r\vert_\infty\\
&\le \sqrt{pr} \l\Vert \l(\wh{\bm\Lambda}^\top \wh{\bm\Lambda}\r)^{-1}\wh{\bm \Lambda}^\top \bm\Lambda - \wh{\mbf H}^{-1} \r\Vert \max_{t\in[n]} \l\vert \mbf F_t\r\vert_\infty\\
&\le \sqrt{r}C_{\Lambda H,3} \sqrt{p}\,\eps_{13}(\delta/9) \l\{\eps_5(\delta/9) + \eps_{6}(\delta/9) +\frac{1}{p} + \l( \eps_3(\delta/9) + \eps_4(\delta/9) +\frac{1}{p} \r)^2\r\}.
\end{align*} 
\end{proof}

\begin{lemma}
\label{lem:W1}
Let all conditions in Lemma~\ref{lem:W2} hold. Then we have
\begin{align*}
\max_{t\in[n]} \vert R_{F,t,3} \vert_\infty \le \sqrt{r} C_{H,3}\eps_{14}(\delta/9)\l\{ \eps_1(\delta/9) + \eps_2(\delta/9) + \frac1{\sqrt p} \r\}.
\end{align*}
\end{lemma}

\begin{proof}[Proof of Lemma~\ref{lem:W1}]
Recalling the definition of $R_{F,t,3}$ in~\eqref{eq:decomp:R} and of $\bm\eta_{F,t}$ in~\eqref{eq:eta_F}, by Lemmas~\ref{lem:concen:F_xi_lamAu}~\ref{item:event:lam_u} and~\ref{lem:nonasym:H}~\ref{item:nonasym:Mhat-Hhat} we have
\begin{align}
\max_{t\in[n]} \l\vert R_{F,t,3}  \r\vert_\infty
& = \max_{t\in[n]} \l\vert \l(\frac{\wh{\mbf M}}{p}\r)^{-1} \wh{\mbf H}^{\top} \frac{1}{\sqrt p} \bm \Lambda^\top \bm\xi_t - \mbf J_0\bm\eta_{F,t}\r\vert_\infty\nonumber\\
&= \max_{t\in[n]} \l\vert \l(\frac{\wh{\mbf M}}{p}\r)^{-1} \wh{\mbf H}^{\top} \frac{1}{\sqrt p} \bm \Lambda^\top \bm\xi_t - \mbf M_0^{-1} \mbf J_0 \mbf V_0^\top \bm\Gamma_F^{1/2} \frac{1}{\sqrt{p}}\bm\Lambda^\top \bm\xi_t \r\vert_\infty\nonumber\\
&\le \sqrt{r} \l\Vert \l( \frac{\wh{\mbf M}}{p} \r)^{-1} \wh{\mbf H}^\top - \mbf M_0^{-1} \mbf J_0 \mbf V_0^\top \bm\Gamma_F^{1/2}  \r\Vert \max_{t\in[n]} \l\vert \frac{1}{\sqrt{p}}\bm\Lambda^\top \bm\xi_t  \r\vert_\infty \nonumber\\
&=\sqrt{r} \l\Vert \l( \frac{\wh{\mbf M}}{p} \r)^{-1} \wh{\mbf H}^\top - \mbf M_0^{-1} \mbf J_0 \mbf V_0^\top \bm\Gamma_F^{1/2}  \r\Vert    \max_{t\in[n]} \l\vert \sum_{s=0}^{\infty}  \sum_{h=1}^p \frac{1}{\sqrt{p}}  \l(\bm\Lambda^\top \mbf A_s \r)_{\cdot h} u_{h,t-s} \r\vert_\infty\nonumber\\
&\le \sqrt{r} C_{H,3}\eps_{14}(\delta/9)\l\{ \eps_1(\delta/9) + \eps_2(\delta/9) + \frac1{\sqrt p} \r\}.\nonumber
\end{align}
\end{proof}

\begin{lemma}\label{lem:F_gaussian}
Under Assumptions~\ref{assum:common}, \ref{assum:indep}, \ref{assum:eigval}, \ref{assum:linear:xi} and~\ref{assum:lrv_f}, we have
\begin{align*}
&\quad\;\sup_{z\ge 0} \l\vert \p\l(\max_{t\in[n]} \l\vert \bm\eta_{F,t} \r\vert_\infty \le z \r) - \p\l( \l\vert \bm\zeta_F \r\vert_\infty \le z \r)\r\vert\\ 
&\lesssim \frac{n^{1/q} \log^{5/2}(pn)}{\sqrt{p}}+ \frac{n^{2/q} \log^3(pn)}{p^{1-2/q}} + \l\{ \frac{n \log^{3q/2-2}(pn)}{p^{q/2-1}}\r\}^{1/(q-2)},
\end{align*}
where $\bm\zeta_F \sim \mc N_{nr}(0,\bm\Theta_F)$ and $\bm\Theta_F$ is defined in Assumption~\ref{assum:lrv_f}.
\end{lemma}

\begin{proof}[Proof of Lemma~\ref{lem:F_gaussian}]
Let us define a stacked vector
\begin{align*}
\mbf G &= \begin{bmatrix}
\bm\eta_{F,1}^\top,\ldots, \bm\eta_{F,n}^\top
\end{bmatrix}^\top \\
&= \begin{bmatrix}
\l(\mbf M_0^{-1} \mbf V_0^\top \bm\Gamma_F^{1/2} \frac{1}{\sqrt{p}}\bm\Lambda^\top \bm\xi_1\r)^\top,\ldots, \l(\mbf M_0^{-1} \mbf V_0^\top \bm\Gamma_F^{1/2} \frac{1}{\sqrt{p}}\bm\Lambda^\top \bm\xi_n\r)^\top
\end{bmatrix}^\top \in\R^{nr}.
\end{align*}
For $t\in[n]$ and $\ell \in[r]$, let $\iota (t,\ell) = r(t - 1) + \ell$ denote the coordinate in the stacked vector corresponding to time $t$ and factor coordinate $\ell$.
For each $h\in[p]$, we also define the $\iota(t,\ell)$-th coordinate of the $nr$-dimensional vector $\mbf g_h$ by 
\[
g_{h,\iota(t,\ell)} = \sum_{j=1}^r \l(\mbf M_0^{-1} \mbf V_0^\top \bm\Gamma_F^{1/2}\r)_{\ell j}\sum_{s=0}^\infty \l(\bm\Lambda^\top \mbf A_s\r)_{jh}u_{h,t-s},\text{\ for \ } t\in[n], \ \ell\in[r],
\]
such that
\[
\mbf G = \frac{1}{\sqrt{p}}\sum_{h=1}^p \mbf g_h.
\]
Note that $\mbf g_h\in\R^{nr}$ are independent over $h$ since the innovations $u_{h,t}$ are independent, while their distributions are allowed to differ across. 

We first verify that the infinite series defining each coordinate of $\mbf g_h$ is well-defined. By Lemmas~\ref{lem:nonasym:H}~\ref{item:nonasym:limit-bound} and~\ref{lem:verify:ass8}~(iv), we have
\[
\max_{\ell\in[r], h\in[p]} \sum_{s=0}^\infty \l\vert\sum_{j=1}^r \l(\mbf M_0^{-1} \mbf V_0^\top \bm\Gamma_F^{1/2}\r)_{\ell j} \l(\bm\Lambda^\top \mbf A_s\r)_{jh} \r\vert^2 \le \frac{rM_FM_\Lambda^2C_A^2}{\alpha_{\chi,r}^2} \l(1+ \frac{1}{2\rho_A-1} \r).
\]
Then by Lemma~\ref{lem:rosenthal}, there exists some constant $K_q > 0$, which depends on $q$ only such that
\begin{align*}
&\quad\;\max_{t\in[n],\ell\in[r], h\in[p]} \l\Vert g_{h,\iota(t,\ell)} \r\Vert_q\\
&=\max_{t\in[n],\ell\in[r], h\in[p]} \l\Vert \sum_{s=0}^\infty \sum_{j=1}^r \l(\mbf M_0^{-1} \mbf V_0^\top \bm\Gamma_F^{1/2}\r)_{\ell j} \l(\bm\Lambda^\top \mbf A_s\r)_{jh} u_{h,t-s} \r\Vert_q \\
&\le K_q\max_{\ell\in[r], h\in[p]} \l\{ \l(\sum_{s=0}^\infty \l\vert\sum_{j=1}^r \l(\mbf M_0^{-1} \mbf V_0^\top \bm\Gamma_F^{1/2}\r)_{\ell j} \l(\bm\Lambda^\top \mbf A_s\r)_{jh} \r\vert^q  \r)^{1/q} \r.\\
&\quad\quad\quad\quad\quad\quad\quad\quad + \l. \l(\sum_{s=0}^\infty \l\vert\sum_{j=1}^r \l(\mbf M_0^{-1} \mbf V_0^\top \bm\Gamma_F^{1/2}\r)_{\ell j} \l(\bm\Lambda^\top \mbf A_s\r)_{jh} \r\vert^2  \r)^{1/2}\r\}\\
&\le  2K_q \max_{\ell\in[r], h\in[p]} \l(\sum_{s=0}^\infty \l\vert\sum_{j=1}^r \l(\mbf M_0^{-1} \mbf V_0^\top \bm\Gamma_F^{1/2}\r)_{\ell j} \l(\bm\Lambda^\top \mbf A_s\r)_{jh} \r\vert^2  \r)^{1/2}\\
&\le \frac{2\sqrt{r}K_q\sqrt{M_F}M_\Lambda C_A}{\alpha_{\chi,r}} \l(1+ \frac{1}{2\rho_A-1} \r)^{1/2}.
\end{align*}

We now verify the conditions of Corollary~2.1~(c) in \citet{chernozhukov2023nearly} for $\mbf G$. 
First, for each $t\in[n]$ and $\ell \in [r]$, by Assumption~\ref{assum:lrv_f},
\[
\sigma_{\iota(t,\ell)}^2 = \frac{1}{p}\sum_{h=1}^p \E\l( g_{h,\iota(t,\ell)} ^2\r) = \Theta_{F,tt,\ell\ell} \ge c_F.
\]
Therefore, for every $h\in[p]$, 
\begin{align*}
\l\Vert \max_{t\in[n],\ell\in[r]} \l\vert \frac{g_{h,\iota(t,\ell)}}{\sigma_{\iota(t,\ell)}}\r\vert \r\Vert_q &\le \frac{1}{\sqrt{c_F}}\l\Vert \max_{t\in[n],\ell\in[r]} \l\vert {g_{h,\iota(t,\ell)}}\r\vert \r\Vert_q  \\
&\le  \frac{1}{\sqrt{c_F}} \l[\sum_{t=1}^n\sum_{\ell=1}^r \E\l(\l\vert {g_{h,\iota(t,\ell)}}\r\vert^q \r) \r]^{1/q}\\
&\le \frac{2r^{1/2+1/q}K_q\sqrt{M_F}M_\Lambda C_A}{\sqrt{c_F}\alpha_{\chi,r}}  \l(1+ \frac{1}{2\rho_A-1} \r)^{1/2} n^{1/q}.
\end{align*}
Also, since $q > 4$, we have
\[
\max_{t\in[n],\ell\in[r]}\frac{1}{p}\sum_{h=1}^p \E\l(\l\vert \frac{g_{h,\iota(t,\ell)} }{\sigma_{\iota(t,\ell)}}\r\vert^{4} \r) \le \frac{16r^{2}K_q^4 M_F^{2}M_\Lambda^4 C_A^4}{c_F^2\alpha_{\chi,r}^4} \l(1+ \frac{1}{2\rho_A-1} \r)^{2}.
\]
Then the conditions~(E.3) and~(M) in \citet{chernozhukov2023nearly} are satisfied with $B_n = C_B n^{1/q}$ provided that
\begin{align*}
C_B = &\max\l\{1, \frac{4rK_q^2M_FM_\Lambda^2 C_A^2}{c_F \alpha_{\chi,r}^2} \l(1+ \frac{1}{2\rho_A-1} \r), \r.\\
&\qquad\qquad\l.\frac{2r^{1/2+1/q}K_q\sqrt{M_F}M_\Lambda C_A}{\sqrt{c_F}\alpha_{\chi,r}}  \l(1+ \frac{1}{2\rho_A-1} \r)^{1/2} \r\},
\end{align*}
which is independent of $n$ and $p$. 
Then, we replace $\sigma_{*,W}^2$ in~\cite{chernozhukov2023nearly} by $\mu_{\min}\l(\diag^{-1/2}(\bm\Theta_F)\bm\Theta_F \diag^{-1/2}(\bm\Theta_F) \r)$ which is greater than $c_F$ by Assumption~\ref{assum:lrv_f}. Then Corollary~2.1~(c) of \citet{chernozhukov2023nearly} gives
\begin{align*}
&\quad\;\sup_{z\ge 0} \l\vert \p\l( \l\vert \mbf G\r\vert_\infty \le z \r) - \p\l( \l\vert \bm\zeta_F \r\vert_\infty \le z \r)\r\vert \\&\lesssim \frac{B_n \log^{3/2}(nr) \log(p)}{\sqrt{p}\,c_F}+ \frac{B_n^2 \log^2(nr)\log(p)}{p^{1-2/q}\,c_F} + \l\{ \frac{B_n^q \log^{3q/2-4}(nr)\log(p) \log(pnr)}{p^{q/2-1}\,c_F^{q/2}}\r\}^{1/(q-2)} \\
&\lesssim \frac{n^{1/q} \log^{3/2}(nr) \log(p)}{\sqrt{p}}+ \frac{n^{2/q} \log^2(nr)\log(p)}{p^{1-2/q}} + \l\{ \frac{n \log^{3q/2-4}(nr)\log(p) \log(pnr)}{p^{q/2-1}}\r\}^{1/(q-2)} \\
&\lesssim \frac{n^{1/q} \log^{5/2}(pn)}{\sqrt{p}}+ \frac{n^{2/q} \log^3(pn)}{p^{1-2/q}} + \l\{ \frac{n \log^{3q/2-2}(pn)}{p^{q/2-1}}\r\}^{1/(q-2)}.
\end{align*}
\end{proof}

\subsection{Gaussian approximation of the common component estimation error}
\label{app:gauss:cc}

Throughout this section, we write $\bm\Theta_\chi$ for $\bm\Theta_\chi(\mbf F)$ and similarly suppress the dependence on $\mbf F$ in its blocks and entries.

\begin{proof}[Proof of Theorem~\ref{thm:vec_simul_cc}]

For every $i\in[p]$ and $t\in[n]$, we have
\begin{align}
\min(\sqrt{p}, \sqrt{n}) \l(\wh{\chi}_{it} - \chi_{it} \r) & = \min(\sqrt{p}, \sqrt{n}) \bm\lambda_i^\top \wh{\mbf H}\l(\wh{\mbf F}_t - \wh{\mbf H}^{-1}\mbf F_t \r) \nn \\
& \qquad + \min(\sqrt{p}, \sqrt{n}) \l(\wh{\bm\lambda}_i - \wh{\mbf H}^\top \bm\lambda_i \r)^\top \wh{\mbf H}^{-1}\mbf F_t \nn \\
&\qquad + \min(\sqrt{p}, \sqrt{n})  \l(\wh{\bm\lambda}_i - \wh{\mbf H}^\top \bm\lambda_i \r)^\top\l(\wh{\mbf F}_t - \wh{\mbf H}^{-1}\mbf F_t \r).
\label{eq:chi_decomp}
\end{align}

On the event $\{\mu_{\min}({\mbf F^\top\mbf F}/{n}) \ge {m_F}/{2}\}$, recalling~\eqref{eq:eta_chi}, we have
\begin{align}
\eta_{\chi,it}  =  \min(\sqrt{p}, \sqrt{n}) \l\{\bm\lambda_i^\top \l(\frac{\bm\Lambda^\top\bm\Lambda}{p}\r)^{-1} \frac{\bm\Lambda^\top\bm\xi_t}{p} + \mbf F_t^\top\l(\frac{\mbf F^\top\mbf F}{n }\r)^{-1} \frac1n \sum_{s=1}^n \mbf F_s\xi_{is} \r\},\nn
\end{align}
we then consider the event $\mc E_\chi(\delta)$ defined in~\eqref{eq:event:joint:chi}, which holds with probability at least $1-\delta$.

For any fixed $z\ge 0$, we have
\begin{align*}
&\quad\;\l\{\max_{t\in[n]} \l\vert \bm\eta_{\chi,t} \r\vert_\infty \le  z- \eps_{\chi, n, p}(\delta/11)  \r\} \\
&\qquad\cap \l\{\max_{i\in[p],t\in[n]} \l\vert \min(\sqrt{p} ,\sqrt{n})\l(\wh{\chi}_{it}-\chi_{it} \r) - \eta_{\chi,it} \r\vert \le \eps_{\chi, n, p}(\delta/11) \r\} \\
&\subset \l\{\min(\sqrt{p}, \sqrt{n})\max_{i\in[p]} \max_{t\in[n]}\l\vert\wh{\chi}_{it} - \chi_{it} \r\vert \le  z\r\},
\end{align*}
while
\begin{align*}
&\quad\;\l\{\min(\sqrt{p}, \sqrt{n})\max_{i\in[p]} \max_{t\in[n]}\l\vert\wh{\chi}_{it} - \chi_{it} \r\vert \le  z\r\}\\
&\qquad
\cap \l\{\max_{i\in[p],t\in[n]} \l\vert \min(\sqrt{p} ,\sqrt{n})\l(\wh{\chi}_{it}-\chi_{it} \r) - \eta_{\chi,it} \r\vert \le  \eps_{\chi, n, p}(\delta/11) \r\} \\
&\subset \l\{\max_{t\in[n]} \l\vert \bm\eta_{\chi,t} \r\vert_\infty \le z+ \eps_{\chi, n, p}(\delta/11) \r\}.
\end{align*}
This, together with Lemma~\ref{lem:cc-eta} give
\begin{align*}
&\quad\; \p\l(\max_{t\in[n]} \l\vert \bm\eta_{\chi,t} \r\vert_\infty \le z-\eps_{\chi, n, p}(\delta/11) \big\vert \sigma(\mbf F) \r) - \p\l(\l[\mc E_\chi(\delta)\r]^c \big\vert \sigma(\mbf F)\r)\\
&\le \p\l(\min(\sqrt{p}, \sqrt{n})\max_{i\in[p]} \max_{t\in[n]}\l\vert\wh{\chi}_{it} - \chi_{it} \r\vert \le z\big\vert \sigma(\mbf F) \r)\\
&\le \p\l(\max_{t\in[n]} \l\vert \bm\eta_{\chi,t} \r\vert_\infty \le z+\eps_{\chi, n, p}(\delta/11) \big\vert \sigma(\mbf F) \r) + \p\l(\l[\mc E_\chi(\delta)\r]^c \big\vert \sigma(\mbf F)\r).
\end{align*}

Let $\bm\zeta_\chi$ be as in Lemma~\ref{lem:eta-zeta}. Combining the above inequalities with Lemma~\ref{lem:eta-zeta}, we obtain, almost surely on $\{\mu_{\min}({\mbf F^\top\mbf F}/{n}) \ge {m_F}/{2}\}$,
\begin{align}
&\quad\;\sup_{z\ge 0} \l\vert \p\l(\min(\sqrt{p}, \sqrt{n})\max_{i\in[p]} \max_{t\in[n]}\l\vert\wh{\chi}_{it} - \chi_{it} \r\vert \le z\vert \sigma(\mbf F) \r) - \p\l(\l\vert\bm\zeta_\chi \r\vert_\infty \le z \vert \sigma(\mbf F)\r) \r\vert \nn\\
&\le \sup_{z\ge 0} \l\vert \p\l(\max_{t\in[n]} \l\vert \bm\eta_{\chi,t} \r\vert_\infty \le z\vert \sigma(\mbf F) \r) - \p\l(\l\vert\bm\zeta_\chi \r\vert_\infty \le z\vert \sigma(\mbf F) \r) \r\vert \nn\\
&\qquad + \sup_{z\ge 0} \p\l(z-\eps_{\chi, n, p}(\delta/11) \le \l\vert \bm\zeta_{\chi} \r\vert_\infty \le z+\eps_{\chi, n, p}(\delta/11) \vert \sigma(\mbf F)\r) + \p\l(\l[\mc E_\chi(\delta)\r]^c \big\vert \sigma(\mbf F)\r) \nn \\
&\lesssim \l\{ \frac{B_n^2 \log^5(pn)}{pn} \r\}^{1/4} + \frac{B_n \log^{3/2-1/q}(pn)}{(pn)^{1/2-1/q}} \nn\\
&\qquad + \sup_{z\ge 0} \p\l(z-\eps_{\chi, n, p}(\delta/11) \le \l\vert \bm\zeta_{\chi} \r\vert_\infty \le z+\eps_{\chi, n, p}(\delta/11) \vert \sigma(\mbf F)\r) + \p\l(\l[\mc E_\chi(\delta)\r]^c \big\vert \sigma(\mbf F)\r). \label{eq:thm_cc_1}
\end{align}

By Assumption~\ref{assum:lrv_cc}, the marginal variances of $\bm\zeta_\chi \vert \sigma(\mbf F)$ are bounded below by $c_\chi > 0$. Then conditionally on $\sigma(\mbf F)$ and almost surely on $\{\mu_{\min}({\mbf F^\top\mbf F}/{n}) \ge {m_F}/{2}\}$, Lemma~\ref{lem:anti-concen} gives
\begin{align}
\sup_{z\ge 0} \p\l(z-\eps_{\chi, n, p}(\delta/11) \le \l\vert \bm\zeta_{\chi} \r\vert_\infty \le z+\eps_{\chi, n, p}(\delta/11) \vert \sigma(\mbf F)\r) \lesssim  \sqrt{\log(pn)} \eps_{\chi, n, p}(\delta/11),
\label{eq:anti_cc}
\end{align}
Note that the application of Lemma~\ref{lem:anti-concen} remains valid when $\bm\Theta_\chi$ is singular, since it requires only a uniform positive lower bound on its diagonal entries.
The two exceptional events are controlled separately. For $\delta\in(0,1)$, by~\eqref{eq:exp_E_chi}, we have $\E\l(\p([\mc E_\chi(\delta)]^c \vert \sigma(\mbf F))\r)\le\delta$. Moreover, provided that~\eqref{eq:pca:small_error_2} of Lemma~\ref{lem:nonasym:H} holds with probability level $\delta/11$, we have $\p\l(\mu_{\min}(\mbf F^\top\mbf F/n)<m_F/2\r)\le\delta/11$. Since the conditional distributional distance is bounded by one on the latter exceptional event, both contributions can be absorbed into the existing $O(\delta)$ term.
Therefore, substituting~\eqref{eq:anti_cc} into~\eqref{eq:thm_cc_1} and taking expectations and applying Lemma~\ref{lem:eta-zeta} give
\begin{align}
&\quad\;\E\l(\sup_{z\ge 0} \l\vert \p\l(\min(\sqrt{p}, \sqrt{n})\max_{i\in[p]} \max_{t\in[n]}\l\vert\wh{\chi}_{it} - \chi_{it} \r\vert \le z \big\vert \sigma(\mbf F) \r) - \p\l(\l\vert\bm\zeta_\chi \r\vert_\infty \le z \big\vert \sigma(\mbf F) \r) \r\vert  \r)\nn\\
&\lesssim \l\{ \min(p,n) \l( \frac{1}{p}+n^{2/q-1} \r)^2 \log^5(pn) \r\}^{1/4} \nn\\
&\quad+ \min(\sqrt p,\sqrt n) \l( \frac{1}{p}+n^{2/q-1}  \r) (pn)^{1/q}\log^{3/2-1/q}(pn) + \delta + \sqrt{\log(pn)} \eps_{\chi, n, p}(\delta/11).
\label{eq:proof:cc:1}
\end{align}

Since the distributional distance is bounded by one, it suffices to consider $n$ and $p$ for which the RHS of~\eqref{eq:proof:cc:1} is smaller than a sufficiently small fixed constant. In particular, $n^{2/(q-2)}\log^{(3q-2)/(q-2)}(pn) \le p$ and $\min(p,n) p^{2/q} \log^{3-2/q}(pn) \le n^{2-6/q}$. Consequently, $\log(pn) = O(\log(n))$.
We then take 
\begin{align}
\delta &= \l\{ \min(\sqrt{p},\sqrt{n})\log^{1/2}(pn) \l[ n^{1/q-1}\log(pn)+n^{1/q}p^{-1} \r] \r\}^{q/(q+1)}\nn\\
&\quad\vee \l\{ \min(\sqrt{p},\sqrt{n})\log^{1/2}(pn) \l[n^{2/q-1/2}p^{-1/2}+n^{2/q-1} \r] \r\}^{q/(q+2)} \nn\\
&\quad\vee \l\{ \min(\sqrt{p},\sqrt{n}) n^{5/q-2}p^{4/q}\log^{9/2}(pn) \r\}^{q/(q+5)}.
\label{eq:cc:delta}
\end{align}
Under~\eqref{eq:cc:delta}, we have
\begin{align*}
&\quad\;\E\l(\sup_{z\ge 0} \l\vert \p\l(\min(\sqrt{p}, \sqrt{n})\max_{i\in[p]} \max_{t\in[n]}\l\vert\wh{\chi}_{it} - \chi_{it} \r\vert \le z \big\vert \sigma(\mbf F) \r) - \p\l(\l\vert\bm\zeta_\chi \r\vert_\infty \le z \big\vert \sigma(\mbf F) \r) \r\vert  \r)\\
&\lesssim \l[ \min(p,n) \l( \frac{1}{p}+ \frac{1}{n^{1-2/q}} \r)^2 \log^5(pn) \r]^{1/4} + \l[\min(\sqrt{p},\sqrt{n})  \frac{p^{4/q} \log^{9/2}(pn) }{n^{2-5/q}}\r]^{q/(q+5)}  \\
&\qquad + \min(\sqrt{p},\sqrt{n})\l( \frac{n^{1/q}}{p^{1-1/q}}+ \frac{p^{1/q}}{n^{1-3/q}} \r)  \log^{3/2-1/q}(pn).
\end{align*}
Under Assumption~\ref{assum:dim:cc}, we have
\begin{align*}
&\quad\;\E\l(\sup_{z\ge 0} \l\vert \p\l(\min(\sqrt{p}, \sqrt{n})\max_{i\in[p]} \max_{t\in[n]}\l\vert\wh{\chi}_{it} - \chi_{it} \r\vert \le z \big\vert \sigma(\mbf F) \r) - \p\l(\l\vert\bm\zeta_\chi \r\vert_\infty \le z \big\vert \sigma(\mbf F) \r) \r\vert  \r)\\
& \lesssim \l\{\frac{\log^5(pn)}{\min(p, n^{1 - 4/q})}\r\}^{1/4}
+ \l\{\frac{n^{2/(q-2)}\log^{(3q-2)/(q-2)}(pn)}{p}\r\}^{(q-2)/(2q)} \\
& \qquad + \l\{\frac{\min(p, n)\, p^{2/q}\log^{3-2/q}(pn)}{n^{2-6/q}}\r\}^{1/2}
+ \l\{\frac{\min(p, n)\, p^{8/q}\log^9(pn)}{n^{4-10/q}}\r\}^{q/(2q + 10)} \to 0.
\end{align*}

In addition, the corresponding unconditional bound follows by the tower property,
\begin{align*}
&\quad\;\sup_{z\ge 0} \l\vert \p\l(\min(\sqrt{p}, \sqrt{n})\max_{i\in[p]} \max_{t\in[n]}\l\vert\wh{\chi}_{it} - \chi_{it} \r\vert \le z \r) - \p\l(\l\vert\bm\zeta_\chi \r\vert_\infty \le z \r) \r\vert \nn\\
&\le \E\l(\sup_{z\ge 0} \l\vert \p\l(\min(\sqrt{p}, \sqrt{n})\max_{i\in[p]} \max_{t\in[n]}\l\vert\wh{\chi}_{it} - \chi_{it} \r\vert \le z \big\vert \sigma(\mbf F) \r) - \p\l(\l\vert\bm\zeta_\chi \r\vert_\infty \le z \big\vert \sigma(\mbf F) \r) \r\vert  \r).
\end{align*}
\end{proof}

\subsubsection{Supporting lemmas}

\begin{lemma}
\label{lem:fxixi_upper}
Suppose that Assumptions~\ref{assum:common}, \ref{assum:indep} and~\ref{assum:linear:xi} hold. Let us write $q = \min(q_F, q_u)$ with $q_F$ and $q_u$ which are specified in Assumption~\ref{assum:common}~\ref{assum:common:fdm} and Assumption~\ref{assum:linear:xi}, respectively. There exist constants $C_{15}, C_{16} >0$ independent of $n$, $p$ and $\delta$, such that for every $\delta\in(0,1)$, define
\begin{align}
\mc E_{15} &= \l\{ \max_{t\in[n]} \l\vert \frac{1}{pn}\sum_{s=1}^n \mbf F_s\bm\xi_s^\top\bm\xi_t \r\vert_2 \le \eps_{15}(\delta)\r\} \text{\ with \ } \eps_{15}(\delta) = C_{15}\l( \frac{n}{\delta}\r)^{2/q} \l( \frac{1}{\sqrt{pn}} + \frac1n \r)
\label{eq:event:e15}\\
\mc E_{16} &= \l\{ \max_{t\in[n]} \frac{\l\vert \bm\xi_t \r\vert_2}{\sqrt{p}} \le \eps_{16}(\delta)\r\} \text{\ with \ } \eps_{16}(\delta) = C_{16}\l( \frac{n}{\delta}\r)^{1/q}.
\label{eq:event:e16}
\end{align}
Then for every $\delta\in(0,1)$, we have
\begin{enumerate}[label = (\roman*)]
\item $\p(\mc E_{15} ) \ge 1-\delta$;
\item $\p(\mc E_{16} ) \ge 1-\delta$.
\end{enumerate}
\end{lemma}

\begin{proof}[Proof of Lemma~\ref{lem:fxixi_upper}~(i)]
By Assumption~\ref{assum:linear:xi}, we have
\begin{align}
\l\Vert \frac{\bm\xi_s^\top \bm\xi_t}{p}\r\Vert_{q/2} &\le \frac{1}{p} \l\Vert {\bm\xi_s^\top \bm\xi_t} - \E\l({\bm\xi_s^\top \bm\xi_t} \r) \r\Vert_{q/2} + \frac{1}{p} \l\vert \E\l({\bm\xi_s^\top \bm\xi_t} \r) \r\vert \nn\\
&\lesssim \frac{1}{p} \l(\sum_{h=0}^\infty \sum_{\ell=0}^\infty \l\Vert \mbf A_h ^\top \mbf A_\ell \r\Vert_F^2 \r)^{1/2} + \frac{1}{p} \sum_{h=0}^\infty \l\vert \tr\l(\mbf A_{h + \vert s-t\vert} ^\top  \mbf A_h \r) \r\vert\nn \\
&\le \frac{1}{p} \l(\sum_{h=0}^\infty \sum_{\ell=0}^\infty \l\Vert \mbf A_h \r\Vert_F^2 \l\Vert \mbf A_\ell \r\Vert^2 \r)^{1/2} + \frac{1}{p}\sum_{h=0}^\infty \l\Vert \mbf A_{h + \vert s-t\vert} ^\top \r\Vert_F \l\Vert  \mbf A_h\r\Vert_F \nn\\
& \le p^{-1/2}\sum_{h=0}^\infty (1+h)^{-2\rho_A} + \sum_{h=0}^\infty \l(1+h + \vert s-t\vert \r)^{-\rho_A} (1+h)^{-\rho_A} \nn\\
&\lesssim p^{-1/2} + \l(1+\vert s-t \vert \r)^{-\rho_A}.\label{eq:xixip}
\end{align}

For any deterministic sequence $\{a_s\}_{s\in[n]}$, by Assumption~\ref{assum:common}~\ref{assum:common:fdm}, we have
\[
\E\l( \l\vert \sum_{s=1}^n a_s F_{js} \r\vert^{q/2} \r) \lesssim \l(\sum_{s=1}^n a_s^2 \r)^{q/4},\text{ \ for \ } j\in[r].
\]
Let $a_s = \bm\xi_s^\top \bm\xi_t/p$, given the values of $\{\bm\xi_t\}_{t\in[n]}$, we have deterministic $\{a_s\}_{s\in[n]}$. Then by Assumption~\ref{assum:indep}, we have, almost surely,
\[
\E\l(\l\vert \sum_{s=1}^n  F_{js} \frac{ \bm\xi_s^\top \bm\xi_t}{p}\r\vert^{q/2} \Bigg\vert\  \bm\xi_1,\ldots,\bm\xi_n \r) \lesssim  
\l[\sum_{s=1}^n \l( \frac{ \bm\xi_s^\top \bm\xi_t}{p}\r)^2 \r]^{q/4},\text{ \ for \ } j\in[r].
\]
Then by the tower property, we have
\begin{align}
\E\l(\l\vert \sum_{s=1}^n  F_{js}\frac{ \bm\xi_s^\top \bm\xi_t}{p} \r\vert^{q/2} \r) \lesssim \E\l(\l[\sum_{s=1}^n \l( \frac{ \bm\xi_s^\top \bm\xi_t}{p}\r)^2 \r]^{q/4} \r),\text{ \ for \ } j\in[r].
\label{eq:condxi}
\end{align}
We take $q/2$-th root of~\eqref{eq:condxi} and divided by $n$, the triangle inequality in $L^{q/4}$ and~\eqref{eq:xixip} give
\begin{align*}
\l\Vert \frac1{pn} \sum_{s=1}^n F_{js}\bm\xi_s^\top\bm\xi_t \r\Vert_{q/2} \lesssim 
\frac{1}{n} \l\{\sum_{s=1}^n\l\Vert \frac{\bm\xi_s^\top\bm\xi_t}{p} \r\Vert_{q/2}^2 \r\}^{1/2} \lesssim \frac{1}{\sqrt{pn}} + \frac1n,\text{ \ for \ } j\in[r].
\end{align*}
Since $r$ is fixed, we have
\[
\max_{t\in[n]} \l\Vert \l\vert  \frac1{pn} \sum_{s=1}^n \mbf F_{s}\bm\xi_s^\top\bm\xi_t  \r\vert_2 \r\Vert_{q/2}  \lesssim \frac{1}{\sqrt{pn}} + \frac1n.
\]
Then, by Markov's inequality and the Bonferroni correction over $t\in[n]$, for some sufficiently large constant $C_{15}>0$, we have
\begin{align*}
\p\l(\max_{t\in[n]} \l\vert \frac{1}{pn}\sum_{s=1}^n \mbf F_s\bm\xi_s^\top\bm\xi_t \r\vert_2 > C_{15}\l(\frac{n}{\delta} \r)^{2/q} \l(\frac{1}{\sqrt{pn}} + \frac1n \r) \r)\le \sum_{t=1}^n \frac{\E\l(\l\vert  \frac1{pn} \sum_{s=1}^n \mbf F_{s}\bm\xi_s^\top\bm\xi_t  \r\vert_2^{q/2} \r)}{C_{15}^{q/2} \frac{n}{\delta} \l(\frac{1}{\sqrt{pn}} + \frac1n \r) ^{q/2}} \le \delta.
\end{align*}
\end{proof}

\begin{proof}[Proof of Lemma~\ref{lem:fxixi_upper}~(ii)]
By Assumption~\ref{assum:linear:xi} and Lemma~\ref{lem:rosenthal}, for any $i\in[p]$ and $t\in[n]$, we have
\begin{align*}
\Vert \xi_{it}\Vert_q & = \l\Vert \sum_{s=0}^\infty \sum_{j=1}^p A_{s,ij}u_{j,t-s} \r\Vert_q\\
&\le K_q \l\{ \l(  \sum_{s=0}^\infty \sum_{j=1}^p \l\vert A_{s,ij} \r\vert^q \l\Vert u_{j,t-s} \r\Vert_q^q \r)^{1/q}  +  \l(\sum_{s=0}^\infty \sum_{j=1}^p \l\vert A_{s,ij} \r\vert^2 \l\Vert u_{j,t-s} \r\Vert_2^2 \r)^{1/2} \r\}\\
&\le K_q(1+C_u) \l(\sum_{s=0}^\infty \l\vert \mbf A_{s,i\cdot} \r\vert_2^2  \r)^{1/2} \le K_q(1+C_u) \l(\sum_{s=0}^\infty (1+s)^{-2\rho_A} \r)^{1/2} \lesssim 1.
\end{align*}
Hence
\[
\l\Vert \l\vert \bm\xi_t \r\vert_2 \r\Vert_q^2 = \l\Vert \sum_{i=1}^p \xi_{it}^2 \r\Vert_{q/2} \le \sum_{i=1}^p \l\Vert \xi_{it}\r\Vert_q^2 \lesssim p.
\]

Then by Markov's inequality and a Bonferroni correction over $t\in[n]$, for some sufficiently large constant $C_{16} > 0$, we have
\begin{align*}
\p\l(\max_{t\in[n]}\frac{\vert \bm\xi_t \vert_2}{\sqrt{p}} > C_{16}\l(\frac{n}{\delta} \r)^{1/q} \r) \le \sum_{t=1}^n \p\l( \frac{\vert \bm\xi_t \vert_2}{\sqrt{p}} > C_{16}\l(\frac{n}{\delta} \r)^{1/q}\r) \lesssim \sum_{t=1}^n \frac{\E\l(\vert \bm\xi_t \vert_2^q \r)}{C_{16}^q p^{q/2}(n/\delta)} \lesssim \delta.
\end{align*}
\end{proof}

For $\delta\in(0,1)$, we work on the joint event $\mc E_\chi(\delta)$ in Lemma~\ref{lem:cc-eta}, where
\begin{align}
\mc E_\chi(\delta) = \bigcap_{i\in[16]\backslash\{8,9,10,11,12\}} \mc E_i(\delta/11).
\label{eq:event:joint:chi}
\end{align}
The events $\mc E_i(\delta/11)$ are defined in~\eqref{eq:event:X}, \eqref{eq:event:F}, \eqref{eq:event:xi}, \eqref{eq:event:Fxi}, \eqref{eq:event:F_xi_lam}, \eqref{eq:event:xi_lam},  \eqref{eq:event:lam_xixi}, \eqref{eq:event:F_single}, \eqref{eq:event:lam_u}, \eqref{eq:event:e15} and~\eqref{eq:event:e16}, respectively. 
All constituent events in~\eqref{eq:event:joint:chi}, together with the associated remainder bounds, are defined under the joint distribution of $(\mbf F_t,\bm\xi_t)$, and their probability bounds are established unconditionally. In particular, $\mc E_2(\delta/11)$ and $\mc E_{13}(\delta/11) \in\sigma(\mbf F)$, whereas $\mc E_{\chi}(\delta)$ also depends on the idiosyncratic errors and is generally not $\sigma(\mbf F)$-measurable.

Since each event satisfies $\p([\mc E_i(\delta/11)]^c) \le \delta/11$ for $i\in[16]\backslash\{8,9,10,11,12\}$, the union bound gives
\[
\p\l([\mc E_\chi (\delta)]^c \r) \le \sum_{i\in[16]\backslash\{8,9,10,11,12\}} \p([\mc E_i(\delta/11)]^c) \le \delta.
\]
By the tower property, we have
\begin{align}
\E\l(\p \l(\l[\mc E_\chi(\delta)\r]^c \big\vert \sigma(\mbf F) \r) \r) \le \delta.
\label{eq:exp_E_chi}
\end{align}
With $\delta$ chosen as in~\eqref{eq:cc:delta}, the small-error conditions in~\eqref{eq:pca:small_error_3} of Lemma~\ref{prop:nonasym:loading}, \eqref{eq:pca:small_error_1} of Lemma~\ref{lem:pca:eigenvectors} and~\eqref{eq:pca:small_error_2} of Lemma~\ref{lem:nonasym:H} hold with probability level $\delta/11$, for all sufficiently large $n$ and $p$.

Accordingly, in Lemma~\ref{lem:cc-eta}, we control the estimation remainders on $\mc E_\chi(\delta)$ while the Gaussian approximation in Lemma~\ref{lem:eta-zeta} is established conditional on $\sigma(\mbf F)$. In the proof of Theorem~\ref{thm:vec_simul_cc}, we combine these results by conditioning the remainder event inclusion on $\sigma(\mbf F)$, and then take expectations to obtain the unconditional bound using the tower property.

\begin{lemma}
\label{lem:cc-eta}
Suppose that Assumptions~\ref{assum:common}, \ref{assum:indep}, \ref{assum:eigval} and~\ref{assum:linear:xi} hold. Let us write $q = \min(q_F, q_u)$ with $q_F$ and $q_u$ which are specified in Assumption~\ref{assum:common}~\ref{assum:common:fdm} and Assumption~\ref{assum:linear:xi}. 
For $\delta\in(0,1)$, we work on the joint event $\mc E_\chi(\delta)$ as defined in~\eqref{eq:event:joint:chi}, and suppose that~\eqref{eq:pca:small_error_3} of Lemma~\ref{prop:nonasym:loading}, \eqref{eq:pca:small_error_1} of Lemma~\ref{lem:pca:eigenvectors} and~\eqref{eq:pca:small_error_2} of Lemma~\ref{lem:nonasym:H} hold with the probability level $\delta/11$. Let $\bm\eta_{\chi,t}$ be defined in~\eqref{eq:eta_chi}. Then we have
\begin{align*}
&\quad\;\max_{t\in[n]}\l\vert \min(\sqrt{p} ,\sqrt{n})\l(\wh{\bm\chi}_{t} - \bm\chi_{t}  \r) - \bm\eta_{\chi,t} \r\vert_\infty \\
&\lesssim\min(\sqrt{p} ,\sqrt{n})\l\{ n^{1/q-1} \log(pn/\delta) \delta^{-1/q} \r. + n^{5/q-2} p^{4/q} \log^{4}(pn/\delta) \delta^{-5/q} \nn \\
&\qquad \qquad \qquad \qquad + n^{1/q} p^{-1} \delta^{-1/q} + n^{2/q-1/2}p^{-1/2}\delta^{-2/q} + \l. n^{2/q-1}\delta^{-2/q} \r\}=: \eps_{\chi,n,p}(\delta/11).\nn
\end{align*}
Moreover,
\begin{align*}
\p\l( \max_{t\in[n]}\l\vert \min(\sqrt{p} ,\sqrt{n})\l(\wh{\bm\chi}_{t} - \bm\chi_{t}  \r) - \bm\eta_{\chi,t} \r\vert_\infty > \eps_{\chi,n,p}(\delta/11) \Big\vert \sigma(\mbf F) \r)\le \p \l(\l[\mc E_\chi(\delta)\r]^c \big\vert \sigma(\mbf F) \r).
\end{align*}
\end{lemma}

\begin{proof}[Proof of Lemma~\ref{lem:cc-eta}]

For each $t\in[n]$ and $i\in[p]$, by the decomposition in~\eqref{eq:chi_decomp} and the definition of $\bm\eta_{\chi,t}$ in~\eqref{eq:eta_chi}, we have
\begin{align*}
&\quad\;\min(\sqrt{p} ,\sqrt{n})\l(\wh{\chi}_{it} - \chi_{it}  \r) - \eta_{\chi,it}\\
&= \min(\sqrt{p} ,\sqrt{n}) \l\{ \frac{1}{\sqrt{p}} \bm\lambda_i^\top\l(  \wh{\mbf H}  - \bm\Gamma_F^{1/2}\mbf V_0 \mbf J_0\r)\mbf J_0\bm\eta_{F,t} \r.\\
& \qquad\qquad\qquad\qquad +  \frac{1}{\sqrt{p}}\bm\lambda_i^\top \wh{\mbf H}\sum_{j=1}^3 R_{F,t,j}\\
& \qquad\qquad\qquad\qquad +\l[\wh{\bm\lambda}_i - \wh{\mbf H}^\top\bm\lambda_i - \mbf J_0 \mbf V_0^\top \bm\Gamma_F^{-1/2}\frac1n\sum_{s=1}^n \mbf F_s\xi_{is}\r]^\top\wh{\mbf H}^{-1} \mbf F_t \\
& \qquad\qquad\qquad\qquad +\l(\frac1n\sum_{s=1}^n \mbf F_s\xi_{is} \r)^\top \bm\Gamma_F^{-1/2}\mbf V_0 \mbf J_0 \l(\wh{\mbf H}^{-1}  - \mbf J_0 \mbf V_0^\top \bm\Gamma_F^{-1/2}\r) \mbf F_t \\
& \qquad\qquad\qquad\qquad + \l(\wh{\bm\lambda}_i - \wh{\mbf H}^\top\bm\lambda_i \r)^\top\l(\wh{\mbf F}_t - \wh{\mbf H}^{-1} \mbf F_t \r) \\
&\qquad\qquad\qquad\qquad + \bm\lambda_i^\top \l[\bm\Sigma_\Lambda^{-1} - \l(\frac{\bm\Lambda^\top\bm\Lambda}{p} \r)^{-1} \r]\frac{\bm\Lambda^\top\bm\xi_t}{p}\\
&\qquad\qquad\qquad\qquad \l. + \mbf F_t^\top \l[\bm\Gamma_F^{-1} - \l(\frac{1}{n}\sum_{t=1}^n\mbf F_t\mbf F_t^\top \r)^{-1} \r]\frac1n \sum_{s=1}^n \mbf F_s\xi_{is}\r\}\\
& =: \min(\sqrt{p} ,\sqrt{n}) \sum_{\ell=1}^7 R_{\chi,it,\ell}
\end{align*}

By Assumption~\ref{assum:common}~\ref{assum:common:loading}, Lemmas~\ref{lem:nonasym:H}~\ref{item:nonasym:Hhat-approx}, \ref{item:nonasym:limit-bound}, \ref{lem:concen:F_xi_lamAu} and~\eqref{eq:eta_F}, we have
\begin{align}
\max_{t\in[n],i\in[p]} \vert R_{\chi,it,1} \vert &=\max_{t\in[n],i\in[p]}\l\vert \frac{1}{\sqrt{p}}\bm\lambda_i^\top\l(  \wh{\mbf H}  - \bm\Gamma_F^{1/2}\mbf V_0 \mbf J_0\r)\mbf J_0\bm\eta_{F,t} \r\vert \nn\\
&\le \frac{1}{\sqrt{p}} \max_{i\in[p]}\l\vert \bm\lambda_i\r\vert_2 \l\Vert \wh{\mbf H}  - \bm\Gamma_F^{1/2}\mbf V_0 \mbf J_0 \r\Vert  \l\Vert \mbf M_0^{-1} \mbf J_0 \mbf V_0^\top \bm\Gamma_F^{1/2} \r\Vert \max_{t\in[n]} \l\vert \frac{\bm\Lambda^\top \bm\xi_t}{\sqrt{p}}\r\vert_2 \nn\\
&\le \frac{M_\Lambda C_{H,2}\sqrt{rM_F}}{\alpha_{\chi,r}}\frac{1}{\sqrt{p}}\eps_{14}(\delta/11) \l\{\eps_{1}(\delta/11) + \eps_{2}(\delta/11) + \frac{1}{\sqrt{p}} \r\}.\label{eq:cc-1}
\end{align}

For $R_{\chi,it,2}$, we reconsider $R_{F,t,1}$ as defined in~\eqref{eq:decomp:R} in particular. By Lemma~\ref{lem:nonasym:pca}~\ref{item:pca:inverse}, \eqref{eq:T_all_1} and the events $\mc E_{15}(\delta/11)$ and $\mc E_{16}(\delta/11)$, we have
\begin{align*}
&\quad\;\frac{1}{\sqrt{p}}\max_{t\in[n]} \vert R_{F,t,1} \vert_2\\
&\le \l\Vert \l( \frac{\wh{\mbf M}}{p}^{-1}\r) \r\Vert \l\Vert  \mbf J_0  \mbf V_0^\top \bm\Gamma_F^{-1/2}\r\Vert \max_{t\in[n]} \l\vert \frac{1}{pn}\sum_{s=1}^n \mbf F_s\bm\xi_s^\top\bm\xi_t \r\vert_2 \\
&\qquad + \l\Vert \l( \frac{\wh{\mbf M}}{p}^{-1}\r) \r\Vert \frac{1}{\sqrt{p}} \l\vert \wh{\bm\Lambda} - \bm\Lambda \wh{\mbf H} - \frac{\bm\Xi^\top\mbf F}{n} \bm\Gamma_F^{-1/2}\mbf V_0 \mbf J_0 \r\vert_2 \max_{t\in[n]}\frac{\vert \bm\xi_t \vert_2}{\sqrt{p}}\\
&\lesssim \eps_{15}(\delta/11) + \frac{\eps_{\Lambda,n,p}(\delta/11)}{\sqrt{n}}\eps_{16}(\delta/11).
\end{align*}
Therefore, by Lemmas~\ref{lem:W3} and~\ref{lem:W1}, together with Assumption~\ref{assum:common}~\ref{assum:common:loading} and Lemma~\ref{prop:nonasym:loading}~\ref{item:nonasymp:Hhat}, we obtain
\begin{align*}
&\quad\;\max_{t\in[n],i\in[p]} \vert R_{\chi,it,2} \vert \\
&= \max_{t\in[n],i\in[p]} \l\vert \frac{1}{\sqrt{p}}\bm\lambda_i^\top \wh{\mbf H}\sum_{j=1}^3 R_{F,t,j} \r\vert \\
&\le \max_{i\in[p]} \vert \bm\lambda_i \vert_2 \Vert \wh{\mbf H} \Vert \sum_{j=1}^3 \frac{1}{\sqrt{p}} \max_{t\in[n]}\vert R_{F,t,j}\vert_2\\
&\lesssim \frac{\eps_{14}(\delta/11)}{\sqrt{p}} \l\{\eps_1(\delta/11) +\eps_2(\delta/11) + \frac{1}{\sqrt{p}} \r\} + \eps_{15}(\delta/11) + \frac{\eps_{\Lambda,n,p}(\delta/11)}{\sqrt{n}}\eps_{16}(\delta/11)\\
&\qquad + \eps_{13}(\delta/11) \l\{\eps_5(\delta/11) + \eps_6(\delta/11) + \frac{1}{p} + \l[\eps_3(\delta/11) + \eps_4(\delta/11) +\frac{1}{p} \r]^2\r\}.
\end{align*}
Note that the bounds in Lemmas~\ref{lem:W3} and~\ref{lem:W1} do not require the event $\mc E_{12}$. Their proofs therefore apply on $\mc E_\chi(\delta)$, with $\eps_j(\delta/9)$ replaced by $\eps_j(\delta/11)$. 

For $R_{\chi,it,3}$, by~\eqref{eq:T_all_1}, Lemma~\ref{prop:nonasym:loading}~\ref{item:nonasymp:Hhat} and Lemma~\ref{lem:concen:F_xi_lamAu}~\ref{item:event:F_single}, we have
\begin{align*}
\max_{t\in[n],i\in[p]} \vert R_{\chi,it,3} \vert &= \max_{t\in[n],i\in[p]} \l\vert \l[\wh{\bm\lambda}_i - \wh{\mbf H}^\top\bm\lambda_i - \mbf J_0 \mbf V_0^\top \bm\Gamma_F^{-1/2}\frac1n\sum_{s=1}^n \mbf F_s\xi_{is}\r]^\top\wh{\mbf H}^{-1} \mbf F_t \r\vert\\
&\le \max_{t\in[n],i\in[p]} \l\vert \wh{\bm\lambda}_i - \wh{\mbf H}^\top\bm\lambda_i - \mbf J_0 \mbf V_0^\top \bm\Gamma_F^{-1/2}\frac1n\sum_{s=1}^n \mbf F_s\xi_{is} \r\vert \l\Vert \wh{\mbf H}^{-1} \r\Vert \max_{t\in[n]}\vert \mbf F_t \vert_2 \\
&\lesssim \frac{\eps_{\Lambda,n,p}(\delta/11)}{\sqrt{n}} \eps_{13}(\delta/11).
\end{align*}

For $R_{\chi,it,4}$, by Lemmas~\ref{lem:Fxi:concentration}~\ref{item:concen:Fxi}, \ref{lem:nonasym:H} and~\ref{lem:concen:F_xi_lamAu}~\ref{item:event:F_single}, we have
\begin{align*}
\max_{t\in[n],i\in[p]} \vert R_{\chi,it,4} \vert &= \max_{t\in[n],i\in[p]} \l\vert \l(\frac1n\sum_{s=1}^n \mbf F_s\xi_{is} \r)^\top \bm\Gamma_F^{-1/2}\mbf V_0 \mbf J_0 \l(\wh{\mbf H}^{-1}  - \mbf J_0 \mbf V_0^\top \bm\Gamma_F^{-1/2}\r) \mbf F_t \r\vert \\
&\le \max_{i\in[p]} \l\vert \frac1n\sum_{s=1}^n \mbf F_s\xi_{is}\r\vert_2 \l\Vert \bm\Gamma_F^{-1/2}\mbf V_0 \mbf J_0\r\Vert \l\Vert \wh{\mbf H}^{-1}  - \mbf J_0 \mbf V_0^\top \bm\Gamma_F^{-1/2} \r\Vert \max_{t\in[n]} \vert \mbf F_t\vert_2\\
&\lesssim \eps_{4}(\delta/11)\eps_{13}(\delta/11) \l\{\eps_1(\delta/11) + \eps_2(\delta/11) +\frac1{\sqrt{p}}  \r\}.
\end{align*}

For $R_{\chi,it,5}$, Lemmas~\ref{prop:nonasym:loading}~\ref{item:nonasymp:Hhat} and~\ref{lem:concen:F_xi_lamAu}~\ref{item:event:lam_u}, \eqref{eq:eta_F} and~\eqref{eq:decomp:R} yield
\begin{align*}
\max_{t\in[n],i\in[p]} \vert R_{\chi,it,5} \vert & = \max_{t\in[n],i\in[p]}  \l\vert \l(\wh{\bm\lambda}_i - \wh{\mbf H}^\top\bm\lambda_i \r)^\top\l(\wh{\mbf F}_t - \wh{\mbf H}^{-1} \mbf F_t \r) \r\vert\\
&\le \max_{i\in[p]}  \l\vert \wh{\bm\lambda}_i - \wh{\mbf H}^\top\bm\lambda_i  \r\vert \max_{t\in[n]}  \l\vert \wh{\mbf F}_t - \wh{\mbf H}^{-1} \mbf F_t  \r\vert\\
&\lesssim \l\{ \eps_3(\delta/11) + \eps_4(\delta/11) +\frac{1}{p}\r\} \l\{\frac{\eps_{14}(\delta/11)}{\sqrt{p}}  + \sum_{j=1}^3 \frac{1}{\sqrt{p}} \max_{t\in[n]} \vert R_{F,t,j} \vert_2 \r\}.
\end{align*}

For $R_{\chi,it,6}$, by Assumption~\ref{assum:common}~\ref{assum:common:loading} and~Lemma~\ref{lem:concen:F_xi_lamAu}~\ref{item:event:lam_u}
\begin{align*}
\max_{t\in[n],i\in[p]} \vert R_{\chi,it,6} \vert & = \max_{t\in[n],i\in[p]}\l\vert \bm\lambda_i^\top \l[\bm\Sigma_\Lambda^{-1} - \l(\frac{\bm\Lambda^\top\bm\Lambda}{p} \r)^{-1} \r]\frac{\bm\Lambda^\top\bm\xi_t}{p} \r\vert \\
&\le \frac{1}{\sqrt{p}} \max_{i\in[p]}\vert \bm\lambda_i \vert_2 \l\Vert \bm\Sigma_\Lambda^{-1} - \l(\frac{\bm\Lambda^\top\bm\Lambda}{p} \r)^{-1} \r\Vert \max_{t\in[n]} \l\vert\frac{\bm\Lambda^\top\bm\xi_t}{\sqrt{p}} \r\vert_2\\
&\lesssim \frac{\eps_{14}(\delta/11)}{{p}}.
\end{align*}

For $R_{\chi,it,7}$, by Lemmas~\ref{lem:Fxi:concentration}~\ref{item:nonasymp:Hhat}, \ref{item:concen:Fxi} and~\ref{lem:concen:F_xi_lamAu}~\ref{item:event:F_single}, together with~\eqref{eq:pca:small_error_2}, we have
\begin{align*}
\max_{t\in[n],i\in[p]} \vert R_{\chi,it,7} \vert & = \max_{t\in[n],i\in[p]}\l\vert \mbf F_t^\top \l[\bm\Gamma_F^{-1} - \l(\frac{1}{n}\sum_{v=1}^n\mbf F_v\mbf F_v^\top \r)^{-1} \r]\frac1n \sum_{s=1}^n \mbf F_s\xi_{is} \r\vert\\
&\le \max_{t\in[n]} \vert \mbf F_t \vert_2 \l\Vert \bm\Gamma_F^{-1} - \l(\frac{1}{n}\sum_{v=1}^n\mbf F_v\mbf F_v^\top \r)^{-1}  \r\Vert \max_{i\in[p]} \l\vert \frac1n \sum_{s=1}^n \mbf F_s\xi_{is} \r\vert_2\\
&\lesssim \eps_2(\delta/11)\eps_4(\delta/11)\eps_{13}(\delta/11).
\end{align*}

Combining the above, on $\mc E_\chi(\delta)$, we can simplify the RHS as
\begin{align*}
&\quad\; \max_{t\in[n]}\l\vert \min(\sqrt{p} ,\sqrt{n})\l(\wh{\bm\chi}_{t} - \bm\chi_{t}  \r) - \bm\eta_{\chi,t} \r\vert_\infty \\
&\lesssim \min(\sqrt{p} ,\sqrt{n})\l\{ n^{1/q-1} \log(pn/\delta) \delta^{-1/q} \r.+ n^{5/q-2} p^{4/q} \log^{4}(pn/\delta) \delta^{-5/q} \nn \\
&\qquad \qquad \qquad \qquad + n^{1/q} p^{-1} \delta^{-1/q}  + n^{2/q-1/2}p^{-1/2}\delta^{-2/q} + \l. n^{2/q-1}\delta^{-2/q} \r\} = \eps_{\chi,n,p}(\delta/11).\nn
\end{align*}
Therefore
\[
\l\{\max_{t\in[n]}\l\vert \min(\sqrt{p} ,\sqrt{n})\l(\wh{\bm\chi}_{t} - \bm\chi_{t}  \r) - \bm\eta_{\chi,t} \r\vert_\infty > \eps_{\chi,n,p}(\delta/11) \r\} \subset \l[\mc E_\chi(\delta)\r]^c , 
\]
then we have
\begin{align*}
\p\l( \max_{t\in[n]}\l\vert \min(\sqrt{p} ,\sqrt{n})\l(\wh{\bm\chi}_{t} - \bm\chi_{t}  \r) - \bm\eta_{\chi,t} \r\vert_\infty > \eps_{\chi,n,p}(\delta/11) \Big\vert \sigma(\mbf F) \r)\le \p \l(\l[\mc E_\chi(\delta)\r]^c \big\vert \sigma(\mbf F) \r).
\end{align*}
\end{proof}

\begin{lemma}
\label{lem:eta-zeta}
Suppose that Assumptions~\ref{assum:common}, \ref{assum:indep}, \ref{assum:linear:xi} and~\ref{assum:lrv_cc} hold.
Let us write $q = \min(q_F, q_u)$ with $q_F$ and $q_u$ which are specified in Assumption~\ref{assum:common}~\ref{assum:common:fdm} and Assumption~\ref{assum:linear:xi}. 
Let $\bm\eta_{\chi,t}$ be defined in~\eqref{eq:eta_chi} with the convention on the singular event stated above. 
There exists a random vector $\bm\zeta_\chi $, on an enlarged probability space if necessary, satisfying $\bm\zeta_\chi \vert \sigma(\mbf F) \sim \mc N_{pn}(0,\bm\Theta_\chi)$.
For a sufficiently large constant $C_B > 0$, define the $\sigma(\mbf F)$-measurable quantity
\[
B_n = C_B\sqrt{pn}\min(\sqrt{p},\sqrt{n})\l( \frac{1}{p}+\frac{\max_{v\in[n]}\vert \mbf F_v \vert_2^2}n \r),
\]
Then almost surely on $\{\mu_{\min}({\mbf F^\top\mbf F}/{n}) \ge {m_F}/{2}\}$, we have
\begin{align*}
&\quad\;\sup_{z\ge 0} \l\vert \p\l(
\max_{t\in[n]}\l\vert \bm\eta_{\chi,t}\r\vert_\infty \le z \Big\vert \sigma(\mbf F) \r) -
\p\l( \vert \bm\zeta_\chi \vert_\infty \le z \big\vert \sigma(\mbf F) \r) \r\vert \\
&\lesssim \l\{ \frac{B_n^2 \log^5(pn)}{pn} \r\}^{1/4} + \frac{B_n \log^{3/2-1/q}(pn)}{(pn)^{1/2-1/q}}.
\end{align*}
Moreover, for every $\delta \in(0,1)$ such that \eqref{eq:pca:small_error_2} of Lemma~\ref{lem:nonasym:H} hold with probability level $\delta/11$, we have
\begin{align*}
&\quad\;\E\l(\sup_{z\in\R} \l\vert \p\l(
\max_{t\in[n]}\l\vert \bm\eta_{\chi,t}\r\vert_\infty \le z \Big\vert \sigma(\mbf F) \r) -
\p\l( \vert \bm\zeta_\chi \vert_\infty \le z \big\vert \sigma(\mbf F) \r)  \r\vert \r)\\
&\lesssim \l\{ \min(p,n) \l( \frac{1}{p}+n^{2/q-1} \r)^2 \log^5(pn) \r\}^{1/4} \\
&\quad+ \min(\sqrt p,\sqrt n) \l( \frac{1}{p}+n^{2/q-1}  \r) (pn)^{1/q}\log^{3/2-1/q}(pn) + \delta,
\end{align*}
\end{lemma}

\begin{proof}[Proof of Lemma~\ref{lem:eta-zeta}]
Since $\bm\Theta_\chi$ is a $\sigma(\mbf F)$-measurable positive semidefinite matrix, so is its positive semidefinite square root $\bm\Theta_\chi^{1/2}$.
Let $\mbf Z \sim \mc N_{pn}(\mbf 0,\mbf I_{pn})$ be independent of $\mbf F$, enlarging the probability space if necessary, and set $\bm\zeta_\chi = \bm\Theta_\chi^{1/2} \mbf Z$.
Then $\bm{\zeta}_\chi \vert \sigma(\mbf F) \sim \mathcal{N}_{pn}(0,\bm{\Theta}_\chi)$,
while its unconditional law is generally a Gaussian mixture. 

Recalling the definition of $\bm\eta_{\chi,t}$ in~\eqref{eq:eta_chi}, we write
\begin{align*}
\begin{bmatrix}
\bm\eta_{\chi,1}\\ \vdots\\ \bm\eta_{\chi,n}
\end{bmatrix} 
= \frac{1}{\sqrt{pn}} \sum_{h=1}^p \sum_{s=1}^n \mbf g_{\chi,hs}.
\end{align*}
For $t\in[n]$ and $i \in[p]$, let $\iota (t,i) = p(t - 1) + i$ denote the coordinate in the stacked vector corresponding to time $t$ and idiosyncratic coordinate $i$.
Then we work conditionally on $\sigma(\mbf F)$ and almost surely on $\{\mu_{\min}({\mbf F^\top\mbf F}/{n}) \ge {m_F}/{2}\}$. For $t,s\in[n]$ and $i,h \in[p]$, the coordinates of $\mbf g_{\chi,hs} \in\R^{pn}$ is given by
\begin{align}
g_{\chi,hs,\iota (t,i)} &= \sqrt{pn} \min(\sqrt{p},\sqrt{n}) \sum_{k=0}^\infty \l\{\frac{1}{p}\bm\lambda_i^\top \l(\frac{\bm\Lambda^\top\bm\Lambda}{p}\r)^{-1} \l(\bm\Lambda^\top\mbf A_{t-s+kn} \r)_{\cdot h} \r. \nn\\
&\qquad\qquad\qquad\qquad\qquad\qquad \l. + \frac{1}{n}\sum_{v=1}^n \mbf F_t^\top \l(\frac{\mbf F^\top \mbf F}{n} \r)^{-1} \mbf F_v A_{v-s+kn,ih} \r\} u_{h,s-kn}.
\label{eq:gg}
\end{align}
Terms with a negative filter index are taken to be zero. Conditional on $\sigma(\mbf F)$, the vectors $\l\{\mbf g_{\chi,hs} :h\in[p],s\in[n]\r\}  \in\R^{pn} $ are independent and mean-zero since each depends only on $\{u_{h,s-kn}, k\in\N\}$, and these innovation collections are disjoint for distinct pairs $(h,s)$. 

For the factor contribution, Assumption~\ref{assum:common}~\ref{assum:common:loading} and~\ref{assum:linear:xi} yield
\begin{align}
&\quad\; \sum_{k=0}^\infty \max_{t\in[n],i\in[p]} \l\vert \frac{1}{p}\bm\lambda_i^\top \l(\frac{\bm\Lambda^\top\bm\Lambda}{p}\r)^{-1} \l(\bm\Lambda^\top\mbf A_{t-s+kn} \r)_{\cdot h}\r\vert\nn\\
&\le \frac{1}{p} \max_{i\in[p]} \vert \bm\lambda_i \vert_2 \l\Vert  \l(\frac{\bm\Lambda^\top\bm\Lambda}{p}\r)^{-1}\r\Vert \max_{j\in[p]} \vert \bm\lambda_j \vert_2 \sum_{k=0}^\infty \max_{t\in[n]} \l\Vert \mbf A_{t-s+kn} \r\Vert_1 \nn\\
&\le \frac{1}{p} \l\{1 + \sum_{k=1}^\infty [1+(k-1)n]^{-\rho_A} \r\} \lesssim \frac{1}{p}.
\label{eq:gfactor}
\end{align}

For the loading contribution, by Assumptions~\ref{assum:common}, \ref{assum:linear:xi} and on $\{\mu_{\min}({\mbf F^\top\mbf F}/{n}) \ge {m_F}/{2}\}$, we have
\begin{align}
&\quad\; \sum_{k=0}^\infty \max_{t\in[n],i\in[p]} \l\vert \frac{1}{n}\sum_{v=1}^n \mbf F_t^\top \l(\frac{\mbf F^\top \mbf F}{n} \r)^{-1} \mbf F_v A_{v-s+kn,ih} \r\vert \nn\\
&\le \frac1n \max_{t\in[n]}  \vert \mbf F_t \vert_2 \l\Vert \l(\frac{\mbf F^\top \mbf F}{n} \r)^{-1} \r\Vert \max_{v\in[n]}  \vert \mbf F_v \vert_2 \sum_{k=0}^\infty \sum_{v=1}^n \max_{i\in[p]} \l\vert A_{v-s+kn,ih} \r\vert \nn\\
&\lesssim \frac{\max_{v\in[n]}\vert \mbf F_v \vert_2^2}{n}\sum_{k=0}^\infty \sum_{v=1}^n \mathbb I_{\{v-s+kn \ge 0\}} (1+v-s+kn )^{-\rho_A} \nn\\
&= \frac{\max_{v\in[n]}\vert \mbf F_v \vert_2^2}{n} \sum_{\ell=0}^\infty (1+\ell)^{-\rho_A} \lesssim\frac{\max_{v\in[n]}\vert \mbf F_v \vert_2^2}{n}.
\label{eq:gloading}
\end{align}

Take the maximum absolute coefficients in~\eqref{eq:gg} before applying conditional Minkowski’s inequality. For each $k$, the same scalar innovation $u_{h,s-kn}$ appears in every coordinate of $\mbf g_{\chi,hs}$. Thus, \eqref{eq:gfactor} and~\eqref{eq:gloading} together with $\Vert u_{h,s-kn}\Vert_q \le C_u$ implied by Assumption~\ref{assum:linear:xi} give
\begin{align}
&\quad\;\max_{h\in[p],s\in[n]}\l[ \E\l( \l\vert \mbf g_{\chi,hs}\r\vert_\infty^q  \vert \sigma(\mbf F) \r)\r]^{1/q}\nn\\
&= \sqrt{pn} \min(\sqrt{p},\sqrt{n})\max_{h\in[p],s\in[n]} \l\{\E\l( \max_{i\in[p],t\in[n]} \l\vert \sum_{k=0}^\infty \l[\frac{1}{p}\bm\lambda_i^\top \l(\frac{\bm\Lambda^\top\bm\Lambda}{p}\r)^{-1} \l(\bm\Lambda^\top\mbf A_{t-s+kn} \r)_{\cdot h} \r.\r. \r.\r.\nn\\
&\qquad\qquad\qquad\qquad\qquad\qquad\qquad \l.\l.\l.\l. + \frac{1}{n}\sum_{v=1}^n \mbf F_t^\top \l(\frac{\mbf F^\top \mbf F}{n} \r)^{-1} \mbf F_v A_{v-s+kn,ih} \r] u_{h,s-kn} \r\vert^q \Bigg\vert \sigma(\mbf F) \r) \r\}^{1/q}\nn\\
&\le \sqrt{pn} \min(\sqrt{p},\sqrt{n})\nn\\
&\qquad\cdot \max_{h\in[p],s\in[n]} \l\{\E\l( \l\{ \sum_{k=0}^\infty \l[\max_{i\in[p],t\in[n]}\l\vert\frac{1}{p}\bm\lambda_i^\top \l(\frac{\bm\Lambda^\top\bm\Lambda}{p}\r)^{-1} \l(\bm\Lambda^\top\mbf A_{t-s+kn} \r)_{\cdot h} \r\vert\r. \r.\r.\r.\nn\\
&\qquad\qquad\qquad\qquad\l.\l.\l.\l. + \max_{i\in[p],t\in[n]} \l\vert  \frac{1}{n}\sum_{v=1}^n \mbf F_t^\top \l(\frac{\mbf F^\top \mbf F}{n} \r)^{-1} \mbf F_v A_{v-s+kn,ih} \r\vert\r] \l\vert u_{h,s-kn} \r\vert \r\}^q \Bigg\vert \sigma(\mbf F) \r) \r\}^{1/q}\nn\\
&\le \sqrt{pn} \min(\sqrt{p},\sqrt{n})\nn\\
&\qquad\cdot\max_{h\in[p],s\in[n]} \sum_{k=0}^\infty \l[\max_{i\in[p],t\in[n]}\l\vert\frac{1}{p}\bm\lambda_i^\top \l(\frac{\bm\Lambda^\top\bm\Lambda}{p}\r)^{-1} \l(\bm\Lambda^\top\mbf A_{t-s+kn} \r)_{\cdot h} \r\vert\r. \nn\\
&\qquad\qquad\qquad\qquad\l. + \max_{i\in[p],t\in[n]} \l\vert  \frac{1}{n}\sum_{v=1}^n \mbf F_t^\top \l(\frac{\mbf F^\top \mbf F}{n} \r)^{-1} \mbf F_v A_{v-s+kn,ih} \r\vert\r] \l[\E\l(\l\vert u_{h,s-kn} \r\vert ^q \vert \sigma(\mbf F) \r)\r]^{1/q} \nn\\
&\le C_u \cdot \sqrt{pn} \min(\sqrt{p},\sqrt{n}) \max_{h\in[p],s\in[n]} \sum_{k=0}^\infty \l[\max_{i\in[p],t\in[n]}\l\vert\frac{1}{p}\bm\lambda_i^\top \l(\frac{\bm\Lambda^\top\bm\Lambda}{p}\r)^{-1} \l(\bm\Lambda^\top\mbf A_{t-s+kn} \r)_{\cdot h} \r\vert\r. \nn\\
&\qquad\qquad\qquad\qquad\qquad\qquad\qquad\qquad\l. + \max_{i\in[p],t\in[n]} \l\vert  \frac{1}{n}\sum_{v=1}^n \mbf F_t^\top \l(\frac{\mbf F^\top \mbf F}{n} \r)^{-1} \mbf F_v A_{v-s+kn,ih} \r\vert\r] \nn\\
&\lesssim \sqrt{pn}\min(\sqrt{p},\sqrt{n}) \l\{\frac{1}{p} + \frac{\max_{v\in[n]}\vert \mbf F_v \vert_2^2}{n}\r\}.
\label{eq:chi:g:q}
\end{align}

We verify the Condition~(M) and Eq.~(18) of \citet{chernozhukov2022improved} for the conditionally independent summands after standardising each coordinate by $\Theta_{\chi,tt,ii}^{1/2}$. 
By the definition of $\mbf g_{\chi,hs}$, we see that
\[
\frac{1}{pn}\sum_{h=1}^p \sum_{s=1}^n \E\l( \vert g_{\chi,hs,\iota(t,i)}\vert^2 \big\vert \sigma(\mbf F) \r) = \Theta_{\chi,tt,ii}.
\]
Hence,
\begin{align}
\frac{1}{pn}\sum_{h=1}^p \sum_{s=1}^n \E\l( \l\vert \frac{ g_{\chi,hs,\iota(t,i)}}{\Theta_{\chi,tt,ii}^{1/2}}\r\vert^2 \Big\vert \sigma(\mbf F)\r) = 1.
\label{eq:gg_2_std}
\end{align}
 
By Lemma~\ref{lem:rosenthal} at moment order $4$ and the coefficient bounds in~\eqref{eq:gfactor} and~\eqref{eq:gloading}, we have
\begin{align}
\E\l( \vert g_{\chi,hs,\iota(t,i)}\vert^4 \big\vert  \sigma(\mbf F) \r) &\lesssim \l[ \E\l( \vert g_{\chi,hs,\iota(t,i)}\vert^2 \big\vert  \sigma(\mbf F) \r)\r]^2 \nn\\
&\lesssim np\min(p,n) \l\{ \frac{1}{p}+\frac{\max_{v\in[n]}\vert \mbf F_v \vert_2^2}n \r\}^{2} \E\l(\vert g_{\chi,hs,\iota(t,i)}\vert^2 \big\vert  \sigma(\mbf F)\r).
\label{eq:gg_4}
\end{align}

By Assumption~\ref{assum:lrv_cc} and~\eqref{eq:gg_2_std}, we have
\begin{align}
&\quad\;\max_{t\in[n],i\in[p]}\frac{1}{pn}\sum_{h=1}^p \sum_{s=1}^n \E\l( \l\vert \frac{ g_{\chi,hs,\iota(t,i)}}{\Theta_{\chi,tt,ii}^{1/2}}\r\vert^4 \Big\vert \sigma(\mbf F)\r) \nn\\
&\lesssim np\min(p,n) \l\{ \frac{1}{p}+\frac{\max_{v\in[n]}\vert \mbf F_v \vert_2^2}n \r\}^{2} \max_{t\in[n],i\in[p]} \frac{1}{\Theta_{\chi,tt,ii}} \lesssim B_n^2.
\label{eq:gg_4_std}
\end{align}

Therefore, \eqref{eq:gg_2_std} and~\eqref{eq:gg_4_std} verify Condition~(M) of \citet{chernozhukov2022improved}.

Similarly, Assumption~\ref{assum:lrv_cc} and~\eqref{eq:chi:g:q} give
\begin{align}
&\quad\;\max_{h\in[p],s\in[n]}\E\l(\max_{i\in[p],t\in[n]} \l\vert \frac{ g_{\chi,hs,\iota(t,i)}}{\Theta_{\chi,tt,ii}^{1/2}}\r\vert^q \Bigg\vert \sigma(\mbf F)\r) \nn\\
&\lesssim c_\chi^{-q/2}\max_{h\in[p],s\in[n]}\l[ \E\l( \l\vert \mbf g_{\chi,hs}\r\vert_\infty^q  \vert\sigma(\mbf F) \r)\r] \nn\\
&\lesssim \l\{\sqrt{pn}\min(\sqrt{p},\sqrt{n}) \l( \frac{1}{p}+\frac{\max_{v\in[n]}\vert \mbf F_v \vert_2^2}n \r)\r\}^{q} \lesssim B_n^q.
\label{eq:gg_q}
\end{align}
We have~\eqref{eq:gg_q} verifying Eq.~(18) of \citet{chernozhukov2022improved}.
Therefore, \citet[Theorem~2.5]{chernozhukov2022improved} gives
\begin{align*}
&\quad\;\sup_{z\ge 0} \l\vert \p\l(
\max_{t\in[n]}\l\vert \bm\eta_{\chi,t}\r\vert_\infty \le z \Big\vert \sigma(\mbf F) \r) -
\p\l( \vert \bm\zeta_\chi \vert_\infty \le z \big\vert \sigma(\mbf F) \r) \r\vert \\
&\lesssim \l\{ \frac{B_n^2 \log^5(pn)}{pn} \r\}^{1/4} + \frac{B_n \log^{3/2-1/q}(pn)}{(pn)^{1/2-1/q}}.
\end{align*}

Since $r$ is fixed, by Assumption~\ref{assum:common}~\ref{assum:common:fdm} and Jensen's inequality, we have
\begin{align*}
\E\l(\max_{v\in[n]} \vert\mbf F_v\vert_2^2 \r) \le \l[\E\l(\max_{v\in[n]} \vert\mbf F_v\vert_2^q \r) \r]^{2/q} &\le \l[\sum_{v=1}^n\E\l( \vert\mbf F_v\vert_2^q \r) \r]^{2/q}\\
&\le \l[r^{q/2-1}\sum_{v=1}^n\sum_{j=1}^r\E\l( \vert  F_{jv}\vert^q \r) \r]^{2/q} \le r K_F^2n^{2/q} \lesssim n^{2/q}.
\end{align*}
Consequently,
\[
\E\l(\l[ \frac{1}{p}+\frac{\max_{v\in[n]}\vert \mbf F_v \vert_2^2}n \r]^{1/2} \r) \lesssim \l(\frac{1}{p}+ n^{2/q-1} \r)^{1/2}.
\]
Under~\eqref{eq:pca:small_error_2} of Lemma~\ref{lem:nonasym:H}, the inverse bound holds on $\mc E_2(\delta/11)$, whose complement has probability at most $\delta/11$. Since the conditional distributional distance is bounded by one, taking expectations and applying Jensen's inequality together with the preceding moment bound yields
\begin{align*}
&\quad\;\E\l(\sup_{z\in\R} \l\vert \p\l(
\max_{t\in[n]}\l\vert \bm\eta_{\chi,t}\r\vert_\infty \le z \Big\vert \sigma(\mbf F) \r) -
\p\l( \vert \bm\zeta_\chi \vert_\infty \le z \big\vert \sigma(\mbf F) \r)  \r\vert \r)\\
&\lesssim \l\{ \min(p,n) \l( \frac{1}{p}+n^{2/q-1} \r)^2 \log^5(pn) \r\}^{1/4} \\
&\quad+ \min(\sqrt p,\sqrt n) \l( \frac{1}{p}+n^{2/q-1}  \r) (pn)^{1/q}\log^{3/2-1/q}(pn) + \delta.
\end{align*}
\end{proof}

\begin{lemma}
\label{lem:thetachi:example}
Suppose that Assumptions~\ref{assum:common} and~\ref{assum:indep} hold. Further, assume that the idiosyncratic components satisfy
\begin{align}
\E(\xi_{it})=0 \text{ \ and \ } \E(\xi_{it}\xi_{js})=
\begin{cases}
1, & i=j\text{ and }t=s,\\
0, & \text{otherwise},
\end{cases},\text{ \ for all \ } i,j \in[p],\ t,s\in\Z.
\label{eq:example:xi}
\end{align}
Then, on $\{\mu_{\min}({\mbf F^\top\mbf F}/{n}) \ge {m_F}/{2}\}$, we have
\begin{align}
\Theta_{\chi,tt,ii} = \min(p,n) &\l\{ \l[\bm\Lambda(\bm\Lambda^\top \bm\Lambda)^{-1}\bm\Lambda^\top\r]_{ii} + \l[\mbf F (\mbf F^\top \mbf F)^{-1}\mbf F^\top\r]_{tt} \r. \nn\\
&\qquad\l.+ 2 \l[\bm\Lambda(\bm\Lambda^\top \bm\Lambda)^{-1}\bm\Lambda^\top\r]_{ii}\l[\mbf F (\mbf F^\top \mbf F)^{-1}\mbf F^\top\r]_{tt} \r\}.\label{eq:theta_chi:special}\nn
\end{align}
Consequently, for some constant $c>0$, independent of $n$ and $p$, Assumption~\ref{assum:lrv_cc} holds if 
\[
p \min_{i\in[p]} \l[\bm\Lambda(\bm\Lambda^\top \bm\Lambda)^{-1}\bm\Lambda^\top\r]_{ii} \ge c,
\]
when $p\le n$, and
\[
n\min_{t\in[n]} \l[\mbf F (\mbf F^\top \mbf F)^{-1}\mbf F^\top\r]_{tt} \ge c,
\]
almost surely on $\{\mu_{\min}({\mbf F^\top\mbf F}/{n}) \ge {m_F}/{2} \}$, when $p > n$.
\end{lemma}

\begin{proof}[Proof of Lemma~\ref{lem:thetachi:example}]
By Assumption~\ref{assum:common}~\ref{assum:common:loading} and Weyl's inequality,
\[
\mu_{\min} \l(\frac{\bm\Lambda^\top \bm\Lambda}{p}\r) \ge \mu_{\min} (\bm\Sigma_\Lambda) - \l\Vert \frac{\bm\Lambda^\top \bm\Lambda}{p} -  \bm\Sigma_\Lambda\r\Vert \ge \mu_{\min} (\bm\Sigma_\Lambda) - \frac{C_\Lambda}{\sqrt{p}} \ge \frac12\mu_{\min} (\bm\Sigma_\Lambda) > 0,
\]
provided that $p\ge [2C_\Lambda/\mu_{\min} (\bm\Sigma_\Lambda)]^2$. Thus, $\bm\Lambda^\top \bm\Lambda$ is invertible and we have
\[
\l\Vert \l(\bm\Lambda^\top \bm\Lambda \r)^{-1}\r\Vert \le \frac{2}{p\mu_{\min} (\bm\Sigma_\Lambda)}\lesssim \frac1p.
\]

Recalling from~\eqref{eq:eta_chi}, for sufficiently large $p$ such that $\bm\Lambda^\top \bm\Lambda$ is invertible, and on the event $\{\mu_{\min}({\mbf F^\top\mbf F}/{n}) \ge {m_F}/{2} \}$, we have
\[
\frac{\eta_{\chi,it}^{(1)}}{\min(\sqrt{p}, \sqrt{n})} = \sum_{h=1}^p \l[\bm\Lambda  \l(\bm\Lambda^\top \bm\Lambda \r)^{-1}\bm\Lambda^\top \r]_{ih} \xi_{ht},
\]
and
\[
\frac{\eta_{\chi,it}^{(2)}}{\min(\sqrt{p}, \sqrt{n})}=\sum_{s=1}^n\l[\mbf F\l( \mbf F^\top\mbf F\r)^{-1} \mbf F^\top \r]_{ts}\xi_{is}.
\]
By symmetry and idempotence of the two projection matrices, we have
\[
\Var\l(\frac{\eta_{\chi,it}^{(1)}}{\min(\sqrt{p}, \sqrt{n})} \Bigg\vert \sigma(\mbf F) \r) = \l[\bm\Lambda(\bm\Lambda^\top \bm\Lambda)^{-1}\bm\Lambda^\top\r]_{ii},
\]
and
\[
\Var\l(\frac{\eta_{\chi,it}^{(2)}}{\min(\sqrt{p}, \sqrt{n})} \Bigg\vert \sigma(\mbf F) \r) = \l[\mbf F (\mbf F^\top \mbf F)^{-1}\mbf F^\top\r]_{tt}.
\]
Further, by Assumption~\ref{assum:indep} and~\eqref{eq:example:xi}, we have
\[
\Cov\l(\frac{\eta_{\chi,it}^{(1)}}{\min(\sqrt{p}, \sqrt{n})} ,\frac{\eta_{\chi,it}^{(2)}}{\min(\sqrt{p}, \sqrt{n})} \Bigg\vert \sigma(\mbf F)  \r) = \l[\bm\Lambda(\bm\Lambda^\top \bm\Lambda)^{-1}\bm\Lambda^\top\r]_{ii}\l[\mbf F (\mbf F^\top \mbf F)^{-1}\mbf F^\top\r]_{tt}.
\]
Consequently, 
\begin{align}
\Theta_{\chi,tt,ii} = \min(p,n) &\l\{ \l[\bm\Lambda(\bm\Lambda^\top \bm\Lambda)^{-1}\bm\Lambda^\top\r]_{ii} + \l[\mbf F (\mbf F^\top \mbf F)^{-1}\mbf F^\top\r]_{tt} \r. \nn\\
&\qquad\l.+ 2 \l[\bm\Lambda(\bm\Lambda^\top \bm\Lambda)^{-1}\bm\Lambda^\top\r]_{ii}\l[\mbf F (\mbf F^\top \mbf F)^{-1}\mbf F^\top\r]_{tt} \r\}.\nn
\end{align}
The sufficient conditions for Assumption~\ref{assum:lrv_cc} follow from the non-negativity of the diagonal entries of both projection matrices.

\textbf{An example satisfying Assumption~\ref{assum:lrv_cc}.}
Consider the special case of Assumption~\ref{assum:linear:xi} with $\mbf A_0 = \mbf I_p$ and $\mbf A_s = \mbf 0$ for $s\ge 1$. Suppose that $r=1$, $\lambda_i = 1$ for all $i\in[p]$, and let $F_t$ be i.i.d. taking values $-\sqrt{2}, -1, 1, \sqrt{2}$, each with probability $1/4$, independently of the idiosyncratic components. Then $\bm\Gamma_F = 3/2$ and $n^{-1}\sum_{s=1}^n \mbf F_s^2\ge 1$, almost surely, so that $\{\mu_{\min}({\mbf F^\top\mbf F}/{n}) \ge {m_F}/{2} \}$ holds with probability one when $m_F=3/2$. We then have $\l[\bm\Lambda(\bm\Lambda^\top \bm\Lambda)^{-1}\bm\Lambda^\top\r]_{ii} = 1/p$ and $\l[\mbf F (\mbf F^\top \mbf F)^{-1}\mbf F^\top\r]_{tt} = (\sum_{s=1}^n F_s^2)^{-1}F_t^2 \ge (2n)^{-1}$. It follows from Lemma~\ref{lem:thetachi:example} that 
\[
\min_{t\in[n],i\in[p]}\Theta_{\chi,tt,ii}  \ge \min(p,n) \l(\frac{1}{p} + \frac{1}{2n}\r)\ge \frac12,
\]
almost surely. Hence Assumption~\ref{assum:lrv_cc} holds with $c_\chi = 1/2$ for every $n$, $p$ although the conditional covariance varies with the realised factor sample. 
\end{proof}

\clearpage
\section{Further information on calibration methods}

\subsection{Estimation of the lag-zero covariance}
\label{app:est:shrinkage}

We describe the selection of $b_0$ for the shrinkage estimator of the correlation matrix of $\bm\xi_t$ presented in Section~\ref{sec:calib:factor:sampling}.
For this, we make explicit the dependence of $\wt{\bm\Gamma}_\xi(0)$ on $b_0$ by writing $\wt{\bm\Gamma}_\xi(0, b_0)$.
Then, we find
\[
b_0 = \mathop{\arg\min}_{-(p-1)^{-1} \le b \le 1} \l\vert \wh{\bm\Gamma}_\xi(0) - \l(\mbf I_p - \wh{\bm\Lambda} \wh{\mbf M}^{-1} \wh{\bm\Lambda}^\top\r) \wt{\bm\Gamma}_\xi(0, b) \l(\mbf I_p - \wh{\bm\Lambda} \wh{\mbf M}^{-1} \wh{\bm\Lambda}^\top\r) \r\vert_2^2,
\]
and set $a_0 = 1 - b_0$.
The square loss function is motivated by the observation: Note that
\begin{align*}
\wh{\bm\xi}_t = \mbf X_t - \wh{\bm\Lambda}\wh{\mbf F}_t = \mbf X_t - \wh{\bm\Lambda}\wh{\mbf M}^{-1}\wh{\bm\Lambda}^\top\mbf X_t = (\mbf I_p - \wh{\bm\Lambda}\wh{\mbf M}^{-1}\wh{\bm\Lambda}^\top)\mbf X_t.
\end{align*}
Substituting~\eqref{eq:vec:model} into the above, we have 
\begin{align*}
\wh{\bm\xi}_t = (\mbf I_p - \wh{\bm\Lambda}\wh{\mbf M}^{-1}\wh{\bm\Lambda}^\top)(\bm\Lambda\mbf F_t + \bm\xi_t) \approx (\mbf I_p - \wh{\bm\Lambda}\wh{\mbf M}^{-1}\wh{\bm\Lambda}^\top)\bm\xi_t
\end{align*}
since $(\mbf I_p - \wh{\bm\Lambda}\wh{\mbf M}^{-1}\wh{\bm\Lambda}^\top) \bm\Lambda \approx \mbf 0$.
We thus introduce the multiplicative factor $(\mbf I_p - \wh{\bm\Lambda}\wh{\mbf M}^{-1}\wh{\bm\Lambda}^\top) \bm\xi_t$ to account for the estimation steps leading to $\wh{\bm\xi}_t$, which is then used to obtain $\wh{\bm\Gamma}_\xi(0)$.

\subsection{Oracle calibration}
\label{app:oracle}

We describe the oracle calibration methods to produce the benchmark results in Section~\ref{sec:simu}.

\begin{enumerate}[label = (\roman*)]
\item \textbf{Loading matrix.} The lag-$h$ autocovariance of $\{\bm\eta_{\Lambda, t}\}$ in~\eqref{eq:eta_t} is given by $(\phi_f\phi_\xi)^{\vert h\vert}(\bm\Sigma_\xi\otimes\mbf I_r)$, such that its long-run covariance matrix is $\bm\Theta_\Lambda =\rho \cdot (\bm\Sigma_\xi \otimes \mbf I_r )$, where $\rho = (1 + \phi_{f}\phi_{\xi})/(1 - \phi_{f}\phi_{\xi})$;
we have $\rho=1$ in~\eqref{scenario:D1}, \eqref{scenario:D3} and~\eqref{scenario:D5}, and $\rho \approx 1.532$ in~\eqref{scenario:D2}, \eqref{scenario:D4} and~\eqref{scenario:D6}. 

\item \textbf{Factor time series.} The covariance matrix $\bm\Theta_F$ in Assumption~\ref{assum:lrv_f} depends on the loading matrix. Therefore, we generate $\bm\Theta_F^{(m)}$ for each $m \in [R]$, whose $(t,s)$-th block is
\[
{\bm\Theta}_{F,ts}^{(m)} = \phi_\xi^{\vert t-s \vert} \l(\mbf D_\Lambda^{(m)} \r)^{-1} \l[\frac{1}{p} \l(\bm\Lambda^{(m)}\r)^\top \bm\Sigma_\xi \bm\Lambda^{(m)} \r]\l(\mbf D_\Lambda^{(m)} \r)^{-1} \in\R^{r\times r},
\]
where $\mbf D_\Lambda^{(m)} = (\bm\Lambda^{(m)})^\top \bm\Lambda^{(m)}/p$.

\item \textbf{Common components.} The conditional covariance matrix $\bm\Theta_\chi(\mbf F)$ in Assumption~\ref{assum:lrv_cc} depends on  the realised ${\bm\Lambda}^{(m)}$ and $\mbf F^{(m)}$, together with the autocovariances of the idiosyncratic component $\bm\Gamma_\xi(h) = \phi_\xi^{\vert h \vert}\bm\Sigma_\xi$.
Therefore, for each $m\in[R]$, we calculate
\begin{align*}
\bm\Theta_{\chi}^{(m)} &= \min(p,n) \times\l\{\mbf I_n \otimes \bm\Lambda^{(m)} \l[ \l(\bm\Lambda^{(m)} \r)^\top \bm\Lambda^{(m)} \r]^{-1} \l( \bm\Lambda^{(m)} \r)^\top \r.\\
&\qquad\qquad\qquad\qquad+ \l. \mbf F^{(m)} \l[\l(\mbf F^{(m)} \r)^\top \mbf F^{(m)} \r]^{-1} \l(\mbf F^{(m)} \r)^\top \otimes \mbf I_p\r\} \l[\phi_\xi^{\vert t-s\vert} \bm\Sigma_\xi\r]_{t,s=1}^n\\
&\qquad\qquad\qquad \times\l\{\mbf I_n \otimes \bm\Lambda^{(m)} \l[ \l(\bm\Lambda^{(m)} \r)^\top \bm\Lambda^{(m)} \r]^{-1} \l( \bm\Lambda^{(m)} \r)^\top \r.\\
&\qquad\qquad\qquad\qquad+ \l. \mbf F^{(m)} \l[\l(\mbf F^{(m)} \r)^\top \mbf F^{(m)} \r]^{-1} \l(\mbf F^{(m)} \r)^\top \otimes \mbf I_p\r\}.
\end{align*}
\end{enumerate}

\clearpage
\section{Complete numerical experiments}
\label{app:sim}

\subsection{Empirical simultaneous coverage for loadings}
\label{app:sim:loadings}

\begin{figure}[h!t!b!]
\centering
\includegraphics[width=0.8\linewidth]{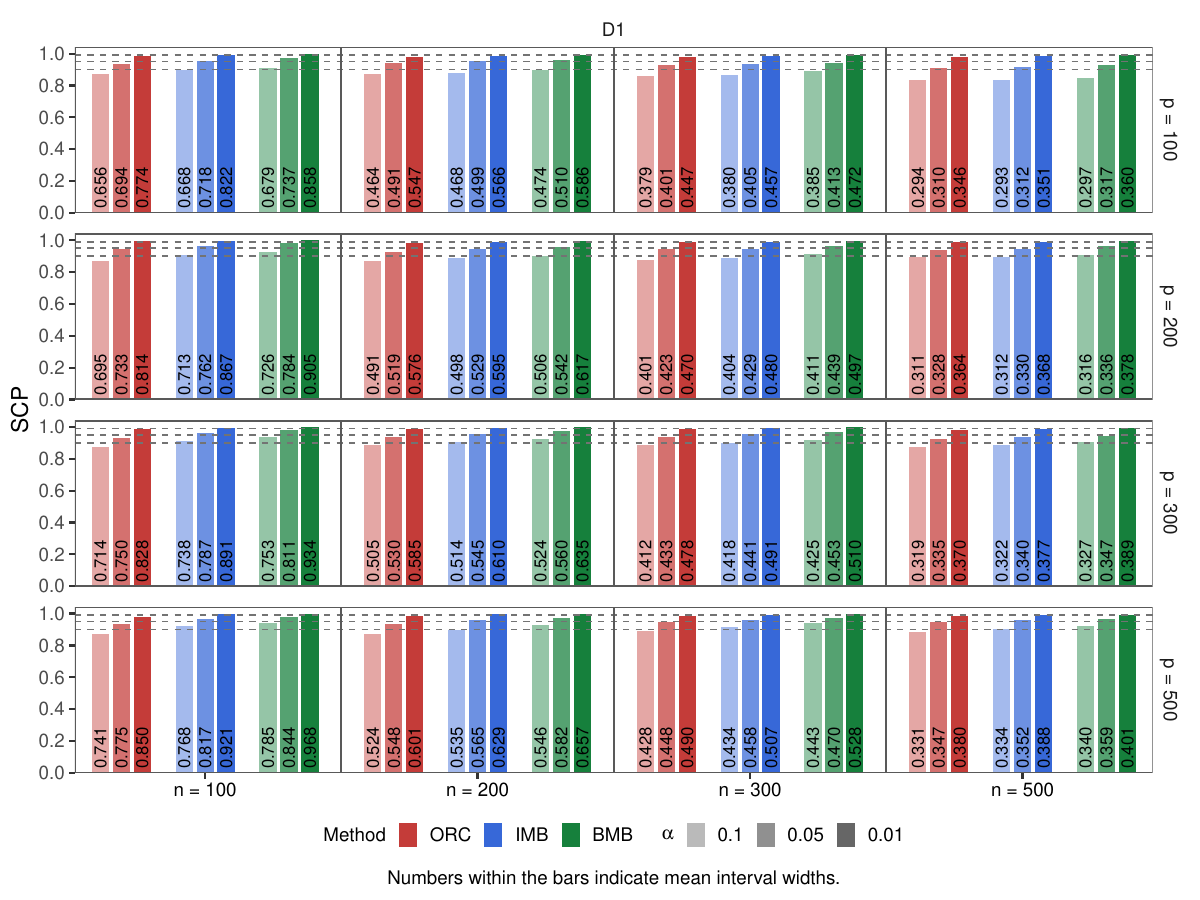}
\caption{Loading matrix: Empirical simultaneous coverage measured as in~\eqref{eq:esc} of $\imb$ and $\bmb$ against $\orc$ for varying $\alpha \in \{0.01, 0.05, 0.1\}$ under Scenario~\eqref{scenario:D1} with the innovation distribution in~\ref{innov:one} when $r = 1$.}
\label{fig:scp_load_gauss_D1_r1}
\end{figure}

\begin{figure}[h!t!b!]
\centering
\includegraphics[width=0.8\linewidth]{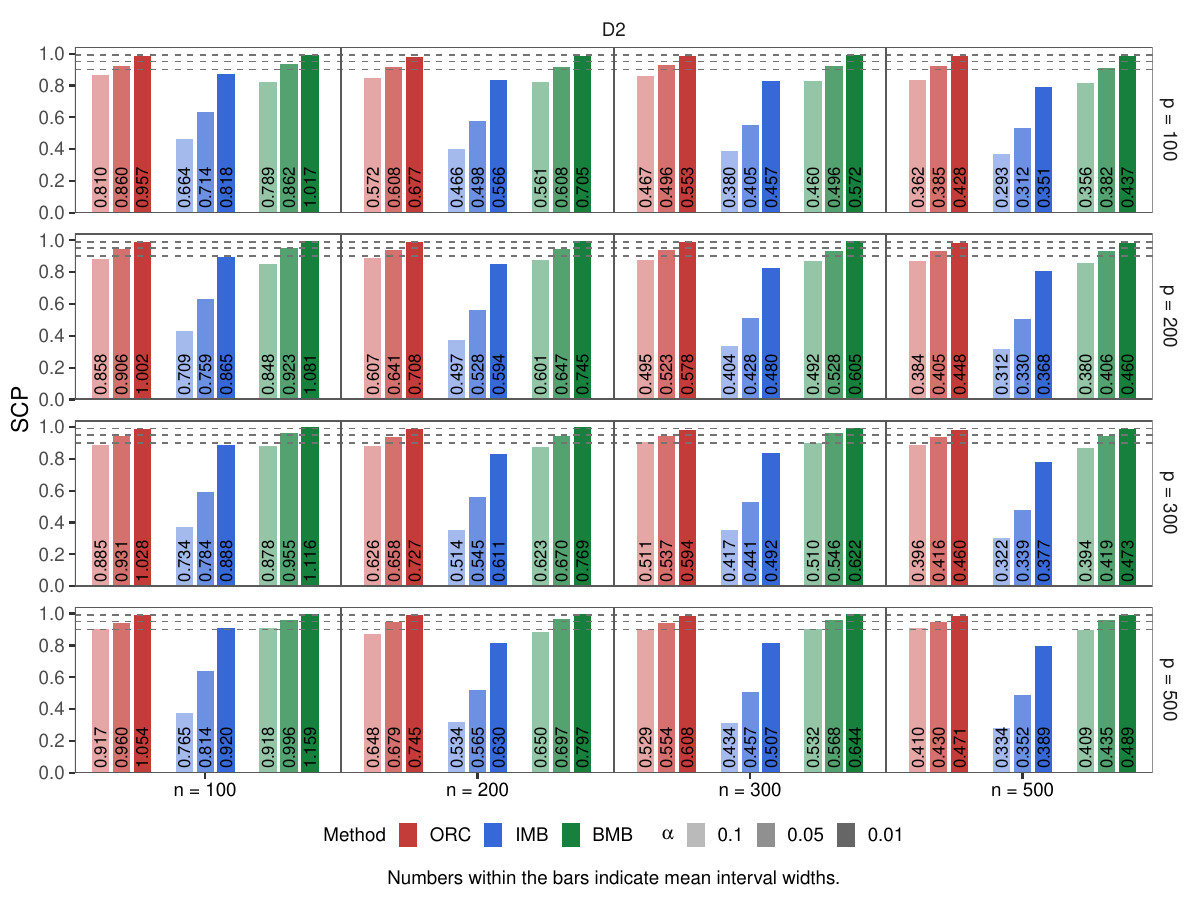}
\caption{Loading matrix: Empirical simultaneous coverage measured as in~\eqref{eq:esc} of $\imb$ and $\bmb$ against $\orc$ for varying $\alpha \in \{0.01, 0.05, 0.1\}$ under Scenario~\eqref{scenario:D2} with the innovation distribution in~\ref{innov:one} when $r = 1$.}
\label{fig:scp_load_gauss_D2_r1}
\end{figure}

\begin{figure}[h!t!b!]
\centering
\includegraphics[width=0.8\linewidth]{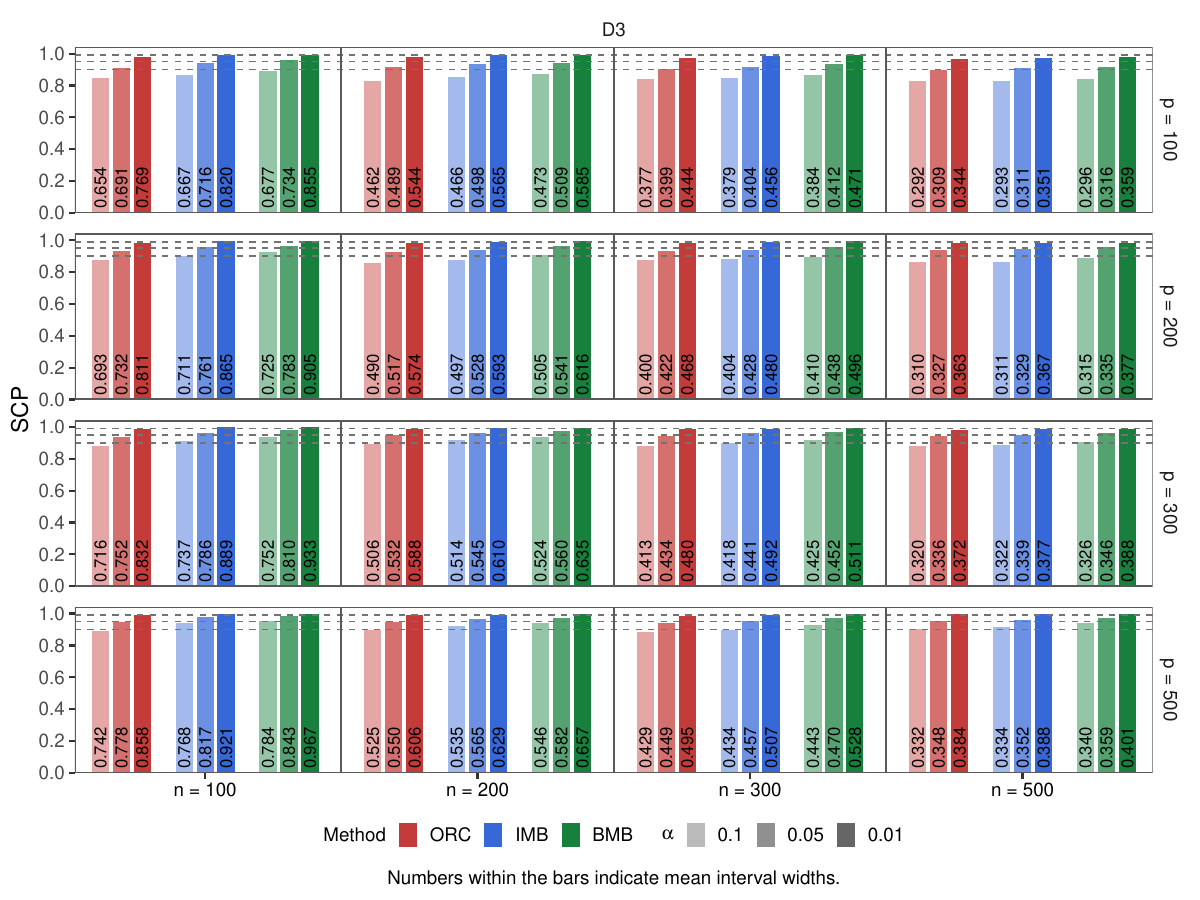}
\caption{Loading matrix: Empirical simultaneous coverage measured as in~\eqref{eq:esc} of $\imb$ and $\bmb$ against $\orc$ for varying $\alpha \in \{0.01, 0.05, 0.1\}$ under Scenario~\eqref{scenario:D3} with the innovation distribution in~\ref{innov:one} when $r = 1$.}
\label{fig:scp_load_gauss_D3_r1}
\end{figure}

\begin{figure}[h!t!b!]
\centering
\includegraphics[width=0.8\linewidth]{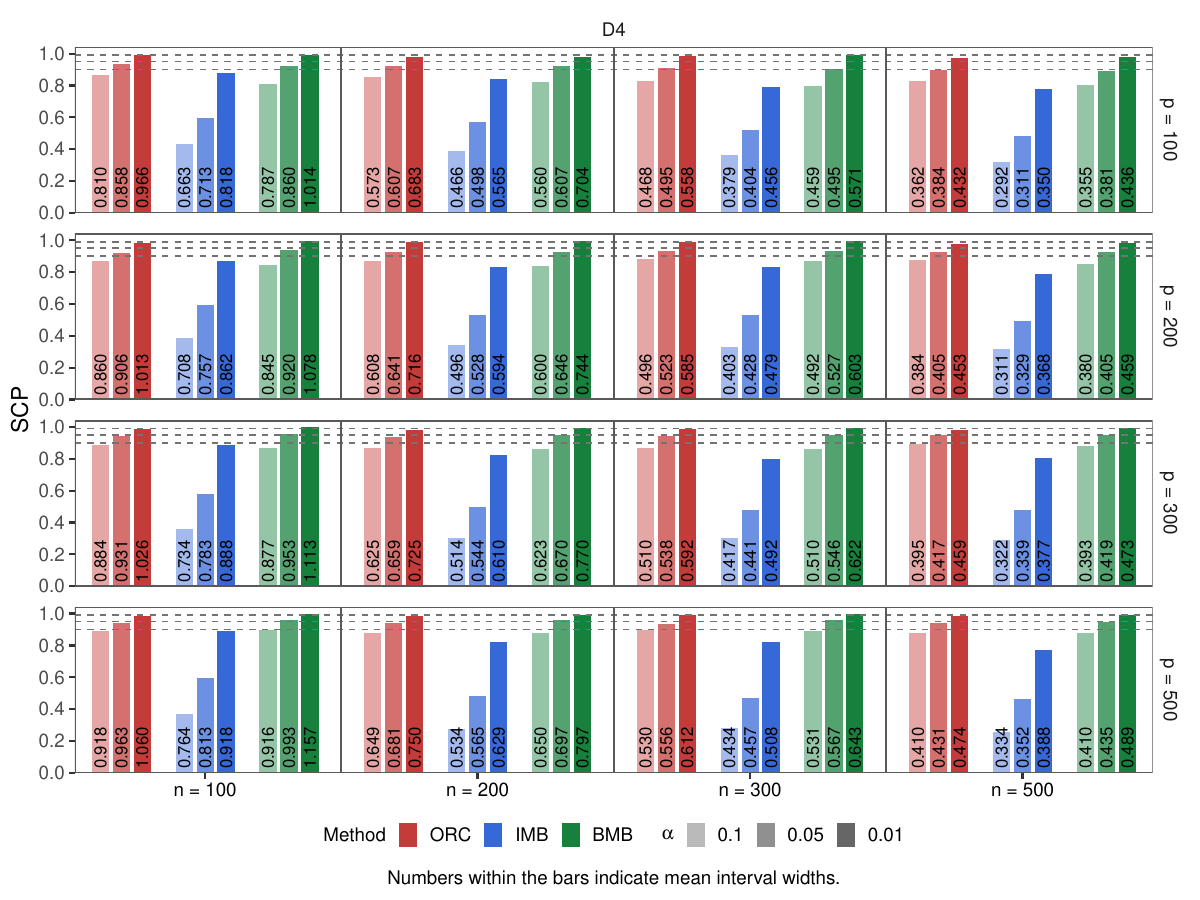}
\caption{Loading matrix: Empirical simultaneous coverage measured as in~\eqref{eq:esc} of $\imb$ and $\bmb$ against $\orc$ for varying $\alpha \in \{0.01, 0.05, 0.1\}$ under Scenario~\eqref{scenario:D4} with the innovation distribution in~\ref{innov:one} when $r = 1$.}
\label{fig:scp_load_gauss_D4_r1}
\end{figure}

\begin{figure}[h!t!b!]
\centering
\includegraphics[width=0.8\linewidth]{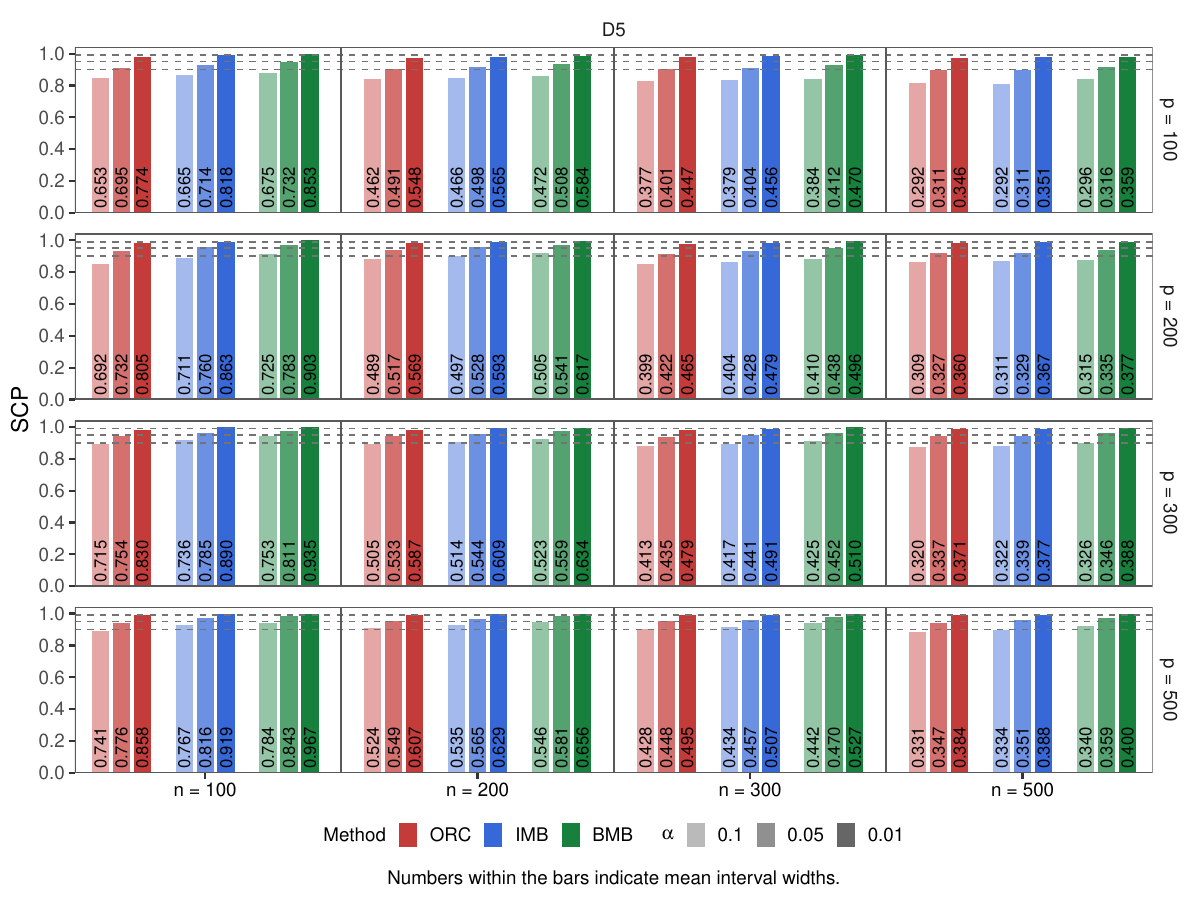}
\caption{Loading matrix: Empirical simultaneous coverage measured as in~\eqref{eq:esc} of $\imb$ and $\bmb$ against $\orc$ for varying $\alpha \in \{0.01, 0.05, 0.1\}$ under Scenario~\eqref{scenario:D5} with the innovation distribution in~\ref{innov:one} when $r = 1$.}
\label{fig:scp_load_gauss_D5_r1}
\end{figure}

\begin{figure}[h!t!b!]
\centering
\includegraphics[width=0.8\linewidth]{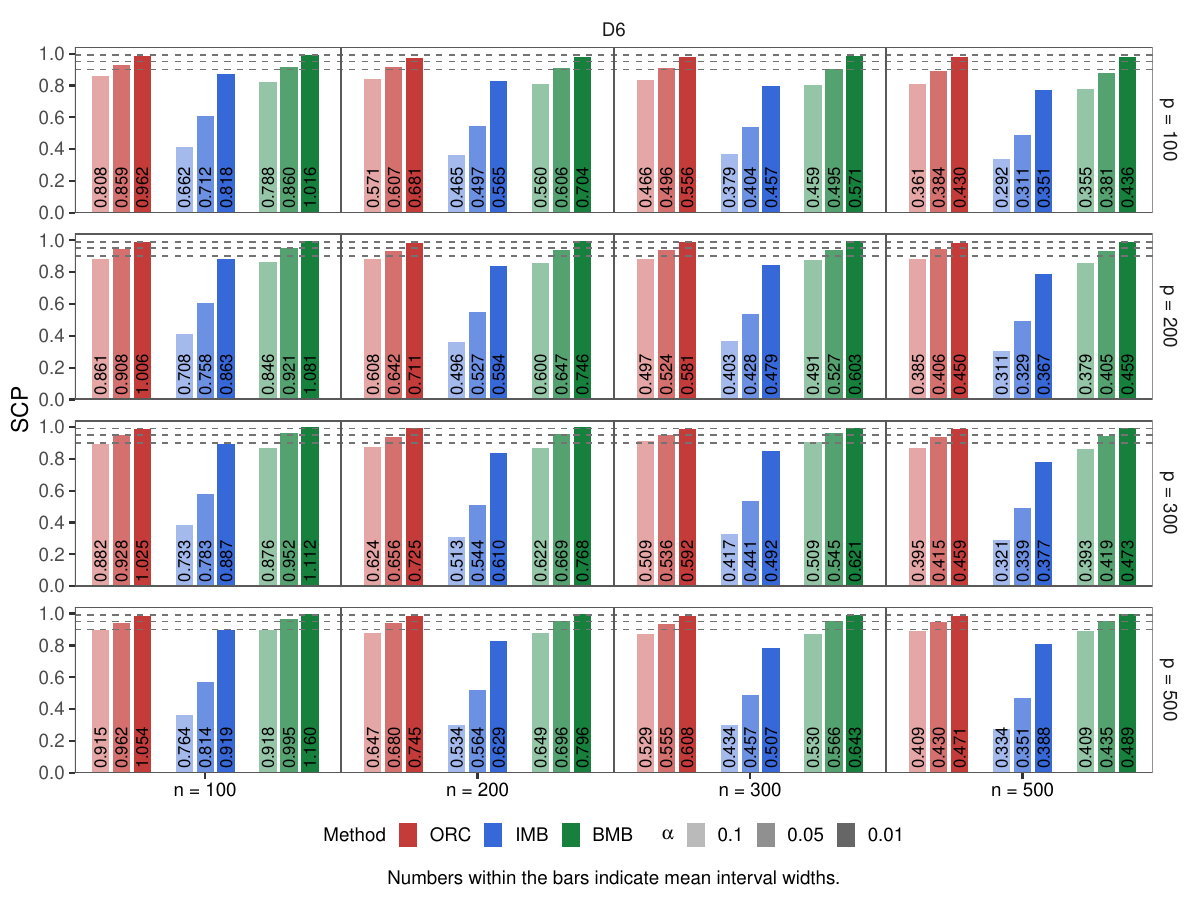}
\caption{Loading matrix: Empirical simultaneous coverage measured as in~\eqref{eq:esc} of $\imb$ and $\bmb$ against $\orc$ for varying $\alpha \in \{0.01, 0.05, 0.1\}$ under Scenario~\eqref{scenario:D6} with the innovation distribution in~\ref{innov:one} when $r = 1$.}
\label{fig:scp_load_gauss_D6_r1}
\end{figure}

\begin{figure}[h!t!b!]
\centering
\includegraphics[width=0.8\linewidth]{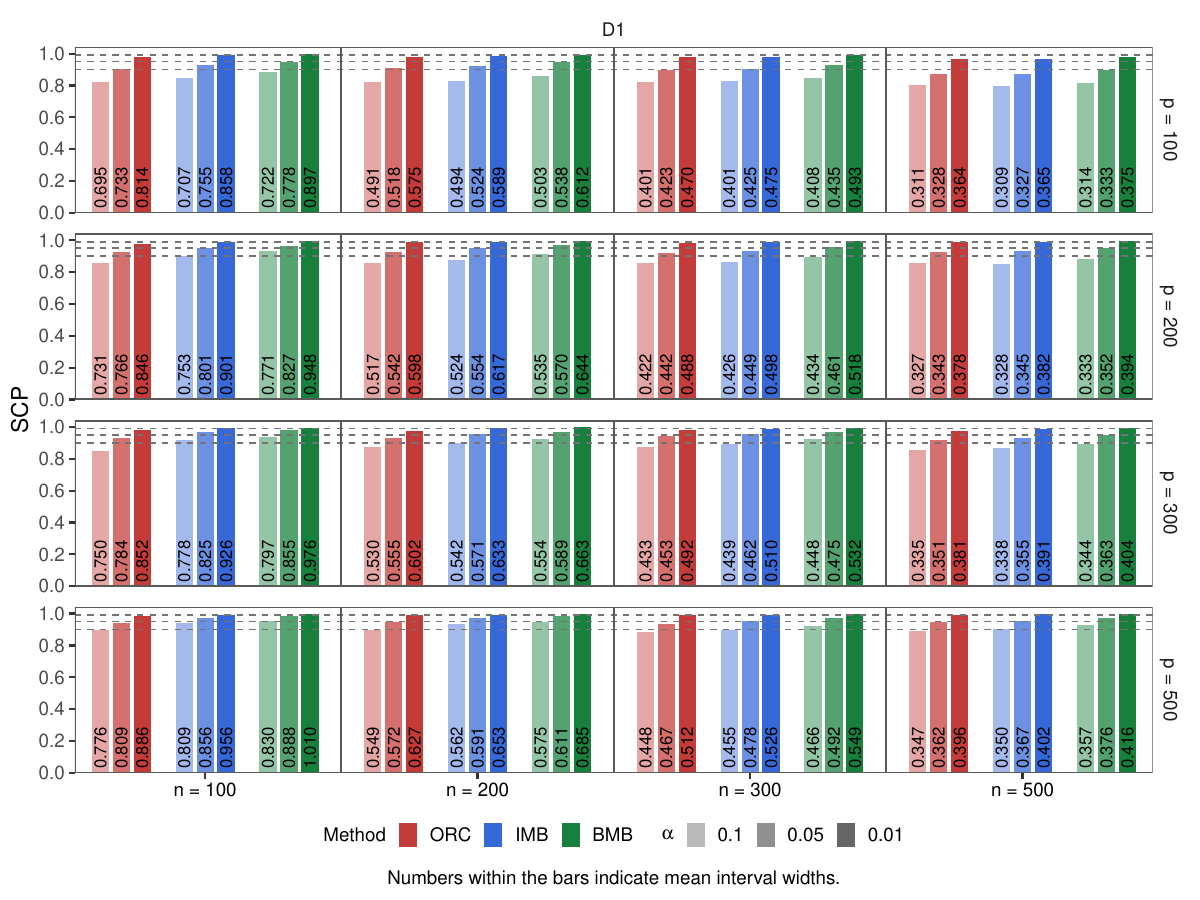}
\caption{Loading matrix: Empirical simultaneous coverage measured as in~\eqref{eq:esc} of $\imb$ and $\bmb$ against $\orc$ for varying $\alpha \in \{0.01, 0.05, 0.1\}$ under Scenario~\eqref{scenario:D1} with the innovation distribution in~\ref{innov:one} when $r = 2$.}
\label{fig:scp_load_gauss_D1_r2}
\end{figure}

\begin{figure}[h!t!b!]
\centering
\includegraphics[width=0.8\linewidth]{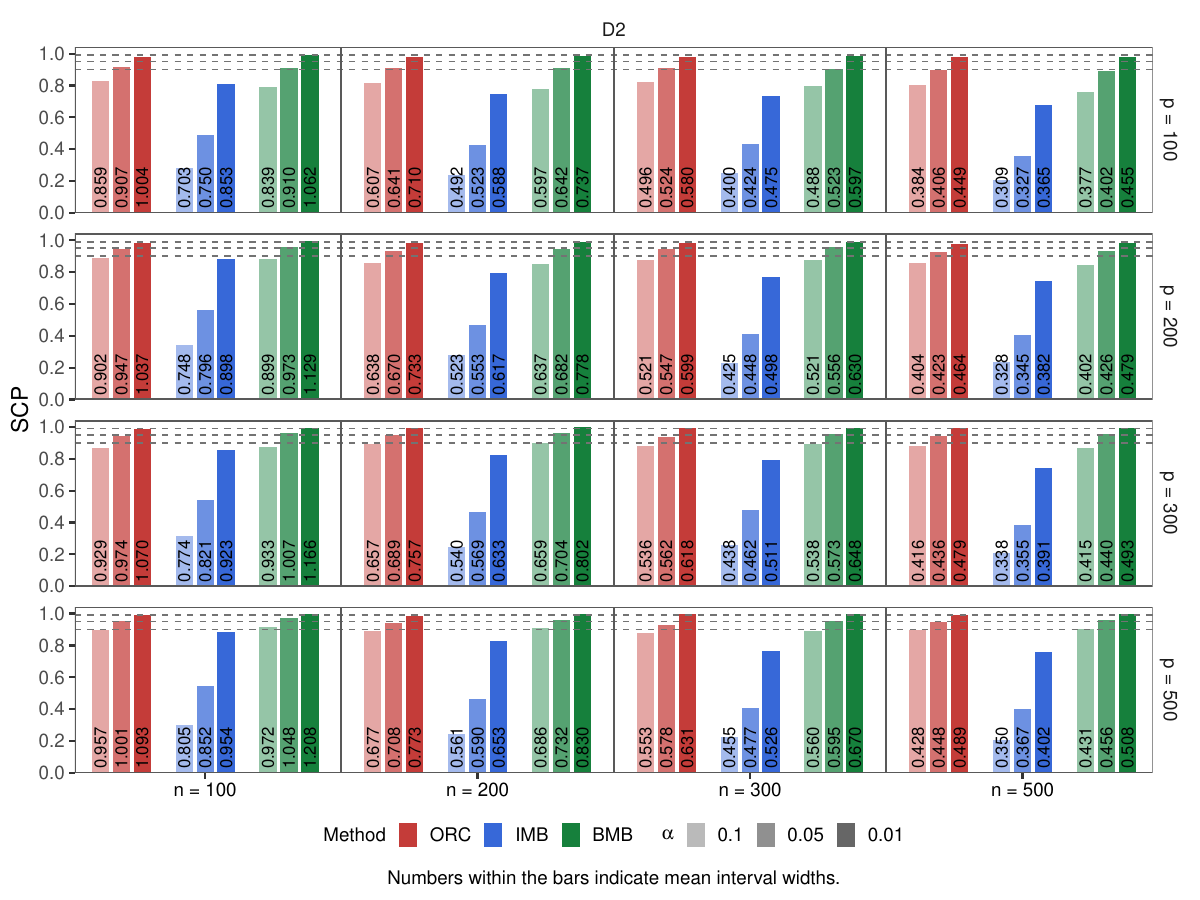}
\caption{Loading matrix: Empirical simultaneous coverage measured as in~\eqref{eq:esc} of $\imb$ and $\bmb$ against $\orc$ for varying $\alpha \in \{0.01, 0.05, 0.1\}$ under Scenario~\eqref{scenario:D2} with the innovation distribution in~\ref{innov:one} when $r = 2$.}
\label{fig:scp_load_gauss_D2_r2}
\end{figure}

\begin{figure}[h!t!b!]
\centering
\includegraphics[width=0.8\linewidth]{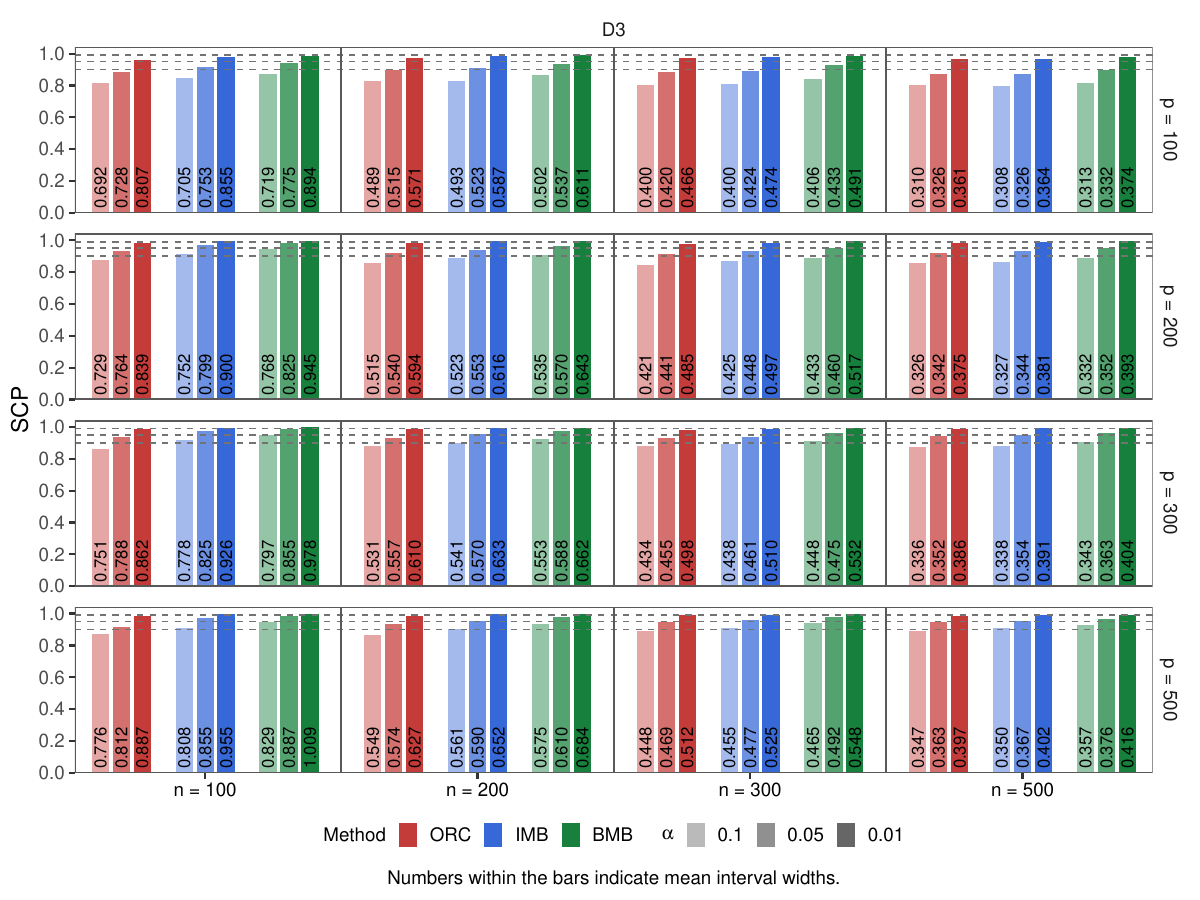}
\caption{Loading matrix: Empirical simultaneous coverage measured as in~\eqref{eq:esc} of $\imb$ and $\bmb$ against $\orc$ for varying $\alpha \in \{0.01, 0.05, 0.1\}$ under Scenario~\eqref{scenario:D3} with the innovation distribution in~\ref{innov:one} when $r = 2$.}
\label{fig:scp_load_gauss_D3_r2}
\end{figure}

\begin{figure}[h!t!b!]
\centering
\includegraphics[width=0.8\linewidth]{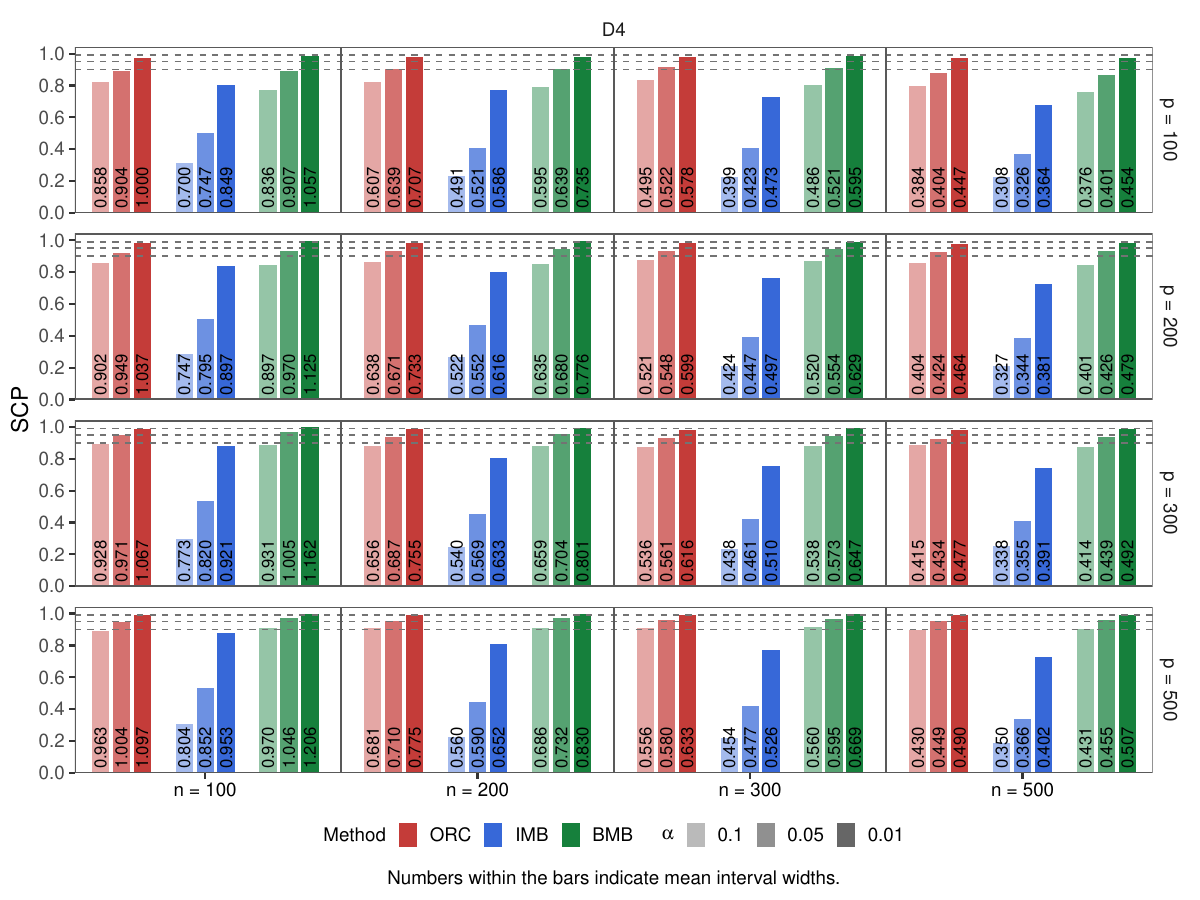}
\caption{Loading matrix: Empirical simultaneous coverage measured as in~\eqref{eq:esc} of $\imb$ and $\bmb$ against $\orc$ for varying $\alpha \in \{0.01, 0.05, 0.1\}$ under Scenario~\eqref{scenario:D4} with the innovation distribution in~\ref{innov:one} when $r = 2$.}
\label{fig:scp_load_gauss_D4_r2}
\end{figure}

\begin{figure}[h!t!b!]
\centering
\includegraphics[width=0.8\linewidth]{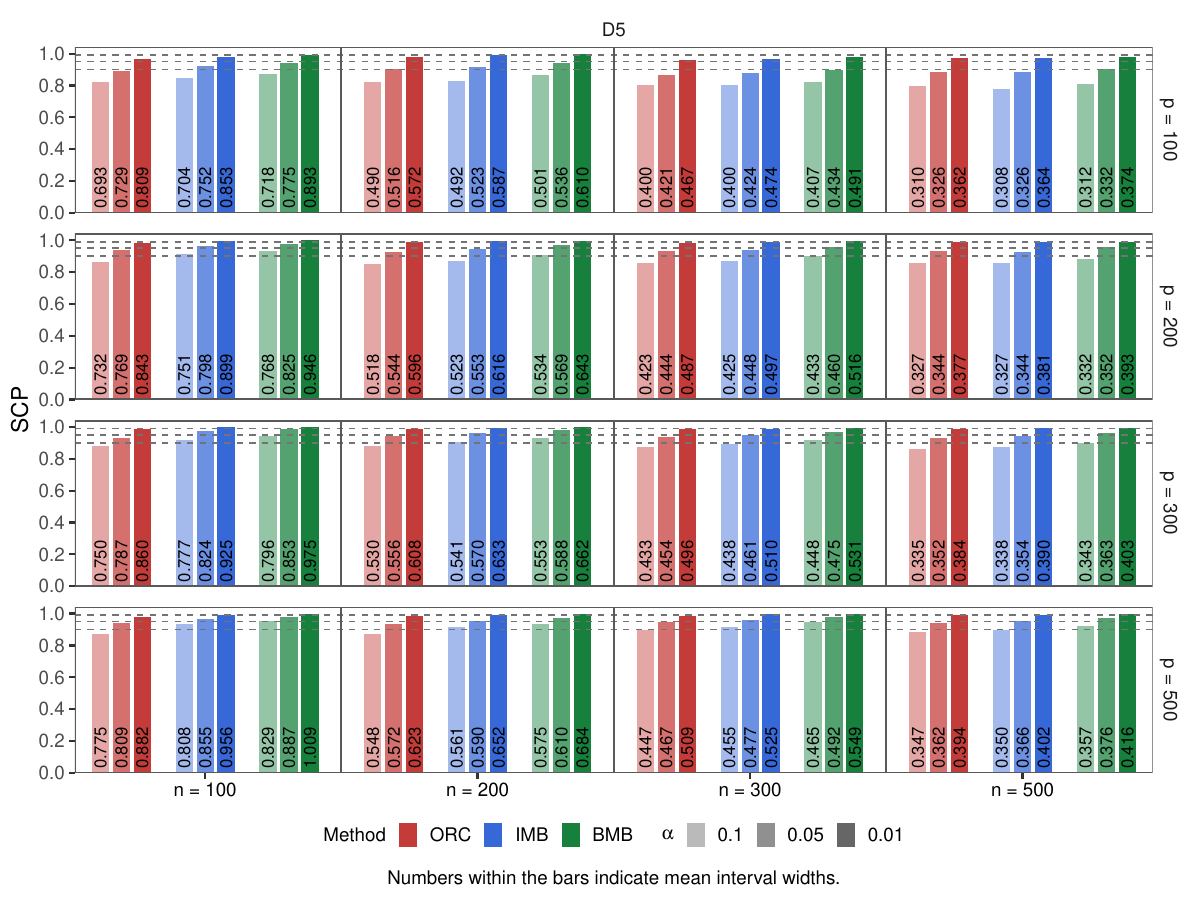}
\caption{Loading matrix: Empirical simultaneous coverage measured as in~\eqref{eq:esc} of $\imb$ and $\bmb$ against $\orc$ for varying $\alpha \in \{0.01, 0.05, 0.1\}$ under Scenario~\eqref{scenario:D5} with the innovation distribution in~\ref{innov:one} when $r = 2$.}
\label{fig:scp_load_gauss_D5_r2}
\end{figure}

\begin{figure}[h!t!b!]
\centering
\includegraphics[width=0.8\linewidth]{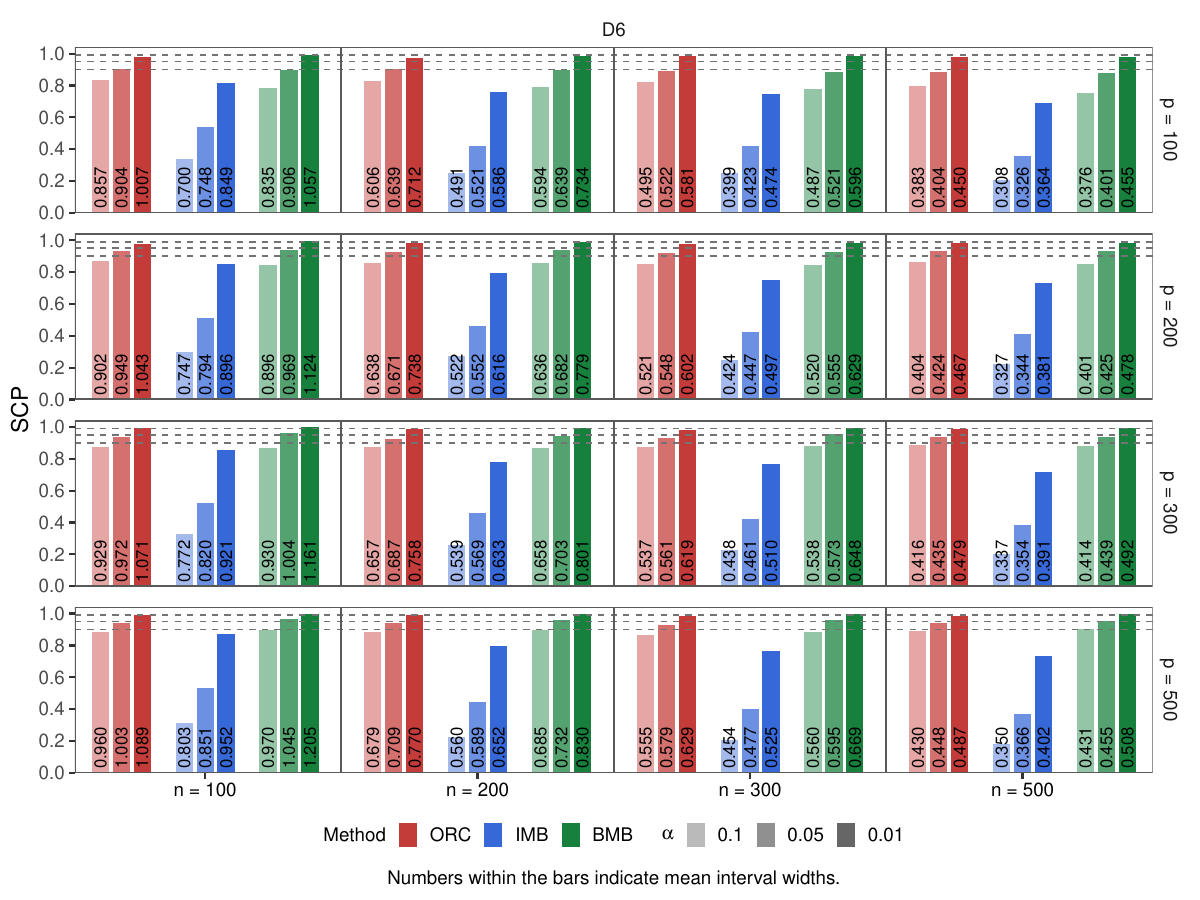}
\caption{Loading matrix: Empirical simultaneous coverage measured as in~\eqref{eq:esc} of $\imb$ and $\bmb$ against $\orc$ for varying $\alpha \in \{0.01, 0.05, 0.1\}$ under Scenario~\eqref{scenario:D6} with the innovation distribution in~\ref{innov:one} when $r = 2$.}
\label{fig:scp_load_gauss_D6_r2}
\end{figure}

\begin{figure}[h!t!b!]
\centering
\includegraphics[width=0.8\linewidth]{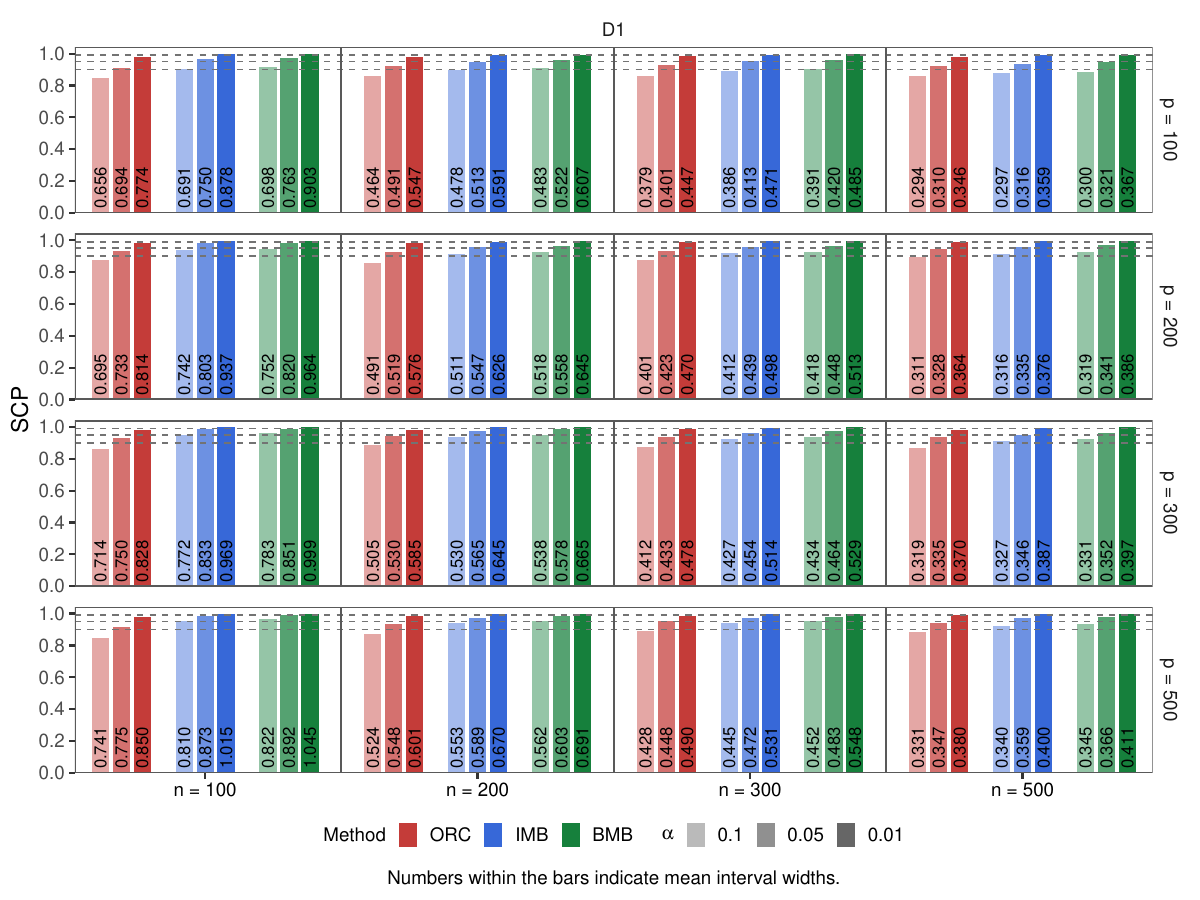}
\caption{Loading matrix: Empirical simultaneous coverage measured as in~\eqref{eq:esc} of $\imb$ and $\bmb$ against $\orc$ for varying $\alpha \in \{0.01, 0.05, 0.1\}$ under Scenario~\eqref{scenario:D1} with the innovation distribution in~\ref{innov:two} when $r = 1$.}
\label{fig:scp_load_t9_D1_r1}
\end{figure}

\begin{figure}[h!t!b!]
\centering
\includegraphics[width=0.8\linewidth]{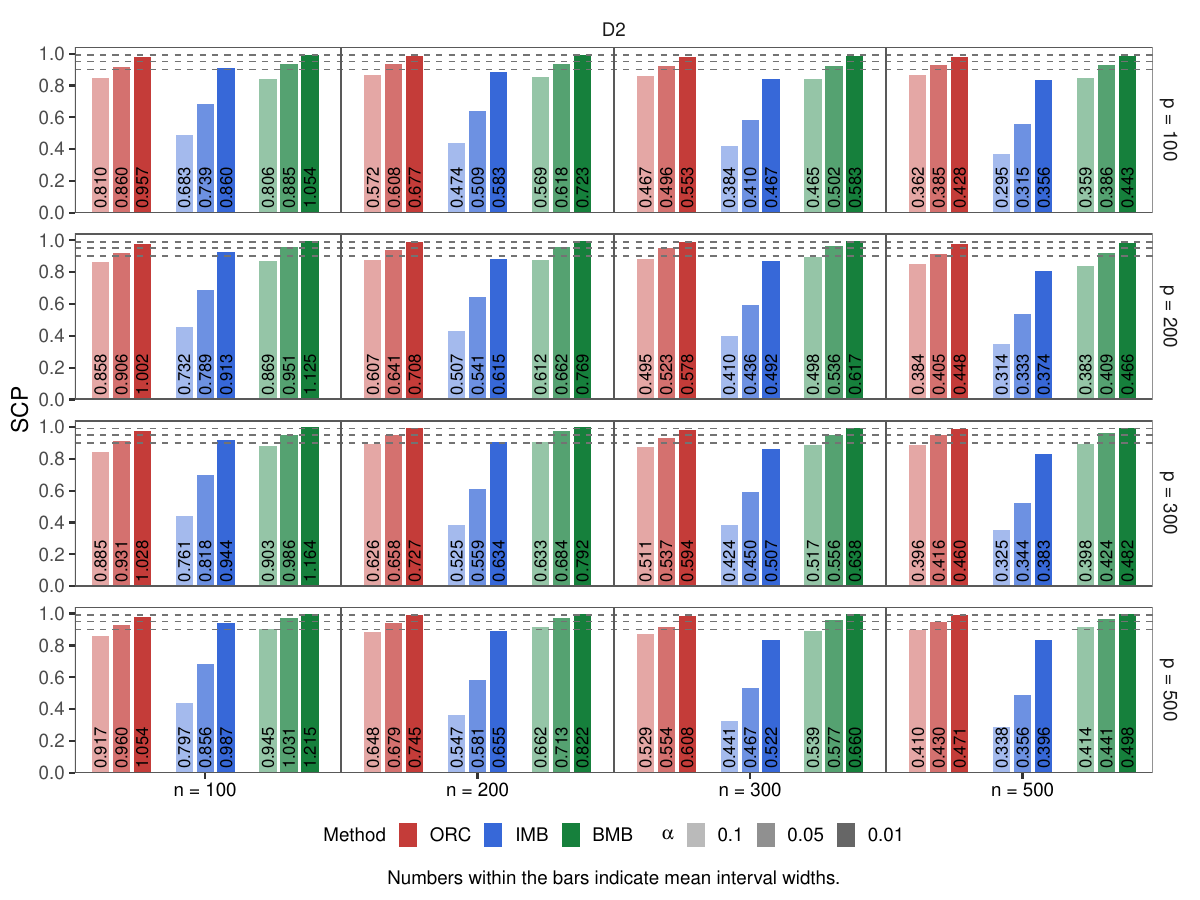}
\caption{Loading matrix: Empirical simultaneous coverage measured as in~\eqref{eq:esc} of $\imb$ and $\bmb$ against $\orc$ for varying $\alpha \in \{0.01, 0.05, 0.1\}$ under Scenario~\eqref{scenario:D2} with the innovation distribution in~\ref{innov:two} when $r = 1$.}
\label{fig:scp_load_t9_D2_r1}
\end{figure}

\begin{figure}[h!t!b!]
\centering
\includegraphics[width=0.8\linewidth]{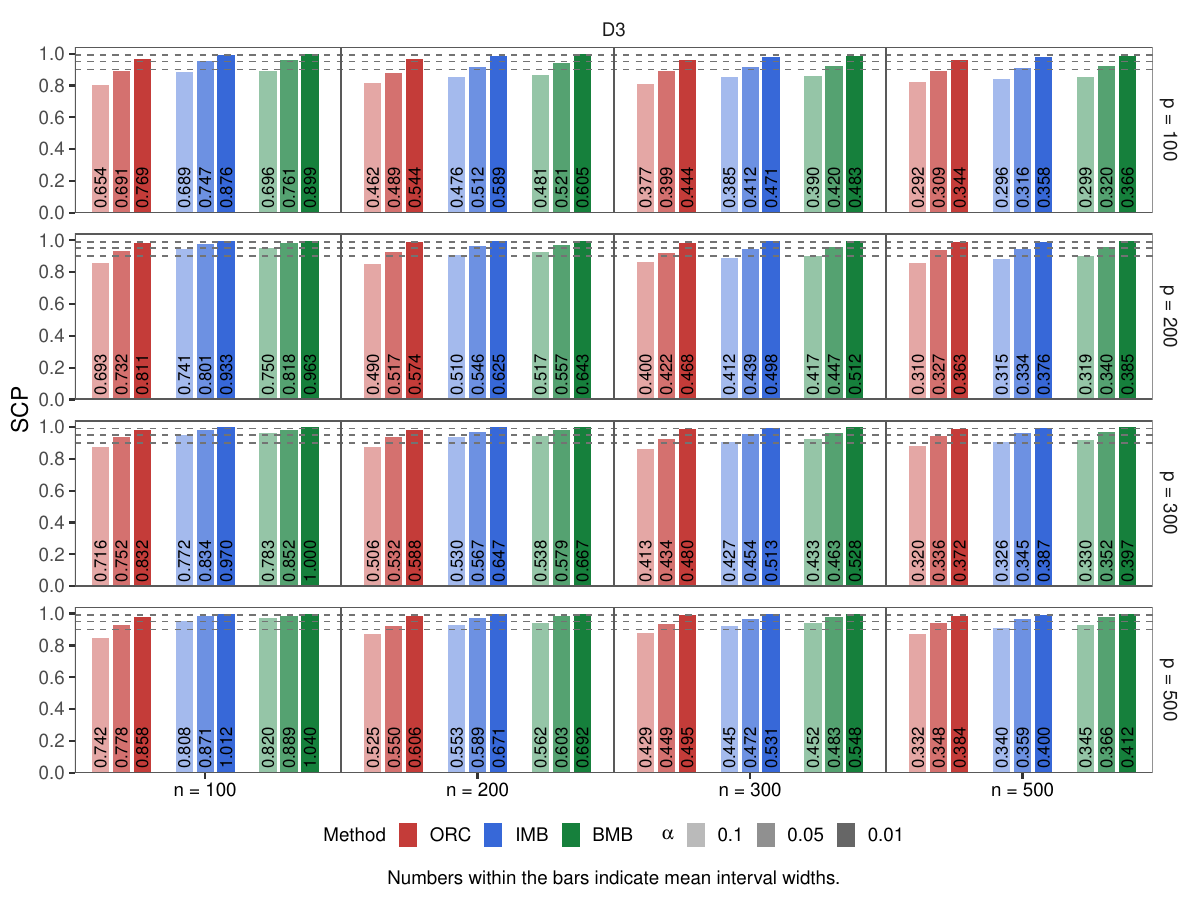}
\caption{Loading matrix: Empirical simultaneous coverage measured as in~\eqref{eq:esc} of $\imb$ and $\bmb$ against $\orc$ for varying $\alpha \in \{0.01, 0.05, 0.1\}$ under Scenario~\eqref{scenario:D3} with the innovation distribution in~\ref{innov:two} when $r = 1$.}
\label{fig:scp_load_t9_D3_r1}
\end{figure}

\begin{figure}[h!t!b!]
\centering
\includegraphics[width=0.8\linewidth]{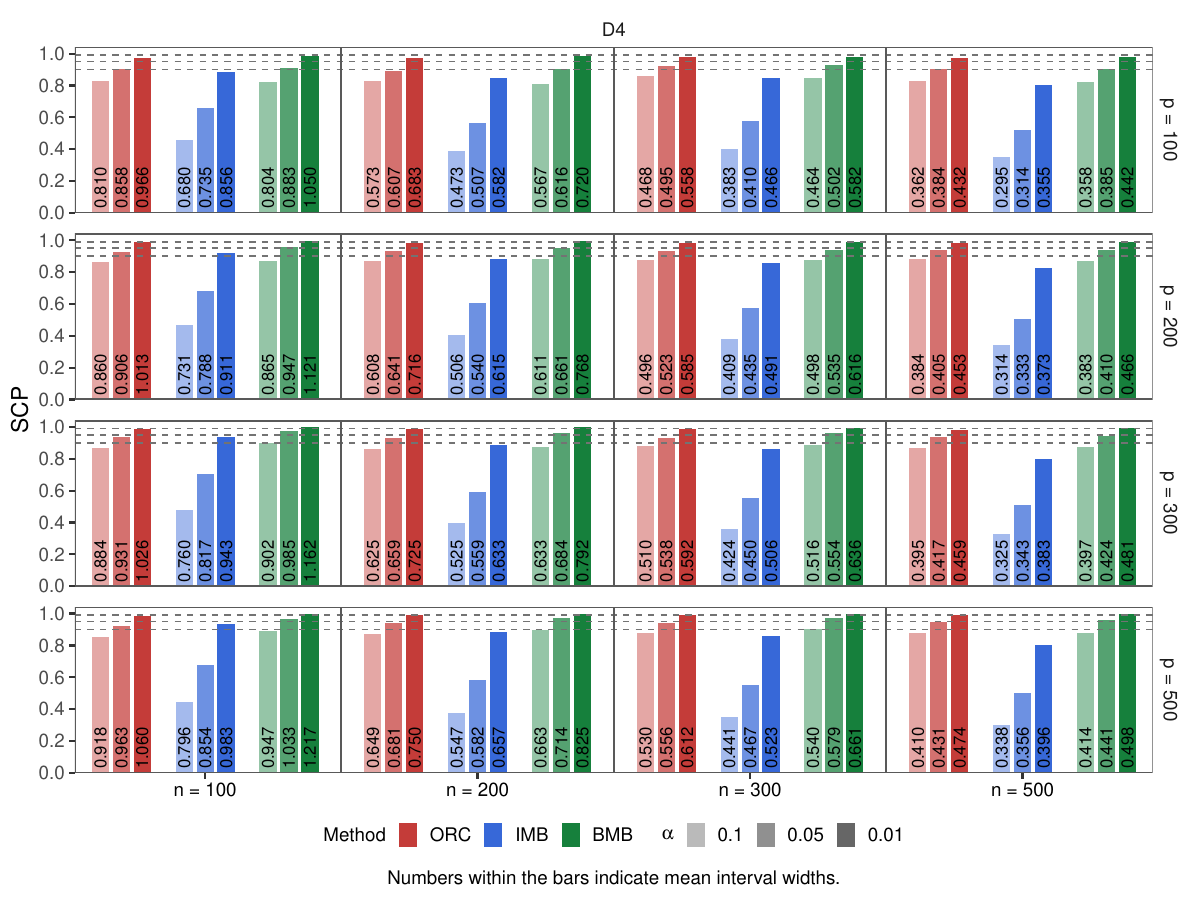}
\caption{Loading matrix: Empirical simultaneous coverage measured as in~\eqref{eq:esc} of $\imb$ and $\bmb$ against $\orc$ for varying $\alpha \in \{0.01, 0.05, 0.1\}$ under Scenario~\eqref{scenario:D4} with the innovation distribution in~\ref{innov:two} when $r = 1$.}
\label{fig:scp_load_t9_D4_r1}
\end{figure}

\begin{figure}[h!t!b!]
\centering
\includegraphics[width=0.8\linewidth]{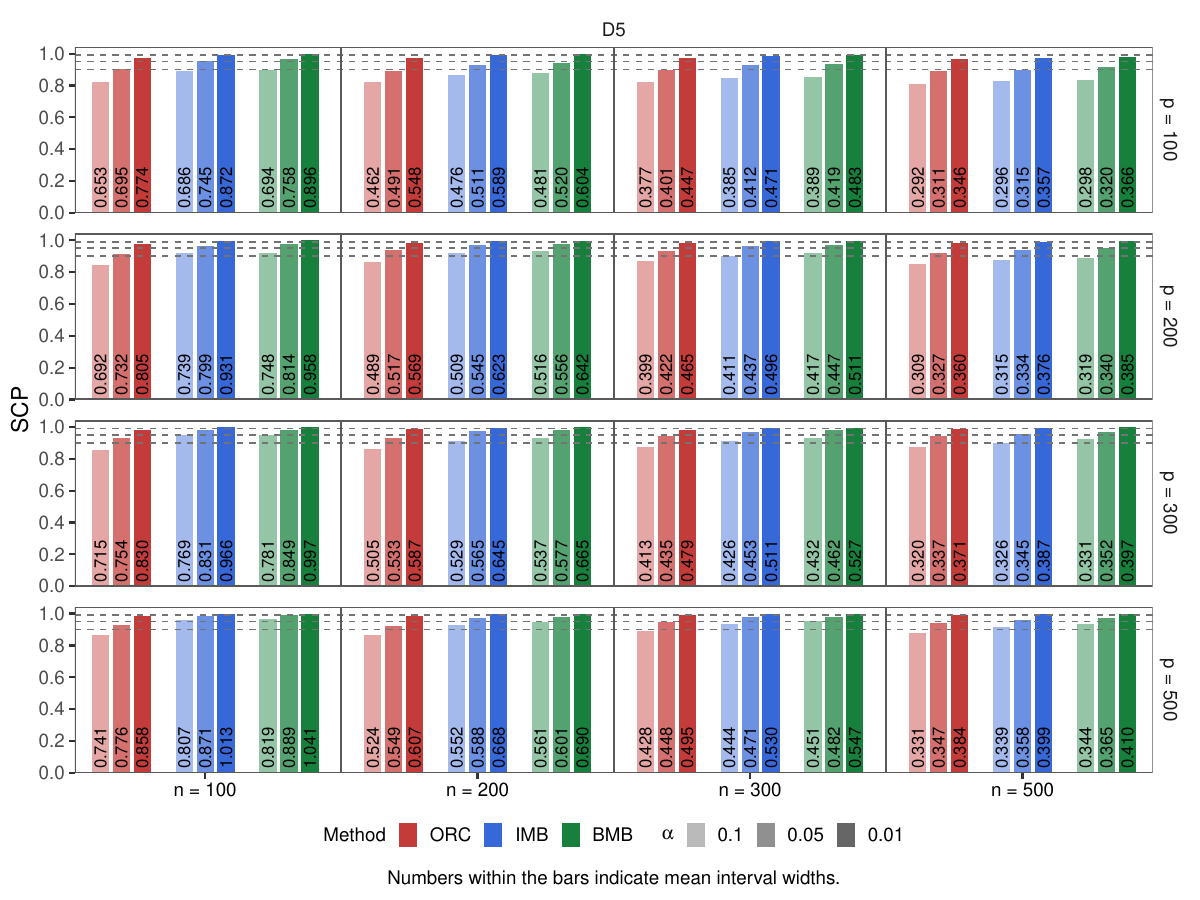}
\caption{Loading matrix: Empirical simultaneous coverage measured as in~\eqref{eq:esc} of $\imb$ and $\bmb$ against $\orc$ for varying $\alpha \in \{0.01, 0.05, 0.1\}$ under Scenario~\eqref{scenario:D5} with the innovation distribution in~\ref{innov:two} when $r = 1$.}
\label{fig:scp_load_t9_D5_r1}
\end{figure}

\begin{figure}[h!t!b!]
\centering
\includegraphics[width=0.8\linewidth]{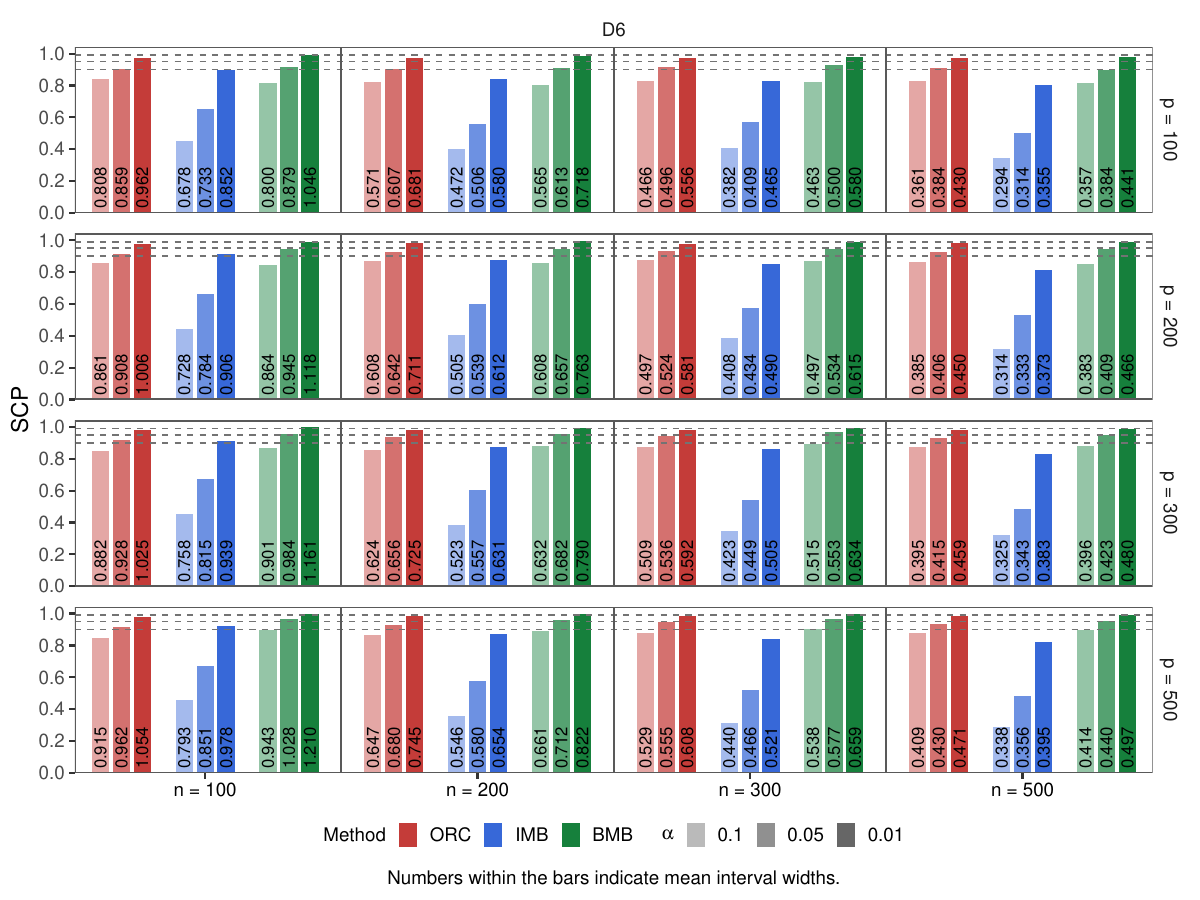}
\caption{Loading matrix: Empirical simultaneous coverage measured as in~\eqref{eq:esc} of $\imb$ and $\bmb$ against $\orc$ for varying $\alpha \in \{0.01, 0.05, 0.1\}$ under Scenario~\eqref{scenario:D6} with the innovation distribution in~\ref{innov:two} when $r = 1$.}
\label{fig:scp_load_t9_D6_r1}
\end{figure}

\begin{figure}[h!t!b!]
\centering
\includegraphics[width=0.8\linewidth]{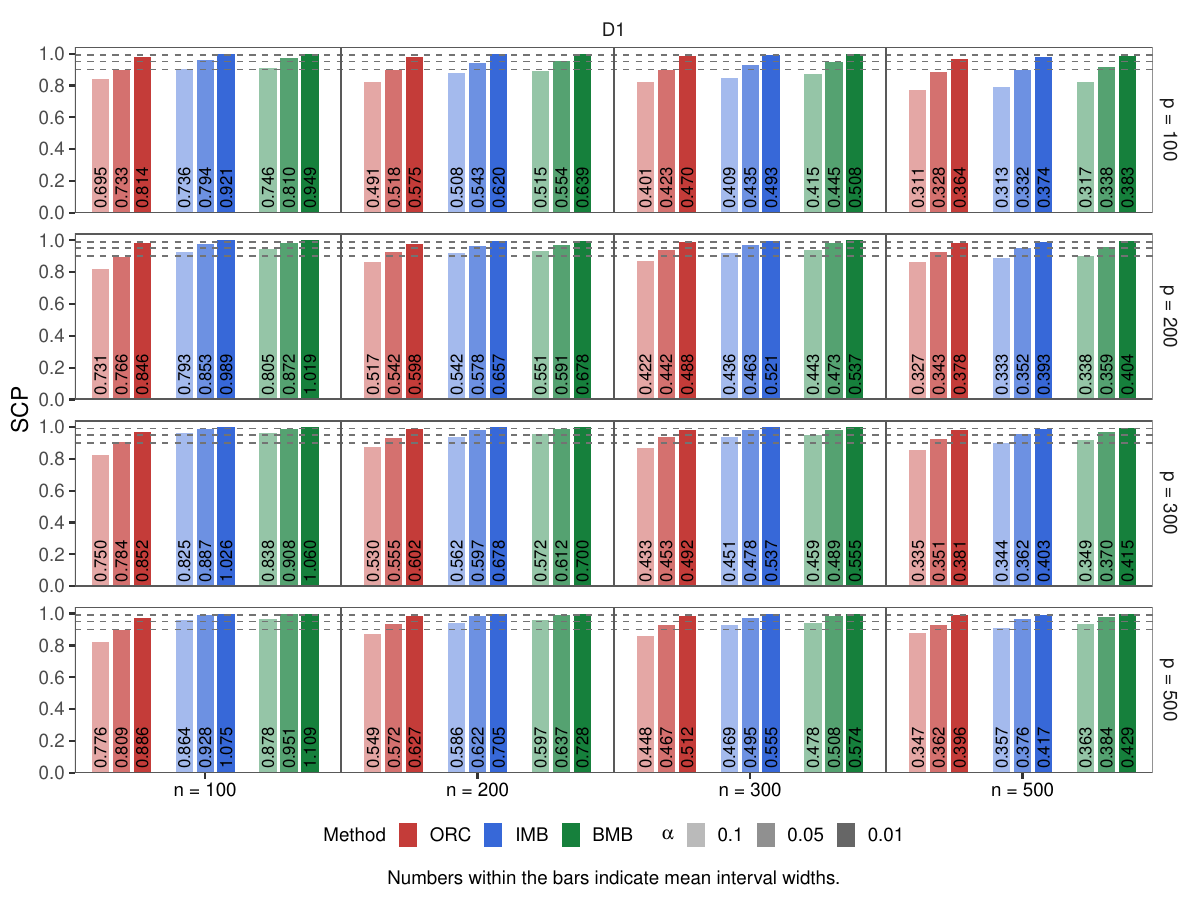}
\caption{Loading matrix: Empirical simultaneous coverage measured as in~\eqref{eq:esc} of $\imb$ and $\bmb$ against $\orc$ for varying $\alpha \in \{0.01, 0.05, 0.1\}$ under Scenario~\eqref{scenario:D1} with the innovation distribution in~\ref{innov:two} when $r = 2$.}
\label{fig:scp_load_t9_D1_r2}
\end{figure}

\begin{figure}[h!t!b!]
\centering
\includegraphics[width=0.8\linewidth]{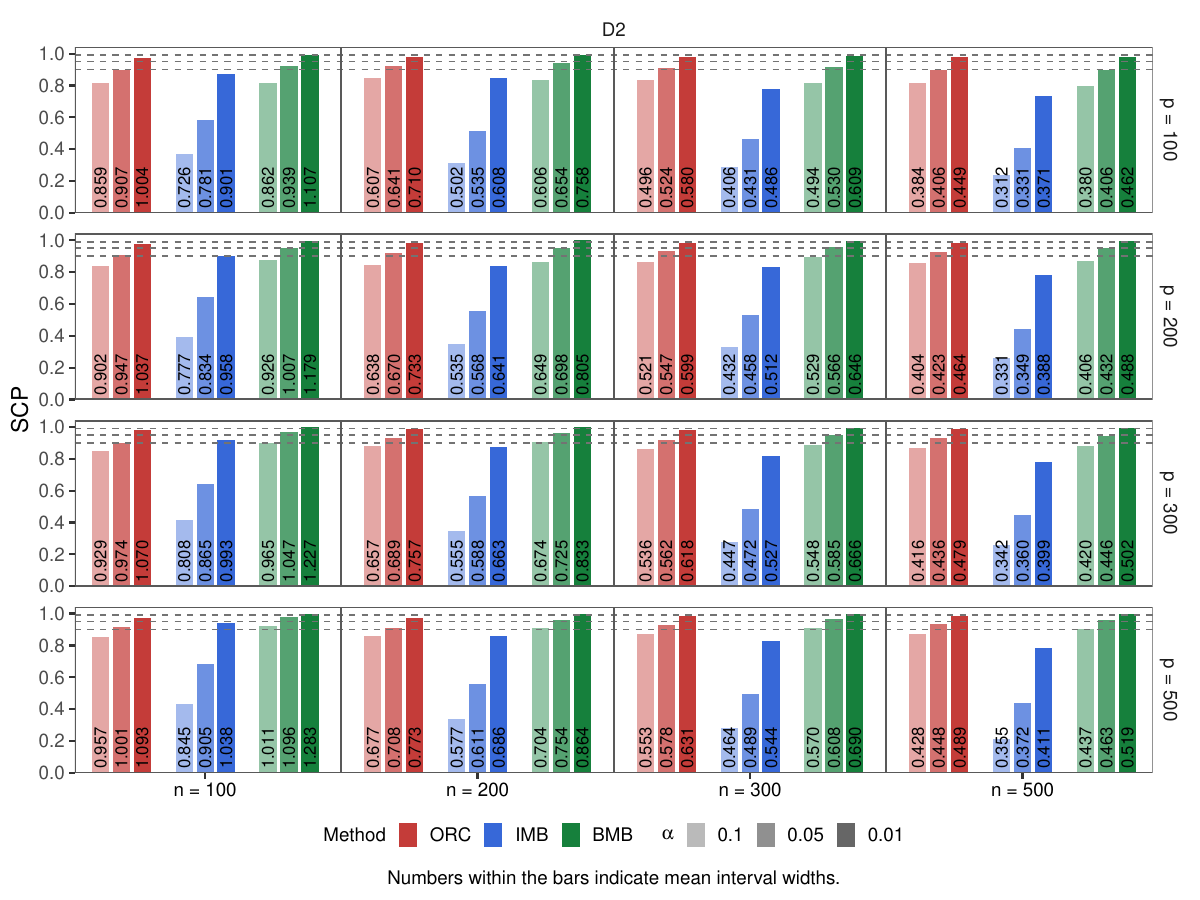}
\caption{Loading matrix: Empirical simultaneous coverage measured as in~\eqref{eq:esc} of $\imb$ and $\bmb$ against $\orc$ for varying $\alpha \in \{0.01, 0.05, 0.1\}$ under Scenario~\eqref{scenario:D2} with the innovation distribution in~\ref{innov:two} when $r = 2$.}
\label{fig:scp_load_t9_D2_r2}
\end{figure}

\begin{figure}[h!t!b!]
\centering
\includegraphics[width=0.8\linewidth]{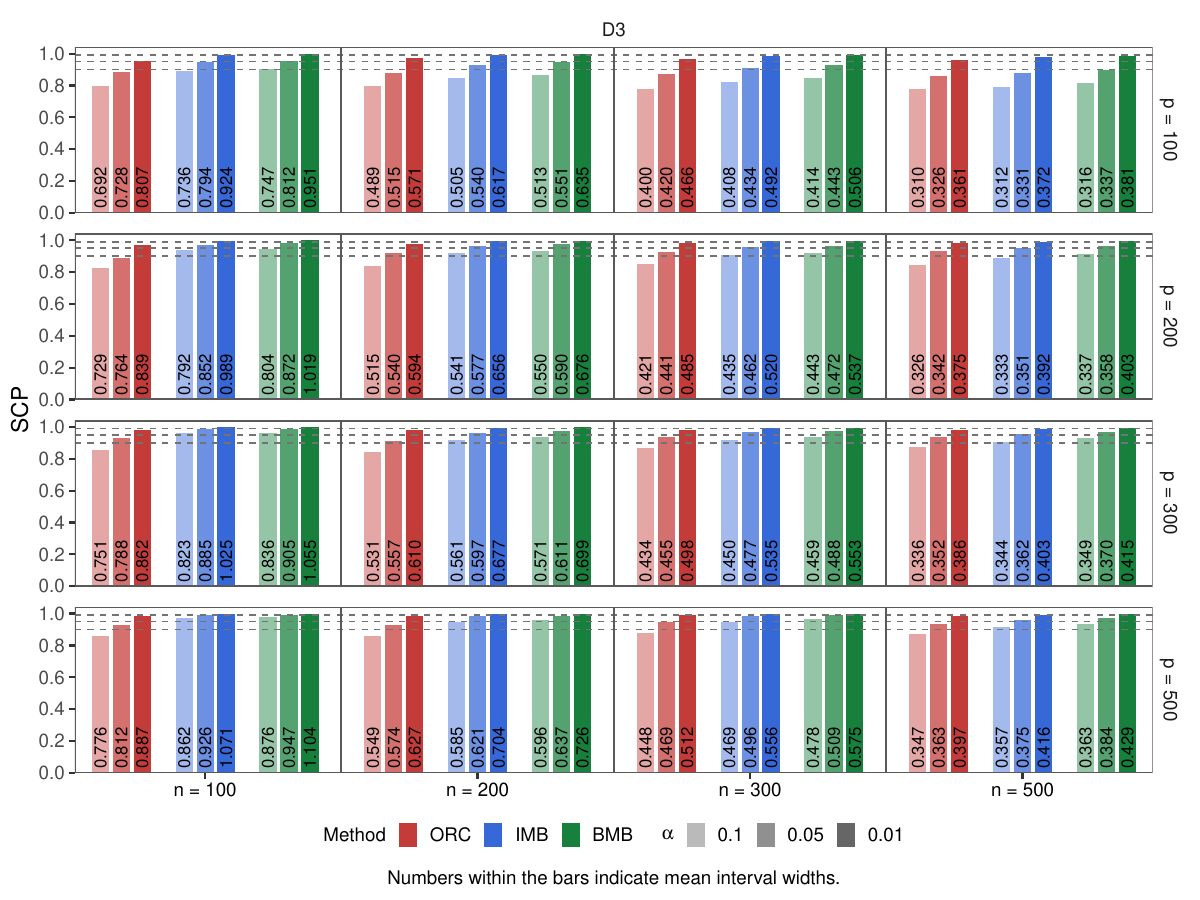}
\caption{Loading matrix: Empirical simultaneous coverage measured as in~\eqref{eq:esc} of $\imb$ and $\bmb$ against $\orc$ for varying $\alpha \in \{0.01, 0.05, 0.1\}$ under Scenario~\eqref{scenario:D3} with the innovation distribution in~\ref{innov:two} when $r = 2$.}
\label{fig:scp_load_t9_D3_r2}
\end{figure}

\begin{figure}[h!t!b!]
\centering
\includegraphics[width=0.8\linewidth]{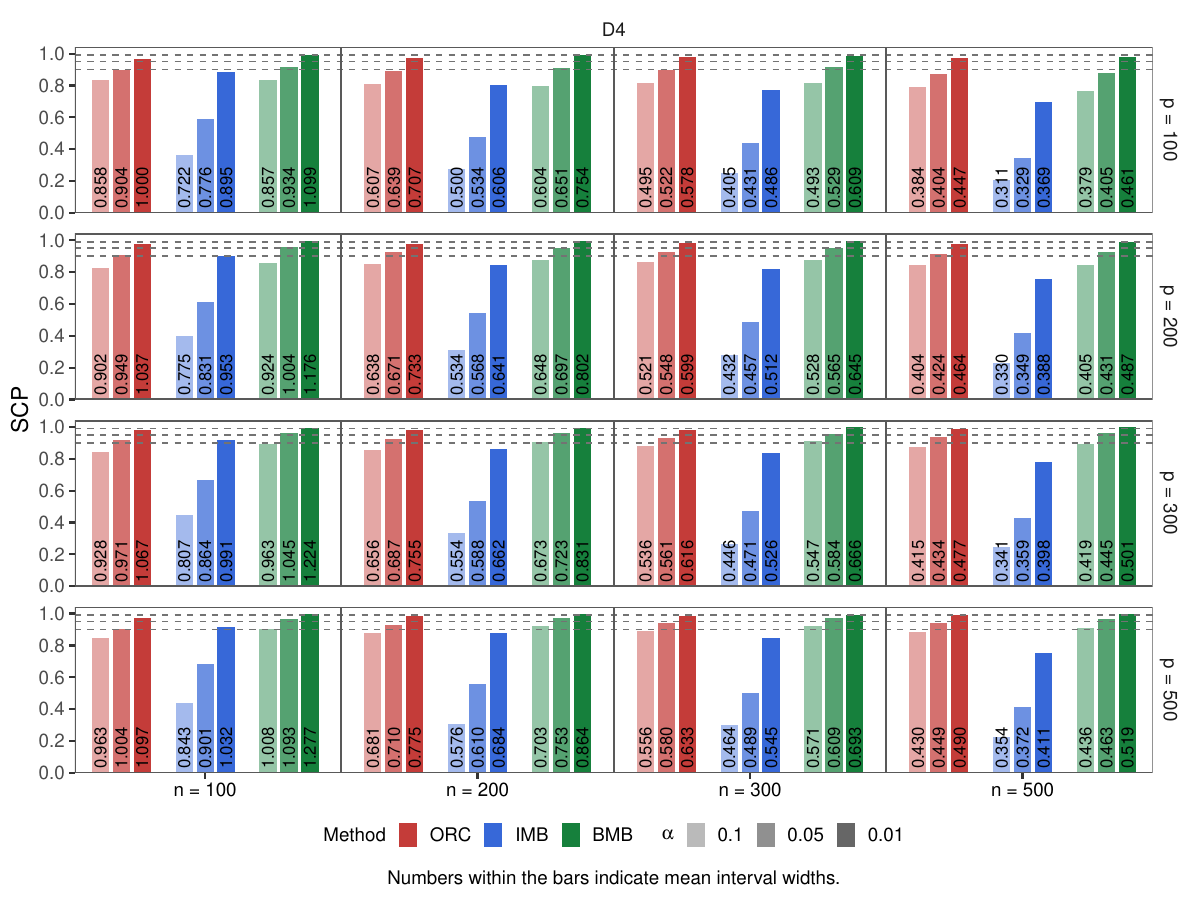}
\caption{Loading matrix: Empirical simultaneous coverage measured as in~\eqref{eq:esc} of $\imb$ and $\bmb$ against $\orc$ for varying $\alpha \in \{0.01, 0.05, 0.1\}$ under Scenario~\eqref{scenario:D4} with the innovation distribution in~\ref{innov:two} when $r = 2$.}
\label{fig:scp_load_t9_D4_r2}
\end{figure}

\begin{figure}[h!t!b!]
\centering
\includegraphics[width=0.8\linewidth]{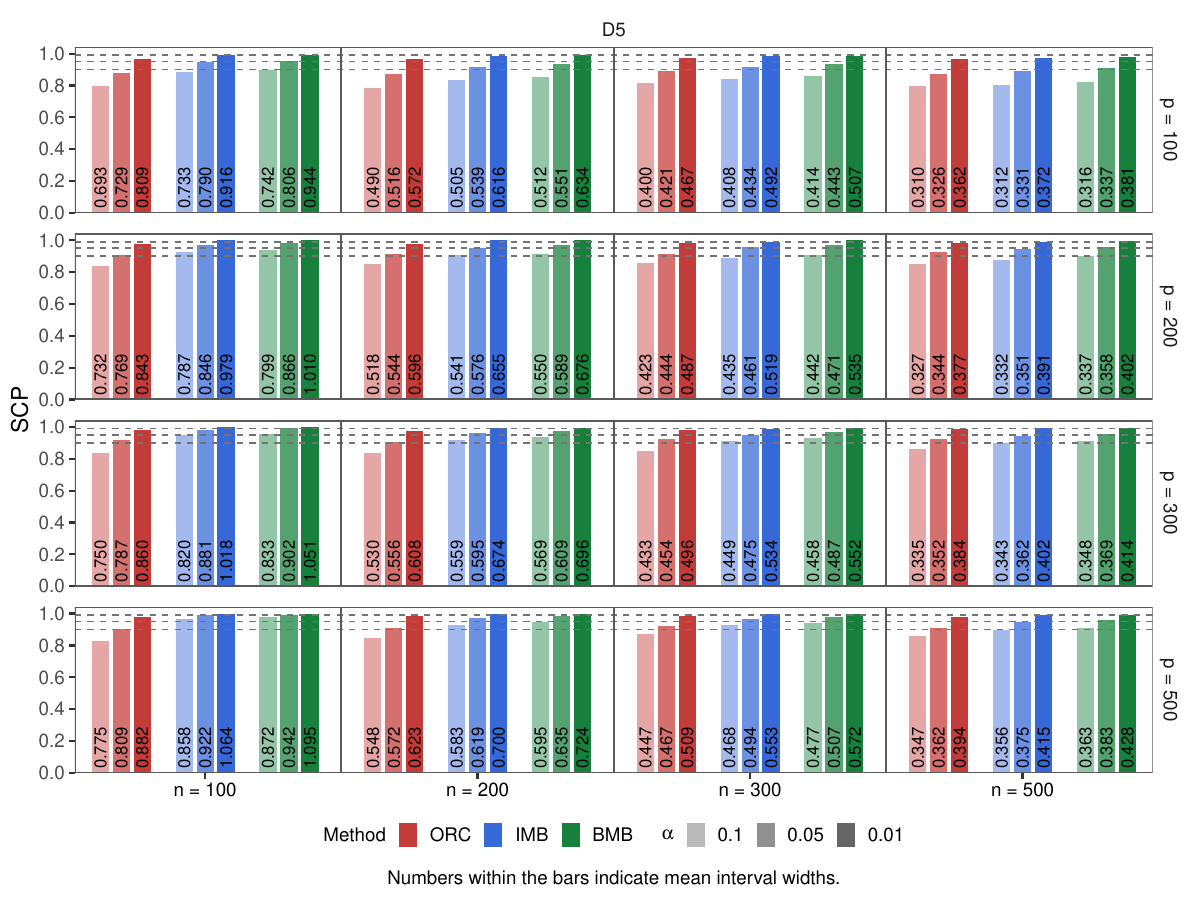}
\caption{Loading matrix: Empirical simultaneous coverage measured as in~\eqref{eq:esc} of $\imb$ and $\bmb$ against $\orc$ for varying $\alpha \in \{0.01, 0.05, 0.1\}$ under Scenario~\eqref{scenario:D5} with the innovation distribution in~\ref{innov:two} when $r = 2$.}
\label{fig:scp_load_t9_D5_r2}
\end{figure}

\begin{figure}[h!t!b!]
\centering
\includegraphics[width=0.8\linewidth]{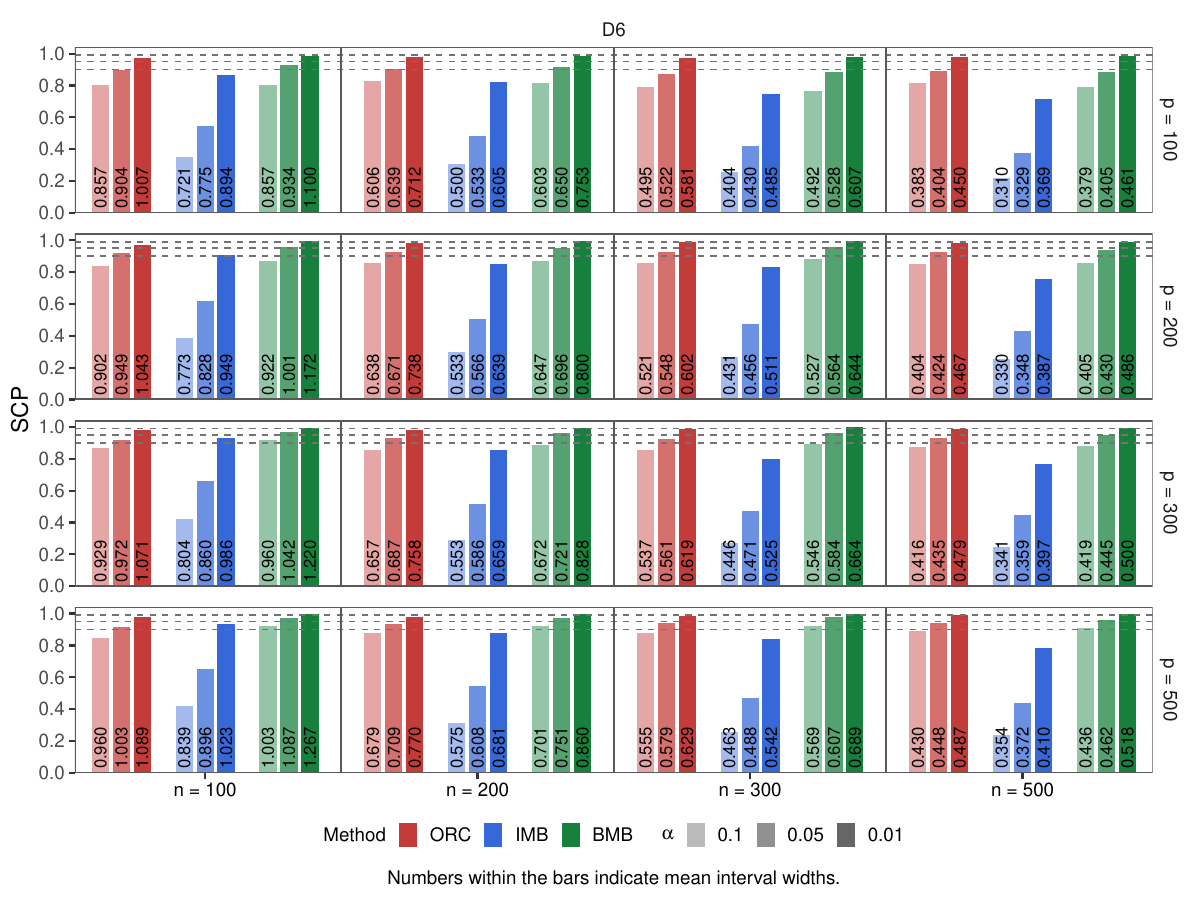}
\caption{Loading matrix: Empirical simultaneous coverage measured as in~\eqref{eq:esc} of $\imb$ and $\bmb$ against $\orc$ for varying $\alpha \in \{0.01, 0.05, 0.1\}$ under Scenario~\eqref{scenario:D6} with the innovation distribution in~\ref{innov:two} when $r = 2$.}
\label{fig:scp_load_t9_D6_r2}
\end{figure}

Figures~\ref{fig:scp_load_gauss_D1_r1}--\ref{fig:scp_load_t9_D6_r2} report the empirical simultaneous coverage of $\imb$ and $\bmb$ introduced in Section~\ref{sec:cv_loading}, against $\orc$, for loading inference under Scenarios~\eqref{scenario:D1}--\eqref{scenario:D6}, with Gaussian and standardised $t_9$ innovations and $r\in\{1,2\}$.
The results are presented for varying sample sizes and cross-sectional dimensions $n,p \in \{ 100,200,300,500\}$, at three nominal coverage levels $1-\alpha \in \{0.9,0.95,0.99\}$.

\subsubsection{Gaussian innovations with one factor}

\clearpage
\subsubsection{Gaussian innovations with two factors}

\clearpage
\subsubsection{Standardised \texorpdfstring{$t_9$}{t9} innovations with one factor}

\clearpage
\subsubsection{Standardised \texorpdfstring{$t_9$}{t9} innovations with two factors}

\clearpage
\subsection{Empirical simultaneous coverage for factors}
\label{app:simu:factor}

\begin{figure}[h!t!b!]
\centering
\includegraphics[width=0.8\linewidth]{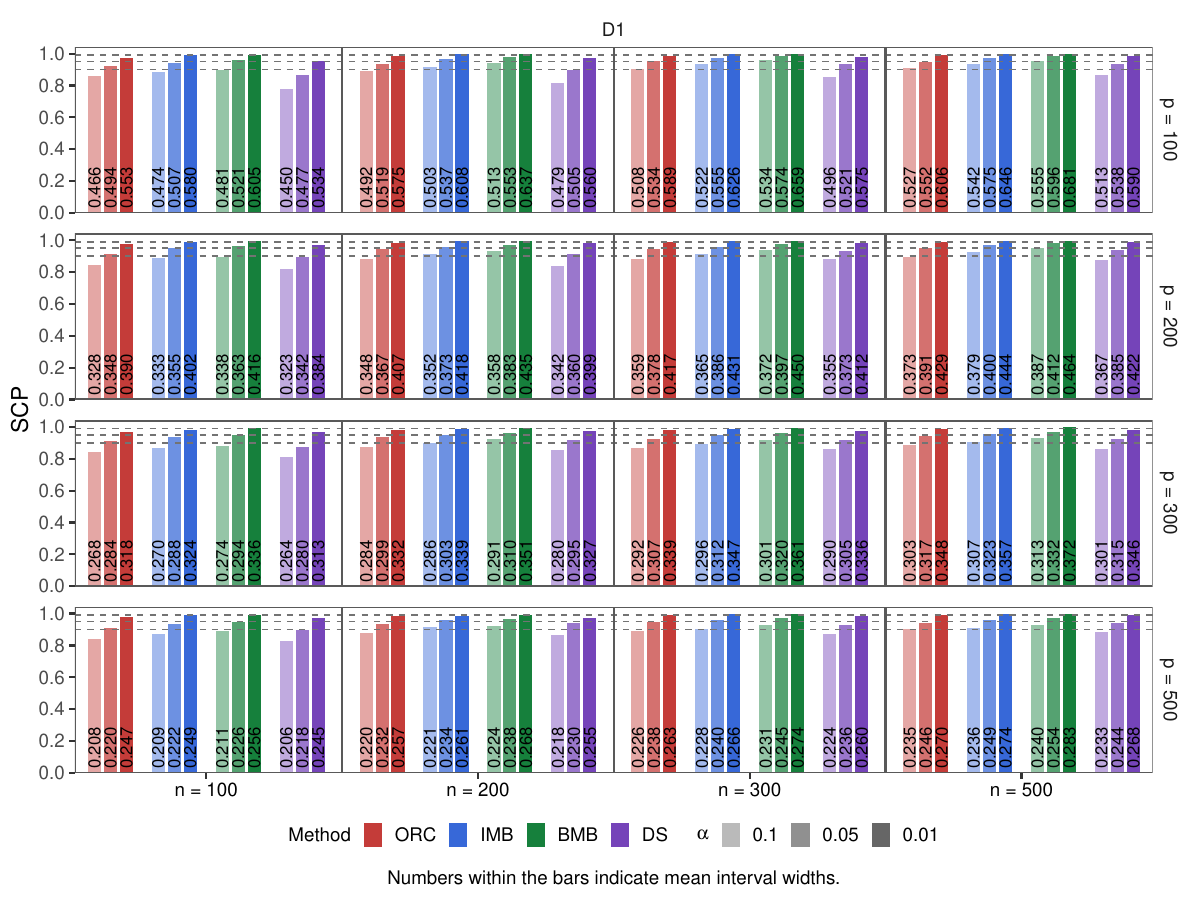}
\caption{Factor time series: Empirical simultaneous coverage measured as in~\eqref{eq:esc} of $\imb$, $\bmb$ and $\rce$ against $\orc$ for varying $\alpha \in \{0.01, 0.05, 0.1\}$ under Scenario~\eqref{scenario:D1} with the innovation distribution in~\ref{innov:one} when $r = 1$.}
\label{fig:scp_f_gauss_D1_r1}
\end{figure}

\begin{figure}[h!t!b!]
\centering
\includegraphics[width=0.8\linewidth]{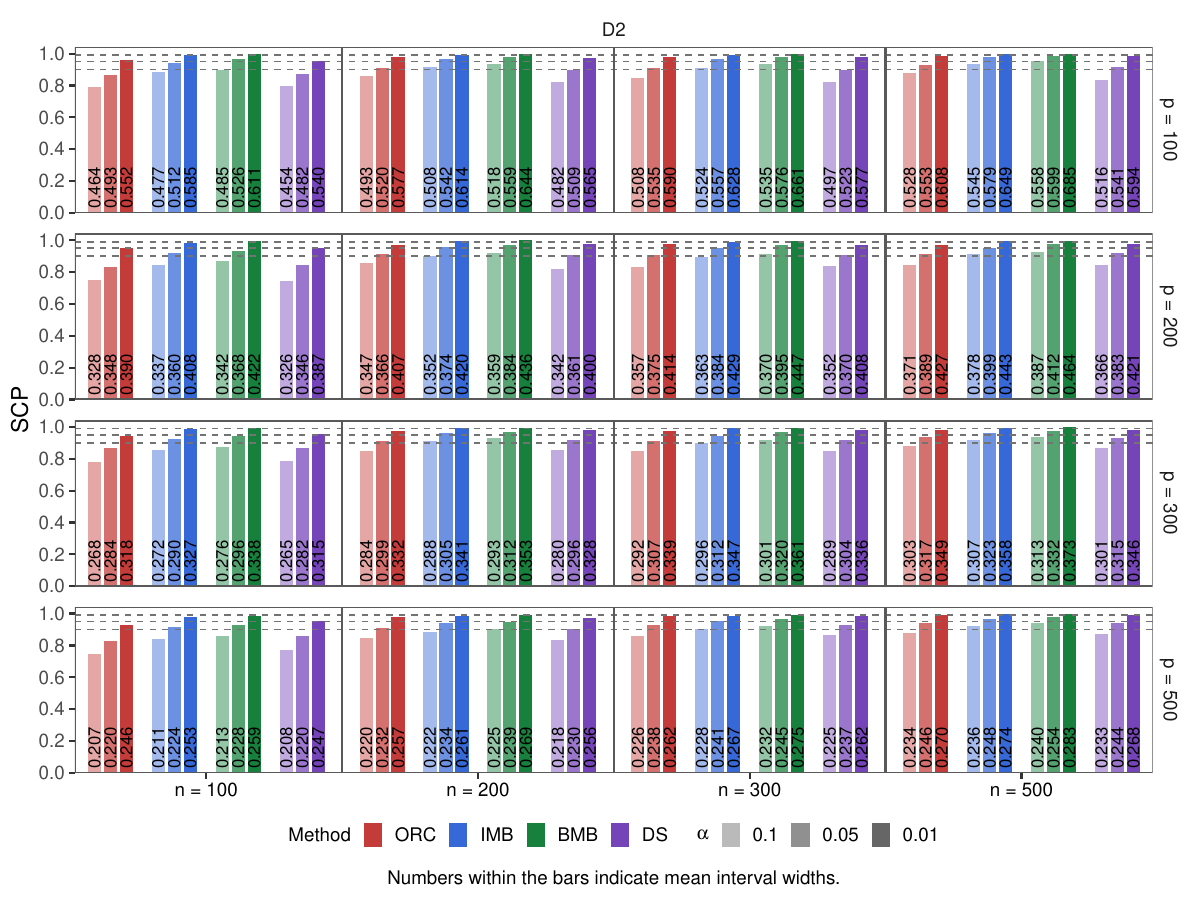}
\caption{Factor time series: Empirical simultaneous coverage measured as in~\eqref{eq:esc} of $\imb$, $\bmb$ and $\rce$ against $\orc$ for varying $\alpha \in \{0.01, 0.05, 0.1\}$ under Scenario~\eqref{scenario:D2} with the innovation distribution in~\ref{innov:one} when $r = 1$.}
\label{fig:scp_f_gauss_D2_r1}
\end{figure}

\begin{figure}[h!t!b!]
\centering
\includegraphics[width=0.8\linewidth]{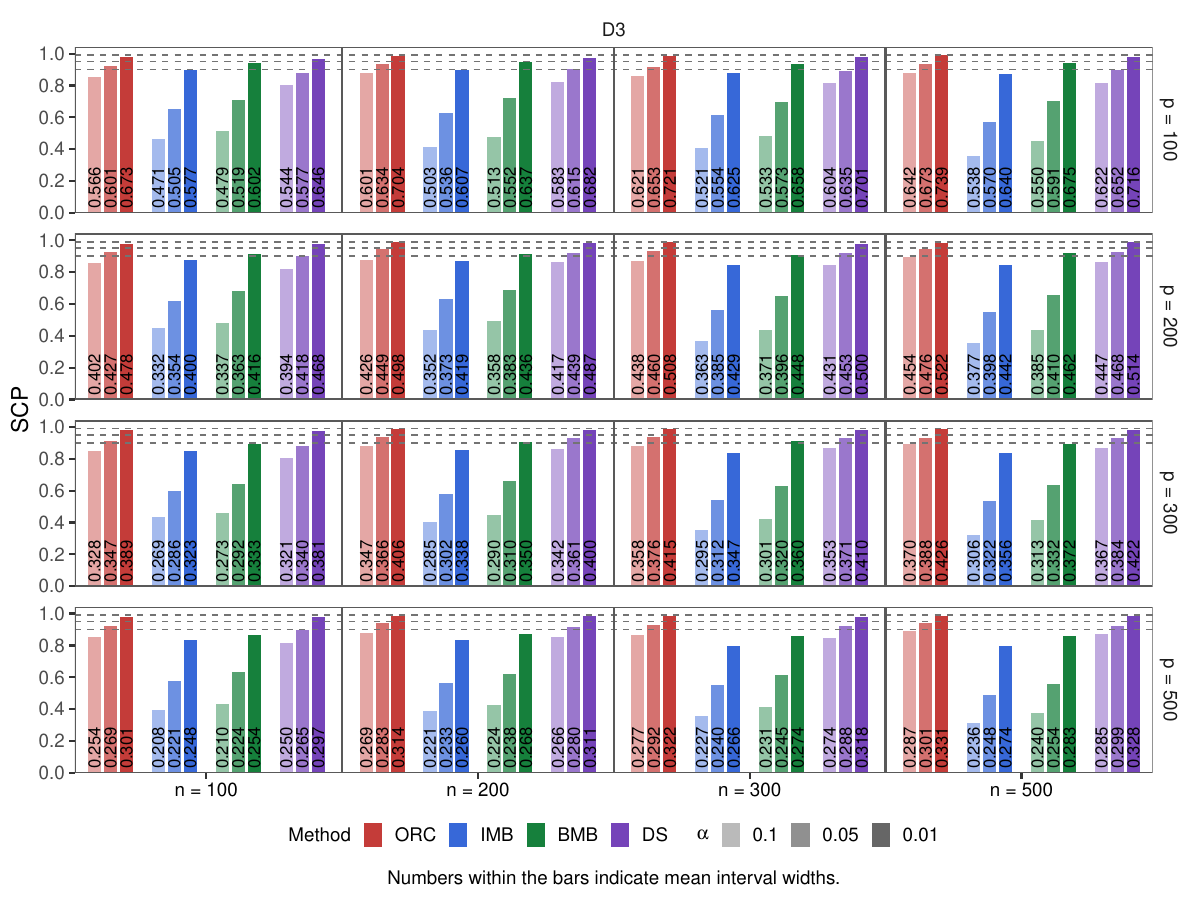}
\caption{Factor time series: Empirical simultaneous coverage measured as in~\eqref{eq:esc} of $\imb$, $\bmb$ and $\rce$ against $\orc$ for varying $\alpha \in \{0.01, 0.05, 0.1\}$ under Scenario~\eqref{scenario:D3} with the innovation distribution in~\ref{innov:one} when $r = 1$.}
\label{fig:scp_f_gauss_D3_r1}
\end{figure}

\begin{figure}[h!t!b!]
\centering
\includegraphics[width=0.8\linewidth]{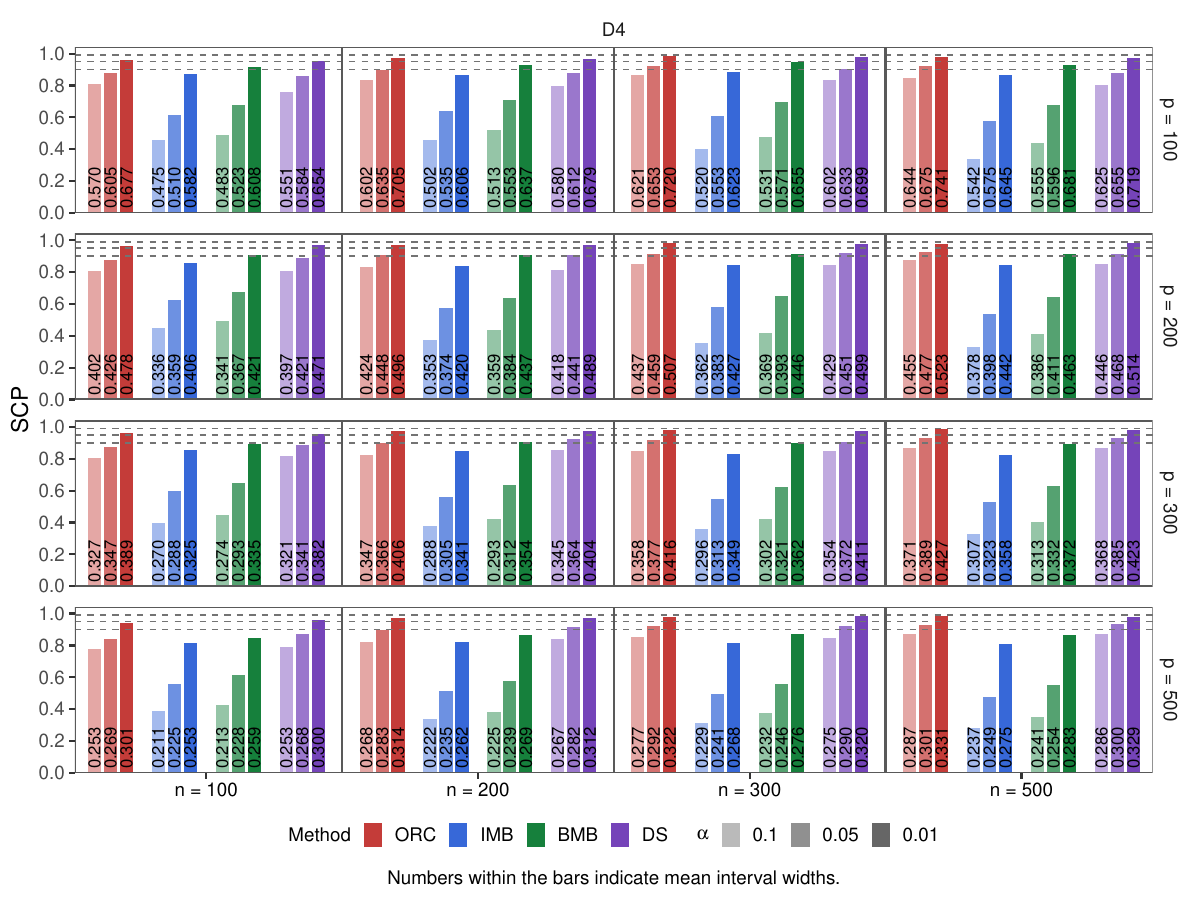}
\caption{Factor time series: Empirical simultaneous coverage measured as in~\eqref{eq:esc} of $\imb$, $\bmb$ and $\rce$ against $\orc$ for varying $\alpha \in \{0.01, 0.05, 0.1\}$ under Scenario~\eqref{scenario:D4} with the innovation distribution in~\ref{innov:one} when $r = 1$.}
\label{fig:scp_f_gauss_D4_r1}
\end{figure}

\begin{figure}[h!t!b!]
\centering
\includegraphics[width=0.8\linewidth]{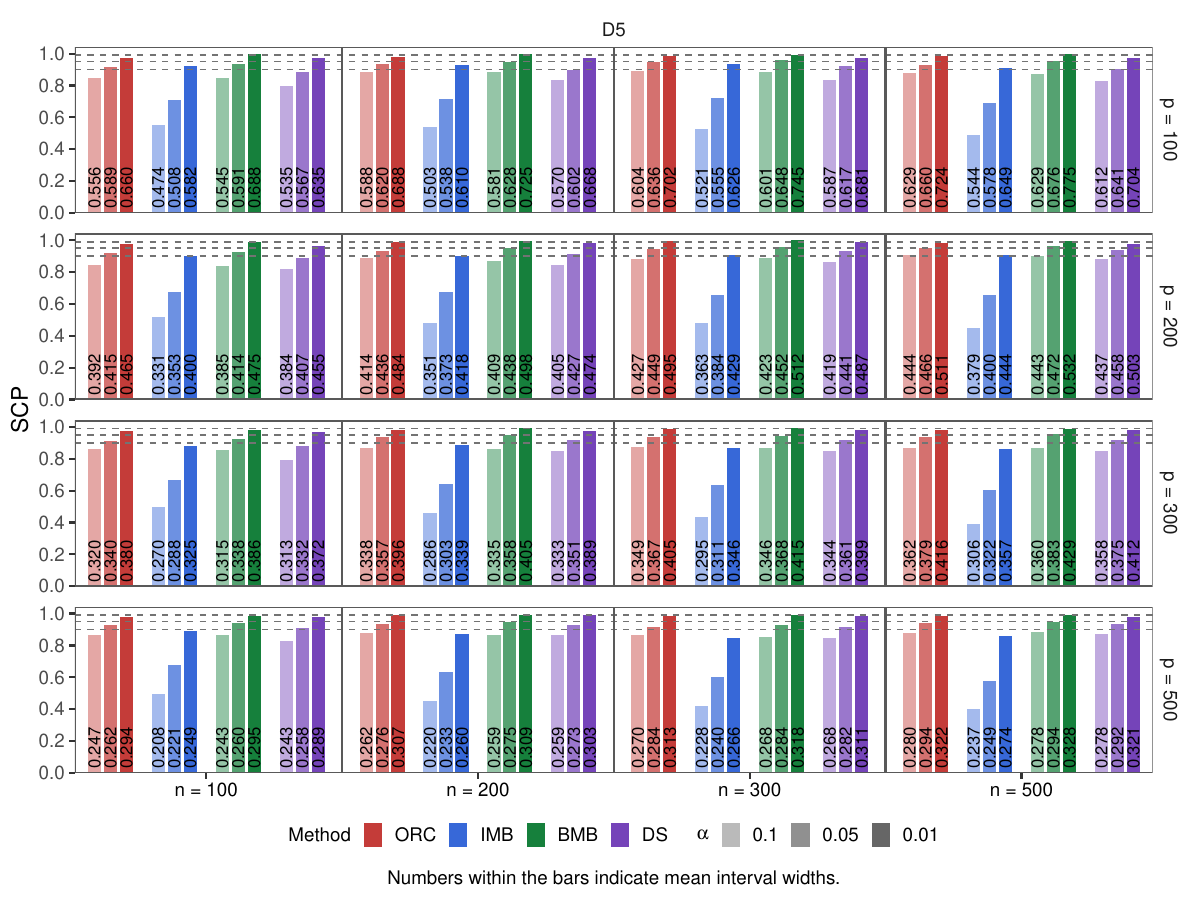}
\caption{Factor time series: Empirical simultaneous coverage measured as in~\eqref{eq:esc} of $\imb$, $\bmb$ and $\rce$ against $\orc$ for varying $\alpha \in \{0.01, 0.05, 0.1\}$ under Scenario~\eqref{scenario:D5} with the innovation distribution in~\ref{innov:one} when $r = 1$.}
\label{fig:scp_f_gauss_D5_r1}
\end{figure}

\begin{figure}[h!t!b!]
\centering
\includegraphics[width=0.8\linewidth]{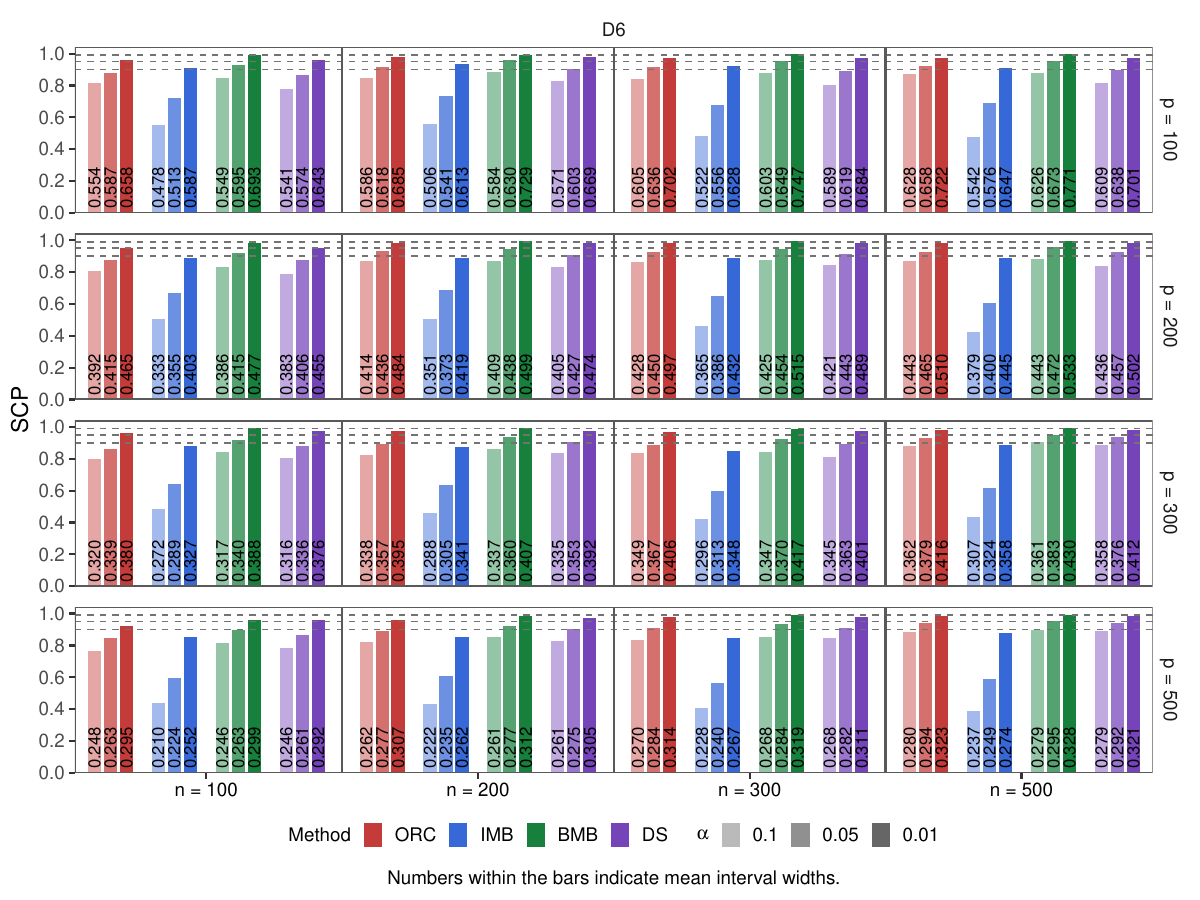}
\caption{Factor time series: Empirical simultaneous coverage measured as in~\eqref{eq:esc} of $\imb$, $\bmb$ and $\rce$ against $\orc$ for varying $\alpha \in \{0.01, 0.05, 0.1\}$ under Scenario~\eqref{scenario:D6} with the innovation distribution in~\ref{innov:one} when $r = 1$.}
\label{fig:scp_f_gauss_D6_r1}
\end{figure}

\begin{figure}[h!t!b!]
\centering
\includegraphics[width=0.8\linewidth]{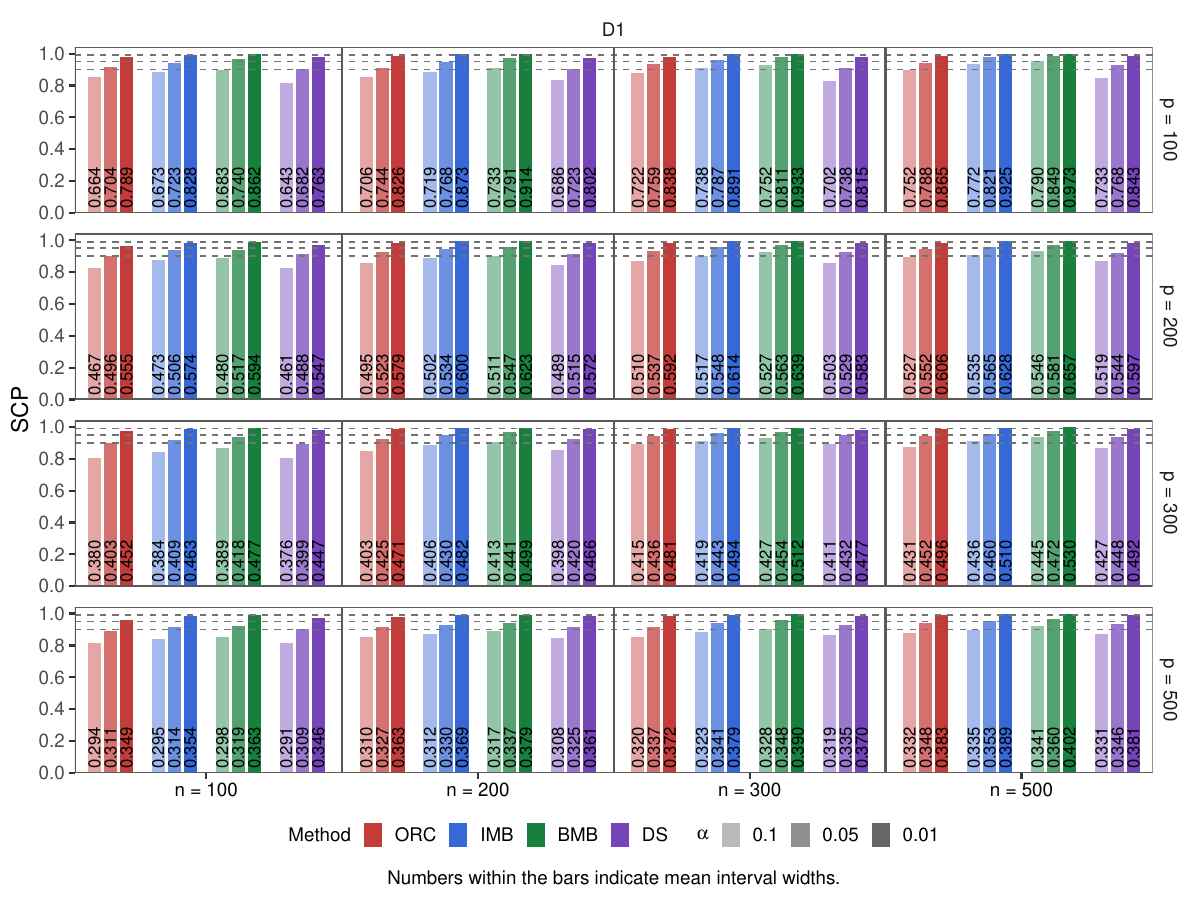}
\caption{Factor time series: Empirical simultaneous coverage measured as in~\eqref{eq:esc} of $\imb$, $\bmb$ and $\rce$ against $\orc$ for varying $\alpha \in \{0.01, 0.05, 0.1\}$ under Scenario~\eqref{scenario:D1} with the innovation distribution in~\ref{innov:one} when $r = 2$.}
\label{fig:scp_f_gauss_D1_r2}
\end{figure}

\begin{figure}[h!t!b!]
\centering
\includegraphics[width=0.8\linewidth]{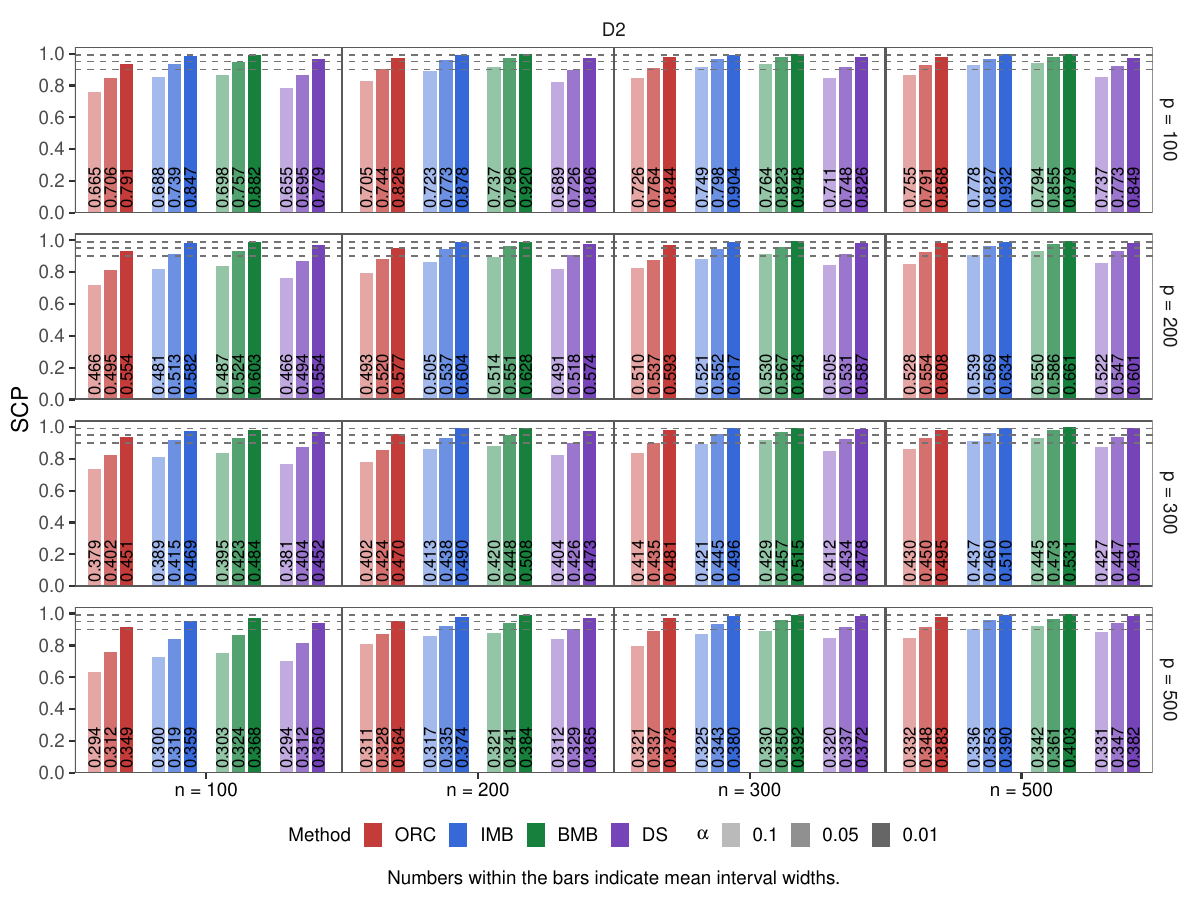}
\caption{Factor time series: Empirical simultaneous coverage measured as in~\eqref{eq:esc} of $\imb$, $\bmb$ and $\rce$ against $\orc$ for varying $\alpha \in \{0.01, 0.05, 0.1\}$ under Scenario~\eqref{scenario:D2} with the innovation distribution in~\ref{innov:one} when $r = 2$.}
\label{fig:scp_f_gauss_D2_r2}
\end{figure}

\begin{figure}[h!t!b!]
\centering
\includegraphics[width=0.8\linewidth]{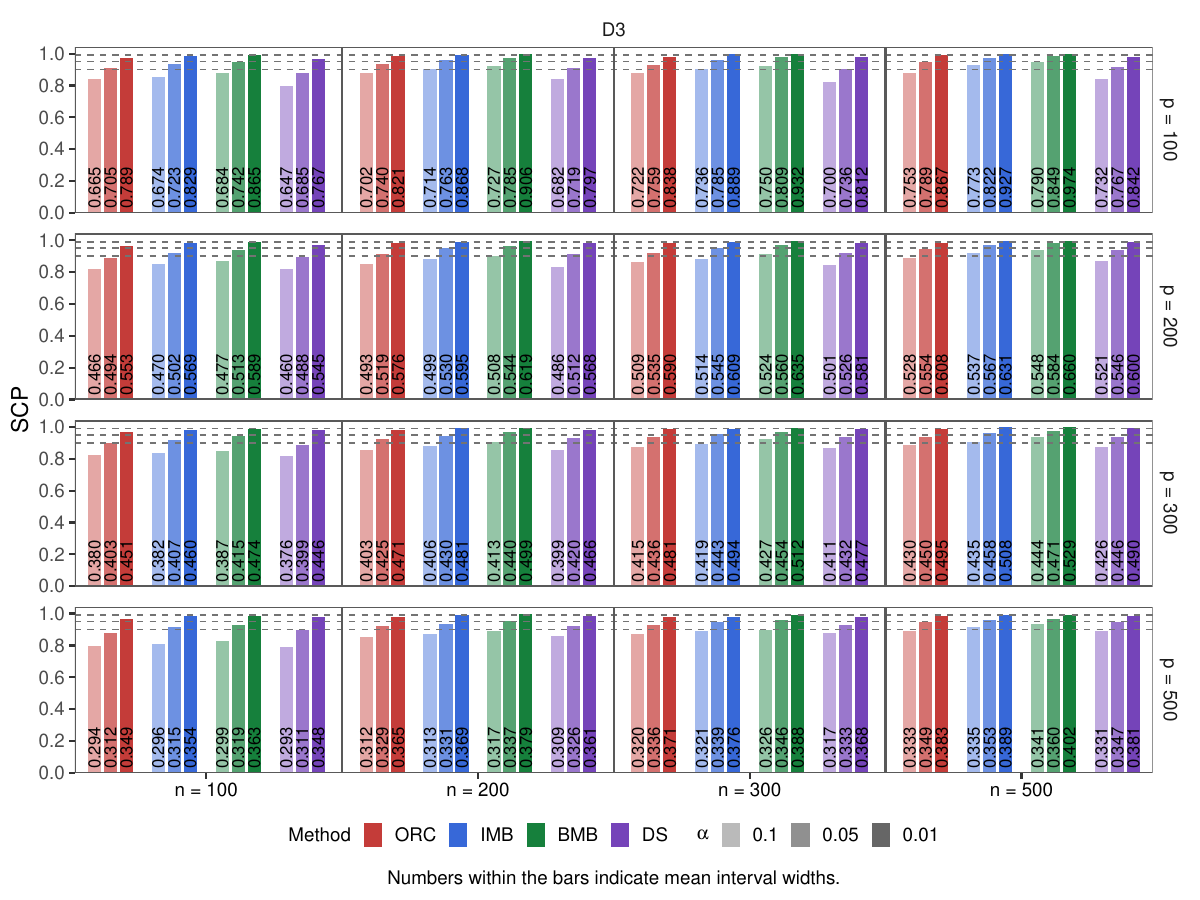}
\caption{Factor time series: Empirical simultaneous coverage measured as in~\eqref{eq:esc} of $\imb$, $\bmb$ and $\rce$ against $\orc$ for varying $\alpha \in \{0.01, 0.05, 0.1\}$ under Scenario~\eqref{scenario:D3} with the innovation distribution in~\ref{innov:one} when $r = 2$.}
\label{fig:scp_f_gauss_D3_r2}
\end{figure}

\begin{figure}[h!t!b!]
\centering
\includegraphics[width=0.8\linewidth]{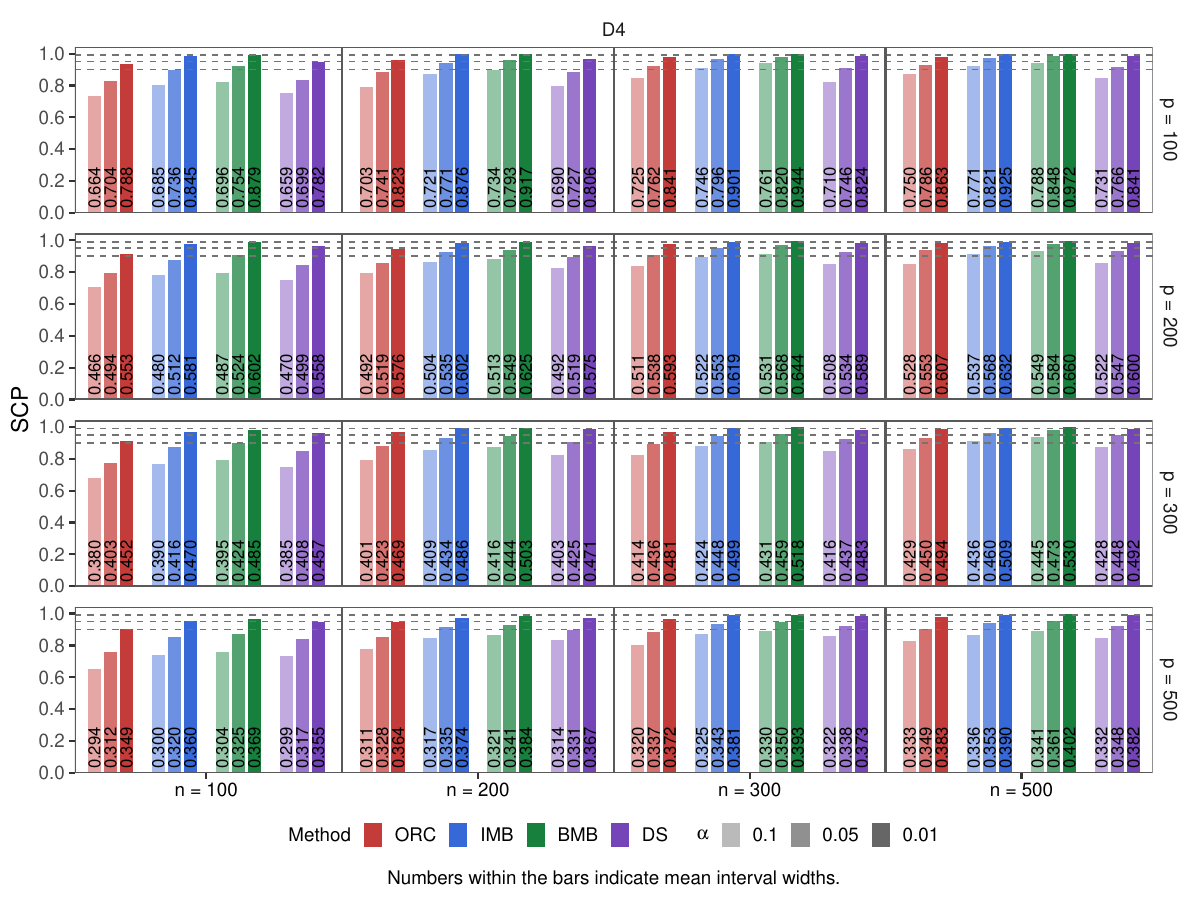}
\caption{Factor time series: Empirical simultaneous coverage measured as in~\eqref{eq:esc} of $\imb$, $\bmb$ and $\rce$ against $\orc$ for varying $\alpha \in \{0.01, 0.05, 0.1\}$ under Scenario~\eqref{scenario:D4} with the innovation distribution in~\ref{innov:one} when $r = 2$.}
\label{fig:scp_f_gauss_D4_r2}
\end{figure}

\begin{figure}[h!t!b!]
\centering
\includegraphics[width=0.8\linewidth]{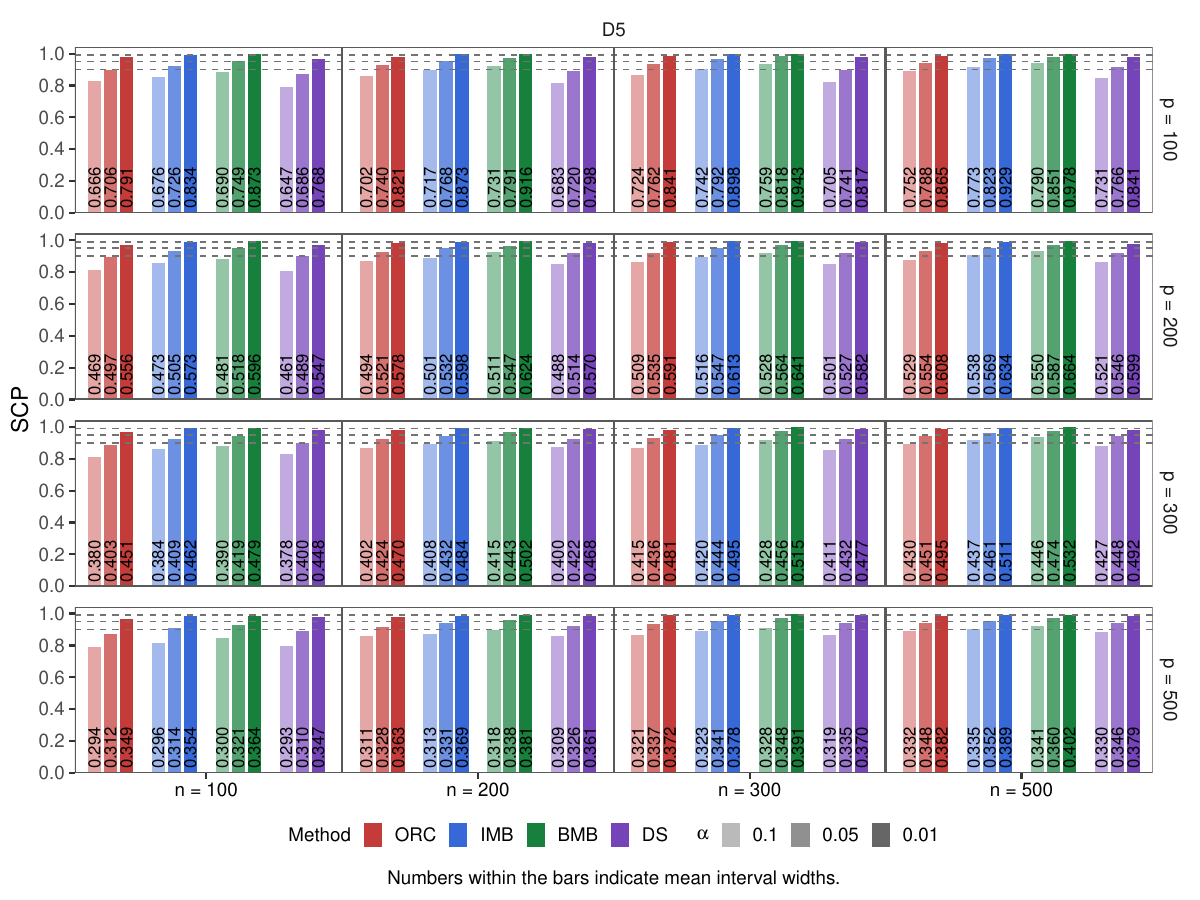}
\caption{Factor time series: Empirical simultaneous coverage measured as in~\eqref{eq:esc} of $\imb$, $\bmb$ and $\rce$ against $\orc$ for varying $\alpha \in \{0.01, 0.05, 0.1\}$ under Scenario~\eqref{scenario:D5} with the innovation distribution in~\ref{innov:one} when $r = 2$.}
\label{fig:scp_f_gauss_D5_r2}
\end{figure}

\begin{figure}[h!t!b!]
\centering
\includegraphics[width=0.8\linewidth]{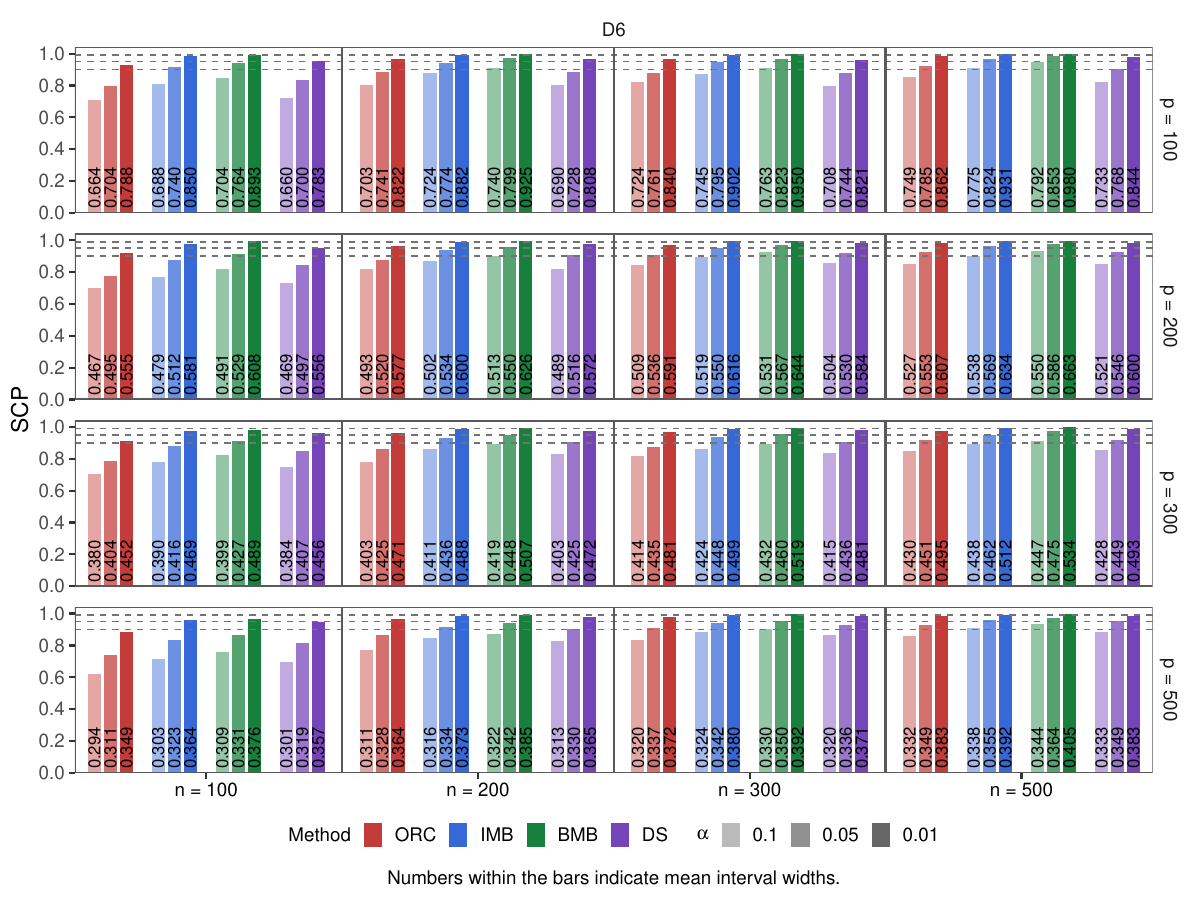}
\caption{Factor time series: Empirical simultaneous coverage measured as in~\eqref{eq:esc} of $\imb$, $\bmb$ and $\rce$ against $\orc$ for varying $\alpha \in \{0.01, 0.05, 0.1\}$ under Scenario~\eqref{scenario:D6} with the innovation distribution in~\ref{innov:one} when $r = 2$.}
\label{fig:scp_f_gauss_D6_r2}
\end{figure}

\begin{figure}[h!t!b!]
\centering
\includegraphics[width=0.8\linewidth]{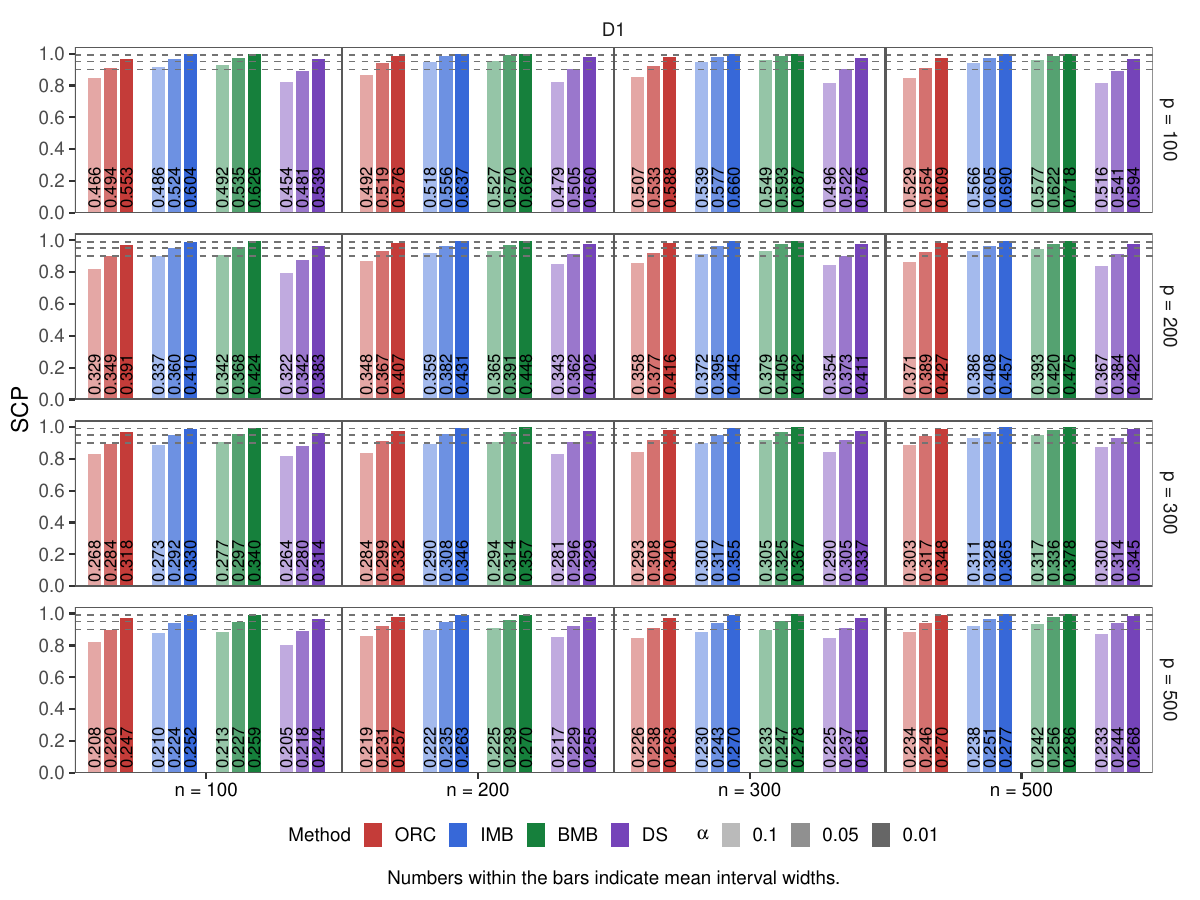}
\caption{Factor time series: Empirical simultaneous coverage measured as in~\eqref{eq:esc} of $\imb$, $\bmb$ and $\rce$ against $\orc$ for varying $\alpha \in \{0.01, 0.05, 0.1\}$ under Scenario~\eqref{scenario:D1} with the innovation distribution in~\ref{innov:two} when $r = 1$.}
\label{fig:scp_f_t9_D1_r1}
\end{figure}

\begin{figure}[h!t!b!]
\centering
\includegraphics[width=0.8\linewidth]{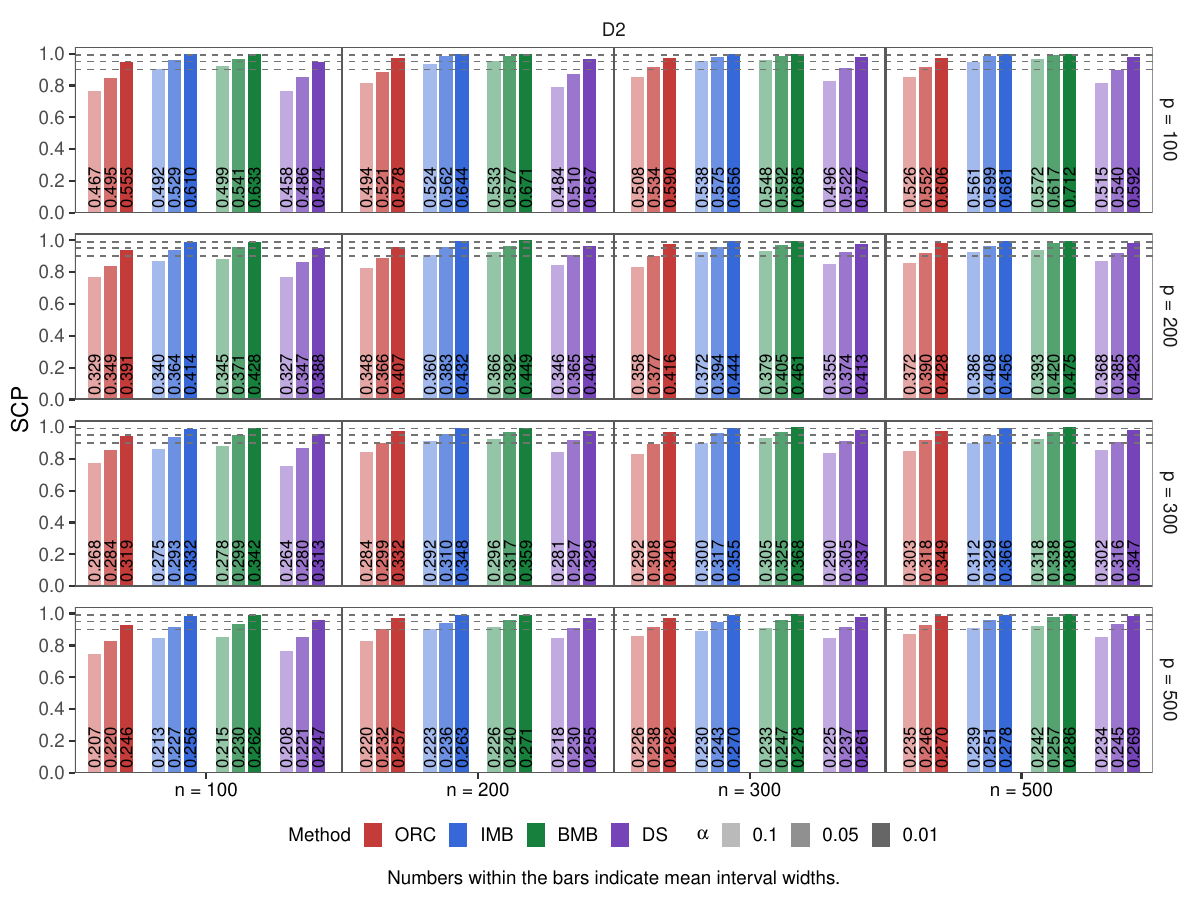}
\caption{Factor time series: Empirical simultaneous coverage measured as in~\eqref{eq:esc} of $\imb$, $\bmb$ and $\rce$ against $\orc$ for varying $\alpha \in \{0.01, 0.05, 0.1\}$ under Scenario~\eqref{scenario:D2} with the innovation distribution in~\ref{innov:two} when $r = 1$.}
\label{fig:scp_f_t9_D2_r1}
\end{figure}

\begin{figure}[h!t!b!]
\centering
\includegraphics[width=0.8\linewidth]{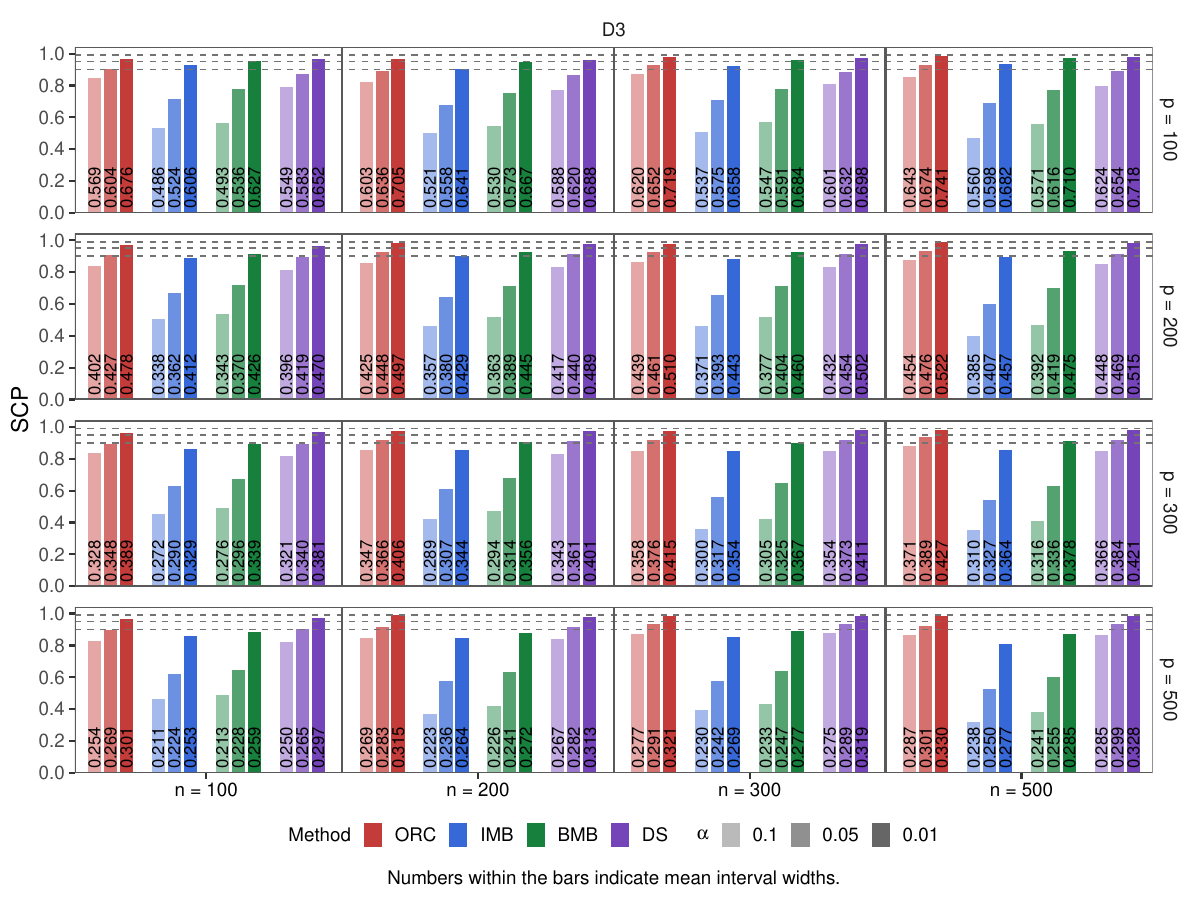}
\caption{Factor time series: Empirical simultaneous coverage measured as in~\eqref{eq:esc} of $\imb$, $\bmb$ and $\rce$ against $\orc$ for varying $\alpha \in \{0.01, 0.05, 0.1\}$ under Scenario~\eqref{scenario:D3} with the innovation distribution in~\ref{innov:two} when $r = 1$.}
\label{fig:scp_f_t9_D3_r1}
\end{figure}

\begin{figure}[h!t!b!]
\centering
\includegraphics[width=0.8\linewidth]{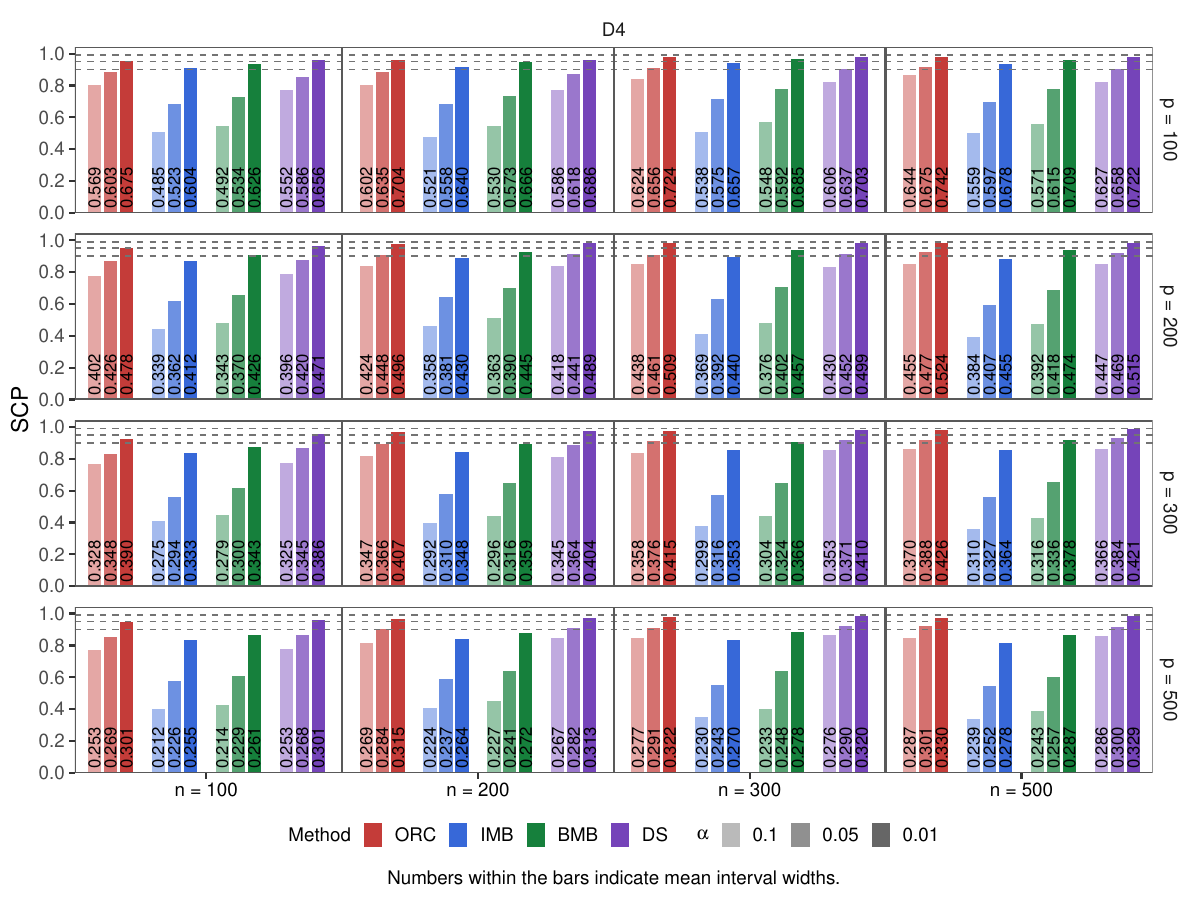}
\caption{Factor time series: Empirical simultaneous coverage measured as in~\eqref{eq:esc} of $\imb$, $\bmb$ and $\rce$ against $\orc$ for varying $\alpha \in \{0.01, 0.05, 0.1\}$ under Scenario~\eqref{scenario:D4} with the innovation distribution in~\ref{innov:two} when $r = 1$.}
\label{fig:scp_f_t9_D4_r1}
\end{figure}

\begin{figure}[h!t!b!]
\centering
\includegraphics[width=0.8\linewidth]{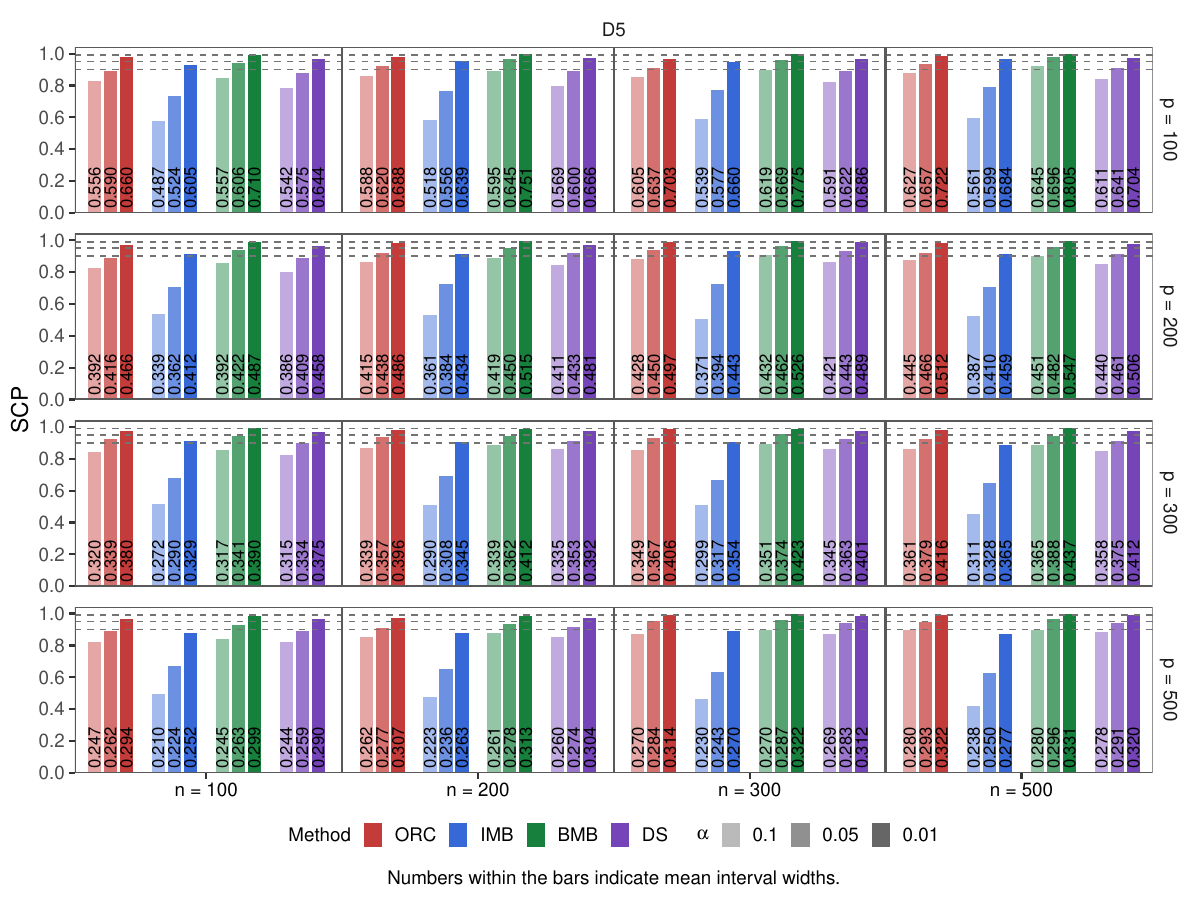}
\caption{Factor time series: Empirical simultaneous coverage measured as in~\eqref{eq:esc} of $\imb$, $\bmb$ and $\rce$ against $\orc$ for varying $\alpha \in \{0.01, 0.05, 0.1\}$ under Scenario~\eqref{scenario:D5} with the innovation distribution in~\ref{innov:two} when $r = 1$.}
\label{fig:scp_f_t9_D5_r1}
\end{figure}

\begin{figure}[h!t!b!]
\centering
\includegraphics[width=0.8\linewidth]{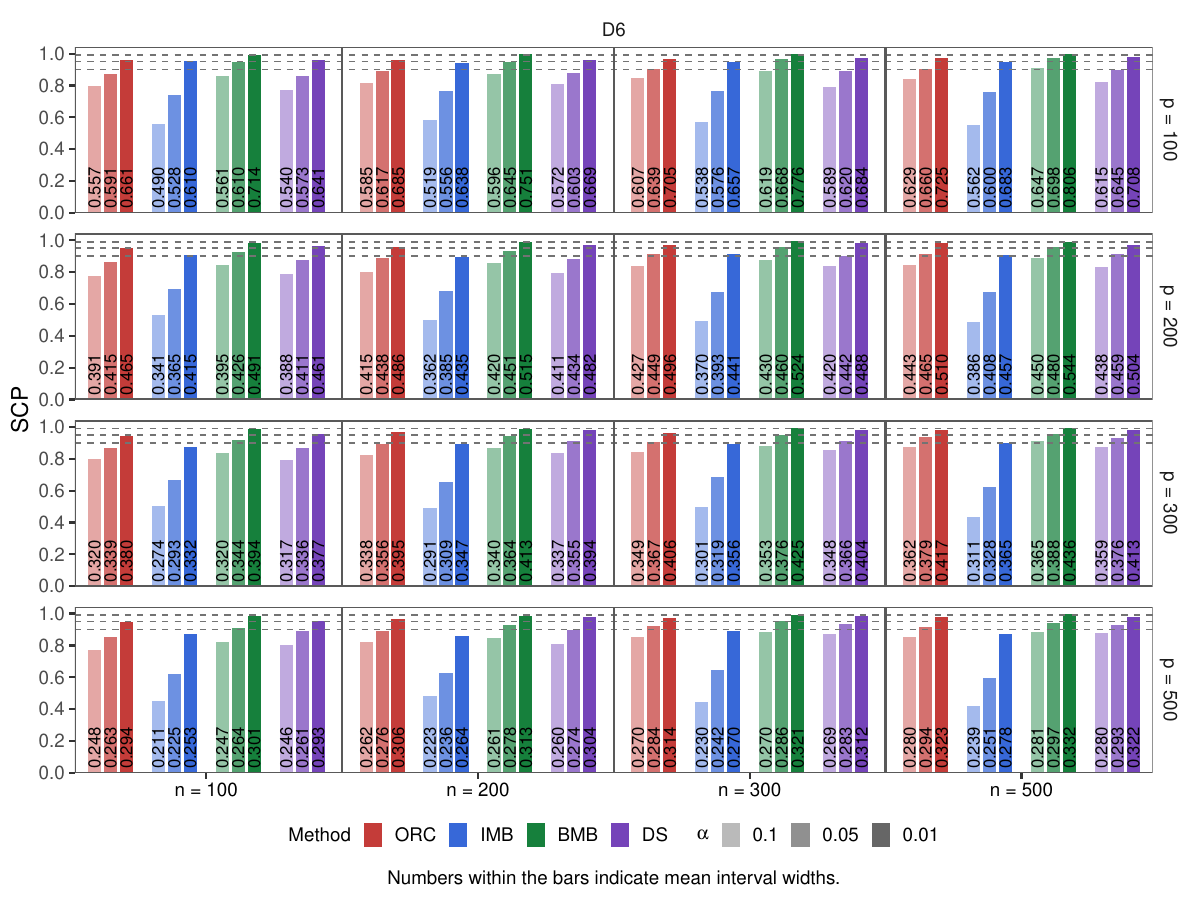}
\caption{Factor time series: Empirical simultaneous coverage measured as in~\eqref{eq:esc} of $\imb$, $\bmb$ and $\rce$ against $\orc$ for varying $\alpha \in \{0.01, 0.05, 0.1\}$ under Scenario~\eqref{scenario:D6} with the innovation distribution in~\ref{innov:two} when $r = 1$.}
\label{fig:scp_f_t9_D6_r1}
\end{figure}

\begin{figure}[h!t!b!]
\centering
\includegraphics[width=0.8\linewidth]{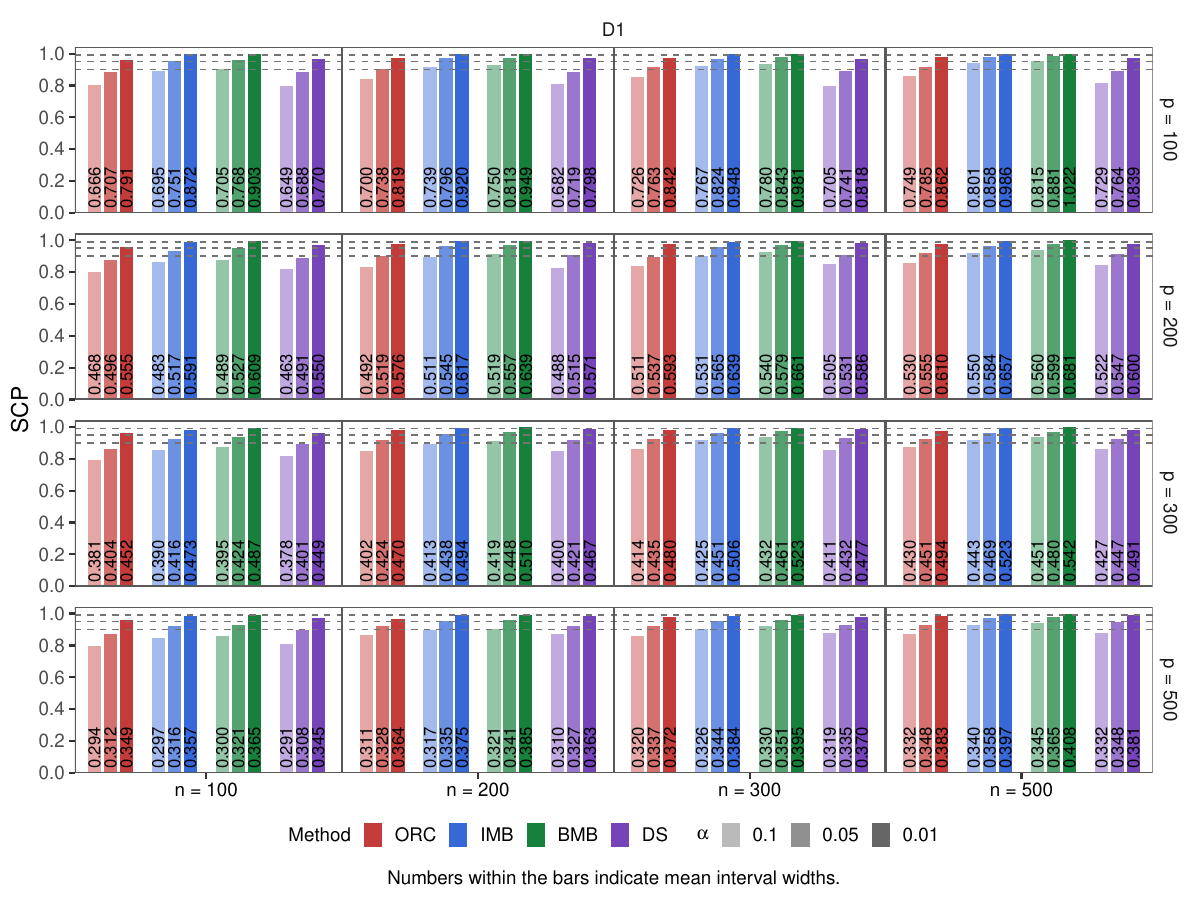}
\caption{Factor time series: Empirical simultaneous coverage measured as in~\eqref{eq:esc} of $\imb$, $\bmb$ and $\rce$ against $\orc$ for varying $\alpha \in \{0.01, 0.05, 0.1\}$ under Scenario~\eqref{scenario:D1} with the innovation distribution in~\ref{innov:two} when $r = 2$.}
\label{fig:scp_f_t9_D1_r2}
\end{figure}

\begin{figure}[h!t!b!]
\centering
\includegraphics[width=0.8\linewidth]{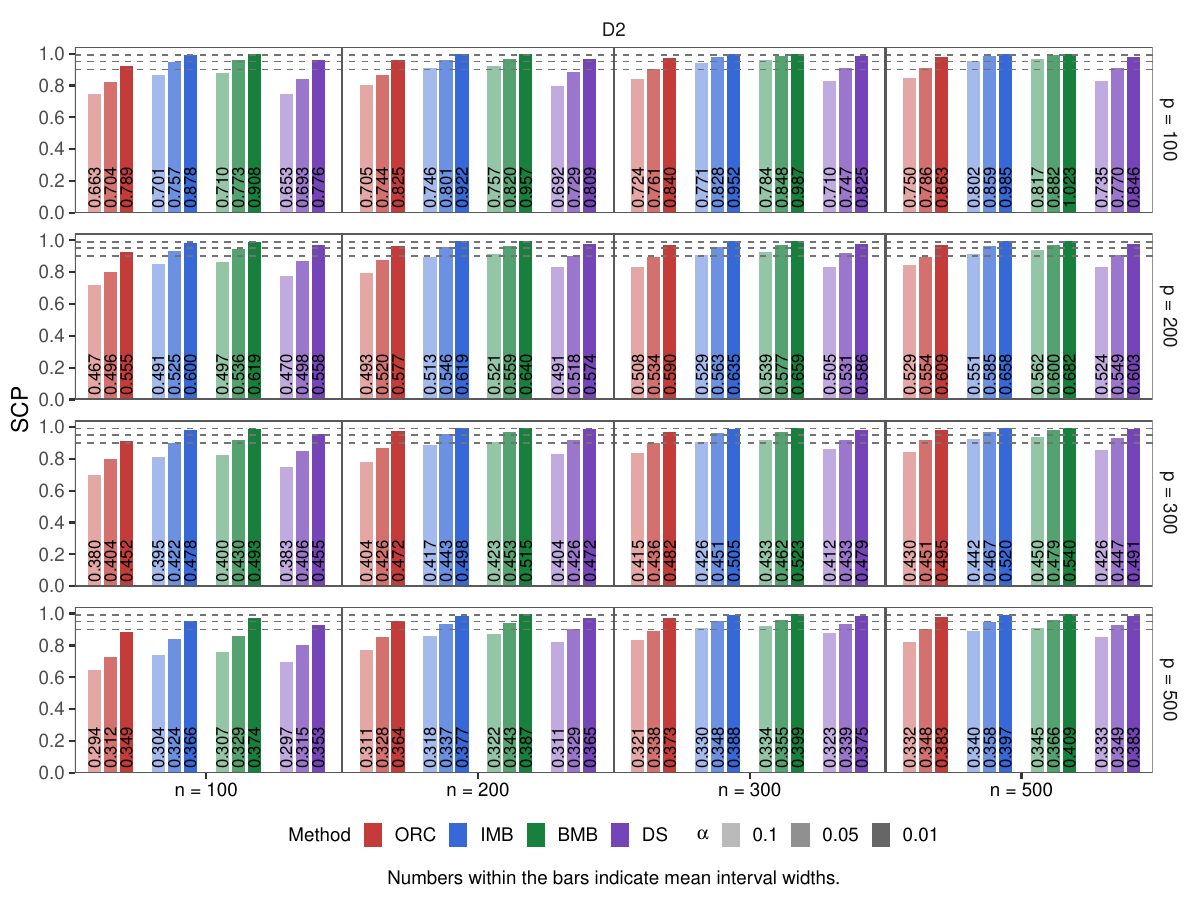}
\caption{Factor time series: Empirical simultaneous coverage measured as in~\eqref{eq:esc} of $\imb$, $\bmb$ and $\rce$ against $\orc$ for varying $\alpha \in \{0.01, 0.05, 0.1\}$ under Scenario~\eqref{scenario:D2} with the innovation distribution in~\ref{innov:two} when $r = 2$.}
\label{fig:scp_f_t9_D2_r2}
\end{figure}

\begin{figure}[h!t!b!]
\centering
\includegraphics[width=0.8\linewidth]{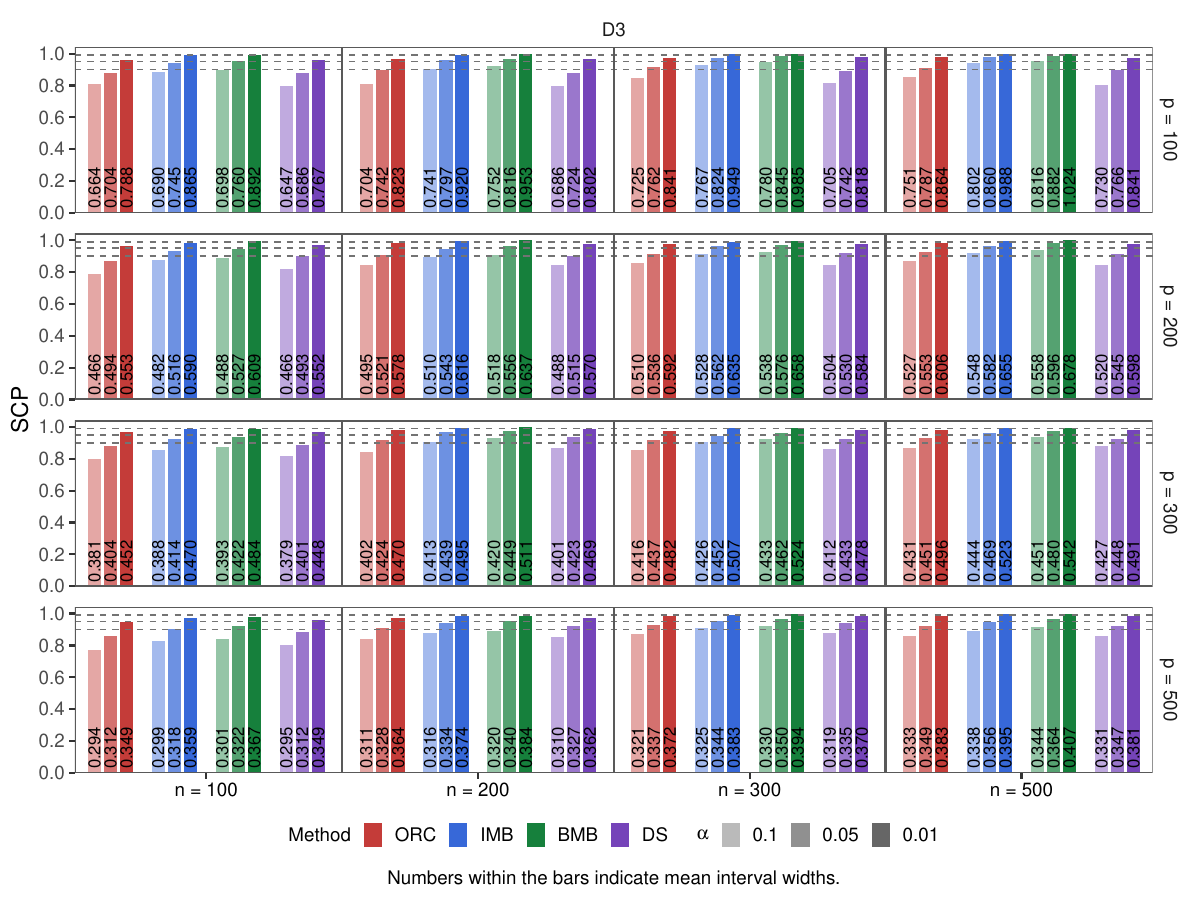}
\caption{Factor time series: Empirical simultaneous coverage measured as in~\eqref{eq:esc} of $\imb$, $\bmb$ and $\rce$ against $\orc$ for varying $\alpha \in \{0.01, 0.05, 0.1\}$ under Scenario~\eqref{scenario:D3} with the innovation distribution in~\ref{innov:two} when $r = 2$.}
\label{fig:scp_f_t9_D3_r2}
\end{figure}

\begin{figure}[h!t!b!]
\centering
\includegraphics[width=0.8\linewidth]{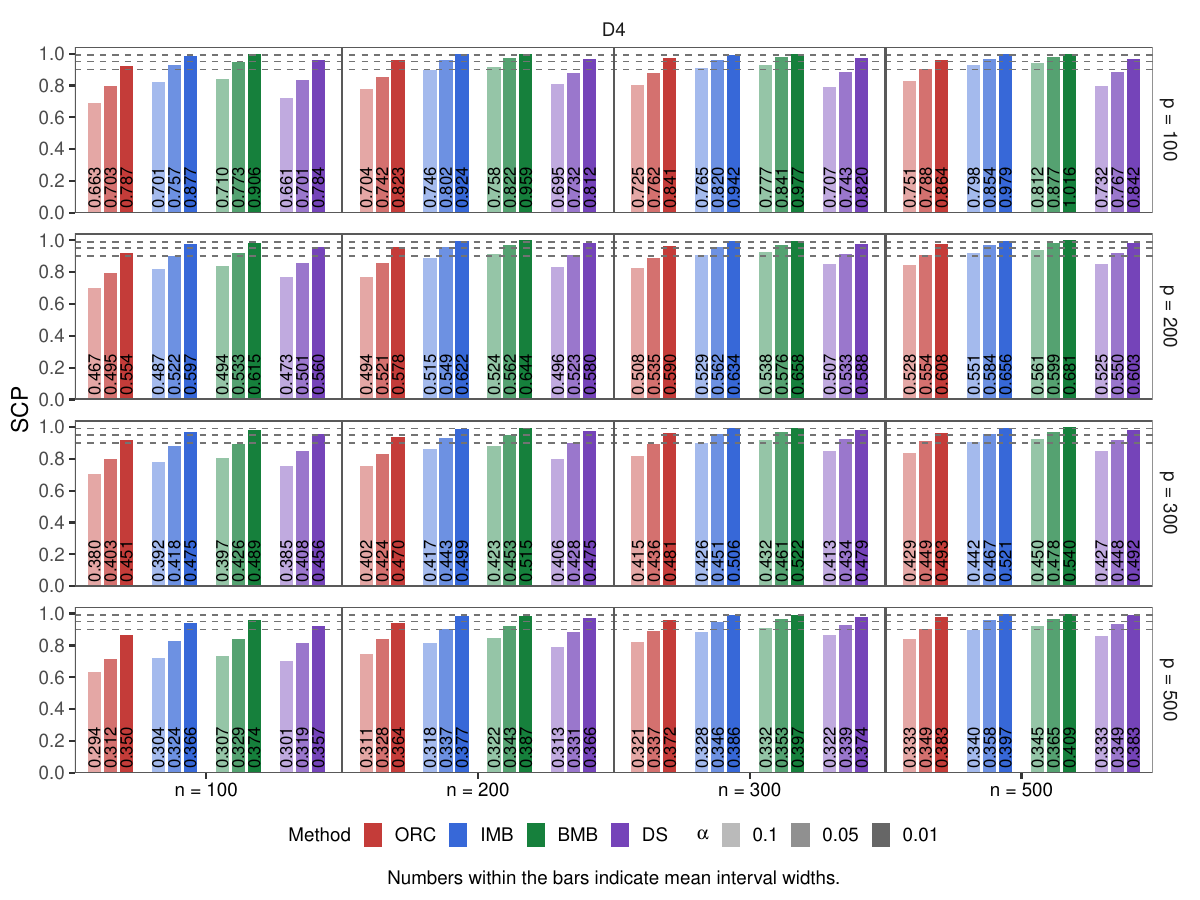}
\caption{Factor time series: Empirical simultaneous coverage measured as in~\eqref{eq:esc} of $\imb$, $\bmb$ and $\rce$ against $\orc$ for varying $\alpha \in \{0.01, 0.05, 0.1\}$ under Scenario~\eqref{scenario:D4} with the innovation distribution in~\ref{innov:two} when $r = 2$.}
\label{fig:scp_f_t9_D4_r2}
\end{figure}

\begin{figure}[h!t!b!]
\centering
\includegraphics[width=0.8\linewidth]{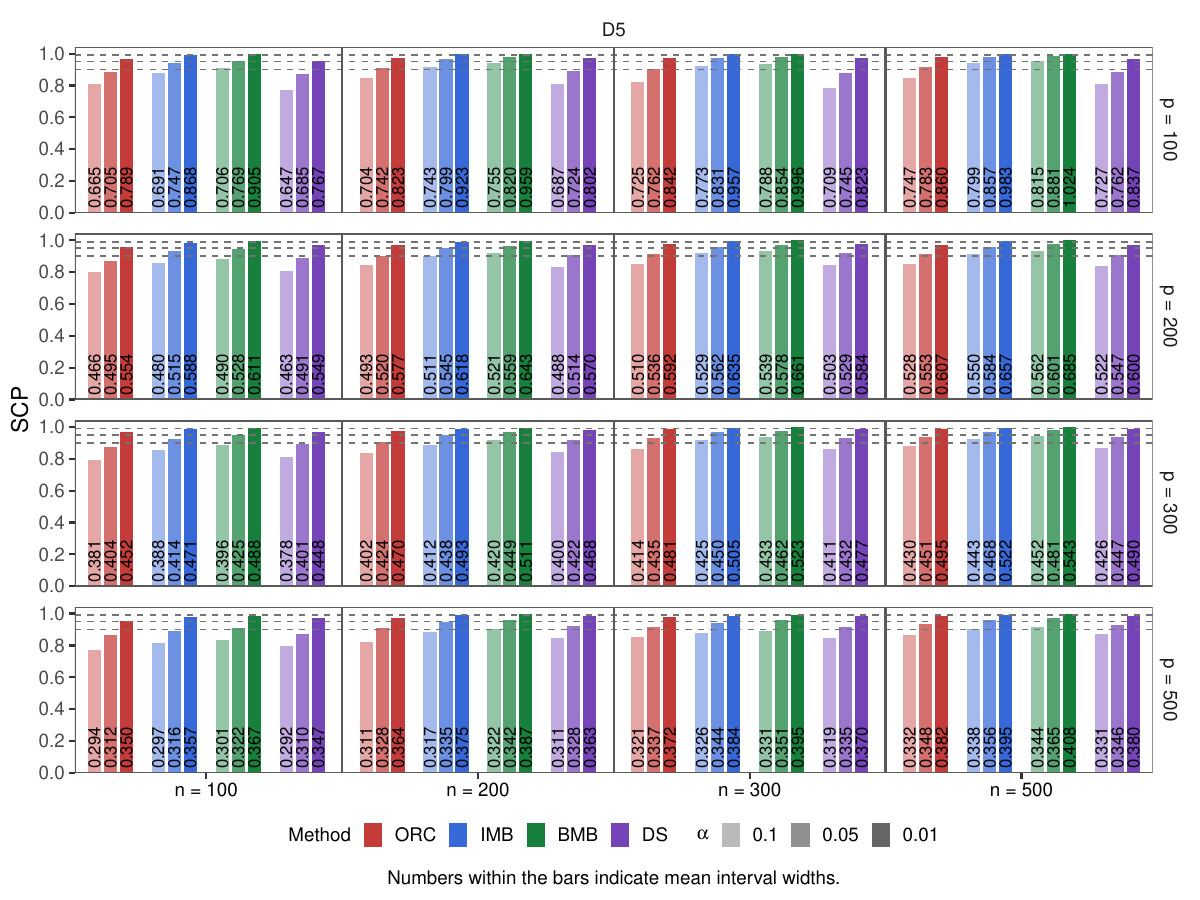}
\caption{Factor time series: Empirical simultaneous coverage measured as in~\eqref{eq:esc} of $\imb$, $\bmb$ and $\rce$ against $\orc$ for varying $\alpha \in \{0.01, 0.05, 0.1\}$ under Scenario~\eqref{scenario:D5} with the innovation distribution in~\ref{innov:two} when $r = 2$.}
\label{fig:scp_f_t9_D5_r2}
\end{figure}

\begin{figure}[h!t!b!]
\centering
\includegraphics[width=0.8\linewidth]{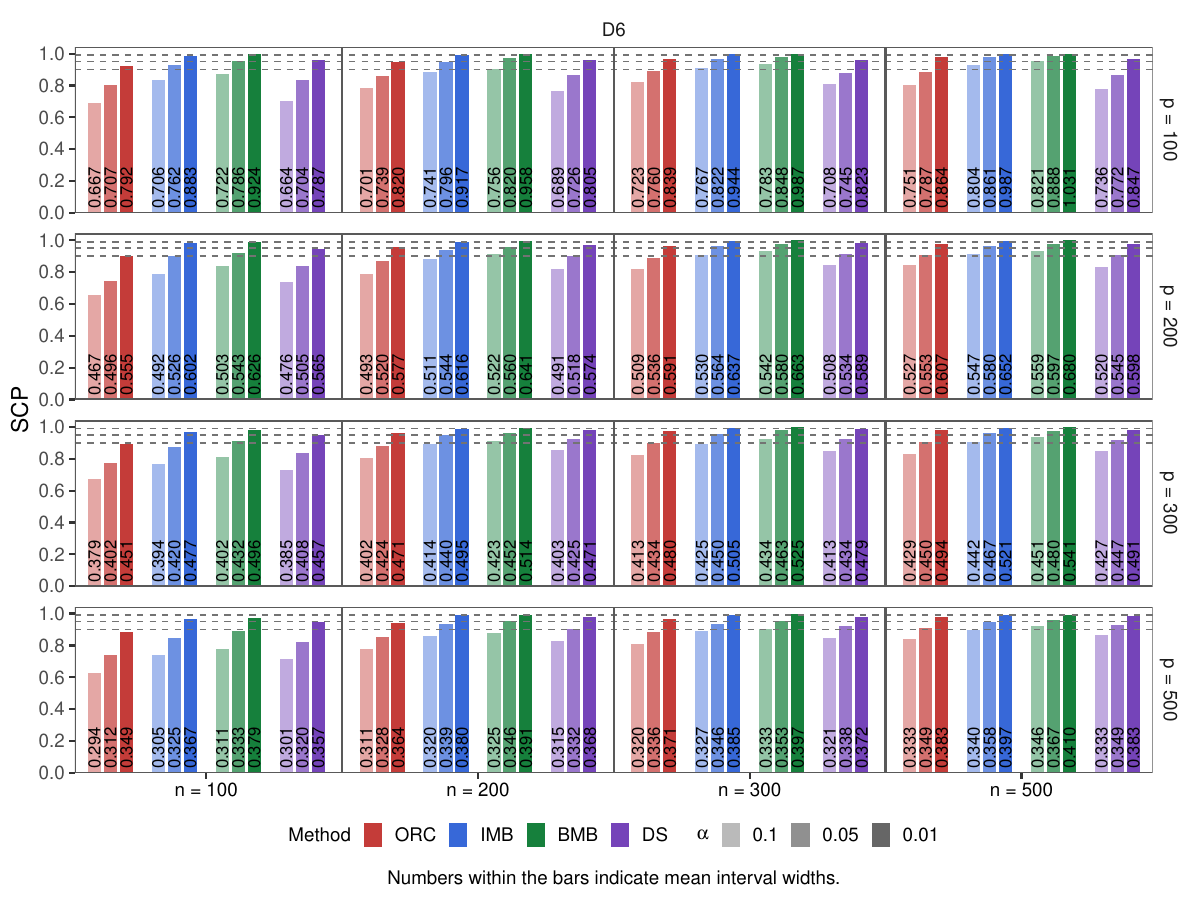}
\caption{Factor time series: Empirical simultaneous coverage measured as in~\eqref{eq:esc} of $\imb$, $\bmb$ and $\rce$ against $\orc$ for varying $\alpha \in \{0.01, 0.05, 0.1\}$ under Scenario~\eqref{scenario:D6} with the innovation distribution in~\ref{innov:two} when $r = 2$.}
\label{fig:scp_f_t9_D6_r2}
\end{figure}

Figures~\ref{fig:scp_f_gauss_D1_r1}--\ref{fig:scp_f_t9_D6_r2} report the empirical simultaneous coverage probabilities for factor inference under Scenarios~\eqref{scenario:D1}--\eqref{scenario:D6}, with Gaussian and standardised $t_9$ innovations and $r\in\{1,2\}$.
The results are presented for varying sample sizes and cross-sectional dimensions $n,p \in \{ 100,200,300,500\}$, at three nominal coverage levels $1-\alpha \in \{0.9,0.95,0.99\}$, using the critical value calibration methods $\orc$, $\imb$, $\bmb$ and $\rce$ introduced in Section~\ref{sec:cv_factor}.

\medskip
\textbf{Contribution of cross-sectional dependence.} Recalling the data generating process in Section~\ref{sec:simu:dgp}, since $\mbf D_\Lambda=p^{-1}\bm\Lambda^\top\bm\Lambda$ is diagonal, we have, for $i,j\in[r]$,
\begin{align*}
\Theta_{F,tt,ij} &= \frac{ \sum_{k=1}^p\sum_{h=1}^p \lambda_{ki}\lambda_{hj} (\bm\Sigma_\xi)_{kh}}{ p(\mbf D_\Lambda)_{ii}(\mbf D_\Lambda)_{jj}} = \underbrace{ \frac{ \sum_{k=1}^p\lambda_{ki}\lambda_{kj} (\bm\Sigma_\xi)_{kk} }{p(\mbf D_\Lambda)_{ii}(\mbf D_\Lambda)_{jj}}}_{=:\wt\Theta_{F,tt,ij}} + \frac{ \sum_{k\ne h}\lambda_{ki}\lambda_{hj} (\bm\Sigma_\xi)_{kh} }{ p(\mbf D_\Lambda)_{ii}(\mbf D_\Lambda)_{jj}}.
\end{align*}
The first and second terms represent the contributions of the marginal variances and cross-covariances of $\bm\eta_{F,t}$ (captured by $\bm\xi_t$), respectively. By assigning independent multipliers to individual cross-sections, $\imb$ captures only the first contribution. 
$\bmb$ additionally captures the cross-covariances within each block, accounting for at most a proportion $(\ell-1)/(p-1)=O(\ell/p)=o(1)$ of the off-diagonal entries of $\bm\Sigma_\xi$.
Under~\eqref{scenario:D3} and~\eqref{scenario:D4}, where $(\bm\Sigma_\xi)_{kh}=1/p$ for all $k\ne h$, the contribution of the within-block cross-covariances to each marginal variance of $\bm\eta_{F,t}$ is therefore asymptotically negligible. 
On the other hand, under~\eqref{scenario:D5} and~\eqref{scenario:D6}, the cross-covariances decay geometrically with $\vert k-h\vert$, such that $\bmb$ captures the stronger dependence between neighbouring cross-sectional units. This may explain the better performance of $\bmb$ under~\eqref{scenario:D5} and~\eqref{scenario:D6} compared with~\eqref{scenario:D3} and~\eqref{scenario:D4},
particularly when $r=1$.

\medskip
\textbf{Effect of the factor numbers.} Under~\eqref{scenario:D3} and~\eqref{scenario:D4}, since $\bm\Sigma_\xi= (1-p^{-1})\mbf I_p+ p^{-1}\mbf 1_p\mbf 1_p^\top$, when $i \ne j$, we have 
\begin{align*}
\Theta_{F,tt,ij} =  \frac{(1-p^{-1})(\mbf D_\Lambda)_{ij}} {(\mbf D_\Lambda)_{ii}(\mbf D_\Lambda)_{jj}} + \frac{ \l(p^{-1}\sum_{k=1}^p\lambda_{ki}\r) \l(p^{-1}\sum_{k=1}^p\lambda_{kj}\r)}{ (\mbf D_\Lambda)_{ii}(\mbf D_\Lambda)_{jj}},
\end{align*}
and when $i = j$,
\[
\Theta_{F,tt,jj} = \frac{1-p^{-1}}{(\mbf D_\Lambda)_{jj}} + \frac{ \l(p^{-1}\sum_{k=1}^p\lambda_{kj}\r)^2 }{ (\mbf D_\Lambda)_{jj}^2}.
\]
When $r=1$, the generation of the loadings in Section~\ref{sec:simu:dgp} satisfies that $(\mbf D_\Lambda)_{11}\to2$ and $(p^{-1}\sum_{k=1}^p\lambda_{k1})^2\to1$ as $p\to\infty$. Consequently,
\[
\Theta_{F,tt,11} \to\frac12+\frac1{2^2}=\frac34 \text{ \ and \ } \wt\Theta_{F,tt,11} \to\frac12.
\]
When $r=2$, we have
\[
\mbf D_\Lambda \to
\begin{bmatrix}
3&0\\
0&1
\end{bmatrix},
\quad \l(\frac1p\sum_{k=1}^p\lambda_{k1}\r)^2 \to2 \text{ \ and \ } \l(\frac1p\sum_{k=1}^p\lambda_{k2}\r)^2
\to0.
\]
Hence,
\begin{align*}
\Theta_{F,tt,11} \to\frac13+\frac2{3^2}=\frac59,\quad \Theta_{F,tt,22} \to1, \quad
\Theta_{F,tt,12} =\Theta_{F,tt,21} \to0,
\end{align*}
such that
\begin{align*}
\bm\Theta_{F,tt} \to
\begin{bmatrix}
5/9&0\\
0&1
\end{bmatrix} \text{ \ and \ } \wt{\bm\Theta}_{F,tt} \to
\begin{bmatrix}
1/3&0\\
0&1
\end{bmatrix}.
\end{align*}

\medskip
\textbf{Critical value calibration.}
To illustrate the effect on critical value calibration, consider~\eqref{scenario:D3} with $n=300$ and $\alpha=0.05$. We consider the Gaussian approximation with the above limiting covariance matrices, under which the coordinates are independent across both factors and time. Denoting by $\Phi$ the standard normal distribution function, when $r=1$, we obtain
\[
c_{F,0.95} = \sqrt{\frac34} \Phi^{-1}\l(\frac{1+0.95^{1/300}}2\r) \approx 3.2549.
\]
Retaining only the diagonal entries of $\bm\Sigma_\xi$ gives a critical value of
\[
\wh c_{F,0.95} = \sqrt{\frac12} \Phi^{-1}\l(\frac{1+0.95^{1/300}}2\r) \approx2.6576,
\]
resulting in simultaneous coverage of approximately
\[ 
\l[ 2\Phi\l(\frac{\wh c_{F,0.95}}{\sqrt{3/4}}\r)-1 \r]^{300}  = \l[ 2\Phi\l(\frac{2.6576}{\sqrt{3/4}}\r)-1 \r]^{300} \approx0.5244.
\]
When $r=2$, we obtain $c_{F,0.95}\approx3.7591$ by solving
\[
\l[ 2\Phi\l(\frac{z}{\sqrt{5/9}}\r)-1 \r]^{300} [2\Phi(z)-1]^{300}=0.95.
\]
Replacing $5/9$ with $1/3$ in the above equation gives a critical value of $\wh c_{F,0.95} = 3.7585$, which is almost identical to $c_{F,0.95}$, resulting in simultaneous coverage of approximately
\[
\l[2\Phi\l(\frac{3.7585}{\sqrt{5/9}}\r)-1 \r]^{300} [2\Phi(3.7585)-1]^{300} \approx0.9499.
\]
Thus, for the specific data generating process in Section~\ref{sec:simu:dgp}, when $r=2$, the second coordinate, which has the larger limiting variance, largely determines the critical value. As its limiting variance is unaffected by omitting the cross-covariances of $\bm\xi_t$, this may explain the improved coverage of $\imb$ and $\bmb$ under~\eqref{scenario:D3} and~\eqref{scenario:D4}.

\subsubsection{Gaussian innovations with one factor}

\clearpage
\subsubsection{Gaussian innovations with two factors}

\clearpage
\subsubsection{Standardised \texorpdfstring{$t_9$}{t9} innovations with one factor}

\clearpage
\subsubsection{Standardised \texorpdfstring{$t_9$}{t9} innovations with two factors}

\clearpage
\subsection{Empirical simultaneous coverage for common components}

\begin{figure}[h!t!b!]
\centering
\includegraphics[width=0.8\linewidth]{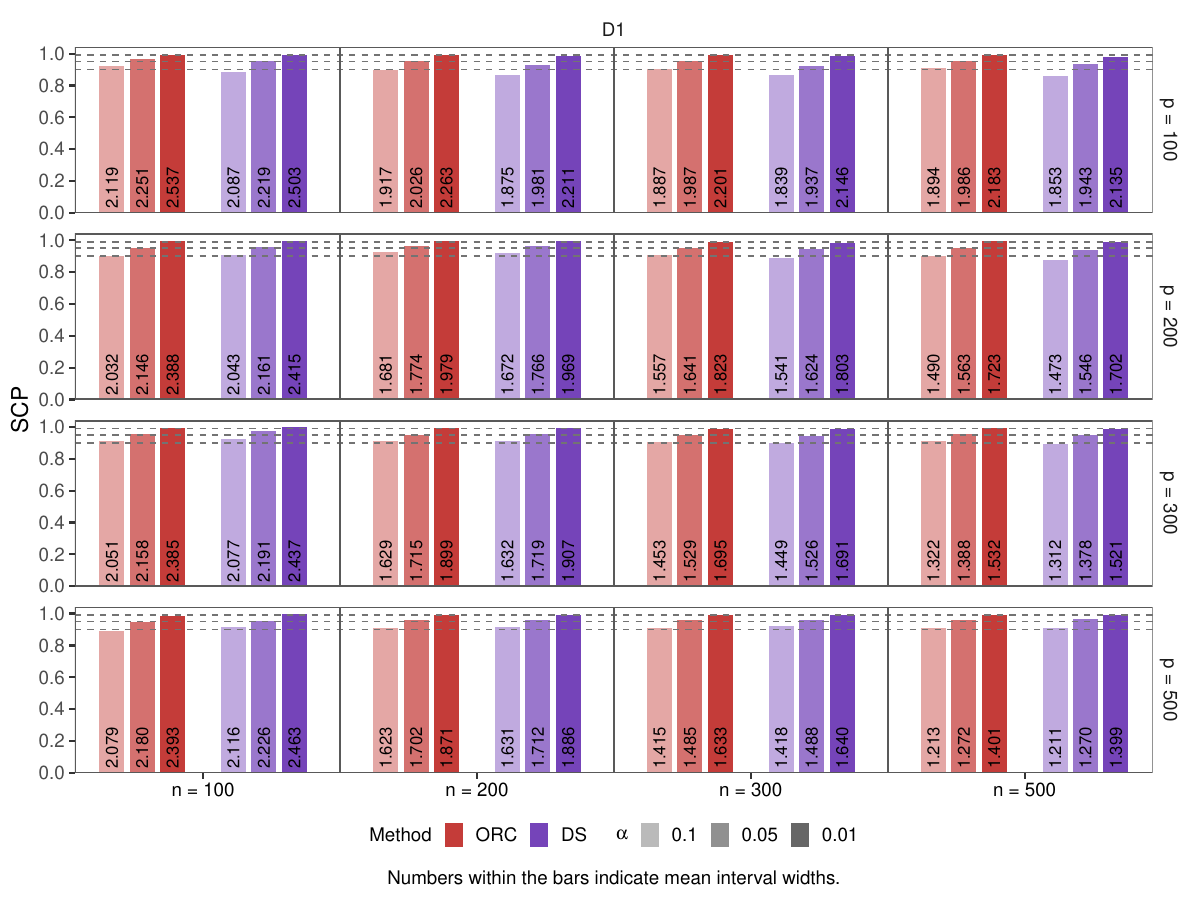}
\caption{Common components: Empirical simultaneous coverage measured as in~\eqref{eq:esc} of $\rce$ against $\orc$ for varying $\alpha \in \{0.01, 0.05, 0.1\}$ under Scenario~\eqref{scenario:D1} with the innovation distribution in~\ref{innov:one} when $r = 1$.}
\label{fig:scp_common_gauss_D1_r1}
\end{figure}

\begin{figure}[h!t!b!]
\centering
\includegraphics[width=0.8\linewidth]{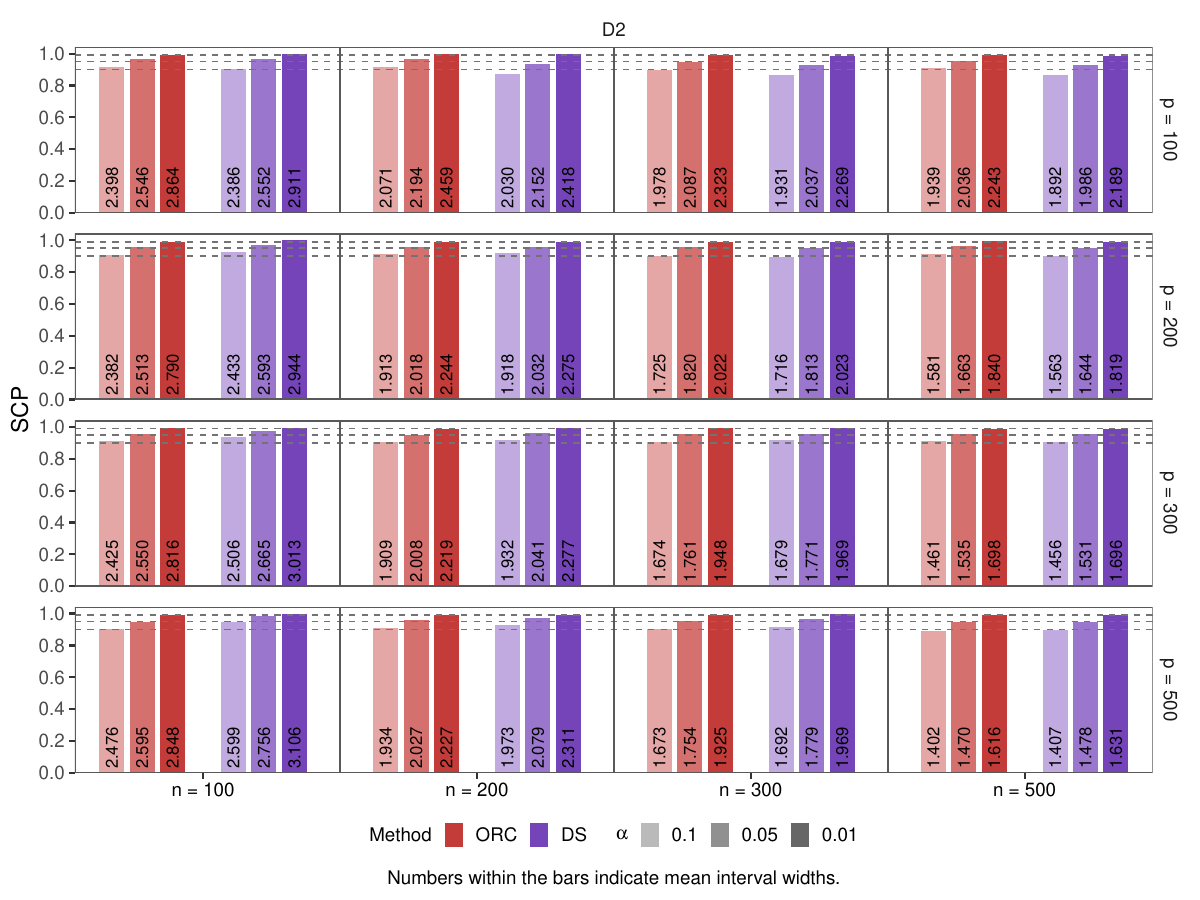}
\caption{Common components: Empirical simultaneous coverage measured as in~\eqref{eq:esc} of $\rce$ against $\orc$ for varying $\alpha \in \{0.01, 0.05, 0.1\}$ under Scenario~\eqref{scenario:D2} with the innovation distribution in~\ref{innov:one} when $r = 1$.}
\label{fig:scp_common_gauss_D2_r1}
\end{figure}

\begin{figure}[h!t!b!]
\centering
\includegraphics[width=0.8\linewidth]{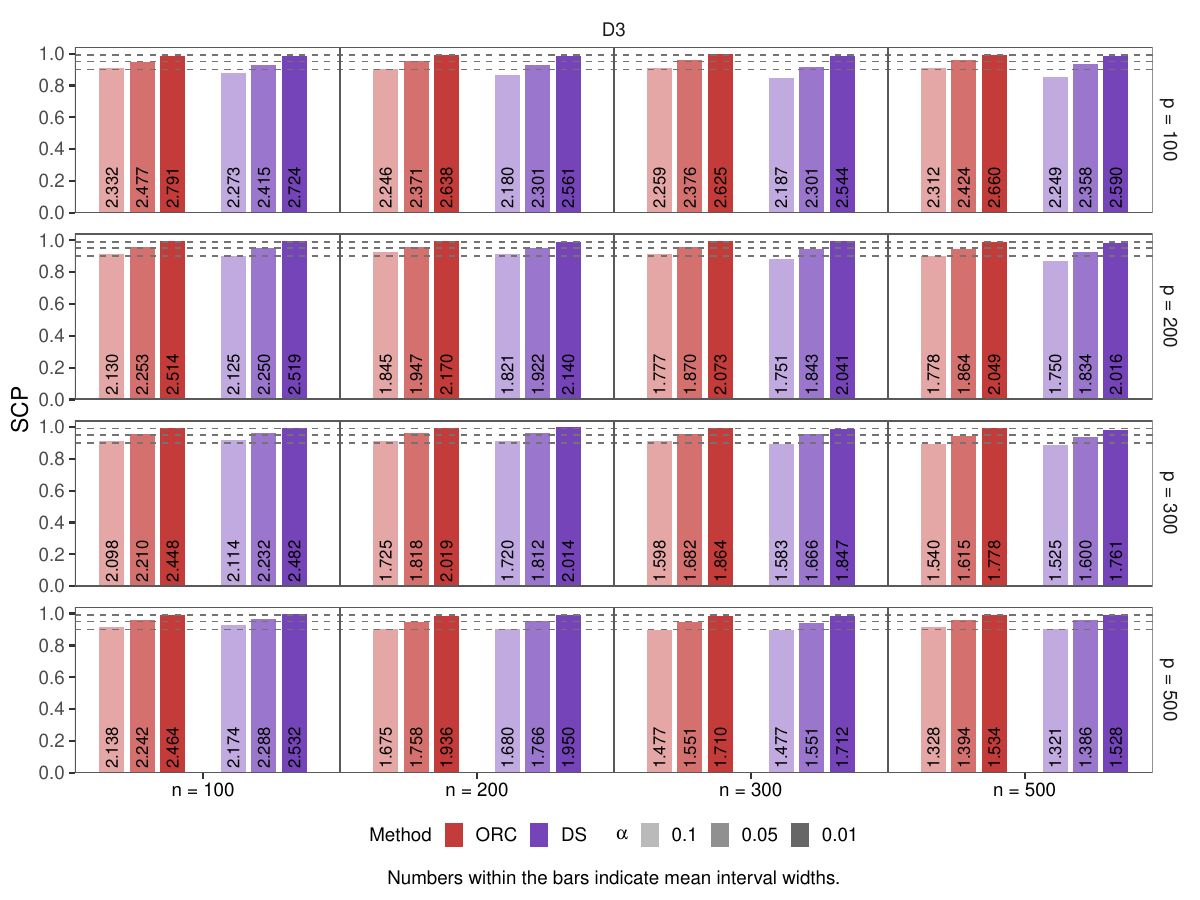}
\caption{Common components: Empirical simultaneous coverage measured as in~\eqref{eq:esc} of $\rce$ against $\orc$ for varying $\alpha \in \{0.01, 0.05, 0.1\}$ under Scenario~\eqref{scenario:D3} with the innovation distribution in~\ref{innov:one} when $r = 1$.}
\label{fig:scp_common_gauss_D3_r1}
\end{figure}

\begin{figure}[h!t!b!]
\centering
\includegraphics[width=0.8\linewidth]{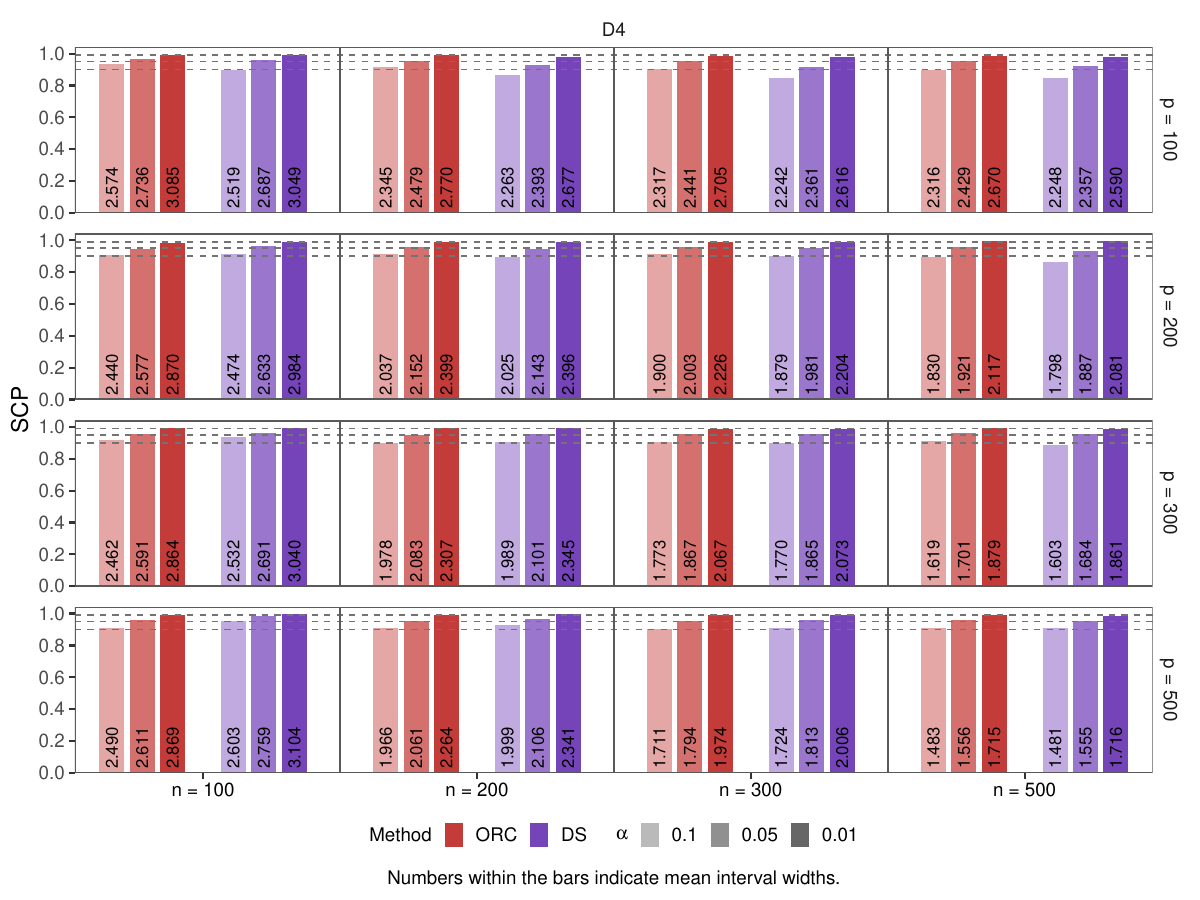}
\caption{Common components: Empirical simultaneous coverage measured as in~\eqref{eq:esc} of $\rce$ against $\orc$ for varying $\alpha \in \{0.01, 0.05, 0.1\}$ under Scenario~\eqref{scenario:D4} with the innovation distribution in~\ref{innov:one} when $r = 1$.}
\label{fig:scp_common_gauss_D4_r1}
\end{figure}

\begin{figure}[h!t!b!]
\centering
\includegraphics[width=0.8\linewidth]{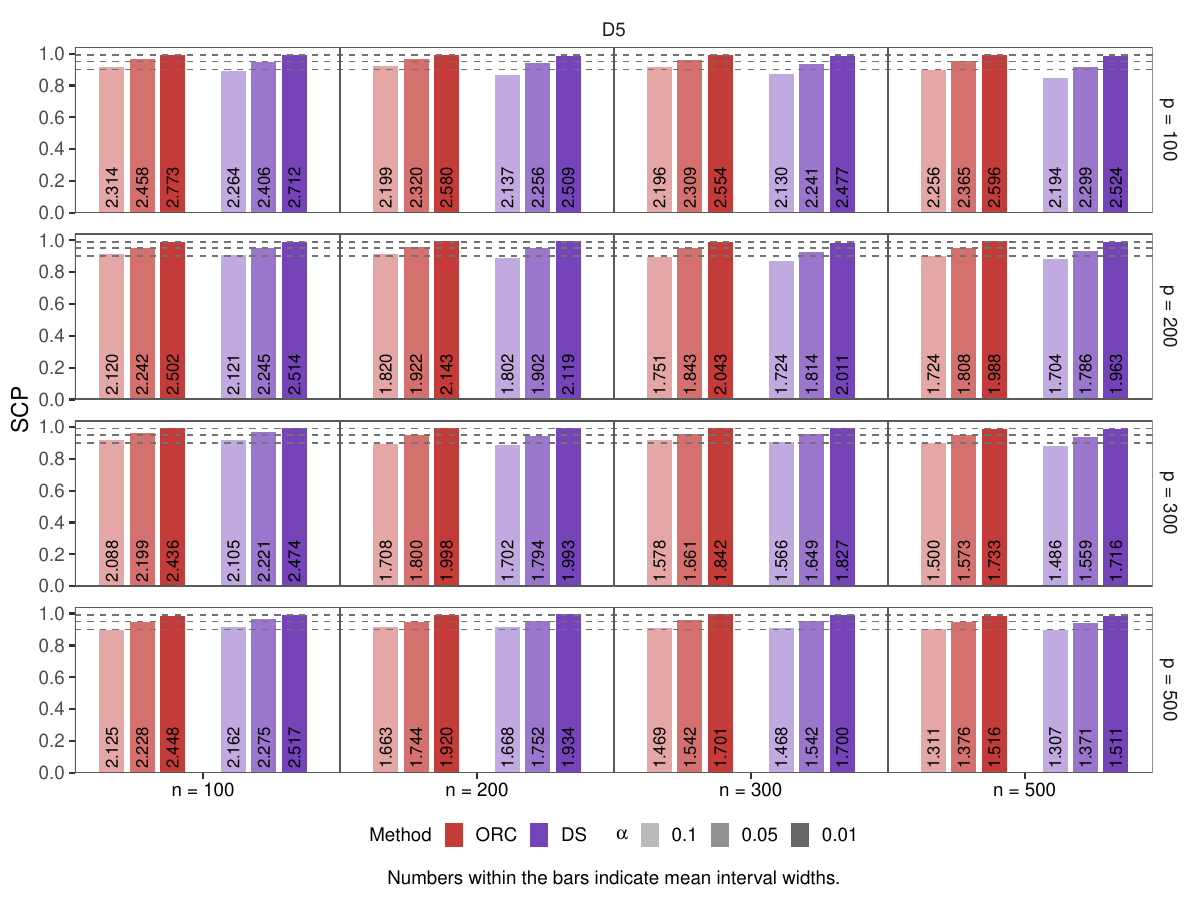}
\caption{Common components: Empirical simultaneous coverage measured as in~\eqref{eq:esc} of $\rce$ against $\orc$ for varying $\alpha \in \{0.01, 0.05, 0.1\}$ under Scenario~\eqref{scenario:D5} with the innovation distribution in~\ref{innov:one} when $r = 1$.}
\label{fig:scp_common_gauss_D5_r1}
\end{figure}

\begin{figure}[h!t!b!]
\centering
\includegraphics[width=0.8\linewidth]{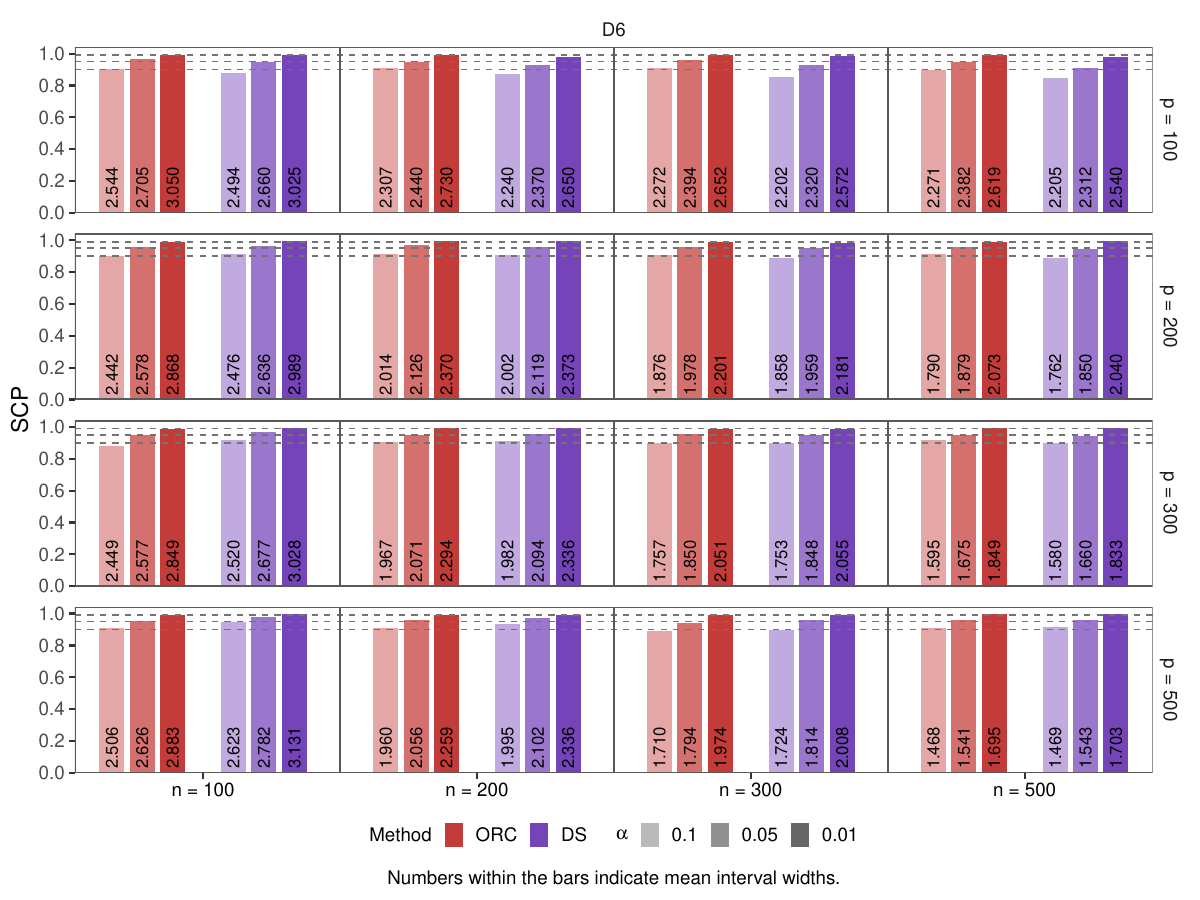}
\caption{Common components: Empirical simultaneous coverage measured as in~\eqref{eq:esc} of $\rce$ against $\orc$ for varying $\alpha \in \{0.01, 0.05, 0.1\}$ under Scenario~\eqref{scenario:D6} with the innovation distribution in~\ref{innov:one} when $r = 1$.}
\label{fig:scp_common_gauss_D6_r1}
\end{figure}

\begin{figure}[h!t!b!]
\centering
\includegraphics[width=0.8\linewidth]{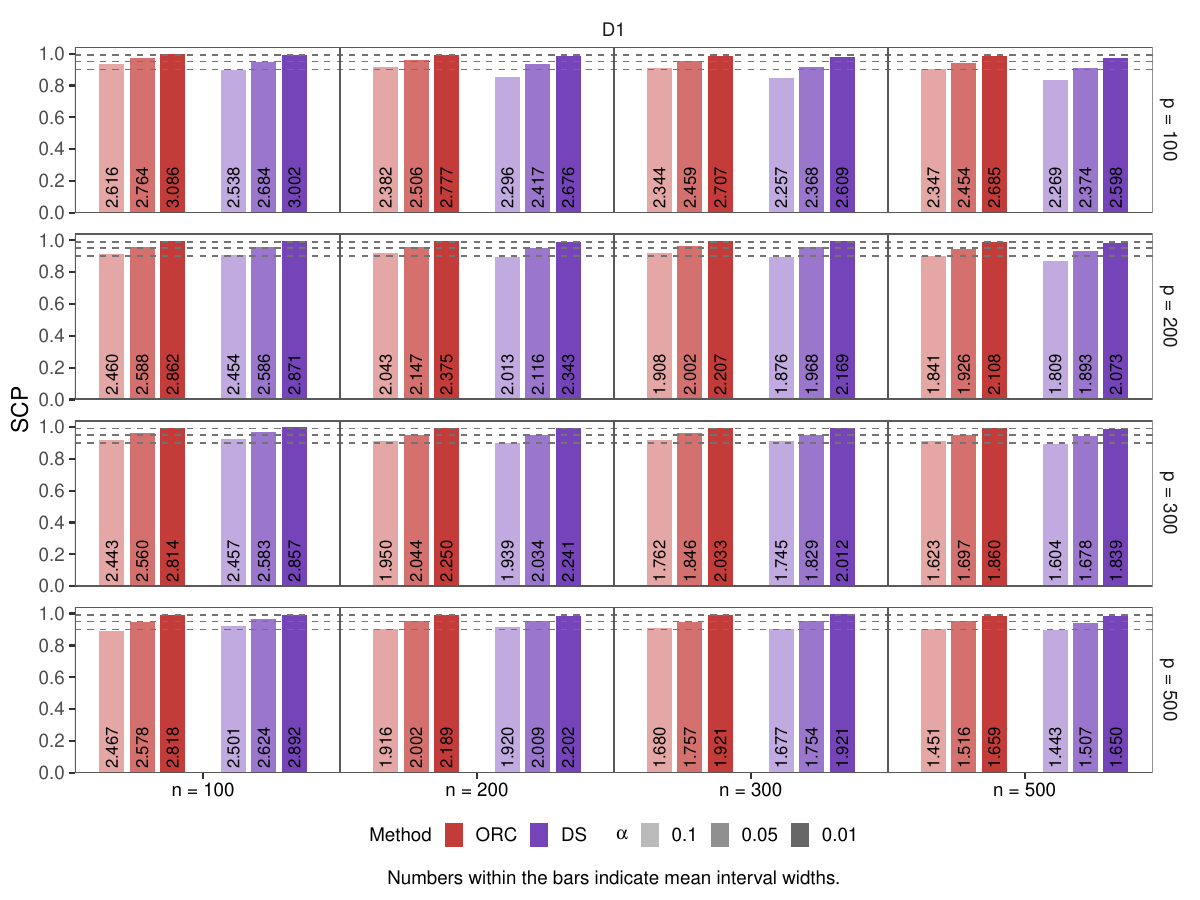}
\caption{Common components: Empirical simultaneous coverage measured as in~\eqref{eq:esc} of $\rce$ against $\orc$ for varying $\alpha \in \{0.01, 0.05, 0.1\}$ under Scenario~\eqref{scenario:D1} with the innovation distribution in~\ref{innov:one} when $r = 2$.}
\label{fig:scp_common_gauss_D1_r2}
\end{figure}

\begin{figure}[h!t!b!]
\centering
\includegraphics[width=0.8\linewidth]{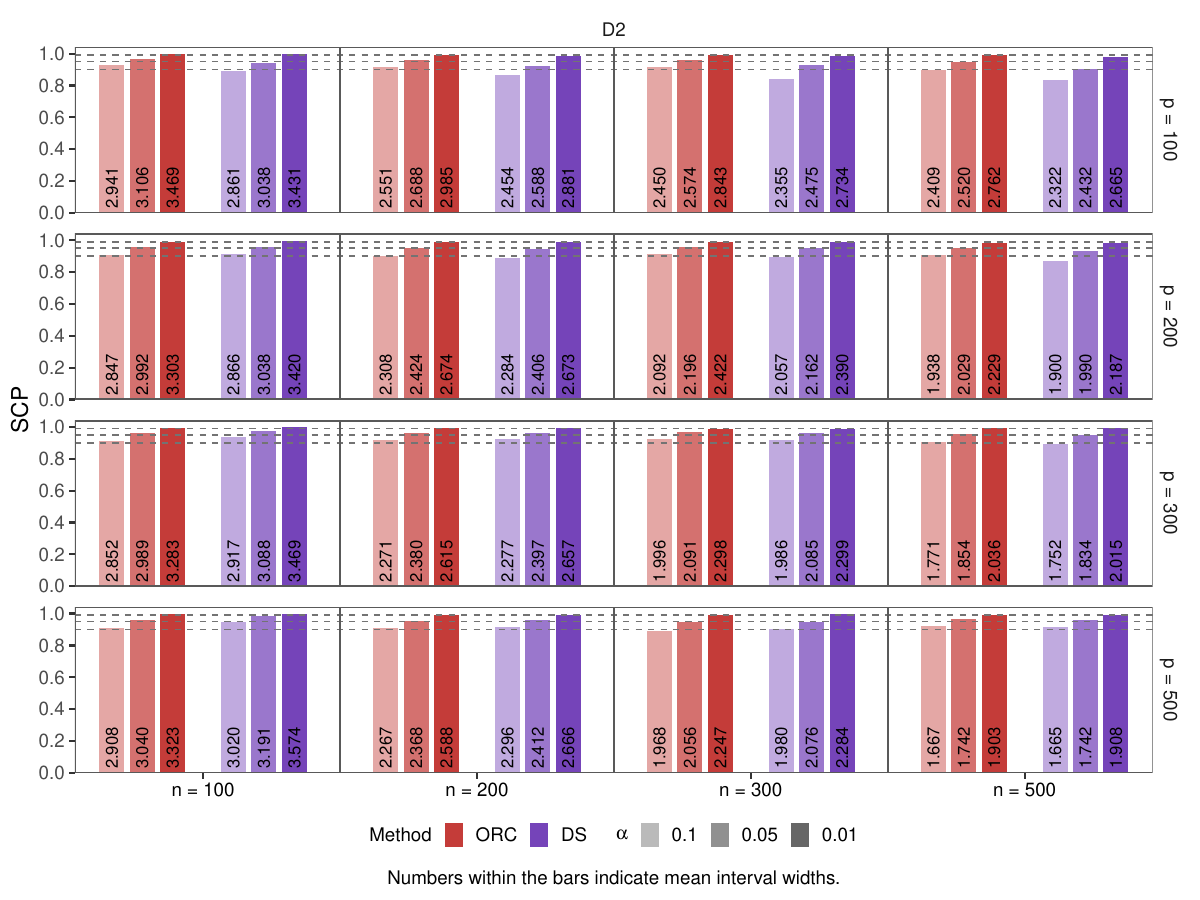}
\caption{Common components: Empirical simultaneous coverage measured as in~\eqref{eq:esc} of $\rce$ against $\orc$ for varying $\alpha \in \{0.01, 0.05, 0.1\}$ under Scenario~\eqref{scenario:D2} with the innovation distribution in~\ref{innov:one} when $r = 2$.}
\label{fig:scp_common_gauss_D2_r2}
\end{figure}

\begin{figure}[h!t!b!]
\centering
\includegraphics[width=0.8\linewidth]{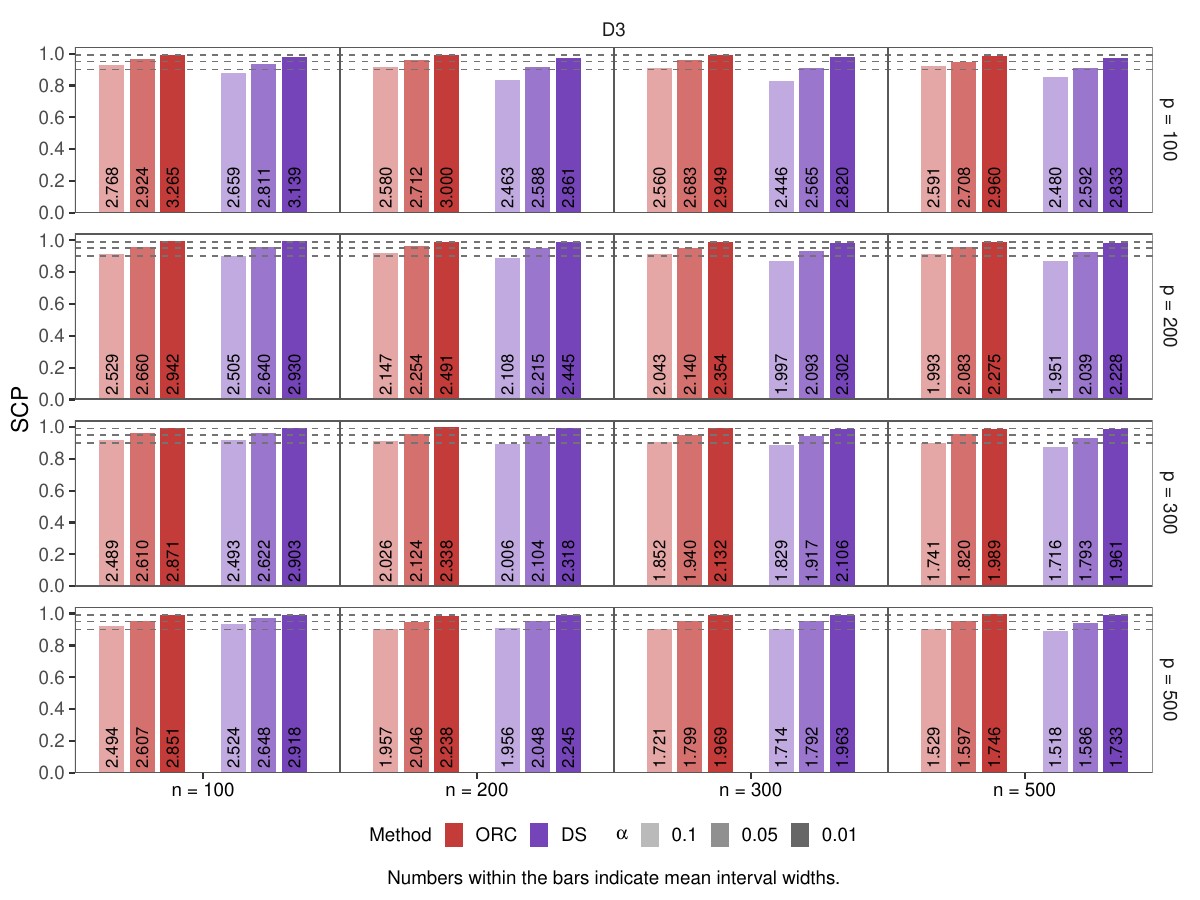}
\caption{Common components: Empirical simultaneous coverage measured as in~\eqref{eq:esc} of $\rce$ against $\orc$ for varying $\alpha \in \{0.01, 0.05, 0.1\}$ under Scenario~\eqref{scenario:D3} with the innovation distribution in~\ref{innov:one} when $r = 2$.}
\label{fig:scp_common_gauss_D3_r2}
\end{figure}

\begin{figure}[h!t!b!]
\centering
\includegraphics[width=0.8\linewidth]{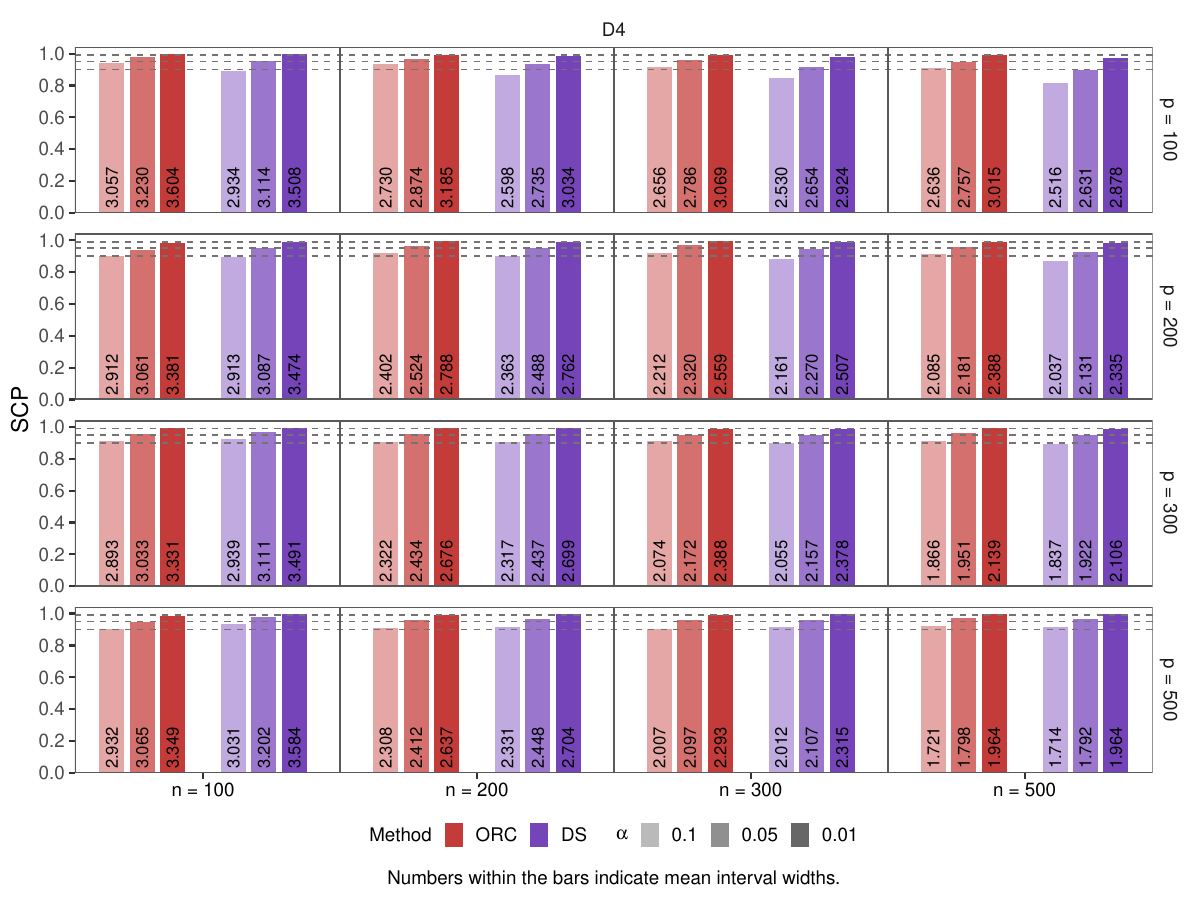}
\caption{Common components: Empirical simultaneous coverage measured as in~\eqref{eq:esc} of $\rce$ against $\orc$ for varying $\alpha \in \{0.01, 0.05, 0.1\}$ under Scenario~\eqref{scenario:D4} with the innovation distribution in~\ref{innov:one} when $r = 2$.}
\label{fig:scp_common_gauss_D4_r2}
\end{figure}

\begin{figure}[h!t!b!]
\centering
\includegraphics[width=0.8\linewidth]{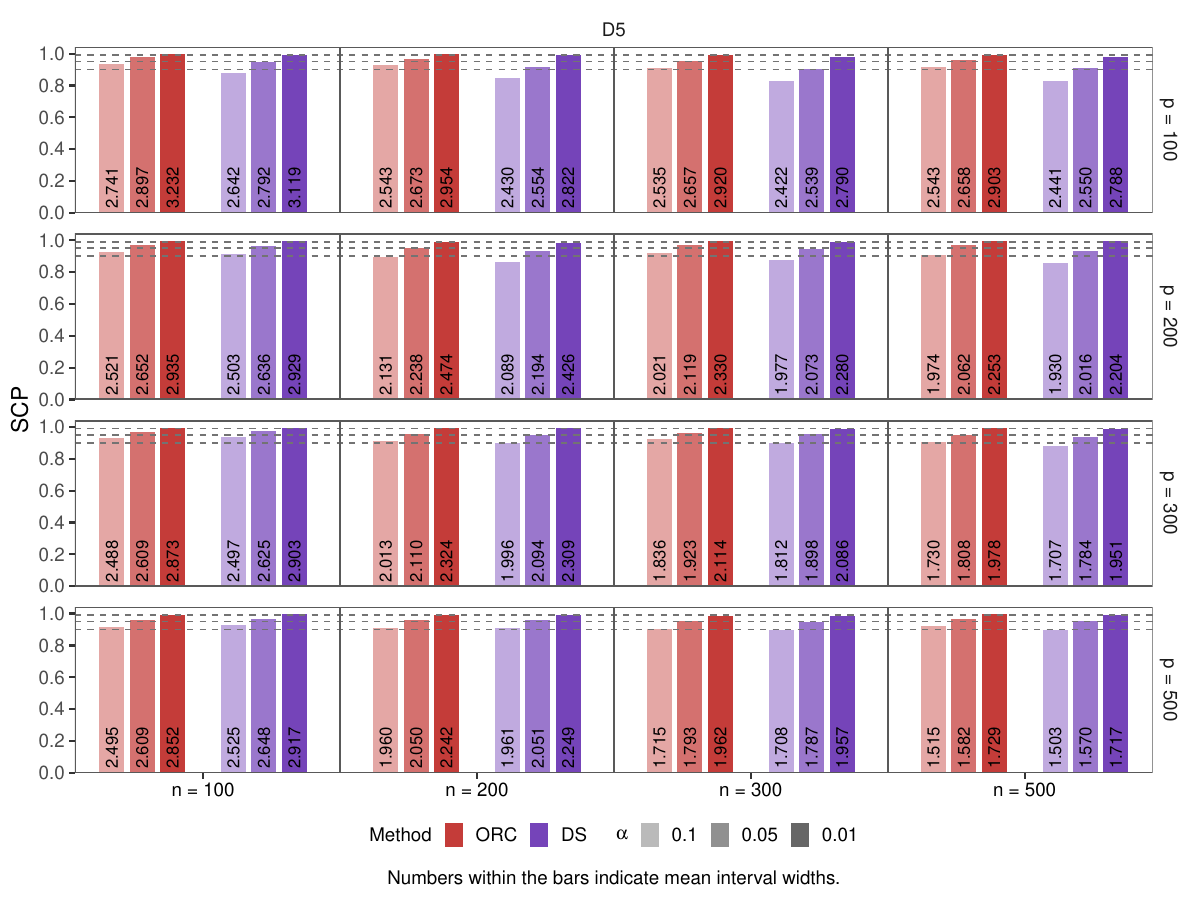}
\caption{Common components: Empirical simultaneous coverage measured as in~\eqref{eq:esc} of $\rce$ against $\orc$ for varying $\alpha \in \{0.01, 0.05, 0.1\}$ under Scenario~\eqref{scenario:D5} with the innovation distribution in~\ref{innov:one} when $r = 2$.}
\label{fig:scp_common_gauss_D5_r2}
\end{figure}

\begin{figure}[h!t!b!]
\centering
\includegraphics[width=0.8\linewidth]{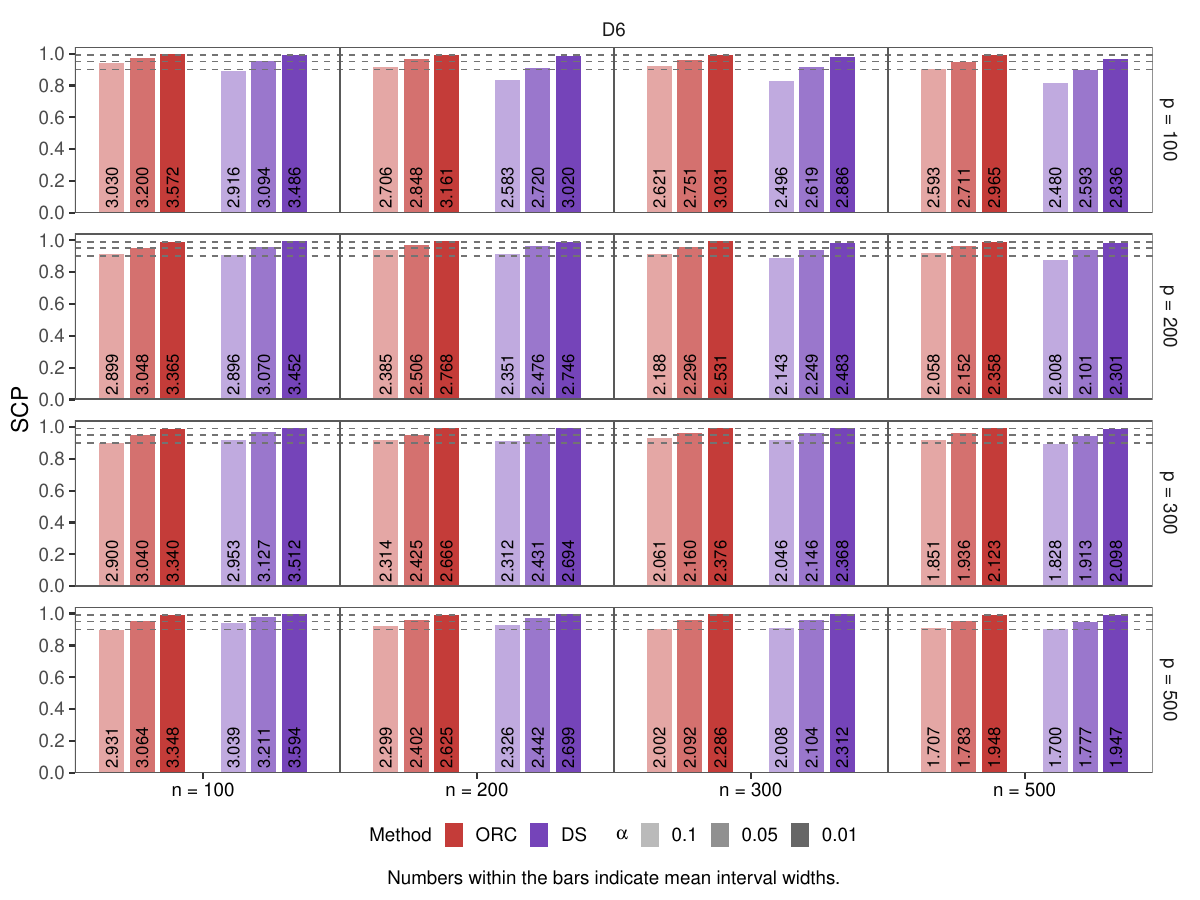}
\caption{Common components: Empirical simultaneous coverage measured as in~\eqref{eq:esc} of $\rce$ against $\orc$ for varying $\alpha \in \{0.01, 0.05, 0.1\}$ under Scenario~\eqref{scenario:D6} with the innovation distribution in~\ref{innov:one} when $r = 2$.}
\label{fig:scp_common_gauss_D6_r2}
\end{figure}

\begin{figure}[h!t!b!]
\centering
\includegraphics[width=0.8\linewidth]{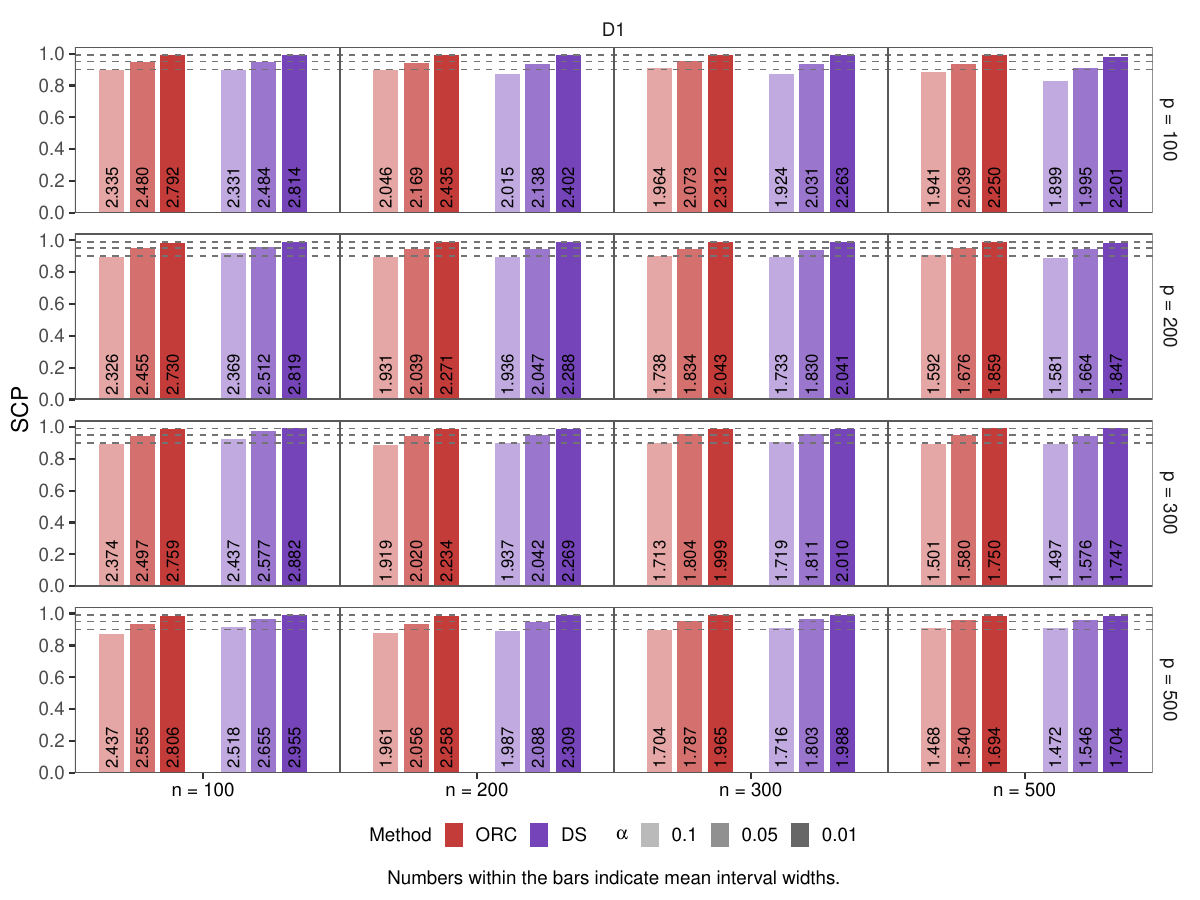}
\caption{Common components: Empirical simultaneous coverage measured as in~\eqref{eq:esc} of $\rce$ against $\orc$ for varying $\alpha \in \{0.01, 0.05, 0.1\}$ under Scenario~\eqref{scenario:D1} with the innovation distribution in~\ref{innov:two} when $r = 1$.}
\label{fig:scp_common_t9_D1_r1}
\end{figure}

\begin{figure}[h!t!b!]
\centering
\includegraphics[width=0.8\linewidth]{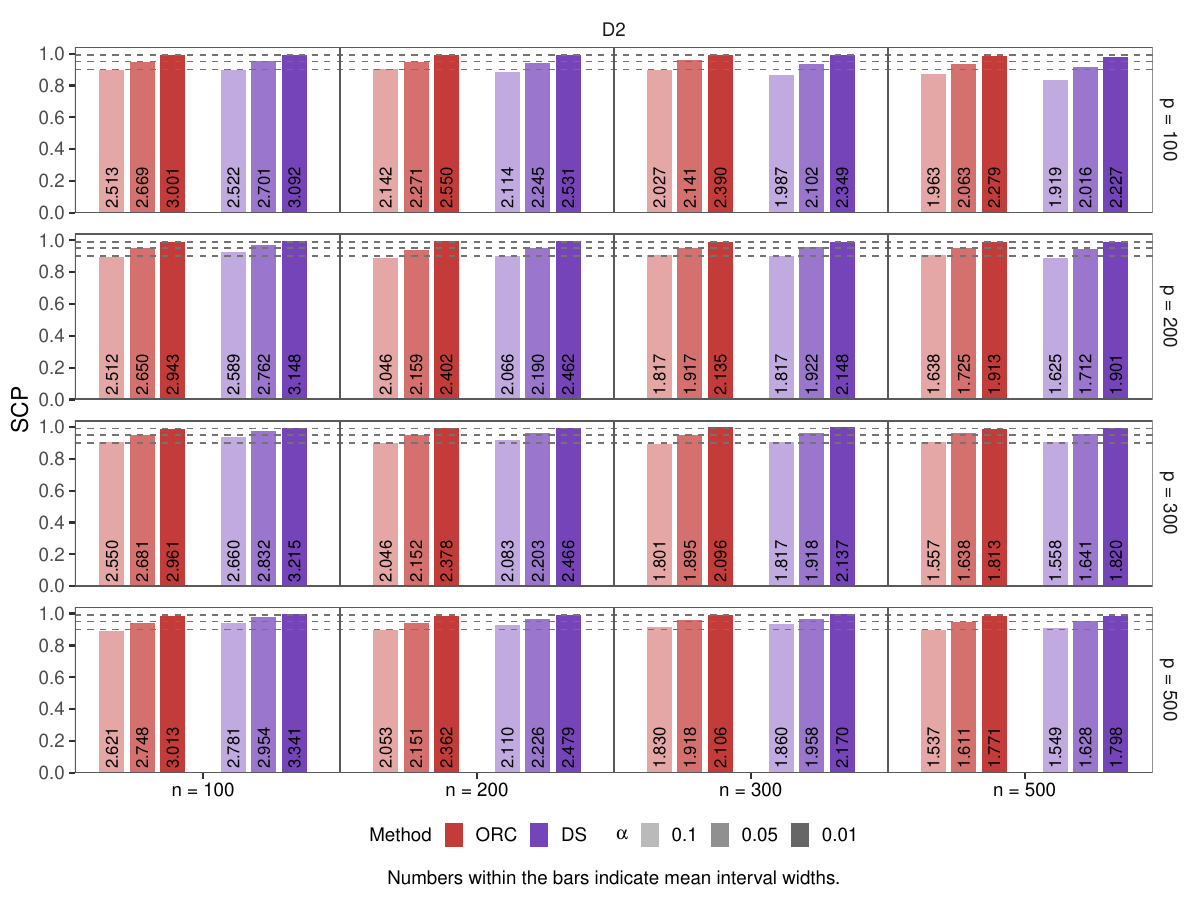}
\caption{Common components: Empirical simultaneous coverage measured as in~\eqref{eq:esc} of $\rce$ against $\orc$ for varying $\alpha \in \{0.01, 0.05, 0.1\}$ under Scenario~\eqref{scenario:D2} with the innovation distribution in~\ref{innov:two} when $r = 1$.}
\label{fig:scp_common_t9_D2_r1}
\end{figure}

\begin{figure}[h!t!b!]
\centering
\includegraphics[width=0.8\linewidth]{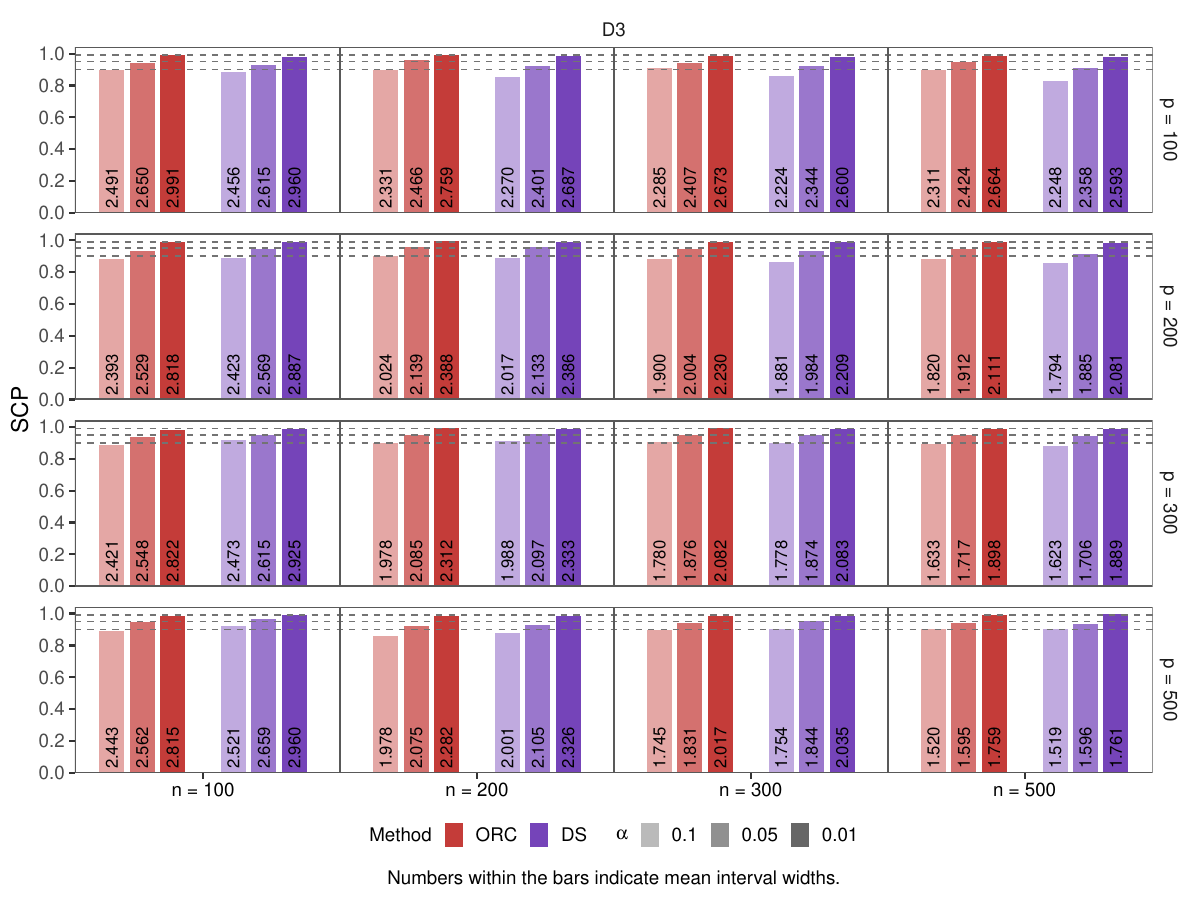}
\caption{Common components: Empirical simultaneous coverage measured as in~\eqref{eq:esc} of $\rce$ against $\orc$ for varying $\alpha \in \{0.01, 0.05, 0.1\}$ under Scenario~\eqref{scenario:D3} with the innovation distribution in~\ref{innov:two} when $r = 1$.}
\label{fig:scp_common_t9_D3_r1}
\end{figure}

\begin{figure}[h!t!b!]
\centering
\includegraphics[width=0.8\linewidth]{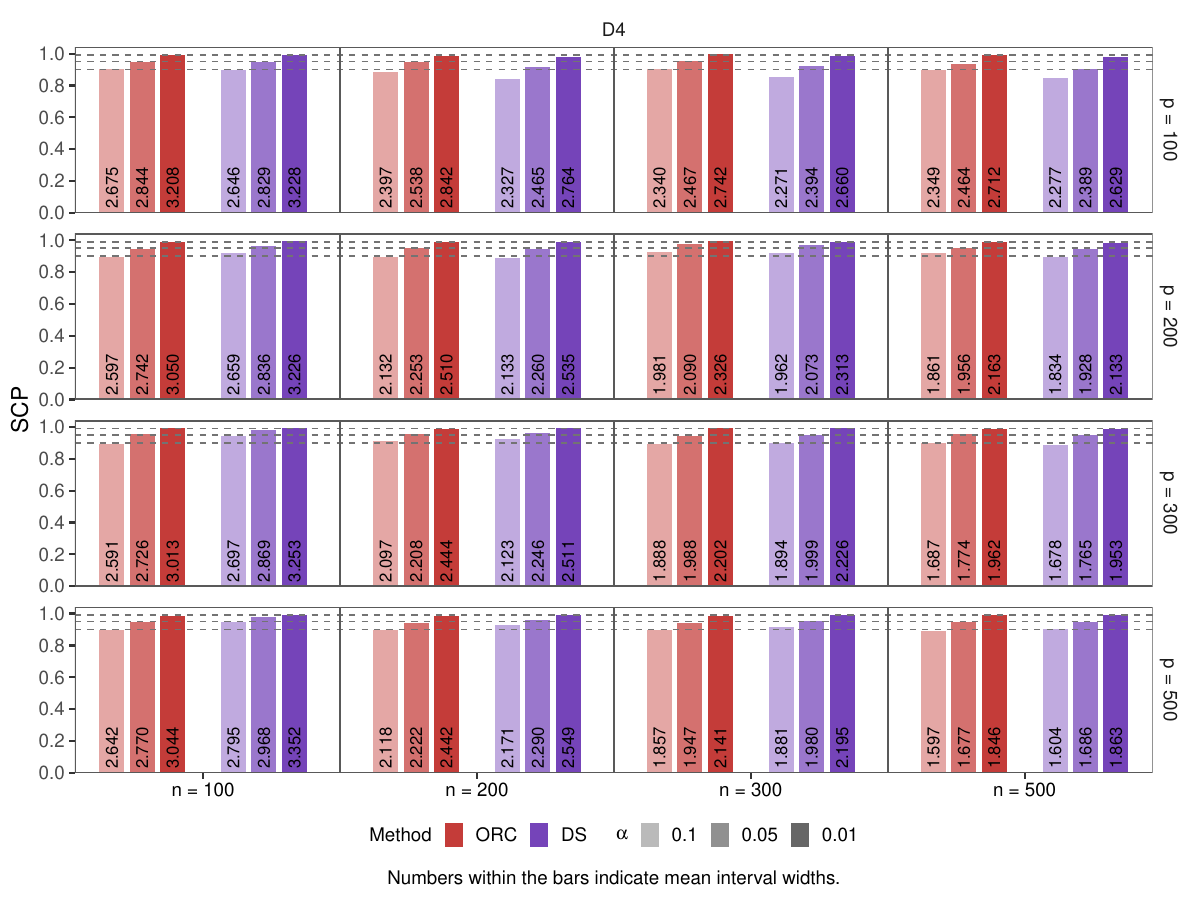}
\caption{Common components: Empirical simultaneous coverage measured as in~\eqref{eq:esc} of $\rce$ against $\orc$ for varying $\alpha \in \{0.01, 0.05, 0.1\}$ under Scenario~\eqref{scenario:D4} with the innovation distribution in~\ref{innov:two} when $r = 1$.}
\label{fig:scp_common_t9_D4_r1}
\end{figure}

\begin{figure}[h!t!b!]
\centering
\includegraphics[width=0.8\linewidth]{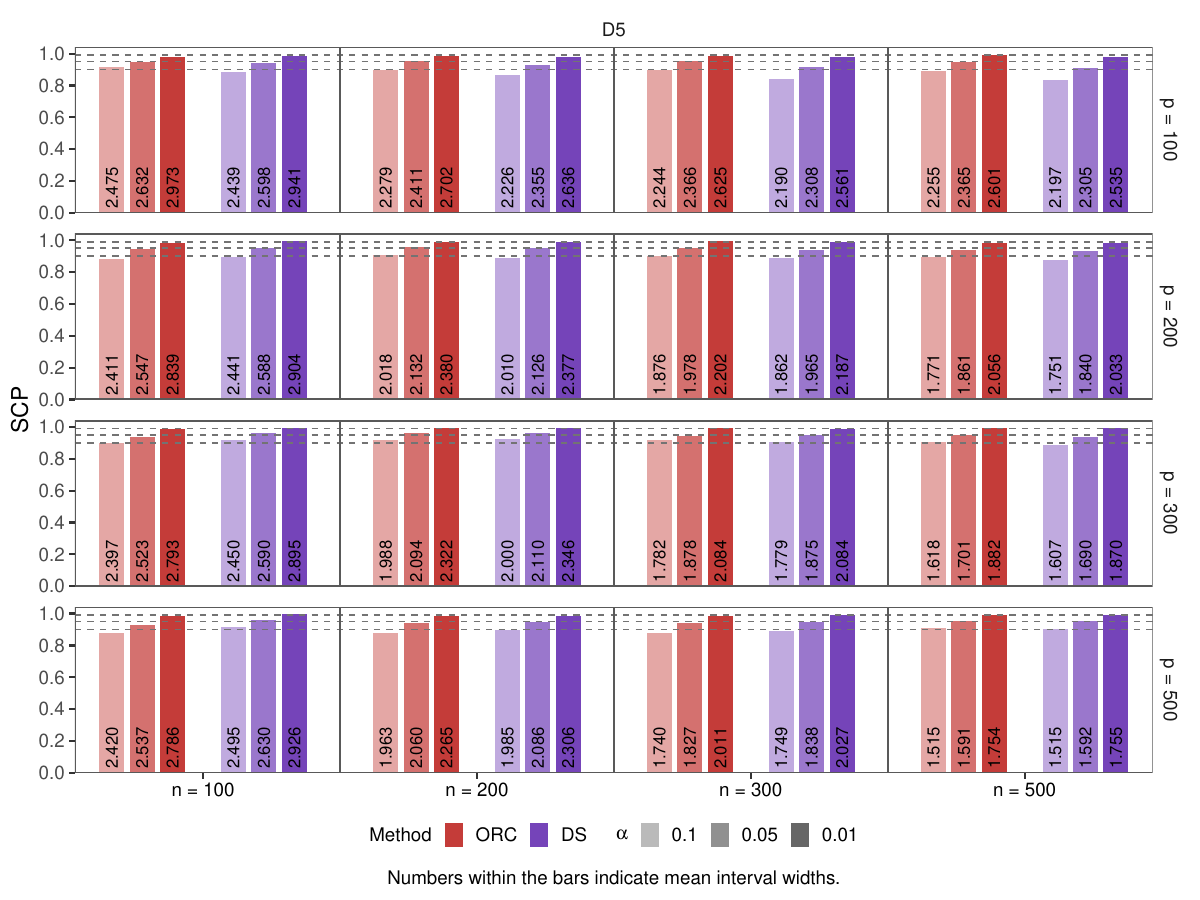}
\caption{Common components: Empirical simultaneous coverage measured as in~\eqref{eq:esc} of $\rce$ against $\orc$ for varying $\alpha \in \{0.01, 0.05, 0.1\}$ under Scenario~\eqref{scenario:D5} with the innovation distribution in~\ref{innov:two} when $r = 1$.}
\label{fig:scp_common_t9_D5_r1}
\end{figure}

\begin{figure}[h!t!b!]
\centering
\includegraphics[width=0.8\linewidth]{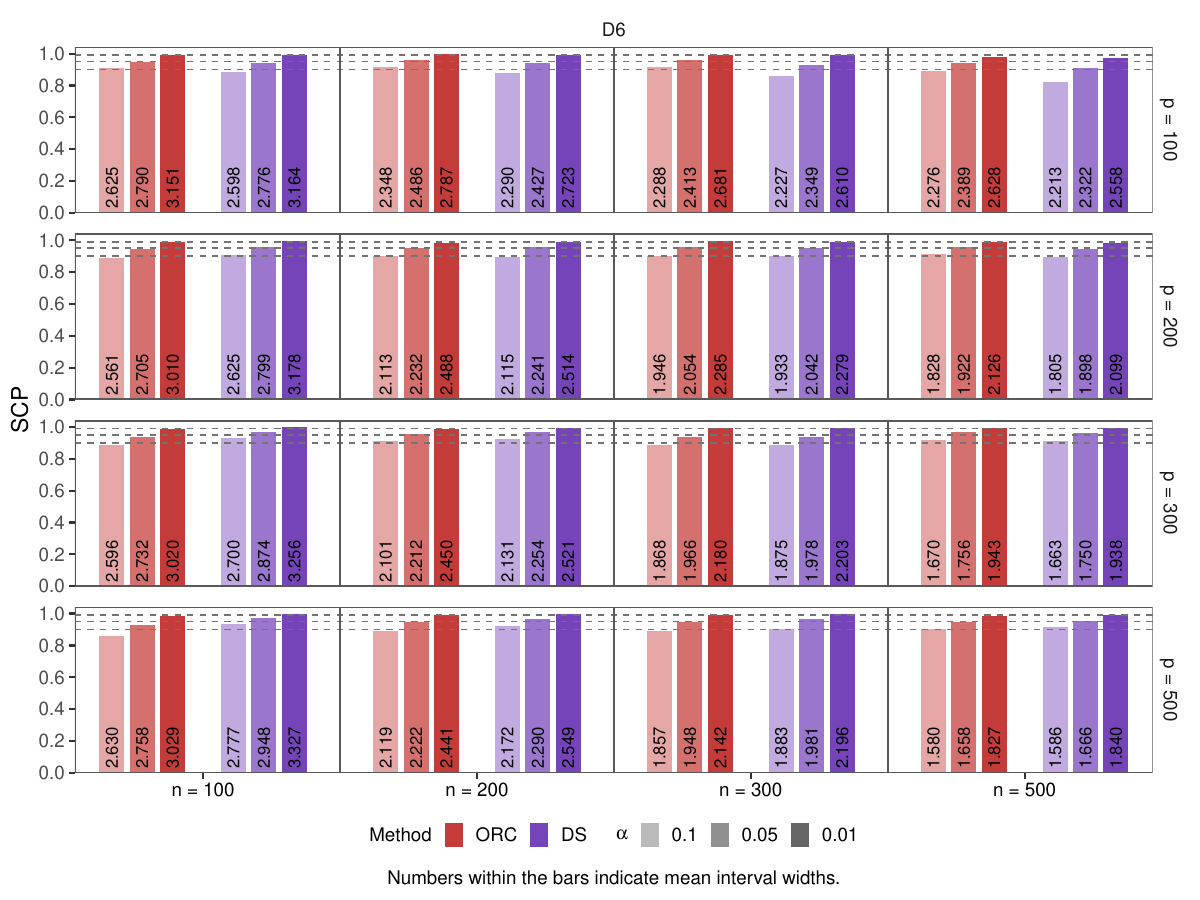}
\caption{Common components: Empirical simultaneous coverage measured as in~\eqref{eq:esc} of $\rce$ against $\orc$ for varying $\alpha \in \{0.01, 0.05, 0.1\}$ under Scenario~\eqref{scenario:D6} with the innovation distribution in~\ref{innov:two} when $r = 1$.}
\label{fig:scp_common_t9_D6_r1}
\end{figure}

\begin{figure}[h!t!b!]
\centering
\includegraphics[width=0.8\linewidth]{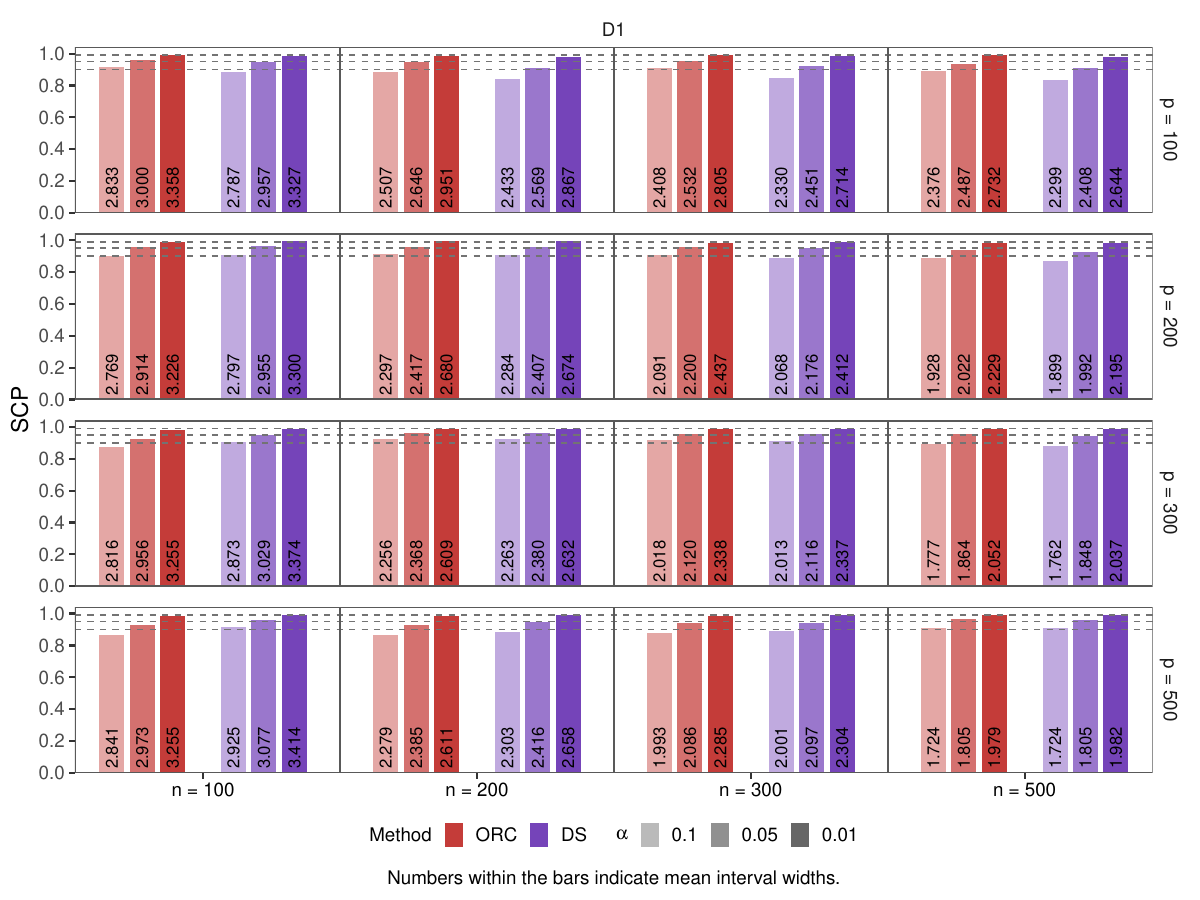}
\caption{Common components: Empirical simultaneous coverage measured as in~\eqref{eq:esc} of $\rce$ against $\orc$ for varying $\alpha \in \{0.01, 0.05, 0.1\}$ under Scenario~\eqref{scenario:D1} with the innovation distribution in~\ref{innov:two} when $r = 2$.}
\label{fig:scp_common_t9_D1_r2}
\end{figure}

\begin{figure}[h!t!b!]
\centering
\includegraphics[width=0.8\linewidth]{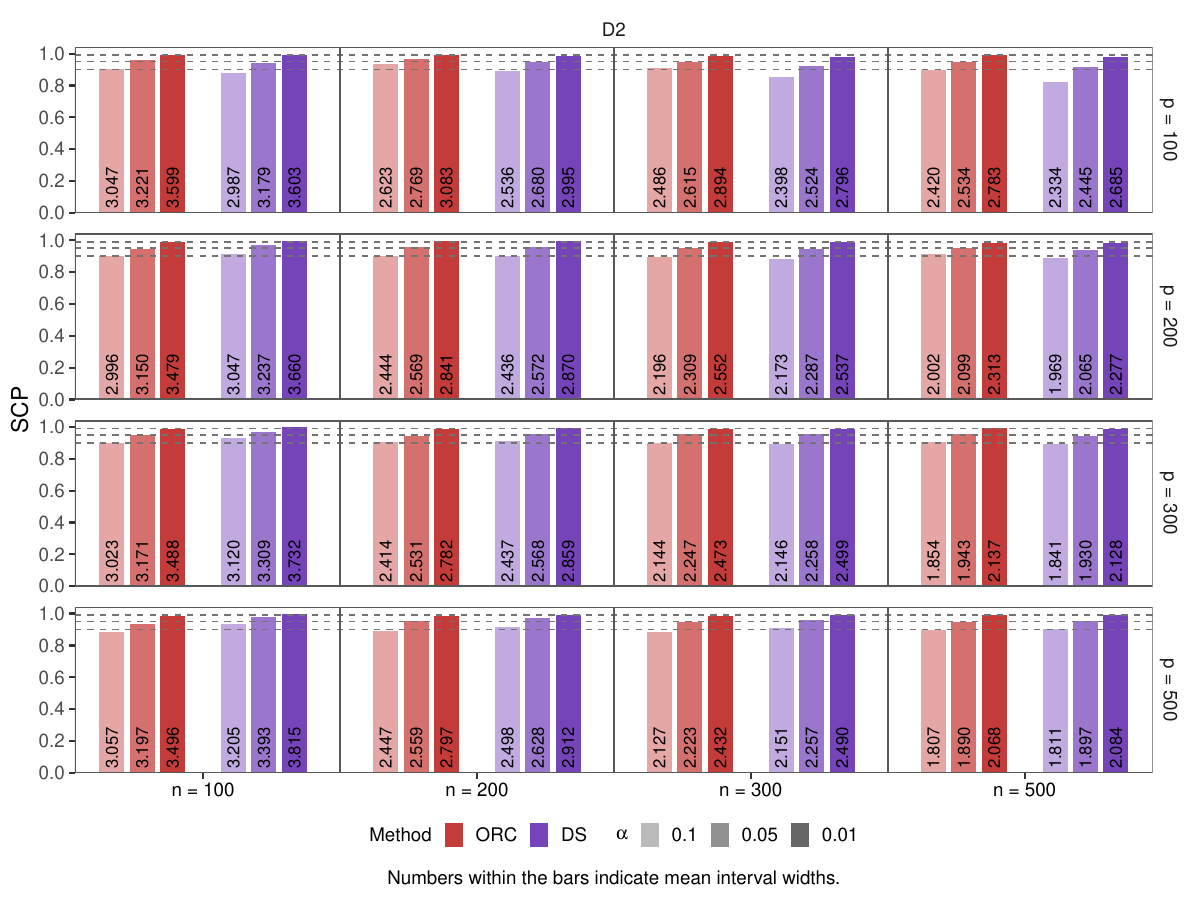}
\caption{Common components: Empirical simultaneous coverage measured as in~\eqref{eq:esc} of $\rce$ against $\orc$ for varying $\alpha \in \{0.01, 0.05, 0.1\}$ under Scenario~\eqref{scenario:D2} with the innovation distribution in~\ref{innov:two} when $r = 2$.}
\label{fig:scp_common_t9_D2_r2}
\end{figure}

\begin{figure}[h!t!b!]
\centering
\includegraphics[width=0.8\linewidth]{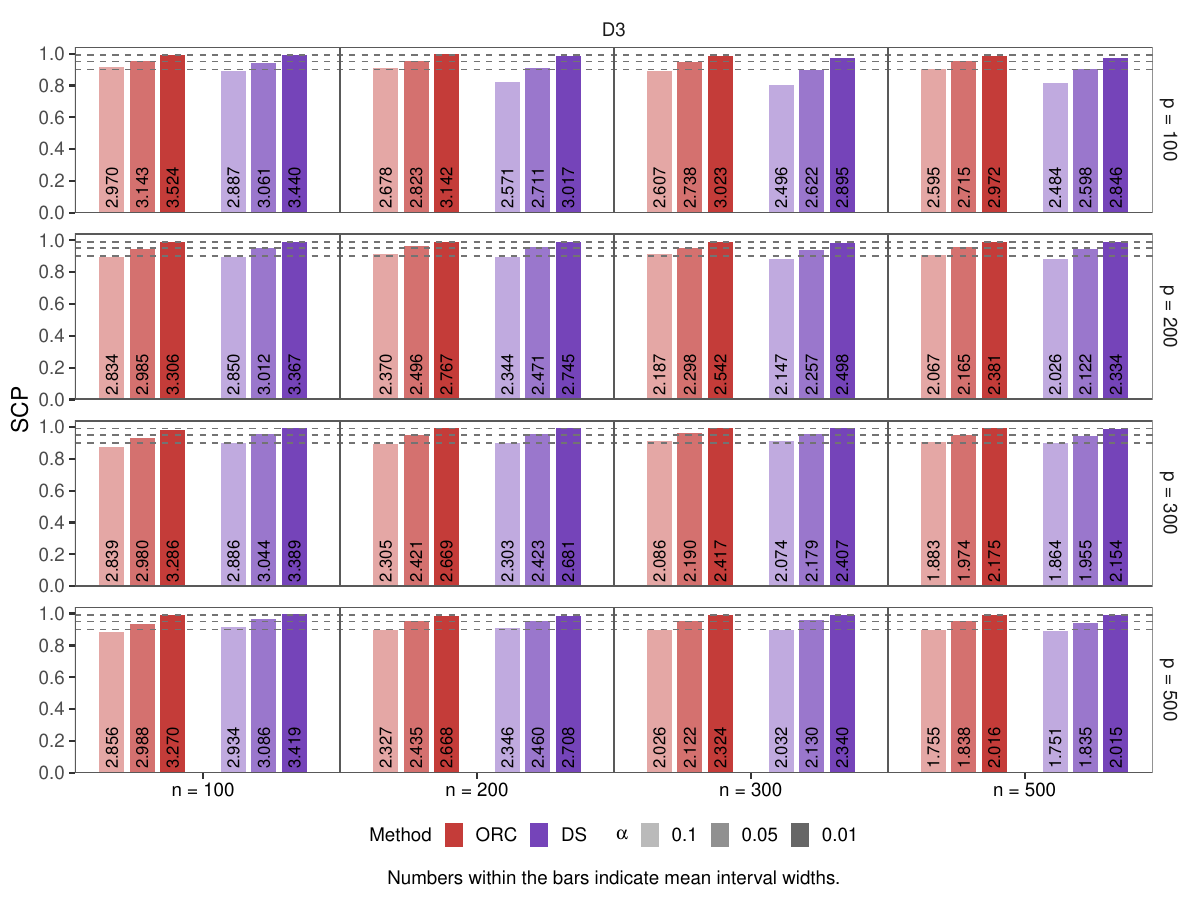}
\caption{Common components: Empirical simultaneous coverage measured as in~\eqref{eq:esc} of $\rce$ against $\orc$ for varying $\alpha \in \{0.01, 0.05, 0.1\}$ under Scenario~\eqref{scenario:D3} with the innovation distribution in~\ref{innov:two} when $r = 2$.}
\label{fig:scp_common_t9_D3_r2}
\end{figure}

\begin{figure}[h!t!b!]
\centering
\includegraphics[width=0.8\linewidth]{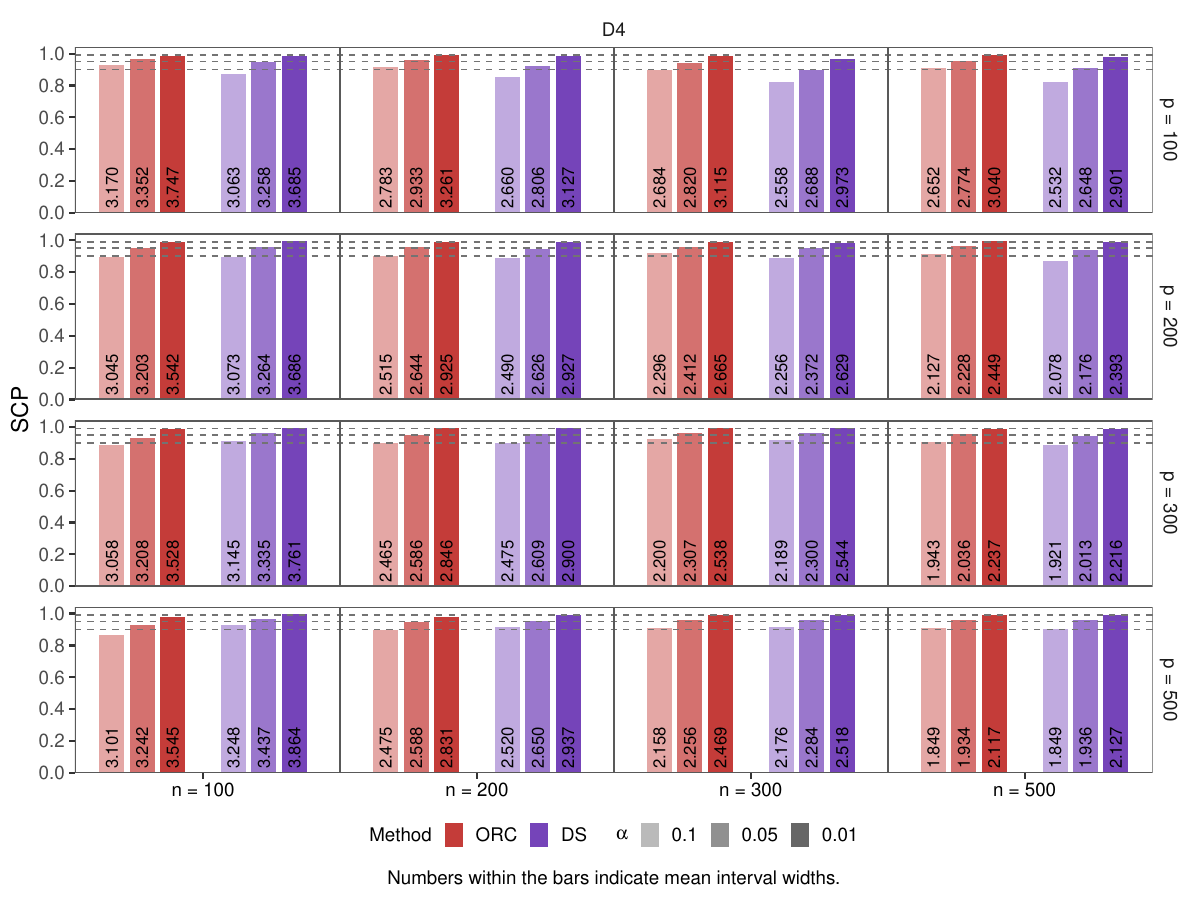}
\caption{Common components: Empirical simultaneous coverage measured as in~\eqref{eq:esc} of $\rce$ against $\orc$ for varying $\alpha \in \{0.01, 0.05, 0.1\}$ under Scenario~\eqref{scenario:D4} with the innovation distribution in~\ref{innov:two} when $r = 2$.}
\label{fig:scp_common_t9_D4_r2}
\end{figure}

\begin{figure}[h!t!b!]
\centering
\includegraphics[width=0.8\linewidth]{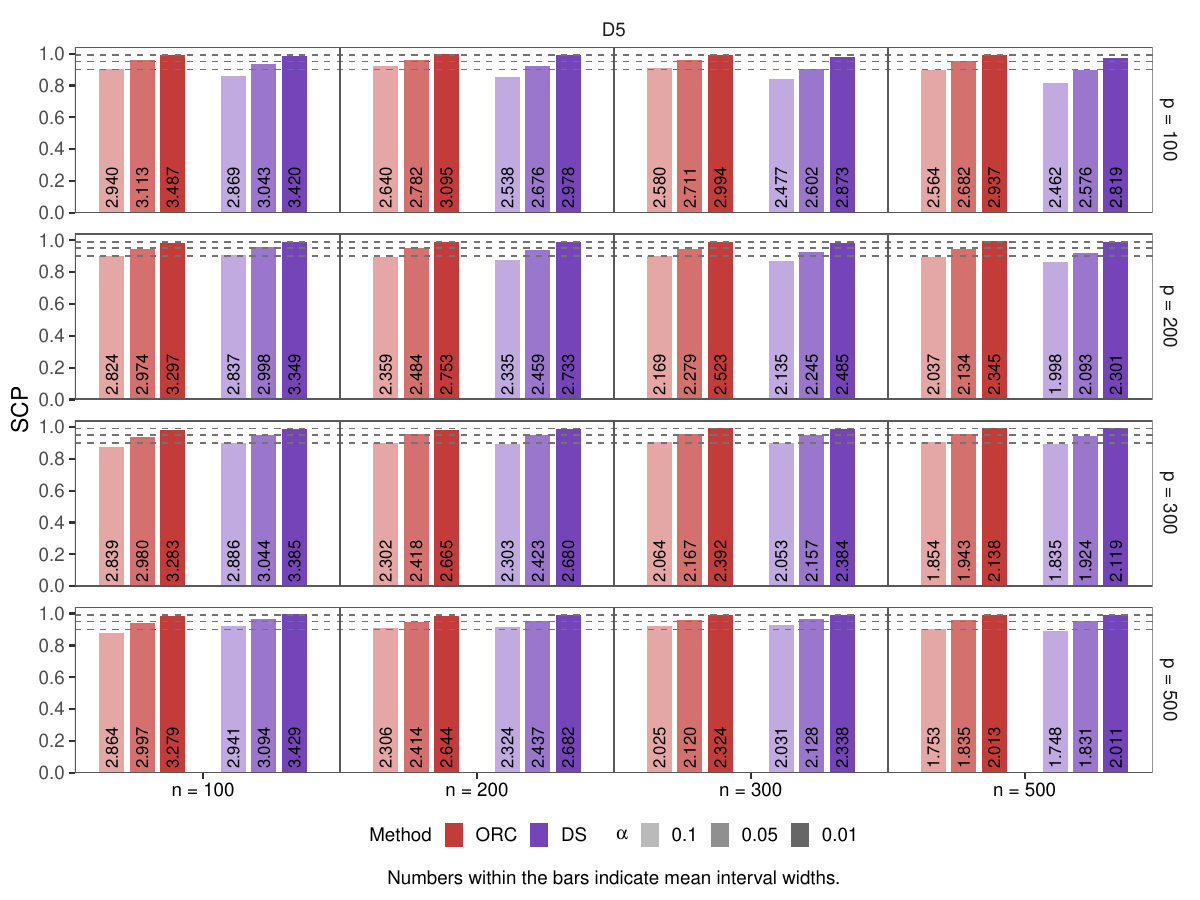}
\caption{Common components: Empirical simultaneous coverage measured as in~\eqref{eq:esc} of $\rce$ against $\orc$ for varying $\alpha \in \{0.01, 0.05, 0.1\}$ under Scenario~\eqref{scenario:D5} with the innovation distribution in~\ref{innov:two} when $r = 2$.}
\label{fig:scp_common_t9_D5_r2}
\end{figure}

\begin{figure}[h!t!b!]
\centering
\includegraphics[width=0.8\linewidth]{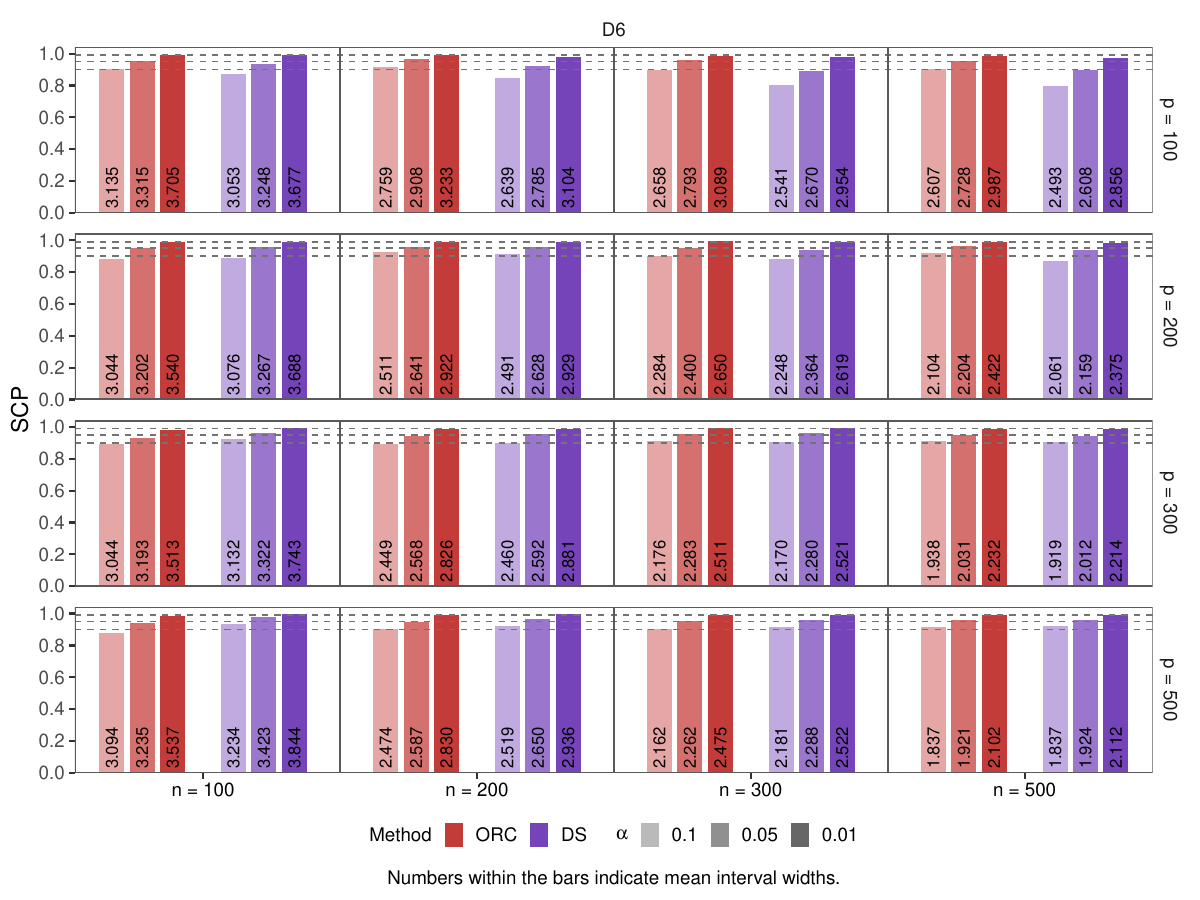}
\caption{Common components: Empirical simultaneous coverage measured as in~\eqref{eq:esc} of $\rce$ against $\orc$ for varying $\alpha \in \{0.01, 0.05, 0.1\}$ under Scenario~\eqref{scenario:D6} with the innovation distribution in~\ref{innov:two} when $r = 2$.}
\label{fig:scp_common_t9_D6_r2}
\end{figure}

Figures~\ref{fig:scp_common_gauss_D1_r1}--\ref{fig:scp_common_t9_D6_r2} report the empirical simultaneous coverage probabilities for common component inference under Scenarios~\eqref{scenario:D1}--\eqref{scenario:D6}, with Gaussian and standardised $t_9$ innovations and $r\in\{1,2\}$.
The results are presented for varying sample sizes and cross-sectional dimensions $n,p \in \{ 100,200,300,500\}$, at three nominal coverage levels $1-\alpha \in \{0.9,0.95,0.99\}$, using the critical value calibration methods $\orc$ and $\rce$ introduced in Section~\ref{sec:cv_cc}.

\subsubsection{Gaussian innovations with one factor}

\clearpage
\subsubsection{Gaussian innovations with two factors}

\clearpage
\subsubsection{Standardised \texorpdfstring{$t_9$}{t9} innovations with one factor}

\clearpage
\subsubsection{Standardised \texorpdfstring{$t_9$}{t9} innovations with two factors}

\clearpage
\section{Additional information for real data application}
\label{app:real}

\subsection{Cross-validation for truncation parameter selection}
\label{app:real:cv}

As noted in Section~\ref{sec:real:covid}, we adopt element-wise truncation to reduce the influence of extreme observations.
For the selection of the truncation parameter $\varpi$,
we adopt the following cross-validation procedure motivated by \cite{barigozzi2025tail} and \cite{dijk2025tail}.

We split the sample into two halves, with their sets of indices denoted by $\mc I_1$ and $\mc I_2$, and select $\varpi$ by minimising
\[
\text{CV}(\varpi) =  \l\vert \wh{\bm\Gamma}_{X,\mc I_1 }(\varpi) - \wh{\bm\Gamma}_{X,\mc I_2 }(\infty) \r\vert_\infty + \l\vert \wh{\bm\Gamma}_{X,\mc I_2 }(\varpi) - \wh{\bm\Gamma}_{X,\mc I_1 }(\infty) \r\vert_\infty 
\]
over a data-driven grid, where $\wh{\bm\Gamma}_{X,\mc I }(\varpi)$ denotes the sample covariance matrix computed using the observations over the subset $\mc I$ truncated at the level $\varpi$.

\subsection{Treatment of COVID-19 via linear interpolation}
\label{app:real:li}

In place of the data truncation described in Section~\ref{sec:real:covid}, we consider linear interpolation over a five-month window from January to May 2020, extending the period between the NBER peak and trough by one month on either side.

Let $t_0$ denote the time stamp corresponding to December 2019. For each $i\in[p]$, we calculate
\[
\wt E_{it} = \l(1-\frac{t - t_0}{6} \r)E_{i,t_0} + \frac{t - t_0}{6} E_{i,t_0 + 6} \text{ \ for \ } t \in \{ t_0 + 1, \ldots, t_0 + 5\},
\]
while $\wt E_{it} = E_{it}$ elsewhere.
This linear interpolation step changes six monthly growth rates, from January to June 2020. Since the observed December and June levels are retained, cumulative log growth between the two endpoints is preserved. Each state therefore has the same full-sample mean growth rate in the original and interpolated panels.
With $\wt{E}_{it}$ in place of $E_{it}$, we compute $X_{it}$ in~\eqref{eq:real:centre}. 

\begin{figure}[h!t!b!]
\centering
\includegraphics[width=\linewidth]{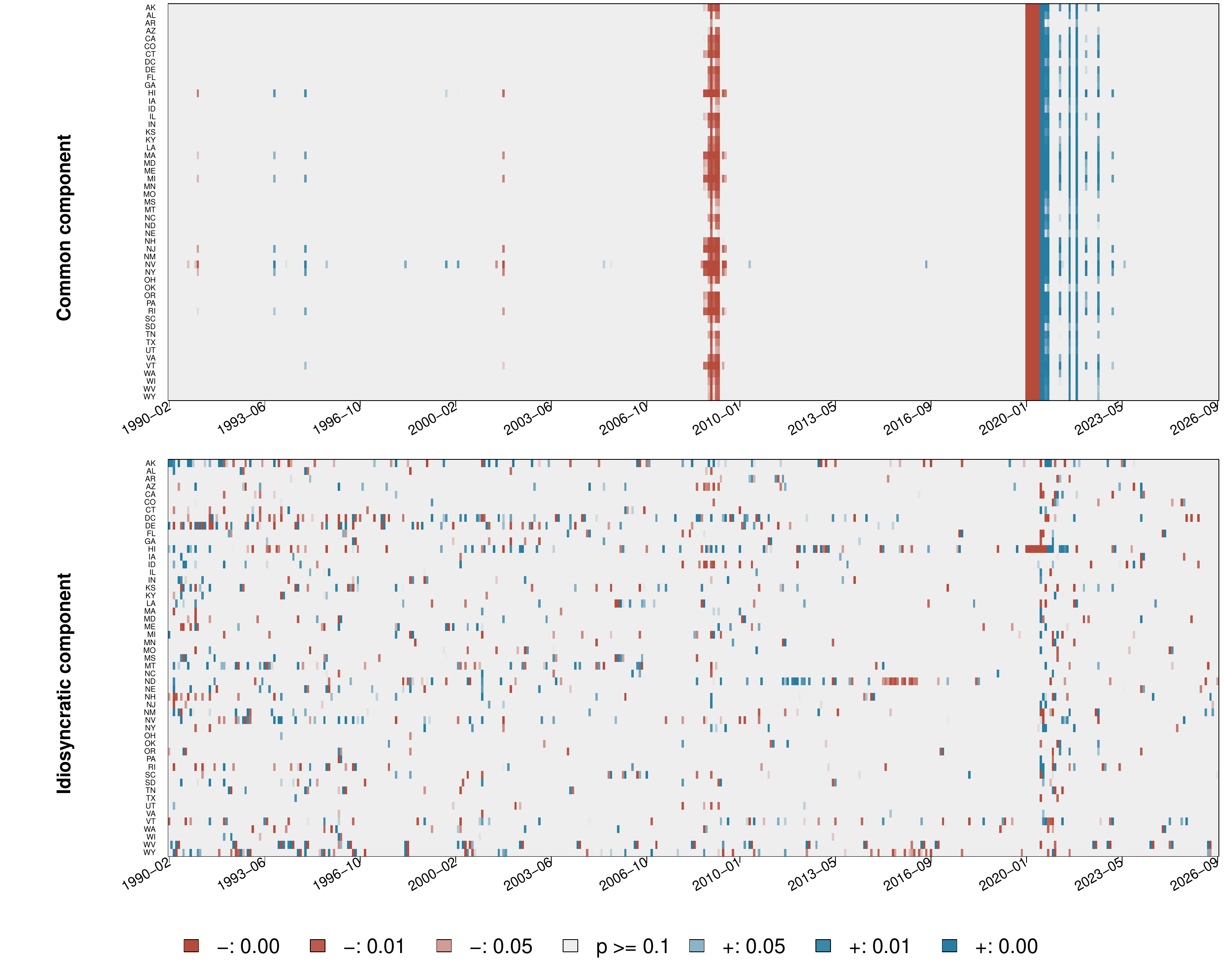}
\caption{Visualisation of the multiplicity-adjusted $p$-values for the common (top) and idiosyncratic (bottom) components of state-level employment growth, where the $x$-axis indicates time and $y$-axis the $p$ cross-sections. 
The $p$-values are calculated with the data obtained from linear interpolation. See Figure~\ref{fig:employment:heatmap:trunc} for more information.}
\label{fig:employment:heatmap:int}
\end{figure}

On such data, the first two eigenvalues of the sample covariance matrix account for 55.52\% and 4.08\% of the total variation, respectively. As in Section~\ref{sec:real}, the eigenvalue ratio criterion of \citet{ahn2013} selects one factor, and we therefore fit a one-factor model.
Figure~\ref{fig:employment:heatmap:int} shows broadly similar patterns in the multiplicity-adjusted $p$-values for the common and idiosyncratic components to those observable in
Figure~\ref{fig:employment:heatmap:trunc}, although fewer significant deviations are detected particularly for the idiosyncratic components.

\begin{figure}[h!t!p!]
\centering
\includegraphics[width=\textwidth]{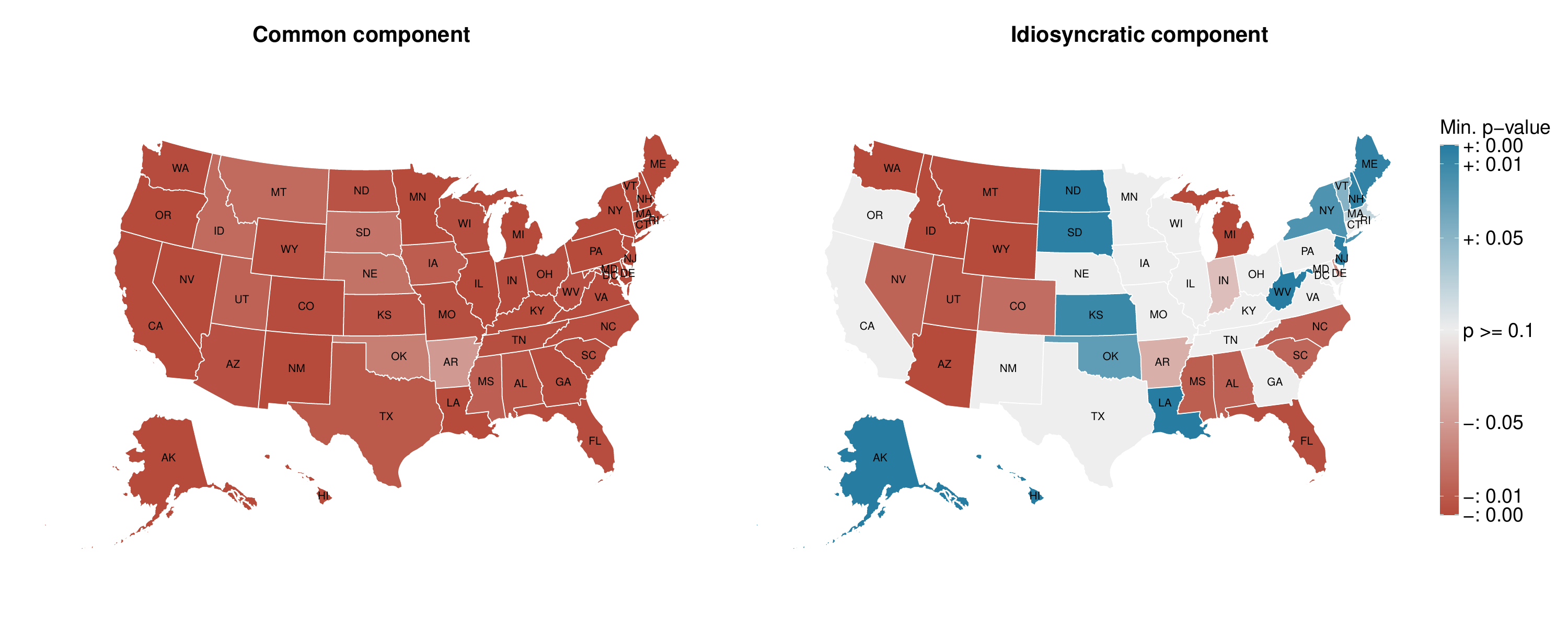}
\caption{Visualisation of the multiplicity-adjusted $p$-values for the common (left) and idiosyncratic (right) components of state-level employment growth from December 2007 to June 2009, when the data are pre-processed via linear interpolation. 
Shaded areas mark the states, with the colours indicating the aggregation of the multiplicity-adjusted $p$-values over the period for each state at $\alpha = 0.1$. 
See the text for the full description.}
\label{fig:employment:map:crisis:int}
\end{figure}

\begin{figure}[h!t!b!p!]
\centering
\includegraphics[width=\textwidth]{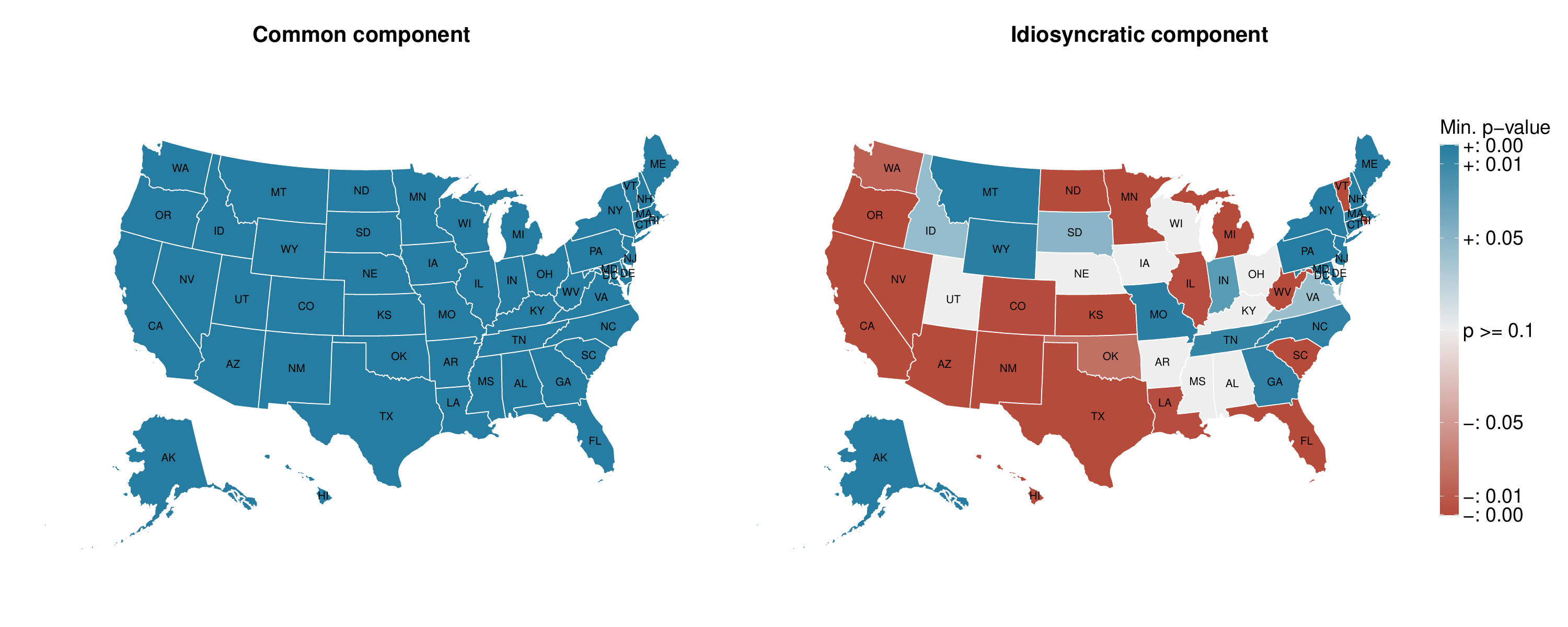}
\caption{Visualisation of the multiplicity-adjusted $p$-values for the common (left) and idiosyncratic (right) components of state-level employment growth from July 2020 to December 2020, when the data are pre-processed via linear interpolation.}
\label{fig:employment:map:recovery:int}
\end{figure}

Figures~\ref{fig:employment:map:crisis:int} and~\ref{fig:employment:map:recovery:int} present the aggregation of the multiplicity-adjusted $p$-values in the same two periods as those considered in Figures~\ref{fig:employment:map:crisis:trunc} and~\ref{fig:employment:map:recovery:trunc}, where similar geographical patterns are observed from the common components. 
During the Great Recession, significantly negative common components are found across all 51 states, while significantly positive common components are found across all states during the post-COVID-19 recovery period. 
The geographical patterns of significant idiosyncratic deviations are also broadly similar. In particular, the directions of the significant deviations in Hawaii, Minnesota and Idaho discussed in the main text remain unchanged. Overall, the empirical findings are insensitive to the choice of pre-processing method.

\end{document}